\documentclass[12pt]{article}
\pdfoutput=1
\usepackage[letterpaper]{geometry}
\usepackage{amsmath,amssymb,amsthm,bm,graphicx,float,array,multirow,multicol,rotfloat,caption,subcaption,hyperref,cleveref,enumerate,mathdots,adjustbox,booktabs,parskip,mathtools,tikz,tikz-cd,pdflscape,csquotes,lscape,rotating,empheq,mathrsfs,longtable,wasysym}
\usepackage{adjustbox}
\usepackage[para]{threeparttable}
\usepackage[usenames,dvipsnames]{xcolor}
\usepackage[all]{xy}
\usepackage[normalem]{ulem}
\usepackage[aligntableaux=center]{ytableau}
\usepackage[numbers,sort&compress]{natbib}

\hypersetup{
    colorlinks=true,
    linkcolor=black,
    citecolor=blue,
    urlcolor=RoyalBlue,
    pdftitle={Microscopic Aspects of Exceptional Flows},
    pdfauthor={Florent Baume, Guido Bonori, Craig Lawrie},
    }

\numberwithin{equation}{section}
\numberwithin{figure}{section}
\allowdisplaybreaks
\makeatletter
\usetikzlibrary{arrows,shapes.misc,positioning,decorations.pathmorphing,decorations.markings,decorations.pathreplacing,matrix,patterns,backgrounds}

\definecolor{gold}{RGB}{255,215,0}
\definecolor{purple}{RGB}{160,32,240}
\tikzset{
scale cd/.style={every label/.append style={scale=#1}, cells={nodes={scale=#1}}},
gauge/.style={rounded rectangle, draw=black!100, thick, minimum size=5mm}, 
gaugeD/.style={rounded rectangle, draw=black!100,double,thick,minimum size=5mm}, 
empty/.style={rounded rectangle, draw=white!100, thick, minimum size=5mm}, 
flavor/.style={rectangle, draw=black!100, thick, minimum size=5mm},
flavorD/.style={rectangle, draw=black!100, double,thick, minimum size=5mm},
node/.style={circle, thick, draw=black!100,fill=white!100, minimum size=2mm, inner sep=0pt},
sqnode/.style={rectangle
, thick, draw=black!100,fill=white!100, minimum size=2mm, inner sep=0pt
},
sonode/.style={circle, thick, draw=black!100,fill=red!100, minimum size=3mm, inner sep=0pt},
spnode/.style={circle, thick, draw=black!100,fill=blue!100, minimum size=3mm, inner sep=0pt},
fnode/.style={rectangle, thick, draw=black!100,fill=white!100, minimum size=3mm, inner sep=0pt},
tnode/.style={rounded rectangle, outer sep=0pt, thick, minimum size=5mm},
brace/.style={decoration={brace, mirror},decorate}
}

\newcommand\notsoscript{\@setfontsize\notsoscript{9}{7}}

\def\kaczero{0}
\def\kacgap{5mm}
\def\kacfirstgap{\kacgap}
\newcommand{\kaccross}[2]{\def\kaclab{#2}\ifx\kaclab\kaczero\else
    \draw[red, line width=1.2pt] ([shift={(-1.6mm,-1.6mm)}]#1.center) -- ([shift={(1.6mm,1.6mm)}]#1.center);
    \draw[red, line width=1.2pt] ([shift={(-1.6mm,1.6mm)}]#1.center) -- ([shift={(1.6mm,-1.6mm)}]#1.center);\fi}

\newcommand{\kacscale}{1}

\newcommand{\kacdiagram}[1][1]{\renewcommand{\kacscale}{#1}\kacdiagramx}

\newcommand{\kacdiagramx}[9]{\begin{gathered}
  \scalebox{\kacscale}{%
  \begin{tikzpicture}[kn/.style={circle, draw, thick, minimum size=2.5mm, inner sep=0pt}, every label/.style={inner sep=1pt}]
    \node[kn, fill=black, label=below:{\footnotesize $#1$}] (A1) {};
    \node[kn, label=below:{\footnotesize $#2$}] (A2) [right=\kacfirstgap of A1] {};
    \node[kn, label=below:{\footnotesize $#3$}] (A3) [right=\kacgap of A2] {};
    \node[kn, label=below:{\footnotesize $#4$}] (A4) [right=\kacgap of A3] {};
    \node[kn, label=below:{\footnotesize $#5$}] (A5) [right=\kacgap of A4] {};
    \node[kn, label=below:{\footnotesize $#6$}] (A6) [right=\kacgap of A5] {};
    \node[kn, label=below:{\footnotesize $#7$}] (B4) [right=\kacgap of A6] {};
    \node[kn, label=below:{\footnotesize $#8$}] (B2) [right=\kacgap of B4] {};
    \node[kn, label=right:{\footnotesize $#9$}] (B3) [above=\kacgap of A6] {};
    \draw (A1) -- (A2) -- (A3) -- (A4) -- (A5) -- (A6) -- (B4) -- (B2);
    \draw (A6) -- (B3);
    \kaccross{A1}{#1}\kaccross{A2}{#2}\kaccross{A3}{#3}\kaccross{A4}{#4}\kaccross{A5}{#5}\kaccross{A6}{#6}\kaccross{B4}{#7}\kaccross{B2}{#8}\kaccross{B3}{#9}
  \end{tikzpicture}%
  }
\end{gathered}}

\theoremstyle{plain}
\newtheorem*{thm*}{Theorem}
\newtheorem{thm}{Theorem}[section]

\newtheorem{conj}[thm]{Conjecture}

\newtheorem{proposal}[thm]{Proposal}

\theoremstyle{definition}
\newtheorem{defn}[thm]{Definition}
\newtheorem*{defn*}{Definition}

\makeatother

\DeclareMathOperator{\Tr}{Tr}

\DeclareMathOperator{\rk}{rk}

\newcommand{\fsu}{\mathfrak{su}}
\newcommand{\fu}{\mathfrak{u}}
\newcommand{\fso}{\mathfrak{so}}
\newcommand{\fsp}{\mathfrak{sp}}
\newcommand{\fg}{\mathfrak{g}}
\newcommand{\ff}{\mathfrak{f}}
\newcommand{\fe}{\mathfrak{e}}

\newcommand{\mcS}{\mathcal{S}}
\newcommand{\mcO}{\mathcal{O}}

\newcommand{\UV}{\mathrm{UV}}
\newcommand{\IR}{\mathrm{IR}}

\newcommand{\HB}{\mathrm{HB}}
\newcommand{\dd}{\mathrm{d}}

\begin{document}

\begin{titlepage}
    \vspace*{-3cm}
    \begin{flushright}
        {\tt DESY-26-060}\\
    \end{flushright}
    \begin{center}
        \vspace{1.4cm}

        {\LARGE\bfseries Microscopic Aspects of Exceptional Flows
        }

        \vspace{1.2cm}
        {\large
        Florent Baume,$^{1}$ Guido Bonori,$^{2}$ and Craig Lawrie$^{1,2}$\\}
        \vspace{.7cm}
        {$^1$ II.~Institut f\"ur Theoretische Physik, Universit\"at Hamburg, 22607 Hamburg, Germany}\par
        \vspace{.2cm}
        {$^2$ Deutsches Elektronen-Synchrotron DESY,
        Notkestr.~85, 22607 Hamburg, Germany}\par

        \vspace{.3cm}

        \scalebox{.9}{\tt fbaume-hep@protonmail.ch, guido.bonori@desy.de, craig.lawrie1729@gmail.com}\par
        \vspace{1.2cm}
        \textbf{Abstract}
    \end{center}
    Orbi-instantons are the 6d $(1,0)$ SCFTs that describe M5-branes probing an M9-brane on a $\mathbb{C}^2/\mathbb{Z}_K$ orbifold singularity, and they are labeled by a homomorphism $\rho : \mathbb{Z}_K \rightarrow E_8$. Theories with different $\rho$ are related by Higgs branch renormalization group flows, but, unlike for Higgsing by a nilpotent orbit, the microscopic description of these flows is not known: there is no $\mathfrak{su}(2)$ subalgebra with which the R-symmetry can mix, and it is not even known which operator acquires a vacuum expectation value. In this work, we propose that the infrared R-symmetry is the ultraviolet R-symmetry shifted by the dominant coweight of $\mathfrak{e}_8$ associated with $\rho$, and that the modes which decouple along the flow form the positively-graded part of $\mathfrak{e}_8$ under the induced $\mathbb{Z}$-grading, each transforming under the infrared R-symmetry in the representation whose dimension is its grade. We show that this proposal reproduces the anomaly polynomials of the infrared SCFTs, and that it requires the Higgs branch chiral ring of the orbi-instanton to contain towers of $\mathfrak{e}_8$-adjoint-valued generators of increasing R-charge, which we find in the Hall--Littlewood indices of the exceptional class $\mathcal{S}$ theories obtained by torus compactification. We propose an explicit vacuum that preserves the infrared R-symmetry, in which the generators of the towers acquire nilpotent vacuum expectation values, and we formulate the analogue, for discrete homomorphisms, of the Higgsing of a puncture at the level of the index.

    \vfill
\end{titlepage}

\tableofcontents

\newpage

\section{Introduction}\label{sec:intro}

Six-dimensional superconformal field theories (SCFTs) were anticipated from the classification of superconformal algebras \cite{Nahm:1977tg} and first constructed in string theory \cite{Witten:1995zh,Strominger:1995ac,Seiberg:1996qx}. They possess no supersymmetry-preserving relevant or marginal deformations \cite{Cordova:2015fha,Louis:2015mka,Cordova:2016xhm}, and thus admit no weakly-coupled Lagrangian description. Nevertheless, a vast landscape of 6d $(1,0)$ SCFTs has been constructed, and conjecturally classified, via F-theory on non-compact elliptically-fibered Calabi--Yau threefolds \cite{Heckman:2013pva,Heckman:2015bfa,Distler:2022yse} (see \cite{Heckman:2018jxk} for a review), and much of their physics can be extracted from the effective field theory at the generic point of the tensor branch.

A particularly rich source of information is the Higgs branch. As a 6d $(1,0)$ SCFT has eight supercharges, its Higgs branch is a hyperk\"ahler cone \cite{Hitchin:1986ea}, which is moreover expected to be a symplectic singularity \cite{Beauville_2000}, or a union thereof; its holomorphic functions make up the Higgs branch chiral ring. There are two levels at which one can try to understand Higgs branch renormalization group flows. Macroscopically, one would like to know which interacting fixed points lie on the Higgs branch and how they are related; this information is captured by the foliation of the Higgs branch into symplectic leaves, and the associated Hasse diagram \cite{Bourget:2019aer}. In 6d, this structure has been explored extensively via complex structure deformations of the F-theory geometry, via magnetic quivers \cite{Cremonesi:2015lsa,Ferlito:2017xdq,Cabrera:2019izd}, and via quiver subtraction/decay and fission \cite{Cabrera:2018ann,Bourget:2019aer,Bourget:2023dkj,Bourget:2024mgn,Lawrie:2024wan}; a small sample is \cite{Heckman:2015ola,Heckman:2016ssk,Mekareeya:2016yal,Heckman:2018pqx,Hassler:2019eso,Frey:2018vpw,Hanany:2018uhm,Cabrera:2019dob,Baume:2021qho,Distler:2022yse,Distler:2022kjb,Fazzi:2022yca,Fazzi:2022hal,Lawrie:2023uiu,Baume:2023onr,Lawrie:2024zon,Lawrie:2025exx}. Microscopically, one would like to know, along a given flow, how the operator spectrum of the ultraviolet SCFT reorganizes itself in the infrared: which operators decouple as free fields, which survive to form the infrared SCFT, and how the infrared $\mathfrak{su}(2)_R$ R-symmetry acts on them. In general, the infrared R-symmetry may be entirely emergent; nevertheless, for nilpotent Higgsing, and, as we argue in this work, for the Higgsing of orbi-instantons, its Cartan can be tracked along the flow. It is this second, microscopic, question that we address in this work.

For one important class of Higgs branch renormalization group flows the microscopic picture is well understood.\footnote{See \cite{Baume:2023onr,Couzens:2023kyf} for recent detailed reviews of nilpotent Higgsing.} Let $\mathfrak{f}$ be a non-Abelian flavor symmetry of an SCFT; giving a nilpotent vacuum expectation value to the associated moment map, valued in a nilpotent orbit $O$ of $\mathfrak{f}$, triggers a Higgs branch flow which depends only on $O$ \cite{Heckman:2016ssk,Heckman:2018pqx,Hassler:2019eso}. By the Jacobson--Morozov theorem, $O$ corresponds to an embedding $\mathfrak{su}(2)_X \hookrightarrow \mathfrak{f}$, under which
\begin{equation}\label{eqn:nilpbranch}
    \mathfrak{f} \,\rightarrow\, \mathfrak{su}(2)_X \oplus \mathfrak{f}_O \,, \qquad \textbf{adj} \,\rightarrow\, \bigoplus_\ell \, (\bm{d}_\ell, \bm{R}_\ell) \,.
\end{equation}
The vacuum expectation value breaks $\mathfrak{su}(2)_R \oplus \mathfrak{su}(2)_X$ to the anti-diagonal combination of their Cartans, which becomes the Cartan of the infrared R-symmetry, and the modes that decouple are the Nambu--Goldstone modes inside of the moment map \cite{Tachikawa:2015bga}, transforming as
\begin{equation}\label{eqn:nilpNG}
    \bigoplus_\ell \, (\bm{d}_\ell - \bm{1}, \bm{R}_\ell) \,,
\end{equation}
of $\mathfrak{su}(2)_R^{\text{IR}} \oplus \mathfrak{f}_O$. These account for $(\dim O)/2$ free hypermultiplets, whose scalars span the tangent directions to the complexified orbit through the vacuum, that is, the Nambu--Goldstone bosons of the broken generators of $\mathfrak{f}$ together with their quasi-Nambu--Goldstone (super)partners. This simple bottom-up picture was shown in \cite{Baume:2023onr} to reproduce exactly the anomaly polynomials of all nilpotently Higgsed long 6d $(1,0)$ SCFTs, as determined from their tensor branch descriptions.

In this work, we study a class of Higgs branch renormalization group flows to which this picture does not apply, namely the flows of the rank $N$ $(\mathfrak{e}_8, \mathfrak{su}(K))$ orbi-instanton, which we denote by $\mathcal{O}_{N,K}$. It is the 6d $(1,0)$ SCFT living on a stack of $N$ M5-branes probing a $\mathbb{C}^2/\mathbb{Z}_K$ orbifold singularity, inside of an end-of-the-world M9-brane \cite{DelZotto:2014hpa}.\footnote{See \cite{Lawrie:2023uiu} for a recent review of the A-type orbi-instanton SCFTs.} At the generic point of its tensor branch it is described by the effective field theory\footnote{We review the notation for such tensor branch configurations in Section \ref{sec:review}.}
\begin{equation}\label{eqn:introTB}
    \operatorname{TB}\left[\mathcal{O}_{N,K}\right] \,\, = \,\, 1\,2\,\overset{\mathfrak{su}_2}{2}\,\overset{\mathfrak{su}_3}{2}\cdots \overset{\mathfrak{su}_{K-1}}{2}\,\overset{\mathfrak{su}_{K}}{2} \, \underbrace{\,\overset{\mathfrak{su}_{K}}{2} \cdots \overset{\mathfrak{su}_{K}}{2}\,}_{N-1} \,,
\end{equation}
and it has flavor symmetry $\mathfrak{e}_8 \oplus \mathfrak{su}(K) \oplus \mathfrak{u}(1)$, which may enhance when $N$ or $K$ is small. The $\mathfrak{su}(K)$ arises from the orbifold, and its nilpotent Higgsing is of the type just described. The $\mathfrak{e}_8$, on the other hand, arises from the M9-brane. Breaking it requires a choice of boundary condition for the $E_8$-bundle on the $S^3/\mathbb{Z}_K$ at infinity, that is, a choice of flat connection, or equivalently of a homomorphism
\begin{equation}
    \rho : \mathbb{Z}_K \rightarrow E_8 \,,
\end{equation}
up to conjugation. Such homomorphisms are captured by Kac diagrams \cite{Kac:1990gs,Reeder-torsion}:\footnote{See \cite{Arias-Tamargo:2026rrf} for a recent summary of the results of Kac on finite-order embeddings.} a (not necessarily faithful) homomorphism $\mathbb{Z}_K \rightarrow E_8$ is specified, up to conjugation, by non-negative integers $\lambda_i$, known as \emph{Kac labels}, assigned to the nodes of the affine $\mathfrak{e}_8$ Dynkin diagram, as we review in Section \ref{sec:Kac}. Following \cite{Lawrie:2023uiu}, we name each node of the affine Dynkin diagram by its affine mark, distinguishing the repeated marks by a prime:
\begin{equation}\label{eqn:introKacdiagram}
    \begin{gathered}
        \begin{tikzpicture}[every node/.style={circle, draw, thick, minimum size=2.5mm, inner sep=0pt}]
            \node[fill=black, label=below:{\footnotesize $\lambda_1$}] (A1) {};
            \node[label=below:{\footnotesize $\lambda_2$}] (A2) [right=6mm of A1] {};
            \node[label=below:{\footnotesize $\lambda_3$}] (A3) [right=6mm of A2] {};
            \node[label=below:{\footnotesize $\lambda_4$}] (A4) [right=6mm of A3] {};
            \node[label=below:{\footnotesize $\lambda_5$}] (A5) [right=6mm of A4] {};
            \node[label=below:{\footnotesize $\lambda_6$}] (A6) [right=6mm of A5] {};
            \node[label=below:{\footnotesize $\lambda_{4'}$}] (B4) [right=6mm of A6] {};
            \node[label=below:{\footnotesize $\lambda_{2'}$}] (B2) [right=6mm of B4] {};
            \node[label=right:{\footnotesize $\lambda_{3'}$}] (B3) [above=5mm of A6] {};
            \draw (A1) -- (A2) -- (A3) -- (A4) -- (A5) -- (A6) -- (B4) -- (B2);
            \draw (A6) -- (B3);
        \end{tikzpicture}
    \end{gathered} \,,
\end{equation}
where the affine node is shaded. The Kac labels are constrained to satisfy
\begin{equation}\label{eqn:introKac}
    \lambda_1 + 2(\lambda_2 + \lambda_{2'}) + 3(\lambda_3 + \lambda_{3'}) + 4(\lambda_4 + \lambda_{4'}) + 5\lambda_5 + 6\lambda_6 = K \,,
\end{equation}
and, up to conjugation, the image of the generator of $\mathbb{Z}_K$ is
\begin{equation}\label{eqn:introgenerator}
    g \,=\, \exp\left( \frac{2\pi i}{K} \sum_i \lambda_i \, \omega_i^\vee \right) \,,
\end{equation}
where the sum runs over the non-affine nodes and the $\omega_i^\vee$ are the fundamental coweights.\footnote{Throughout this work, unless stated otherwise, the index $i$, and any sum over it, runs over the non-affine nodes, $i \in \{2, 3, 4, 5, 6, 4', 3', 2'\}$. Following the standard conventions, we also use $i$ to label the curves of a tensor branch configuration, and the gauge algebras that they support, when discussing the tensor branch effective field theory and the Green--Schwarz mechanism, and to label the irreducible representations in the decomposition of a representation; it should always be clear from the context which is meant.}
The continuous flavor symmetry that survives the breaking is the fixed-point subalgebra of $\mathfrak{e}_8$ under $\rho$, that is, the centralizer of $g$, and its semisimple part, $\mathfrak{f}_\rho$, is read off from the zero-labeled subdiagram of the Kac diagram. For example, for $K > 2$, $\lambda_1 = K-2$ and $\lambda_2 = 1$ yields $\mathfrak{f}_\rho = \mathfrak{e}_7$, while $\lambda_{2'} = 2$ with all other labels vanishing, which is possible only for $K = 4$, yields $\mathfrak{f}_\rho = \mathfrak{so}(16)$. Together with a nilpotent orbit $O$ of $\mathfrak{su}(K)$, this gives rise, for $N$ sufficiently large, to the family of interacting 6d $(1,0)$ SCFTs
\begin{equation}\label{eqn:introfamily}
    \mathcal{O}_{N,K}(\rho, O) \,,
\end{equation}
which are expected to be connected to $\mathcal{O}_{N,K}$ by Higgs branch renormalization group flows \cite{DelZotto:2014hpa}. Much is known about these theories: their tensor branch descriptions and the class $\mathcal{S}$ \cite{Gaiotto:2009we,Gaiotto:2009hg} descriptions of their torus compactifications \cite{Mekareeya:2017jgc,Frey:2018vpw,Baume:2021qho}, their anomaly polynomials, fixed in \cite{Mekareeya:2017jgc} by consistency with the tensor branch and recently derived from anomaly inflow \cite{Zhang:2026eir}, the global structure of their flavor symmetry \cite{Heckman:2022suy}, and the structure of their Higgs branches via magnetic quivers \cite{Cabrera:2019izd,Lawrie:2023uiu}. They have moreover been shown to be the common origin, upon compactification to four dimensions, of all A-type class $\mathcal{S}$ theories \cite{Giacomelli:2024ycb}, and of the A-type Argyres--Douglas theories \cite{Giacomelli:2025zqn}. They are also the building blocks of the heterotic ALE instanton little string theories \cite{Aspinwall:1997ye,Intriligator:1997dh,Blum:1997mm,DelZotto:2022ohj,DelZotto:2022xrh,Bhardwaj:2022ekc,DelZotto:2023myd,DelZotto:2023nrb,Ahmed:2023lhj,Mansi:2023faa,Lawrie:2023uiu}.

While the top-down description from the M9-brane and the corresponding choice of flat connection on the $E_8$-bundle is well understood, what is missing is the microscopic, 6d field-theoretic, picture of the flow
\begin{equation}\label{eqn:introflow}
    \mathcal{O}_{N,K}(\varnothing, O) \,\,\longrightarrow\,\, \mathcal{O}_{N,K}(\rho, O) \,,
\end{equation}
where $\varnothing$ denotes the trivial homomorphism. There is no nilpotent orbit, and thus no $\mathfrak{su}(2)_X$ whose Cartan can recombine with that of $\mathfrak{su}(2)_R$; the datum $\rho$ is discrete. Indeed, it is not even known which operator acquires a vacuum expectation value to trigger the flow. Since the infrared flavor symmetry is the centralizer of the semisimple element $g$, one might expect the vacuum expectation value to be semisimple and aligned with $g$; we will argue instead for a collection of nilpotent vacuum expectation values, carried not only by the moment map but also by further operators in the Higgs branch chiral ring. Even without knowing this, a simple counting argument shows that, whatever triggers the flow, the decoupled modes cannot, in general, all be Nambu--Goldstone modes. The difference in Higgs branch dimension along the flow in equation \eqref{eqn:introflow} is \cite{Mekareeya:2017jgc}
\begin{equation}\label{eqn:introDHB}
    \Delta\mathrm{HB} \,=\, \sum_i \lambda_i \, \langle \varrho, \omega_i^\vee \rangle \,=\, 29\,\lambda_2 + 57\,\lambda_3 + 84\,\lambda_4 + 110\,\lambda_5 + 135\,\lambda_6 + 68\,\lambda_{3'} + 91\,\lambda_{4'} + 46\,\lambda_{2'} \,,
\end{equation}
where $\varrho$, half of the sum of the positive roots, is the Weyl vector of $\mathfrak{e}_8$, whose coefficients in the basis of simple roots are those appearing in equation \eqref{eqn:introDHB}; this is the number of free hypermultiplets that decouple. Consider now the homomorphisms with $\lambda_2 = m$, $\lambda_1 = K - 2m > 0$, and all other labels vanishing. For every such $m$, the infrared flavor symmetry contains $\mathfrak{e}_7 \oplus \mathfrak{u}(1)$. The vacuum need not preserve all of this, since part of the infrared flavor symmetry may be emergent, but in any case, as the $\mathfrak{su}(K) \oplus \mathfrak{u}(1)$ flavor symmetry, where $O$ is the trivial nilpotent orbit, is preserved along the flow, at most the $248$ generators of $\mathfrak{e}_8$ are broken. By Goldstone's theorem, each broken generator gives rise to a Nambu--Goldstone boson, which belongs to a single free hypermultiplet, and so at most $248$ free hypermultiplets can contain a Nambu--Goldstone boson, independently of which operator acquires the vacuum expectation value.\footnote{For nilpotent Higgsing, the Nambu--Goldstone bosons, together with their quasi-Nambu--Goldstone (super)partners, fill out these hypermultiplets completely, and there are only half as many hypermultiplets as there are broken generators of the complexified flavor symmetry. In general, the remaining scalars in such a hypermultiplet need not be associated with any broken generator, as we see in Section \ref{sec:proposedvacuum}.} Even allowing for the breaking of $\mathfrak{su}(2)_R$ and of conformal symmetry, whose Nambu--Goldstone bosons together fill a single hypermultiplet, at most $249$ free hypermultiplets can be accounted for in this way. However, $\Delta\mathrm{HB} = 29m$ grows without bound as $K$, and thus $m$, increases. At least some of the decoupled modes must therefore have a different origin. In the rest of this work we refer to all of the modes that decouple simply as the \emph{decoupled modes}, reserving the term Nambu--Goldstone modes for the nilpotent case \cite{Tachikawa:2015bga}, where it is appropriate.

\subsection{Summary of Results and Outline}

Our first result is a proposal for the decoupled modes and the infrared R-symmetry. The Kac labels define the dominant coweight
\begin{equation}
    \lambda_\rho^\vee \,=\, \sum_i \lambda_i \, \omega_i^\vee \,,
\end{equation}
so that $g = \exp(2\pi i \lambda_\rho^\vee/K)$, as in equation \eqref{eqn:introgenerator}. The element $g$ itself only defines a $\mathbb{Z}_K$-grading of $\mathfrak{e}_8$, by its eigenvalues \cite{Reeder-torsion,Reeder:2012gradings}; the coweight $\lambda_\rho^\vee$, however, induces a $\mathbb{Z}$-grading, with a root $\alpha$ assigned grade $q = \langle \alpha, \lambda_\rho^\vee \rangle$, under which
\begin{equation}\label{eqn:intrograding}
    \mathfrak{e}_8 \,=\, \bigoplus_{q \in \mathbb{Z}} \mathfrak{g}_q \,, \qquad \bm{248} \,\rightarrow\, \bigoplus_i \, \bm{R}_i^{(q_i)} \,,
\end{equation}
where the $\bm{R}_i$ are irreducible representations of $\mathfrak{g}_0$ and the superscript records the grade, so that $\mathfrak{g}_q = \bigoplus_{q_i = q} \bm{R}_i$. Reducing $q$ modulo $K$ recovers the $\mathbb{Z}_K$-grading, and the fixed-point subalgebra is the sum of all $\mathfrak{g}_q$ with $q \equiv 0 \bmod K$. The highest root has grade $K - \lambda_1$, and so, when $\lambda_1 \neq 0$, the fixed-point subalgebra is $\mathfrak{g}_0 = \mathfrak{f}_\rho \oplus \mathfrak{u}(1)^{8 - \operatorname{rk}(\mathfrak{f}_\rho)}$, while, when $\lambda_1 = 0$, it also contains $\mathfrak{g}_{\pm K}$, such that $\mathfrak{f}_\rho$ is strictly larger than the semisimple part of $\mathfrak{g}_0$. Our proposal has two parts. First, the Cartan of the infrared R-symmetry is the image of the Cartan of $\mathfrak{su}(2)_R$ shifted by this grading, that is, of the ultraviolet generator
\begin{equation}\label{eqn:introRIR}
    R_\rho \,=\, R - \lambda_\rho^\vee \,,
\end{equation}
where $R$ is the Cartan generator of $\mathfrak{su}(2)_R$, normalized to integer charges such that a representation of weight $r$, or, equivalently, of spin $r/2$, has charges $-r, -r+2, \dots, r$, and $\lambda_\rho^\vee$ is regarded as an element of the Cartan subalgebra of $\mathfrak{e}_8$, acting on $\mathfrak{g}_q$ with eigenvalue $q$. It generates a $\mathfrak{u}(1)$ subalgebra of the ultraviolet $\mathfrak{e}_8$ flavor symmetry that commutes with $\mathfrak{g}_0$, and $R_\rho$ shifts the R-charge of an operator in $\mathfrak{g}_q$ by $-q$. Second, the decoupled modes transform as
\begin{equation}\label{eqn:introproposal}
    \bigoplus_{q_i > 0} \, (\bm{q}_i, \bm{R}_i) \,,
\end{equation}
of $\mathfrak{su}(2)_R^{\text{IR}}$ and of the semisimple part of $\mathfrak{g}_0$, where the latter is $\mathfrak{f}_\rho$ when $\lambda_1 \neq 0$. This is the natural analogue of equation \eqref{eqn:nilpNG}: graded by the Cartan generator $h$ of $\mathfrak{su}(2)_X$, the Nambu--Goldstone modes are $\bigoplus_{q > 0} (\bm{q}, \mathfrak{f}_q \cap \ker \operatorname{ad}_e)$, where $(e, h, f)$ is the $\mathfrak{su}(2)_X$ triple containing the nilpotent vacuum expectation value $e$, and our proposal replaces $h$ by $\lambda_\rho^\vee$ and, as $\rho$ provides no analogue of this triple, drops the restriction to the kernel of $\operatorname{ad}_e$. The number of decoupled fermions is $\sum_{q > 0} q \dim \mathfrak{g}_q$, exactly twice equation \eqref{eqn:introDHB}. As every vector of positive grade, rather than only the highest weight vectors, gives rise to a decoupled mode, the decoupled modes can outnumber the Nambu--Goldstone modes of any symmetry breaking; when $\lambda_\rho^\vee$ happens to be the Cartan generator of an $\mathfrak{su}(2)$ subalgebra, such that the flow can be compared directly with the nilpotent Higgsing by the corresponding nilpotent orbit $O_\rho$, the excess, $2\Delta\mathrm{HB} - \dim O_\rho = \sum_{q \geq 3} (q - 2) \dim \mathfrak{g}_q$, is present only when there are vectors of grade three or more. Note that each $\bm{R}_i$ with $q_i > 0$ appears with multiplicity $q_i$, filling out an infrared R-symmetry multiplet of dimension $q_i$; we return to the origin of these multiplets below.

We emphasize that both parts of the proposal depend on $\rho$ only through the coweight $\lambda_\rho^\vee$, and so they apply uniformly to all homomorphisms, whether or not the Kac label of the affine node vanishes. The two cases differ only in the infrared: when $\lambda_1 = 0$, the part of $\mathfrak{f}_\rho$ that is associated with the affine node is not contained in $\mathfrak{g}_0$, and the corresponding part of the infrared flavor symmetry is necessarily emergent, as we explain in Section \ref{sec:decoupled}.

Our first piece of evidence for this proposal is that it reproduces the infrared anomalies, which can be computed from the tensor branch effective field theory \cite{Ohmori:2014pca,Ohmori:2014kda,Intriligator:2014eaa}. Both parts are needed: we restrict the anomaly polynomial of $\mathcal{O}_{N,K}(\varnothing, O)$ to the semisimple part of $\mathfrak{g}_0$ and to the infrared R-symmetry in equation \eqref{eqn:introRIR}, subtract the contribution of the decoupled modes in equation \eqref{eqn:introproposal}, and find exactly the anomaly polynomials of $\mathcal{O}_{N,K}(\rho, O)$ derived in \cite{Mekareeya:2017jgc,Zhang:2026eir}, supplemented by the terms involving the flavor backgrounds, which we determine from the tensor branch; the agreement holds for all terms involving the R-symmetry, the gravitational background, and the non-Abelian part of $\mathfrak{g}_0$, including when $\lambda_1=0$. Abelian flavor symmetries are not considered systematically in this work, although we give two examples in Appendix \ref{app:I8-lambda0} for completeness.\footnote{It is straightforward to extend the analysis to include Abelian flavor symmetries; one must only take care to retain the $\mathfrak{u}(1)$ factors which are free of ABJ anomalies, a subtlety which does not arise for non-Abelian flavor symmetries as their generators are traceless \cite{Lee:2018ihr,Apruzzi:2020eqi}.}
This gives a closed-form expression for the anomalies of the whole family in equation \eqref{eqn:introfamily}, generalizing the results of \cite{Baume:2023onr} for $\rho$ trivial; each term has a clear origin in the grading of $\mathfrak{e}_8$ induced by $\rho$.

It is natural to ask what such a prediction implies for the flow itself. 't Hooft anomaly matching \cite{tHooft:1979rat,Frishman:1980dq} relates ultraviolet and infrared anomalies only for symmetries that are preserved by the vacuum, and the superconformal R-symmetry is broken at every point of the Higgs branch other than the origin. For the infrared anomalies involving the R-symmetry to be determined by those of the ultraviolet theory, the vacuum that triggers the flow must therefore preserve the combination $R_\rho$ in equation \eqref{eqn:introRIR}, even though $R$ and $\lambda_\rho^\vee$ are each broken; we refer to such a vacuum as an \emph{$R_\rho$-preserving vacuum}. As all of the vacua that flow to $\mathcal{O}_{N,K}(\rho, O)$ lead to the same infrared physics, a single such vacuum suffices, and, for the anomalies involving the R-symmetry, any $R_\rho$-preserving vacuum will do; the flavor anomalies, on the other hand, are matched only for the part of $\mathfrak{f}_\rho$ that the vacuum preserves. Preserving $R_\rho$ is a strong constraint: an adjoint-valued Higgs branch chiral ring generator transforming with weight $r$ under $\mathfrak{su}(2)_R$ can acquire a vacuum expectation value only in $\mathfrak{g}_{r}$, the subspace of grade $r$ in equation \eqref{eqn:intrograding}.

These observations have a striking consequence for the ultraviolet theory. In nilpotent Higgsing, all of the decoupled modes sit inside of the moment map: the infrared R-symmetry multiplet of each of them is assembled from the components of the moment map along the different weights of a single irreducible representation of $\mathfrak{su}(2)_X$, which carry the required R-charges once these are shifted by the grading. For a homomorphism $\rho$, there is, in general, no $\mathfrak{su}(2)_X$ relating the different grades, and the natural way to assemble the multiplet of a decoupled mode of grade $q$ is instead from the components along the single grade $q$ of adjoint-valued Higgs branch chiral ring operators of $\mathfrak{su}(2)_R$ weights $2, 4, \dots, 2q$; that is, a single grade is spread over many operators, rather than a single operator over many grades. Since $q$ can be as large as $K$, the moment map alone does not suffice, and indeed, for large Kac labels, the grading is too sparse for the components of the moment map to carry the required R-charges at all. Note that this is a statement about where the decoupled modes sit in the ultraviolet chiral ring, not about which operator acquires a vacuum expectation value. We are thus led to conjecture that the Higgs branch chiral ring of the orbi-instanton contains towers of adjoint-valued generators. For $\mathcal{O}_{1,K}$, whose flavor symmetry is $\mathfrak{e}_8 \oplus \mathfrak{su}(K+1)$, we conjecture that these generators are
\begin{equation}\label{eqn:introtower}
    \bigoplus_{s=1}^{K} \, (\bm{248}, \bm{1}, \bm{2s+1})
    \,,
\end{equation}
of $\mathfrak{e}_8 \oplus \mathfrak{su}(K+1) \oplus \mathfrak{su}(2)_R$, where the generator labeled by $s$ has weight $r = 2s$.
The towers for general $\mathcal{O}_{N,K}$ then follow by nilpotent Higgsing of the $\mathfrak{su}(N+K)$ flavor symmetry of $\mathcal{O}_{1,N+K-1}$.\footnote{At rank one, the $\mathfrak{su}(N+K-1) \oplus \mathfrak{u}(1)$ flavor symmetry of $\mathcal{O}_{1,N+K-1}$ enhances to $\mathfrak{su}(N+K)$, as can be seen from the $N+K$ fundamental hypermultiplets of the $\mathfrak{su}(N+K-1)$ gauge algebra on the final $(-2)$-curve. Giving a nilpotent vacuum expectation value to the moment map of $\mathfrak{su}(N+K)$, valued in the orbit associated to the partition $[N, 1^K]$, reduces the rank of the gauge algebra on the $j$th curve from the end by $\max(N-j, 0)$, and thus produces the tensor branch configuration in equation \eqref{eqn:introTB}; the commutant of the associated $\mathfrak{su}(2)$ is $\mathfrak{su}(K) \oplus \mathfrak{u}(1)$, as expected.} These towers are also what makes $R_\rho$-preserving vacua possible: the moment map alone can only take values in $\mathfrak{g}_{2}$, while the tower generators of higher weight reach the higher grades.

In Section \ref{sec:vacuum}, we propose a specific $R_\rho$-preserving vacuum for every $\rho$, which is determined intrinsically by the Kac labels, and which is singled out among the $R_\rho$-preserving vacua that we consider by preserving the largest flavor symmetry. Roughly speaking, the coweight $\lambda_\rho^\vee$ can be written as a positive integral combination of the coroots of a set of mutually orthogonal roots of $\mathfrak{e}_8$, drawn from a canonical set of roots that is singled out by the Weyl group of $\mathfrak{g}_0$, and each root vector acquires a vacuum expectation value in the generator of the tower whose weight is twice the corresponding coefficient. For example, when the only non-zero Kac label of a non-affine node is $\lambda_2 = m$, the vacuum expectation value lies along the minimal nilpotent orbit of $\mathfrak{e}_8$, just as for the minimal nilpotent Higgsing of the $\mathfrak{e}_8$ flavor symmetry, but for $m > 1$ it is carried by the generator of weight $2m$ in the tower rather than by the moment map. In general, the proposed vacuum preserves only a subalgebra $\mathfrak{f}_\rho^{\text{vac}} \subseteq \mathfrak{f}_\rho$, and the remainder of $\mathfrak{f}_\rho$ is emergent; as $\mathfrak{f}_\rho^{\text{vac}}$ is embedded with embedding index one, and the quartic invariants restrict injectively, anomaly matching for $\mathfrak{f}_\rho^{\text{vac}}$ nevertheless determines all of the non-Abelian anomalies of the semisimple part of $\mathfrak{g}_0$, and thus of $\mathfrak{f}_\rho$ when $\lambda_1 \neq 0$. For $K \leq 30$,\footnote{As $\lambda_\rho^\vee$ depends only on the Kac labels of the non-affine nodes, these are accounted for by the $20955$ non-trivial homomorphisms $\rho : \mathbb{Z}_{30} \rightarrow E_8$.} the proposed vacuum is either unique or, as we argue in most cases, and expect in the remaining ones, a point on a continuous family of equally symmetric vacua with the same infrared physics. The resulting picture is self-consistent: the decoupled modes reproduce the infrared anomalies; for the anomalies involving the R-symmetry, this requires some $R_\rho$-preserving vacuum, which the towers of generators make possible; and the vacuum of Section \ref{sec:vacuum} is an explicit one which, in addition, accounts for the non-Abelian flavor anomalies. We emphasize that this is a proposed explanation rather than a proof: as the Higgs branch chiral ring of the orbi-instanton is not known explicitly, we cannot verify directly that the proposed vacuum lies on the Higgs branch, as we discuss in Section \ref{sec:conc}.

Finally, we study the Higgs branch chiral ring directly. Compactifying on a torus preserves the Higgs branch, and the resulting 4d $\mathcal{N}=2$ SCFTs have class $\mathcal{S}$ descriptions \cite{Mekareeya:2017jgc,Lawrie:2023uiu}. In a number of cases these descriptions are alternatively of exceptional type \cite{Baume:2021qho}, where the computation of the Hall--Littlewood index \cite{Gadde:2011uv,Gaiotto:2012uq} is tractable.\footnote{For class $\mathcal{S}$ theories of genus zero with regular untwisted punctures, which is the situation that we are in here, the Hall--Littlewood index is equal to the Hilbert series of the Higgs branch \cite{Gadde:2011uv,Cremonesi:2014vla,Kang:2022zsl}.} For $\mathcal{O}_{1,2}$ and $\mathcal{O}_{1,4}$, we compute the Hall--Littlewood index to high order and find the towers of generators predicted by equation \eqref{eqn:introtower}, and, for $\mathcal{O}_{2,3}$ and $\mathcal{O}_{3,2}$, we find the towers inherited from that of $\mathcal{O}_{1,4}$ via nilpotent Higgsing.\footnote{We give the Hall--Littlewood indices computed with the software \texttt{pynkin v0.2.0} \cite{pynkin} as ancillary files in \texttt{JSON} format with the arXiv submission of this article. The files contain the plethystic logarithms of the indices, to order $\tau^{30}$ for $\mathcal{O}_{1,2}$, and to order $\tau^{40}$ for $\mathcal{O}_{1,4}$, $\mathcal{O}_{2,3}$, and $\mathcal{O}_{3,2}$.} We then implement the flows triggered by $\rho$ at the level of the index: branching under $\mathfrak{e}_8 \rightarrow \mathfrak{g}_0$ and shifting the R-charge by the grading, the index of $\mathcal{O}_{N,K}$ reorganizes into that of $\mathcal{O}_{N,K}(\rho)$, together with the contribution of the decoupled modes, which arises from the components of positive grade of the towers. For nilpotent Higgsing, this is the Hall--Littlewood counterpart of the residue prescription of \cite{Gaiotto:2012uq,Gaiotto:2012xa}. We verify it explicitly for $\mathcal{O}_{1,4}(\rho)$ with $\lambda_1 = 2$ and $\lambda_2 = 1$, and with $\lambda_1 = 0$ and $\lambda_2 = 2$, whose indices we can compute independently, for the two flows from $\mathcal{O}_{1,2}$ in Appendix \ref{app:O12flows}, and, in Appendix \ref{appendix:O14O23-breakings}, for the other homomorphisms $\mathbb{Z}_4 \rightarrow E_8$ and $\mathbb{Z}_3 \rightarrow E_8$, from $\mathcal{O}_{1,4}$ and $\mathcal{O}_{2,3}$, for which the infrared SCFT has a class $\mathcal{S}$ description of exceptional type. This index prescription is the analogue, for discrete homomorphisms, of Higgsing a puncture.

\subsubsection*{Outline}

The remainder of this work is organized as follows.
In Section \ref{sec:review}, we review the construction of 6d $(1,0)$ SCFTs in F-theory and introduce the orbi-instantons $\mathcal{O}_{N,K}(\rho, O)$, together with the classification of homomorphisms $\mathbb{Z}_K \rightarrow E_8$ and the induced grading of $\mathfrak{e}_8$.
In Section \ref{sec:proposal}, we formulate our proposal for the decoupled modes as a generalization of nilpotent Higgsing, compare the two directly in the cases where both apply, and argue for the towers of chiral ring generators.
In Section \ref{sec:anomalies}, we show that subtracting the decoupled modes reproduces the anomaly polynomials of the Higgsed orbi-instantons.
In Section \ref{sec:vacuum}, we explain what this requires of the flow itself, and propose a specific $R_\rho$-preserving vacuum, the most symmetric of its type, whose uniqueness we then discuss.
In Section \ref{sec:HLmethod}, we turn to the torus compactification and the Hall--Littlewood index, and explain how Higgs branch renormalization group flows, both nilpotent and those triggered by $\rho$, are implemented at the level of the index.
In Section \ref{sec:HL_index}, we find the predicted towers in the Hall--Littlewood indices of $\mathcal{O}_{1,2}$, $\mathcal{O}_{1,4}$, $\mathcal{O}_{2,3}$, and $\mathcal{O}_{3,2}$, and track the decoupled modes explicitly along two Higgs branch renormalization group flows from $\mathcal{O}_{1,4}$.
We conclude and discuss future directions in Section \ref{sec:conc}.
Appendix \ref{appendix:grouptheory} collects our group-theoretic conventions, together with the trace relations that enter the computation of the anomaly polynomial and the properties of the Hall--Littlewood polynomials that we use to compute the indices.
In Appendix \ref{app:I8-lambda0}, we give further examples of the anomaly polynomials for homomorphisms with $\lambda_1 = 0$, including the Abelian flavor symmetries.
Finally, Appendix \ref{app:more-flows} contains further examples of flows at the level of the Hall--Littlewood index: the flows from $\mathcal{O}_{1,2}$, with $\lambda_1 = 0$, in Appendix \ref{app:O12flows}, and the flows triggered by further homomorphisms $\mathbb{Z}_4 \rightarrow E_8$ and $\mathbb{Z}_3 \rightarrow E_8$ from $\mathcal{O}_{1,4}$ and $\mathcal{O}_{2,3}$, respectively, in Appendix \ref{appendix:O14O23-breakings}.

\section{Review of 6d \texorpdfstring{$\bm{(1,0)}$}{(1,0)} SCFTs and Orbi-Instantons}\label{sec:review}

In this section, we briefly review the construction of 6d $(1,0)$ SCFTs from F-theory, and we introduce the notation for their tensor branch descriptions that we use throughout this work. We then turn to the A-type orbi-instantons, $\mathcal{O}_{N,K}$, and the families of 6d $(1,0)$ SCFTs, $\mathcal{O}_{N,K}(\rho, O)$, that are obtained from them via Higgs branch renormalization group flows. The atomic construction of 6d $(1,0)$ SCFTs \cite{Heckman:2013pva,Heckman:2015bfa} has been reviewed in detail in \cite{Heckman:2018jxk}, and the A-type orbi-instantons, in particular, have been reviewed in \cite{Lawrie:2023uiu}, and so we only summarize here the aspects that are necessary for this work, and refer to those references for a fuller exposition.

\subsection{6d \texorpdfstring{$(1,0)$}{(1,0)} SCFTs from F-theory}\label{sec:Ftheory}

Six-dimensional SCFTs contain degrees of freedom corresponding to tensionless strings \cite{Witten:1995zh,Seiberg:1996qx}, and, as such, they do not admit conventional Lagrangian descriptions; instead, they are typically constructed from string theory. In this work, we take the F-theory perspective. We begin with a non-compact elliptically-fibered Calabi--Yau threefold $\pi : \widetilde{Y} \rightarrow \widetilde{B}$, where the base $\widetilde{B}$ contains a collection of compact, intersecting, smooth rational curves $C_i$, whose intersection matrix is negative-definite:
\begin{equation}\label{eqn:negdef}
    \eta^{ij} = C_i \cdot C_j \,\prec\, 0 \,.
\end{equation}
We further assume that the elliptic fibration is minimal over every point of $\widetilde{B}$, in the technical sense explained in \cite{Heckman:2013pva,Heckman:2015bfa}. Then, there exists a contraction map $\widetilde{Y} \rightarrow Y$ which simultaneously takes the volumes of all of the $C_i$ to zero \cite{MR137127,MR146182}, and F-theory compactified on the singular Calabi--Yau threefold $Y$ engineers a 6d $(1,0)$ SCFT.\footnote{If the configuration of compact curves is not connected, then the 6d SCFT engineered in this way is a product of several decoupled SCFTs; this does not occur for the theories that we consider in this work.}

The data of $\widetilde{Y}$ that is relevant for the 6d physics is captured by the configuration of the curves $C_i$, together with the singular fibers supported over each $C_i$. Each curve has negative self-intersection number, $C_i \cdot C_i = -n_i$, distinct curves intersect pairwise with intersection number one, if at all, and the singular fiber over the generic point of $C_i$ is associated with a simple Lie algebra $\mathfrak{g}_i$.\footnote{Distinct Kodaira--N\'eron fibers \cite{Kodaira:1963ii,Kodaira:1963iii,Neron:1964} may correspond to the same Lie algebra, e.g., types $I_3$ and $IV$ fibers are both associated with $\mathfrak{su}(3)$; such distinctions do not play a role in this work.} We use a now-standard notation in which such a curve is written as
\begin{equation}
    \overset{\mathfrak{g}_i}{n_i} \,,
\end{equation}
and where curves that are written adjacently intersect. We omit the algebra when the elliptic fiber over the curve is a smooth torus. For example,
\begin{equation}
    1\,\overset{\mathfrak{su}_2}{2}\,\overset{\mathfrak{su}_3}{2} \,,
\end{equation}
denotes three curves, of self-intersection $(-1)$, $(-2)$, and $(-2)$, that intersect in a linear chain, where the elliptic fiber over the $(-1)$-curve is a smooth torus, and the two $(-2)$-curves support singular fibers associated with $\mathfrak{su}(2)$ and $\mathfrak{su}(3)$, respectively. We refer to such data as a curve configuration, or as a tensor branch configuration, for reasons that we now explain.

F-theory compactified on $\widetilde{Y}$, as opposed to $Y$, gives rise to the effective field theory at a generic point of the tensor branch of the 6d SCFT. This is a 6d $(1,0)$ gauge theory coupled to tensor multiplets. Each compact curve $C_i$ gives rise to a tensor multiplet, containing a real scalar $\phi_i$, and each $\mathfrak{g}_i$ is a gauge algebra; the vacuum expectation value of $\phi_i$ and the gauge coupling of $\mathfrak{g}_i$ are both controlled by the volume of $C_i$:
\begin{equation}\label{eqn:volume}
    \operatorname{Vol}(C_i) \,\propto\, \langle \phi_i \rangle \,\propto\, \frac{1}{g_{\text{YM},i}^2} \,.
\end{equation}
D3-branes wrapping $C_i$ give rise to strings, which couple to the two-form in the associated tensor multiplet, and whose tension is proportional to the volume of $C_i$; at the origin of the tensor branch, where all of the curves are shrunk to zero volume, these strings become tensionless and the interacting SCFT emerges. The tensor branch effective field theory also contains hypermultiplets; with a small number of exceptions, the number of hypermultiplets and their representations under the gauge algebras are completely fixed, via gauge-anomaly cancellation, by the self-intersection numbers and the gauge algebras,\footnote{The only exception that is relevant for the theories that we consider in this work is an $\mathfrak{su}(6)$ gauge algebra supported over a $(-1)$-curve, for which gauge-anomaly cancellation allows either fourteen hypermultiplets in the fundamental representation and one in the two-index antisymmetric representation, $\bm{15}$, or fifteen hypermultiplets in the fundamental representation and a half-hypermultiplet in the three-index antisymmetric representation, $\bm{20}$. These lead to distinct 6d $(1,0)$ SCFTs, with different flavor symmetries. Both occur among the orbi-instantons of Section \ref{sec:OIreview}, for example, for $\lambda_{2'} = \lambda_{4'} = 1$ and for $\lambda_{3'} = 2$, respectively, where the matter content is fixed by the Kac labels \cite{Mekareeya:2017jgc}; no such curve appears, however, in the tensor branch configurations that we write explicitly.} and thus we do not need to write them explicitly. Up to discrete $\theta$-angles,\footnote{In six dimensions, an $\mathfrak{sp}(k)$ gauge algebra is accompanied by a choice of discrete $\theta$-angle, as $\pi_5(Sp(k)) = \mathbb{Z}_2$. Not every choice of $\theta$-angles is physical: the outer automorphisms of the gauge and flavor algebras act on the $\theta$-angles, and only those combinations that are not related by such outer automorphisms lead to distinct SCFTs \cite{Mekareeya:2017jgc,Bhardwaj:2019fzv,Distler:2022yse}. For example, when some of the fundamental hypermultiplets of $\mathfrak{sp}(k)$ are not gauged, its $\theta$-angle can be absorbed by an outer automorphism of the flavor symmetry rotating them. In general, a single curve configuration may thus correspond to several distinct SCFTs. Such configurations arise among the Higgsed orbi-instantons, as we discuss in Section \ref{sec:anomalies}.} the curve configuration then completely specifies the 6d $(1,0)$ SCFT.

The theories that we study in this work consist primarily of $\mathfrak{su}(k)$ gauge algebras supported over $(-2)$-curves. Gauge-anomaly cancellation requires that such a gauge algebra is accompanied by exactly $2k$ hypermultiplets in the fundamental representation. Some of these are bifundamental hypermultiplets of the gauge algebras on neighboring curves, and the remainder are referred to as dangling hypermultiplets. When we wish to make the dangling hypermultiplets explicit, we write
\begin{equation}\label{eqn:lone-two}
    \underset{[m]}{\overset{\mathfrak{su}_k}{2}} \,,
\end{equation}
to indicate that there are $m$ dangling fundamental hypermultiplets of $\mathfrak{su}(k)$; these are rotated by a classical $\mathfrak{su}(m)$ flavor symmetry. Similarly, we sometimes write the non-Abelian flavor symmetries of the SCFT in square brackets at the ends of the curve configuration.

A simple generalization of the configuration in equation \eqref{eqn:lone-two} is rank $N$ $\mathfrak{su}(K)$ conformal matter \cite{DelZotto:2014hpa}, which we denote by $\mathcal{A}_{N-1}^{\mathfrak{su}(K)}$. It consists of a linear chain of $N-1$ $(-2)$-curves, each supporting an $\mathfrak{su}(K)$ gauge algebra, with an $\mathfrak{su}(K)$ flavor symmetry at each end:
\begin{equation}\label{eqn:CM-quiver}
    [\mathfrak{su}(K)]\,\underbrace{\overset{\mathfrak{su}_K}{2}\,\overset{\mathfrak{su}_K}{2}\cdots\overset{\mathfrak{su}_{K}}{2}}_{N-1}\,[\mathfrak{su}(K)] \,.
\end{equation}
There are $N$ bifundamental hypermultiplets, one at each intersection of curves, including the intersections with the non-compact curves at either end, which give rise to the flavor symmetries. In M-theory, conformal matter is the worldvolume theory of a stack of $N$ M5-branes probing a $\mathbb{C}^2/\mathbb{Z}_K$ orbifold singularity. The notation $\mathcal{A}_{N-1}^{\mathfrak{su}(K)}$ refers to the shape of the curve configuration: the base of the elliptically-fibered Calabi--Yau threefold is the resolution of $\mathbb{C}^2/\mathbb{Z}_N$, and so, via the McKay correspondence \cite{mckay1980graphs}, minus the intersection matrix of the curves is the Cartan matrix of $A_{N-1}$.\footnote{For the other ADE orbifolds, one similarly finds curves intersecting in the shape of the corresponding Dynkin diagram, or of the affine Dynkin diagram in the case of little string theories; see, e.g., \cite{Lawrie:2024zon, Lawrie:2023uiu, Baume:2023onr, Ahmed:2025fmq, Baume:2024oqn}.}

Each $\mathfrak{su}(K)$ flavor symmetry of conformal matter can be broken by giving a nilpotent vacuum expectation value to the associated moment map, and the SCFT obtained at the end of the Higgs branch renormalization group flow depends only on the nilpotent orbit to which the vacuum expectation value belongs \cite{Heckman:2016ssk,Mekareeya:2016yal}.\footnote{See \cite{Baume:2023onr,Couzens:2023kyf} for recent reviews.} Nilpotent orbits of $\mathfrak{su}(K)$ are in one-to-one correspondence with integer partitions of $K$ \cite{Collingwood_1993}, which we write in multiplicative form as
\begin{equation}\label{eqn:partition}
    O = \left[K^{m_K}, \cdots, 2^{m_2}, 1^{m_1}\right] \qquad \text{ with } \qquad \sum_{i=1}^K i\, m_i = K \,,
\end{equation}
and we write $\mathcal{A}_{N-1}^{\mathfrak{su}(K)}(O_L, O_R)$ for the SCFT obtained by Higgsing the left and right $\mathfrak{su}(K)$ flavor symmetries by $O_L$ and $O_R$, respectively, with $[1^K]$ denoting the trivial orbit. For $N > K$, Higgsing only the left end leads to the tensor branch configuration
\begin{equation}\label{eqn:CMTBnilp}
    \underset{[m_1]}{\overset{\mathfrak{su}_{k_1}}{2}}\,\underset{[m_2]}{\overset{\mathfrak{su}_{k_2}}{2}}\cdots\underset{[m_K]}{\overset{\mathfrak{su}_{k_K}}{2}}\,\underbrace{\,\overset{\mathfrak{su}_K}{2}\cdots\overset{\mathfrak{su}_K}{2}\,}_{N-K-1}\,[\mathfrak{su}(K)] \,,
\end{equation}
for $\mathcal{A}_{N-1}^{\mathfrak{su}(K)}(O, [1^K])$. The ranks $k_i$ are fixed by gauge-anomaly cancellation: for any linear chain of $(-2)$-curves supporting $\mathfrak{su}(k_i)$ gauge algebras, with $m_i$ dangling hypermultiplets on the $i$th curve, it requires that
\begin{equation}\label{eqn:nilpranks}
    C^{ij} k_j = m_i \,,
\end{equation}
where $C$ is the Cartan matrix of $A_{N-1}$, that is, minus the intersection matrix of the curves.\footnote{\label{fn:su1}When $k_i = 1$, the corresponding curve is a $(-2)$-curve with a smooth elliptic fiber, which we write without an algebra; it is nevertheless convenient to regard it as supporting an $\mathfrak{su}(1)$ algebra, both in equation \eqref{eqn:nilpranks} and when counting the dangling hypermultiplets on the neighboring curves.} In equation \eqref{eqn:CMTBnilp}, the $m_i$ with $i \leq K$ are the multiplicities of the parts of $O$, and the last curve, $i = N-1$, carries a further $K$ hypermultiplets, which are rotated by the right $\mathfrak{su}(K)$. Solving equation \eqref{eqn:nilpranks}, $k_i$ is the sum of the first $i$ parts of the transpose of the partition $O$, for $i \leq K$; in particular, $k_K = K$ for every $O$, and for the trivial orbit, $O = [1^K]$, all of the $k_i$ are equal to $K$, and we recover equation \eqref{eqn:CM-quiver}. The non-Abelian part of the flavor symmetry that is preserved by the nilpotent Higgsing is the centralizer in $\mathfrak{su}(K)$ of the image of the $\mathfrak{su}(2)$ embedding associated with $O$ \cite{Heckman:2016ssk, Baume:2023onr},
\begin{equation}\label{eqn:fO}
    \mathfrak{f}_O = \bigoplus_{i} \mathfrak{su}(m_i) \,,
\end{equation}
which is the flavor symmetry rotating the dangling hypermultiplets in equation \eqref{eqn:CMTBnilp}. Higgsing the right end is identical, with the curves counted from the right, and, when $N$ is sufficiently large, both ends can be Higgsed independently.

One of the advantages of the F-theory construction is that there exist quantities that can be computed in the tensor branch effective field theory, and for which it is known how they behave in the limit where the strings become tensionless. In this way, we can study the well-controlled tensor branch to learn about the strongly-coupled SCFT at its origin. Most notably, the anomaly polynomial of the SCFT can be determined from the tensor branch \cite{Ohmori:2014pca,Ohmori:2014kda,Intriligator:2014eaa}, as we review in Section \ref{sec:anomalies}, as can its non-Abelian \cite{Baume:2021qho} and Abelian \cite{Lee:2018ihr,Apruzzi:2020eqi} flavor symmetries. Furthermore, Higgs branch renormalization group flows between 6d $(1,0)$ SCFTs correspond to complex structure deformations of the singular Calabi--Yau threefolds $Y$, and their effect on the tensor branch configurations has been studied extensively; see, for example, \cite{Heckman:2015ola,Heckman:2016ssk,Mekareeya:2016yal,Heckman:2018pqx,Frey:2018vpw,Hassler:2019eso}.

\subsection{A-type Orbi-Instantons}\label{sec:OIreview}

\begin{figure}
    \centering
    \includegraphics[width=0.45\linewidth]{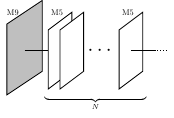}
    \caption{The M-theory brane configuration for the orbi-instanton SCFTs: a stack of $N$ M5-branes probing a $\mathbb{C}^2/\mathbb{Z}_K$ orbifold singularity, inside of an M9-brane.}
    \label{fig:oi_branes}
\end{figure}

The rank $N$ $(\mathfrak{e}_8, \mathfrak{su}(K))$ orbi-instanton, $\mathcal{O}_{N,K}$, is the 6d $(1,0)$ SCFT living on the worldvolume of a stack of $N$ M5-branes probing a $\mathbb{C}^2/\mathbb{Z}_K$ orbifold singularity, inside of an M9-brane \cite{DelZotto:2014hpa}, as depicted in Figure \ref{fig:oi_branes}. In F-theory, it is engineered by the curve configuration given in equation \eqref{eqn:introTB}; making the dangling hypermultiplets and the flavor symmetries explicit, it is:
\begin{equation}\label{eqn:OITB}
    [\mathfrak{e}_8]\,1\,2\,\overset{\mathfrak{su}_2}{2}\,\overset{\mathfrak{su}_3}{2}\cdots\overset{\mathfrak{su}_{K-1}}{2}\,\underset{[1]}{\overset{\mathfrak{su}_K}{2}}\,\underbrace{\,\overset{\mathfrak{su}_K}{2}\cdots\overset{\mathfrak{su}_K}{2}\,}_{N-1}\,[\mathfrak{su}(K)] \,.
\end{equation}
There are $N + K$ compact curves. The ranks of the gauge algebras increase by one along the ramp that begins at the $(-1)$-curve, until reaching the plateau of $N$ curves supporting $\mathfrak{su}(K)$ gauge algebras; gauge-anomaly cancellation requires a single dangling hypermultiplet on the first curve of the plateau, and $K$ dangling hypermultiplets on the last, which are rotated by the $\mathfrak{su}(K)$ flavor symmetry. Tensor branch configurations of this kind, consisting of a plateau of an arbitrarily large number of $(-2)$-curves supporting the same gauge algebra, together with a finite number of curves at either end, are referred to as \emph{long quivers} \cite{Baume:2023onr}. The $\mathfrak{e}_8$ flavor symmetry is associated with the $(-1)$-curve at the left end of the configuration, which, from the M-theory perspective, is the M9-brane, while the $\mathfrak{su}(K)$ arises from the orbifold. The $\mathfrak{u}(1)$ flavor symmetry is the unique combination of the classical $\mathfrak{u}(1)$ symmetries rotating the hypermultiplets that is free of ABJ anomalies \cite{Apruzzi:2020eqi}.

The orbi-instantons are the parents of a whole family of interacting 6d $(1,0)$ SCFTs that are obtained via Higgs branch renormalization group flows breaking the $\mathfrak{e}_8 \oplus \mathfrak{su}(K)$ flavor symmetry \cite{Heckman:2015bfa,Heckman:2016ssk,Mekareeya:2017jgc,Frey:2018vpw,Heckman:2018pqx,Hassler:2019eso,Cabrera:2019izd,Lawrie:2023uiu}. As we explained in Section \ref{sec:intro}, for $N$ sufficiently large, in a sense that we make precise below, these are labeled by a pair $(\rho, O)$, where $\rho \in \operatorname{Hom}(\mathbb{Z}_K, E_8)$ and $O$ is a nilpotent orbit of $\mathfrak{su}(K)$, and we denote them by
\begin{equation}
    \mathcal{O}_{N,K}(\rho, O) \,.
\end{equation}
The orbi-instanton itself is $\mathcal{O}_{N,K} = \mathcal{O}_{N,K}(\varnothing, [1^K])$, where $\varnothing$ denotes the trivial homomorphism and $[1^K]$ the trivial nilpotent orbit, and, when the nilpotent orbit is trivial, we often abbreviate $\mathcal{O}_{N,K}(\rho) = \mathcal{O}_{N,K}(\rho, [1^K])$.

We first consider the Higgsing of the $\mathfrak{su}(K)$ flavor symmetry by a nilpotent orbit $O$. The right end of equation \eqref{eqn:OITB} is identical to that of conformal matter, and so this proceeds exactly as in Section \ref{sec:Ftheory}: for $N > K$, the tensor branch configuration of $\mathcal{O}_{N,K}(\varnothing, O)$ is
\begin{equation}\label{eqn:OITBnilp}
    [\mathfrak{e}_8]\,1\,2\,\overset{\mathfrak{su}_2}{2}\cdots\overset{\mathfrak{su}_{K-1}}{2}\,\underset{[1]}{\overset{\mathfrak{su}_K}{2}}\,\underbrace{\,\overset{\mathfrak{su}_K}{2}\cdots\overset{\mathfrak{su}_K}{2}\,}_{N-K-1}\,\underset{[m_K]}{\overset{\mathfrak{su}_{k_K}}{2}}\cdots\underset{[m_2]}{\overset{\mathfrak{su}_{k_2}}{2}}\,\underset{[m_1]}{\overset{\mathfrak{su}_{k_1}}{2}} \,,
\end{equation}
where the ranks $k_i$ of the last $K$ curves, now counted from the right end, are the same as in equation \eqref{eqn:CMTBnilp}, as the gauge-anomaly cancellation condition in equation \eqref{eqn:nilpranks} involves only neighboring curves.\footnote{The convention of footnote \ref{fn:su1} also applies to the undecorated $(-2)$-curve adjacent to the $(-1)$-curve in equation \eqref{eqn:OITB}, where the $(-1)$-curve plays the role of $k = 0$.} For the trivial orbit, $O = [1^K]$, we recover equation \eqref{eqn:OITB}. As a further example, the minimal nilpotent orbit, $O = [2, 1^{K-2}]$, leads to
\begin{equation}
    [\mathfrak{e}_8]\,1\,2\,\overset{\mathfrak{su}_2}{2}\cdots\overset{\mathfrak{su}_{K-1}}{2}\,\underset{[1]}{\overset{\mathfrak{su}_K}{2}}\,\underbrace{\,\overset{\mathfrak{su}_K}{2}\cdots\overset{\mathfrak{su}_K}{2}\,}_{N-3}\,\underset{[1]}{\overset{\mathfrak{su}_K}{2}}\,\underset{[K-2]}{\overset{\mathfrak{su}_{K-1}}{2}} \,.
\end{equation}
The non-Abelian part of the preserved flavor symmetry is again $\mathfrak{f}_O$, given in equation \eqref{eqn:fO}, which rotates the dangling hypermultiplets in equation \eqref{eqn:OITBnilp}.

The Higgsing of the $\mathfrak{e}_8$ flavor symmetry is of a different nature. As we reviewed in Section \ref{sec:intro}, it corresponds to a choice of flat $E_8$-connection on the $S^3/\mathbb{Z}_K$ at infinity, that is, a homomorphism $\rho : \mathbb{Z}_K \rightarrow E_8$, which is specified by the Kac labels $\lambda_i$ satisfying equation \eqref{eqn:introKac}. The tensor branch configurations of the $\mathcal{O}_{N,K}(\rho, O)$ were determined in terms of the Kac labels in \cite{Mekareeya:2017jgc}, see also \cite{Frey:2018vpw}, and we give several examples in Section \ref{sec:Kac}. When $O$ is trivial, which is the case for most of this work, the choice of $\rho$ modifies only the ramp, which depends in an intricate way on the Kac labels, while the plateau is unaffected, and the tensor branch configuration takes the form \cite{Lawrie:2023uiu}
\begin{equation}\label{eqn:OITBrho}
    \operatorname{TB}\left[\mathcal{O}_{N,K}(\rho, [1^K])\right] \,\, = \,\, \operatorname{TB}\left[\mathcal{O}_{1,K}(\rho, [1^K])\right] \,\, \underbrace{\,\overset{\mathfrak{su}_{K}}{2} \cdots \overset{\mathfrak{su}_{K}}{2}\,}_{N-1} \,,
\end{equation}
for any $N \geq 1$. Turning on a non-trivial $O$ then modifies only the last $p_1$ curves of the configuration, where $p_1$ is the largest part of the partition associated with $O$; this can be seen from equation \eqref{eqn:OITBnilp}, as $k_i = K$ for all $i \geq p_1$ and $m_i = 0$ for all $i > p_1$. If $N > p_1$, then these curves lie within the $N-1$ curves on the right of equation \eqref{eqn:OITBrho}, and the two Higgsings do not interfere: the tensor branch configuration of $\mathcal{O}_{N,K}(\rho, O)$ is obtained by modifying the right end of equation \eqref{eqn:OITBrho} exactly as in equation \eqref{eqn:OITBnilp}. This is what we mean by $N$ being sufficiently large; as $p_1 \leq K$, it is always satisfied when $N > K$.
The non-Abelian flavor symmetry of $\mathcal{O}_{N,K}(\rho, O)$ is generically $\mathfrak{f}_\rho \oplus \mathfrak{f}_O$, where $\mathfrak{f}_\rho$ is read off from the zero-labeled subdiagram of the Kac diagram, as explained in Section \ref{sec:intro}, though this can enhance when $N$ or $K$ is small.

The torus compactification of a 6d $(1,0)$ SCFT gives rise to a 4d $\mathcal{N}=2$ SCFT with the same Higgs branch, and, for the $\mathcal{O}_{N,K}(\rho, O)$, the resulting 4d SCFTs are known to be of class $\mathcal{S}$ \cite{Mekareeya:2017jgc}; we review this here, following \cite{Lawrie:2023uiu}, as it is the starting point for the computation of the Hall--Littlewood index in Sections \ref{sec:HLmethod} and \ref{sec:HL_index}. Class $\mathcal{S}$ theories are obtained from the twisted compactification of a 6d $(2,0)$ SCFT on a punctured Riemann surface \cite{Gaiotto:2009we,Gaiotto:2009hg}. We only require the case where the $(2,0)$ SCFT is of type $\mathfrak{su}(M)$, the Riemann surface is a sphere, and there are three regular untwisted punctures, each of which is labeled by a nilpotent orbit of $\mathfrak{su}(M)$, that is, by an integer partition $P_a$ of $M$; we denote these theories by
\begin{equation}
    \mathcal{S}_{\mathfrak{su}(M)}\langle C_{0,3} \rangle \{ P_1, P_2, P_3 \} \,.
\end{equation}
We use the convention in which the puncture $P = [M^{m_M}, \cdots, 2^{m_2}, 1^{m_1}]$ carries the flavor symmetry $\mathfrak{s}\big[\bigoplus_i \mathfrak{u}(m_i)\big]$, so that $[1^M]$ is the full puncture, and $[M]$ is no puncture at all. The torus compactification of the orbi-instanton is then \cite{Mekareeya:2017jgc}
\begin{equation}\label{eqn:OIclassS}
    \mathcal{O}_{N,K} \,\, \xrightarrow{\,\,T^2\,\,} \,\, \mathcal{S}_{\mathfrak{su}(6(N+K))}\langle C_{0,3} \rangle \big\{ [(N+K)^5, N, 1^K], \, [(2N+2K)^3], \, [(3N+3K)^2] \big\} \,.
\end{equation}
The punctures make manifest only a subalgebra of the flavor symmetry, which, for $N > 1$, is
\begin{equation}
    \mathfrak{s}\big[\mathfrak{u}(5) \oplus \mathfrak{u}(1) \oplus \mathfrak{u}(K)\big] \oplus \mathfrak{su}(3) \oplus \mathfrak{su}(2) \,\subset\, \mathfrak{e}_8 \oplus \mathfrak{su}(K) \oplus \mathfrak{u}(1) \,,
\end{equation}
and which has the same rank; the enhancement to $\mathfrak{e}_8 \oplus \mathfrak{su}(K) \oplus \mathfrak{u}(1)$ can be seen by counting the moment maps in the Hall--Littlewood index. More generally, the torus compactification of $\mathcal{O}_{N,K}(\rho, O)$, where we take $N > p_1$ when $O$ is non-trivial, is \cite{Mekareeya:2017jgc,Lawrie:2023uiu}
\begin{equation}\label{eqn:OIrhoclassS}
    \mathcal{O}_{N,K}(\rho, O) \,\, \xrightarrow{\,\,T^2\,\,} \,\, \mathcal{S}_{\mathfrak{su}(N_\mathcal{S})}\langle C_{0,3} \rangle \{ P_1, P_2, P_3 \} \,,
\end{equation}
where the partitions are
\begin{equation}\label{eqn:OIrhopartitions}
    \begin{aligned}
        P_1 &= \big[\, N + \lambda_1 + \lambda_2 + \lambda_3 + \lambda_4 + \lambda_5, \, \cdots, \, N + \lambda_1 + \lambda_2, \, N + \lambda_1, \, N \,\big] \,\sqcup\, O \,, \\
        P_2 &= \big[\, 2N_\text{inst} + 2\lambda_{4'} + \lambda_{3'} + \lambda_{2'}, \, 2N_\text{inst} + \lambda_{4'} + \lambda_{3'} + \lambda_{2'}, \, 2N_\text{inst} + \lambda_{4'} + \lambda_{3'} \,\big] \,, \\
        P_3 &= \big[\, 3N_\text{inst} + 2\lambda_{4'} + 2\lambda_{3'} + \lambda_{2'}, \, 3N_\text{inst} + 2\lambda_{4'} + \lambda_{3'} + \lambda_{2'} \,\big] \,.
    \end{aligned}
\end{equation}
Here, $\sqcup$ denotes the union of partitions, with $O$ regarded as its associated partition of $K$, so that the six parts of $P_1$ that do not come from $O$ are $N + \sum_{j=1}^{k} \lambda_j$, for $k = 0, \cdots, 5$, and we have defined\footnote{Using equation \eqref{eqn:introKac}, the first five parts of $P_1$ are equivalently $N_\text{inst} - \lambda_6$, $N_\text{inst} - \lambda_6 - \lambda_5$, and so on, which is the form in which they are written in \cite{Lawrie:2023uiu}; in particular, the smallest of the six parts is always $N$.}
\begin{equation}\label{eqn:Ninst}
    N_\text{inst} \,=\, N + K - \sum_{j=2}^{6} (j-1)\,\lambda_j - 2\lambda_{2'} - 3\lambda_{3'} - 4\lambda_{4'} \,.
\end{equation}
Each of the $P_a$ is a partition of
\begin{equation}
    N_\mathcal{S} \,=\, 6N_\text{inst} + 2\lambda_{2'} + 3\lambda_{3'} + 4\lambda_{4'} \,,
\end{equation}
    and, for the trivial homomorphism, for which $\lambda_1 = K$, equation \eqref{eqn:OIrhoclassS} reduces to equation \eqref{eqn:OIclassS} when $O = [1^K]$. As for the parent, the punctures make manifest a subalgebra of the flavor symmetry of the same rank. Generically, the parts of $P_1$ that come from $O$ give rise to $\mathfrak{f}_O$, and the remaining parts of the $P_a$ coincide exactly when the corresponding Kac labels vanish, so that the part of $\mathfrak{f}_\rho$ that is visible from the punctures is that associated with the zero-labeled subdiagram of the Kac diagram after the removal of the trivalent node, which carries $\lambda_6$. The class $\mathcal{S}$ description passes a variety of consistency checks; for example, the 't Hooft anomalies of the 4d SCFT match those obtained from the torus compactification of the 6d SCFT \cite{Mekareeya:2017jgc}, and the Higgs branch dimension, which can be read off from the 3d mirror \cite{Benini:2010uu}, agrees with that of $\mathcal{O}_{N,K}(\rho, O)$.\footnote{The quaternionic dimension of the Higgs branch of $\mathcal{S}_{\mathfrak{su}(M)}\langle C_{0,3} \rangle \{ P_1, P_2, P_3 \}$ is the dimension of the Coulomb branch of its 3d mirror, the star-shaped quiver obtained by gauging the diagonal $\mathfrak{su}(M)$ flavor symmetry of the three $T_{P_a}(SU(M))$ theories \cite{Gaiotto:2008ak,Benini:2010uu}, which is $M - 1 + \sum_a \big( \sum_j (P_a^T)_j^2 - M \big)/2$, where $P^T$ denotes the transpose partition. For the partitions in equation \eqref{eqn:OIrhopartitions}, this is $K(K+1)/2 + 30(N+K) - 1 - \Delta\mathrm{HB} - (\dim O)/2$, where the first three terms are the Higgs branch dimension of $\mathcal{O}_{N,K}$ \cite{Lawrie:2023uiu}, and $\Delta\mathrm{HB}$ is as given in equation \eqref{eqn:introDHB}. For $K = 1$, there is no orbifold singularity to fix the position of the M5-branes along $\mathbb{C}^2$, and the associated center-of-mass mode is an additional free hypermultiplet, which is included in this counting; it must be subtracted to obtain the Higgs branch dimension of the interacting SCFT, which is the rank $N + 1$ E-string.} We note that, in a number of cases, the 4d SCFT obtained from the torus compactification of $\mathcal{O}_{N,K}(\rho, O)$ also admits a description as a class $\mathcal{S}$ theory of exceptional type \cite{Baume:2021qho}, which is more convenient for the computation of the Hall--Littlewood index.

The purpose of this work is to understand, from the 6d field theory perspective, the Higgs branch renormalization group flows that break $\mathfrak{e}_8$ to $\mathfrak{f}_\rho$; before turning to this, we describe the homomorphisms $\rho$, and the structure that they induce on $\mathfrak{e}_8$, in more detail.

\subsection{Homomorphisms \texorpdfstring{$\mathbb{Z}_K \rightarrow E_8$}{Zₖ -> E₈}}\label{sec:Kac}

In this section, we review the classification of the homomorphisms $\rho : \mathbb{Z}_K \rightarrow E_8$, up to conjugation, in terms of Kac labels \cite{Kac:1990gs,Reeder-torsion},\footnote{More generally, Kac diagrams classify the homomorphisms $\mathbb{Z}_K \rightarrow \operatorname{Aut}(\mathfrak{g})$, up to conjugation, for any simple Lie algebra $\mathfrak{g}$ with simply-connected Lie group $G$. Those which land in the inner automorphisms, $\operatorname{Inn}(\mathfrak{g}) \cong G/Z(G)$, are described by labelings of the untwisted affine Dynkin diagram of $\mathfrak{g}$, whereas the non-trivial outer classes require the twisted affine Dynkin diagrams. As $E_8$ is both simply-connected and centerless, and $\mathfrak{e}_8$ has no outer automorphisms, $E_8 = \operatorname{Aut}(\mathfrak{e}_8)$, and the untwisted Kac diagrams capture $\operatorname{Hom}(\mathbb{Z}_K, E_8)$ exactly.} together with the structure that such a homomorphism induces on $\mathfrak{e}_8$, which plays a central role in the remainder of this work, and we illustrate how the Kac labels determine the infrared flavor symmetry and the tensor branch configuration with a few examples.

A homomorphism $\rho$ is specified by the image, $g \in E_8$, of the generator of $\mathbb{Z}_K$, which satisfies $g^K = 1$. As every element of a compact connected Lie group is conjugate to an element of a maximal torus, we can use conjugation to write
\begin{equation}
    g \,=\, \exp(2\pi i H) \,, \qquad H \in \mathfrak{h} \,,
\end{equation}
where $\mathfrak{h}$ is the Cartan subalgebra of $\mathfrak{e}_8$. It is convenient to expand $H$ in the basis of fundamental coweights $\omega_i^\vee$ of the non-affine nodes of the Kac diagram in equation \eqref{eqn:introKacdiagram}. Writing $\alpha_i$ for the simple roots, $\alpha_i^\vee$ for the simple coroots, and $\omega_i$ for the fundamental weights, where $i$ runs over the non-affine nodes, our conventions are
\begin{equation}\label{eqn:pairings}
    \langle \alpha_i, \alpha_j^\vee \rangle \,=\, C_{ij} \,, \qquad \langle \alpha_i, \omega_j^\vee \rangle \,=\, \delta_{ij} \,, \qquad \langle \omega_i, \omega_j^\vee \rangle \,=\, (C^{-1})_{ij} \,,
\end{equation}
where $C_{ij}$ is the Cartan matrix of $\mathfrak{e}_8$, and the coroot and coweight lattices are $Q^\vee = \operatorname{span}_{\mathbb{Z}}\{\alpha_i^\vee\}$ and $P^\vee = \operatorname{span}_{\mathbb{Z}}\{\omega_i^\vee\}$. As $E_8$ is simply-connected and centerless, its coweight lattice coincides with its coroot lattice, and $\exp(2\pi i H) = 1$ exactly when $H$ lies in this lattice; the condition $g^K = 1$ is therefore that $H = \lambda^\vee / K$ for some coweight
\begin{equation}
    \lambda^\vee \,=\, \sum_i \lambda_i \, \omega_i^\vee \,, \qquad \lambda_i \in \mathbb{Z} \,,
\end{equation}
where the sum runs over the non-affine nodes. We are still free to conjugate by the Weyl group, which allows us to take $\lambda^\vee$ to be dominant, that is, $\lambda_i \geq 0$. There is one further redundancy, which arises from the periodicity of the exponential map: shifting $H$ by a coroot leaves $g$ invariant, and combining such a shift with a Weyl reflection gives the affine reflection
\begin{equation}
    H \,\rightarrow\, H + \big(1 - \langle \theta, H \rangle\big)\, \theta^\vee \,,
\end{equation}
which maps $g$ to a conjugate element. Here, $\theta = \sum_i a_i \alpha_i$ is the highest root, where the coefficients $a_i$ are the marks of the non-affine nodes in equation \eqref{eqn:introKacdiagram}. This reflection exchanges $\langle \theta, H \rangle$ with $2 - \langle \theta, H \rangle$, and so, after a further Weyl conjugation, and repeating this procedure if necessary, we can always take $\langle \theta, \lambda^\vee \rangle \leq K$. Once this is done there is no remaining redundancy, and the homomorphisms are classified by \cite{Kac:1990gs}
\begin{equation}\label{eqn:Kaccoweights}
    \operatorname{Hom}(\mathbb{Z}_K, E_8)/\text{conjugation} \,\,\cong\,\, \big\{ \lambda^\vee \text{ dominant} \,\big|\, \langle \theta, \lambda^\vee \rangle \leq K \big\} \,.
\end{equation}
We denote the coweight associated with $\rho$ by $\lambda_\rho^\vee$. Assigning to the affine node, which has mark one, the label
\begin{equation}
    \lambda_1 \,=\, K - \langle \theta, \lambda_\rho^\vee \rangle \,\geq\, 0 \,,
\end{equation}
the condition $\langle \theta, \lambda_\rho^\vee \rangle \leq K$ becomes $\sum_i a_i \lambda_i = K$, with the sum now running over all nodes of the affine Dynkin diagram, which is the constraint in equation \eqref{eqn:introKac}, and $g$ is as given in equation \eqref{eqn:introgenerator}.

The coweight $\lambda_\rho^\vee$ induces the $\mathbb{Z}$-grading of $\mathfrak{e}_8$ in equation \eqref{eqn:intrograding}: the Cartan subalgebra has grade zero, and the root vector $E_\alpha$ has grade $q = \langle \alpha, \lambda_\rho^\vee \rangle$, such that $[\mathfrak{g}_q, \mathfrak{g}_{q'}] \subseteq \mathfrak{g}_{q + q'}$. As $\lambda_\rho^\vee$ is dominant, every positive root has non-negative grade, and the largest grade is that of the highest root, which is $K - \lambda_1$. The adjoint action of $g$ multiplies $\mathfrak{g}_q$ by $e^{2\pi i q/K}$, and thus the fixed-point subalgebra of $\mathfrak{e}_8$ under $\rho$, that is, the Lie algebra of the centralizer of $g$, is
\begin{equation}\label{eqn:fixedpoint}
    \mathfrak{e}_8^\rho \,=\, \bigoplus_{q \,\equiv\, 0 \bmod K} \mathfrak{g}_q \,=\, \mathfrak{f}_\rho \oplus \mathfrak{u}(1)^{8 - \rk(\mathfrak{f}_\rho)} \,.
\end{equation}
When $\lambda_1 \neq 0$, every grade satisfies $|q| < K$, and the fixed-point subalgebra is simply $\mathfrak{g}_0 = \mathfrak{f}_\rho \oplus \mathfrak{u}(1)^{8 - \rk(\mathfrak{f}_\rho)}$. A positive root has grade zero if and only if it is a combination of only those simple roots $\alpha_i$ with $\lambda_i = 0$, and $\mathfrak{f}_\rho$ corresponds to the semisimple Lie algebra whose Dynkin diagram is the zero-labeled subdiagram of the Kac diagram. The $\mathfrak{u}(1)$ factors, which form the center of $\mathfrak{g}_0$, are spanned by the fundamental coweights $\omega_i^\vee$ of the non-affine nodes with $\lambda_i \neq 0$. On the other hand, when $\lambda_1 = 0$, the highest root has grade $K$, and the root vectors of grade $\pm K$ are also fixed by $\rho$, such that the fixed-point subalgebra is strictly larger than $\mathfrak{g}_0$; the lowest root, $-\theta$, then acts as an additional simple root, associated with the affine node. We then have $\mathfrak{f}_\rho\subseteq \mathfrak{g}_{-K}\oplus\mathfrak{g}_0\oplus\mathfrak{g}_K$. 

In both cases, therefore, the semisimple part of the fixed-point subalgebra, which we denote by $\mathfrak{f}_\rho$, is read off from the zero-labeled subdiagram of the full Kac diagram, including the affine node when $\lambda_1 = 0$, and there are $n_\rho - 1$ Abelian factors, where $n_\rho$ is the number of non-zero Kac labels. As our proposal is formulated in terms of the grading, it treats all homomorphisms on the same footing, and the distinction between $\mathfrak{f}_\rho$ and the semisimple part of $\mathfrak{g}_0$ enters only in the interpretation of the infrared flavor symmetry. The flavor symmetry of $\mathcal{O}_{N,K}(\rho, O)$ that is read off from its tensor branch configuration contains a copy of $\mathfrak{f}_\rho$; when $\lambda_1 = 0$, however, the simple factor of this copy that contains the affine node is, at least in part, an emergent symmetry, and it must be distinguished from the corresponding factor of the fixed-point subalgebra in equation \eqref{eqn:fixedpoint}, as we explain in Section \ref{sec:decoupled}.

The tensor branch configuration of $\mathcal{O}_{N,K}(\rho, [1^K])$ is also determined by the Kac labels \cite{Mekareeya:2017jgc,Frey:2018vpw}. We do not need the general algorithm in this work, and so we illustrate it only with a few examples, which also show how $\mathfrak{f}_\rho$ is read off from the Kac diagram; in each Kac diagram below, we cross out the nodes with non-zero labels, such that $\mathfrak{f}_\rho$ is the semisimple Lie algebra whose Dynkin diagram is formed by the remaining nodes. First, consider the homomorphisms with $\lambda_2 = m$ and $\lambda_1 = K - 2m > 0$, which we encountered in Section \ref{sec:intro}, and which have Kac diagram
\begin{equation}\label{eqn:Kace7}
    \def\kacfirstgap{9mm}\kacdiagram{K-2m}{m}{0}{0}{0}{0}{0}{0}{0} \,.
\end{equation}
The remaining nodes form the Dynkin diagram of $E_7$, and, as there are two non-zero labels, $\mathfrak{g}_0 = \mathfrak{e}_7 \oplus \mathfrak{u}(1)$. The tensor branch configuration is
\begin{equation}\label{eqn:TBe7}
    [\mathfrak{e}_7]\,1\,\overset{\mathfrak{su}_2}{2}\,\overset{\mathfrak{su}_4}{2}\cdots\underset{[1]}{\overset{\mathfrak{su}_{2m}}{2}}\,\overset{\mathfrak{su}_{2m+1}}{2}\cdots\overset{\mathfrak{su}_{K-1}}{2}\,\underset{[1]}{\overset{\mathfrak{su}_K}{2}}\,\underbrace{\,\overset{\mathfrak{su}_K}{2}\cdots\overset{\mathfrak{su}_K}{2}\,}_{N-1}\,[\mathfrak{su}(K)] \,,
\end{equation}
where the ranks of the gauge algebras now increase by two along the ramp until reaching $\mathfrak{su}(2m)$, and by one thereafter. For example, for $m = 1$ and $m = 2$, the beginning of the ramp is
\begin{equation}
    m = 1 \,:\quad [\mathfrak{e}_7]\,1\,\underset{[1]}{\overset{\mathfrak{su}_2}{2}}\,\overset{\mathfrak{su}_3}{2}\,\overset{\mathfrak{su}_4}{2}\cdots \,, \qquad
    m = 2 \,:\quad [\mathfrak{e}_7]\,1\,\overset{\mathfrak{su}_2}{2}\,\underset{[1]}{\overset{\mathfrak{su}_4}{2}}\,\overset{\mathfrak{su}_5}{2}\cdots \,.
\end{equation}
Compared to equation \eqref{eqn:OITB}, the Higgsing has removed $m$ compact curves, and there is an additional dangling hypermultiplet, on the curve supporting $\mathfrak{su}(2m)$, which accounts for the additional $\mathfrak{u}(1)$ in $\mathfrak{e}_7 \oplus \mathfrak{u}(1)$. When $K$ is even and $m = K/2$, the label of the affine node vanishes,
\begin{equation}\label{eqn:Kace7su2}
    \kacdiagram{0}{\tfrac{K}{2}}{0}{0}{0}{0}{0}{0}{0} \,,
\end{equation}
and the zero-labeled subdiagram, which now includes the affine node, is that of $\mathfrak{e}_7 \oplus \mathfrak{su}(2)$. Correspondingly, the two dangling hypermultiplets sit on the same curve,
\begin{equation}
    [\mathfrak{e}_7]\,1\,\overset{\mathfrak{su}_2}{2}\,\overset{\mathfrak{su}_4}{2}\cdots\overset{\mathfrak{su}_{K-2}}{2}\,\underset{[2]}{\overset{\mathfrak{su}_K}{2}}\,\underbrace{\,\overset{\mathfrak{su}_K}{2}\cdots\overset{\mathfrak{su}_K}{2}\,}_{N-1}\,[\mathfrak{su}(K)] \,,
\end{equation}
and the $\mathfrak{u}(1)$ rotating the single dangling hypermultiplet is enhanced to the $\mathfrak{su}(2)$ rotating the pair. Similarly, consider $\lambda_{3'} = 1$, with all other non-affine labels vanishing, for $K = 4$ and $K = 3$:
\begin{equation}\label{eqn:Kacsu8}
    \def\kacgap{4mm}K = 4 \,:\,\, \kacdiagram{1}{0}{0}{0}{0}{0}{0}{0}{1} \,, \qquad
    K = 3 \,:\,\, \kacdiagram{0}{0}{0}{0}{0}{0}{0}{0}{1} \,.
\end{equation}
For $K = 4$, the remaining nodes form the Dynkin diagram of $A_7$, and $\mathfrak{g}_0 = \mathfrak{su}(8) \oplus \mathfrak{u}(1)$, while for $K = 3$ the affine node is not crossed out, and the remaining nodes form the Dynkin diagram of $A_8$, such that the fixed-point subalgebra is $\mathfrak{su}(9)$. The tensor branch configurations are
\begin{equation}
    K = 4 \,:\quad [\mathfrak{su}(8)]\,\overset{\mathfrak{su}_3}{1}\,\underset{[1]}{\overset{\mathfrak{su}_4}{2}}\,\underbrace{\,\overset{\mathfrak{su}_4}{2}\cdots\overset{\mathfrak{su}_4}{2}\,}_{N-1}\,[\mathfrak{su}(4)] \,, \qquad
    K = 3 \,:\quad [\mathfrak{su}(9)]\,\overset{\mathfrak{su}_3}{1}\,\underbrace{\,\overset{\mathfrak{su}_3}{2}\cdots\overset{\mathfrak{su}_3}{2}\,}_{N-1}\,[\mathfrak{su}(3)] \,.
\end{equation}
For $K = 4$, the eight fundamental hypermultiplets of the $\mathfrak{su}(3)$ on the $(-1)$-curve that are not bifundamentals are rotated by $\mathfrak{su}(8)$, and the dangling hypermultiplet on the neighboring curve accounts for the $\mathfrak{u}(1)$; for $K = 3$, the $(-1)$-curve itself supports the first $\mathfrak{su}(K)$ algebra, and all nine of its fundamental hypermultiplets that are not bifundamentals are rotated by $\mathfrak{su}(9)$. In these examples, the Higgsing removes three compact curves.

\section{Decoupled Modes and the Higgs Branch Chiral Ring}\label{sec:proposal}

In this section, we formulate our proposal for the infrared R-symmetry and the decoupled modes along the Higgs branch renormalization group flows in equation \eqref{eqn:introflow}, and we discuss what it implies for the Higgs branch chiral ring of the orbi-instantons. We first rewrite the familiar description of nilpotent Higgsing in terms of the grading induced by the Cartan generator of $\mathfrak{su}(2)_X$, in which form it generalizes directly to the gradings induced by the homomorphisms $\rho$; we then subject the resulting proposal to some simple consistency checks, and compare it with nilpotent Higgsing in the cases where the two can be directly compared. Throughout, we take $N$ sufficiently large, in the sense of Section \ref{sec:OIreview}, such that the nilpotent orbit $O$ plays no role.

\subsection{From Nilpotent Higgsing to Kac Gradings}\label{sec:decoupled}

Consider first nilpotent Higgsing, as reviewed around equation \eqref{eqn:nilpNG}, where the moment map of $\mathfrak{f}$ acquires a nilpotent vacuum expectation value $e$, which sits in an $\mathfrak{su}(2)_X$ triple $(e, h, f)$ with $[h, e] = 2e$ and $[h, f] = -2f$. The Cartan generator $h$ induces a $\mathbb{Z}$-grading of the flavor algebra,
\begin{equation}
    \mathfrak{f} \,=\, \bigoplus_q \, \mathfrak{f}_q \,, \qquad \mathfrak{f}_q \,=\, \big\{ X \in \mathfrak{f} \,\big|\, [h, X] = qX \big\} \,,
\end{equation}
exactly analogous to the grading in equation \eqref{eqn:intrograding}, and the Cartan generator of the infrared R-symmetry is $R - h$ \cite{Baume:2023onr}. In each representation $\bm{d}_\ell$ of $\mathfrak{su}(2)_X$ in equation \eqref{eqn:nilpbranch}, the weights of $h$ are $d_\ell - 1, d_\ell - 3, \dots, 1 - d_\ell$, and the highest weight vector, which has grade $d_\ell - 1$, is the vector annihilated by $\operatorname{ad}_e = [e, \cdot]$. Therefore, $\mathfrak{f}_q \cap \ker \operatorname{ad}_e$ is the sum of the $\bm{R}_\ell$ with $d_\ell = q + 1$, and the Nambu--Goldstone modes in equation \eqref{eqn:nilpNG} can be rewritten as
\begin{equation}\label{eqn:nilpNGgraded}
    \bigoplus_{q > 0} \, \big(\bm{q}, \, \mathfrak{f}_q \cap \ker \operatorname{ad}_e\big) \,,
\end{equation}
of $\mathfrak{su}(2)_R^{\text{IR}} \oplus \mathfrak{f}_O$, where $\bm{q}$ denotes the $q$-dimensional representation. Written in this way, both the infrared R-symmetry and the decoupled modes are determined by the grading induced by $h$, and the vacuum expectation value enters only through the restriction to the highest weight vectors. Note that $e$ has grade $+2$, and thus vanishing charge under $R - h$, as it must for the infrared R-symmetry to be unbroken by the vacuum.

For the homomorphisms $\rho : \mathbb{Z}_K \rightarrow E_8$, the coweight $\lambda_\rho^\vee$ induces the grading in equation \eqref{eqn:intrograding}, but $\lambda_\rho^\vee$ is not, in general, the Cartan generator of an $\mathfrak{su}(2)$ subalgebra of $\mathfrak{e}_8$, and even when it is, $\rho$ does not select a nilpotent element: there is no analogue of the triple $(e, h, f)$, and the grading itself is the only datum that $\rho$ provides. Under this grading, the adjoint representation of $\mathfrak{e}_8$ decomposes as
\begin{equation}
    \bm{248} \,\rightarrow\, \bigoplus_i \, \bm{R}_i^{(q_i)} \,,
\end{equation}
where the $\bm{R}_i$ are irreducible representations of $\mathfrak{g}_0$, and the superscript records the grade. As $\mathfrak{g}_{-q}$ is dual to $\mathfrak{g}_q$, the representations of negative grade are the conjugates of those of positive grade. The natural generalization of equation \eqref{eqn:nilpNGgraded} is then to replace $h$ by $\lambda_\rho^\vee$, and, as there is no triple, to drop the restriction to the kernel of $\operatorname{ad}_e$. Our proposal is the following.

\begin{proposal}\label{conj:ngdec}
    Let $\rho : \mathbb{Z}_K \rightarrow E_8$ be a homomorphism. Along the Higgs branch renormalization group flow from $\mathcal{O}_{N,K}(\varnothing, O)$ to $\mathcal{O}_{N,K}(\rho, O)$:
    \begin{enumerate}
        \item The Cartan generator of the infrared R-symmetry, $\mathfrak{su}(2)_R^{\text{IR}}$, is the ultraviolet generator
        \begin{equation}
            R_\rho \,=\, R - \lambda_\rho^\vee \,.
        \end{equation}
        \item The decoupled modes transform in the representation
        \begin{equation}\label{eqn:decoupled}
            \bigoplus_{q_i > 0} \, (\bm{q}_i, \bm{R}_i) \,,
        \end{equation}
        of $\mathfrak{su}(2)_R^{\mathrm{IR}}$ and of the semisimple part of $\mathfrak{g}_0$, where $\bm{q}_i$ denotes the $q_i$-dimensional representation of $\mathfrak{su}(2)_R^{\mathrm{IR}}$, and each $\bm{R}_i$ is restricted from $\mathfrak{g}_0$ to its semisimple part.
    \end{enumerate}
\end{proposal}

Two differences from nilpotent Higgsing are immediate. First, every vector of positive grade gives rise to a decoupled mode, rather than only the highest weight vectors, and so there are, in general, more decoupled modes than the moment map alone could account for; this is the origin of the mismatch with Goldstone's theorem that we found in Section \ref{sec:intro}. Second, the grades are bounded only by that of the highest root, $K - \lambda_1$, which grows with $K$, and so the decoupled modes fill out multiplets of $\mathfrak{su}(2)_R^{\text{IR}}$ of arbitrarily large dimension. We return to the consequences of this for the Higgs branch chiral ring in Section \ref{sec:towers}.

Neither the generator $R_\rho$ nor the representation in equation \eqref{eqn:decoupled} depends on $\lambda_1$; indeed, a homomorphism $\mathbb{Z}_K \rightarrow E_8$ with $\lambda_1 = 0$ has the same coweight as the homomorphism $\mathbb{Z}_{K+1} \rightarrow E_8$ with the same Kac labels on the non-affine nodes and $\lambda_1 = 1$. What does depend on $\lambda_1$ is the relation between $\mathfrak{g}_0$ and the flavor symmetry of the infrared SCFT. When $\lambda_1 \neq 0$, the semisimple part of $\mathfrak{g}_0$ is $\mathfrak{f}_\rho$, and equation \eqref{eqn:decoupled} gives the decoupled modes as representations of the whole of $\mathfrak{f}_\rho$. When $\lambda_1 = 0$, $\mathfrak{f}_\rho$ is strictly larger than the semisimple part of $\mathfrak{g}_0$, as explained in Section \ref{sec:Kac}, and $\lambda_\rho^\vee$ is no longer central in the fixed-point subalgebra: the components of the moment map of $\mathfrak{e}_8$ along the root vectors of grade $\pm K$ have $R_\rho = 2 \mp K$, and so they cannot be flavor currents of the infrared SCFT. The simple factor of the infrared flavor symmetry that corresponds to the factor of $\mathfrak{f}_\rho$ containing the affine node is thus inherited from the ultraviolet only through its intersection with $\mathfrak{g}_0$, and the remainder is an emergent symmetry. We study the Hall--Littlewood index for such flows for $\mathcal{O}_{1,4}$, e.g., with $\lambda_1 = 0$ and $\lambda_2 = 2$, in Section \ref{sec:HLZ2}. Another example is $K = 2$ with $\lambda_2 = 1$, for which $\mathfrak{f}_\rho = \mathfrak{e}_7 \oplus \mathfrak{su}(2)$: the decoupled modes are those of the minimal nilpotent Higgsing of $\mathfrak{e}_8$, the $\mathfrak{su}(2)$ generated by $E_{\pm\theta}$ is the associated $\mathfrak{su}(2)_X$, whose Cartan generator mixes with the R-symmetry, and the $\mathfrak{su}(2)$ factor of the infrared flavor symmetry is a different symmetry, which is not visible in the ultraviolet; this example is special because of a further enhancement, and we follow the Hall--Littlewood index along this flow in Appendix \ref{app:O12flows}.

\subsection{Consistency Checks and Examples}\label{sec:checks}

Proposal \ref{conj:ngdec} passes a simple consistency check: the decoupled modes account for exactly the change in the dimension of the Higgs branch. The number of decoupled fermions is
\begin{equation}
    \sum_{q > 0} q \dim \mathfrak{g}_q \,=\, \sum_{\alpha > 0} \langle \alpha, \lambda_\rho^\vee \rangle \,=\, 2\langle \varrho, \lambda_\rho^\vee \rangle \,=\, 2\sum_i \lambda_i \, \langle \varrho, \omega_i^\vee \rangle \,,
\end{equation}
where the first equality follows as $\lambda_\rho^\vee$ is dominant, such that every root of positive grade is a positive root, and every positive root has non-negative grade. Comparing with equation \eqref{eqn:introDHB}, we find $\sum_{q > 0} q \dim \mathfrak{g}_q = 2\Delta\mathrm{HB}$, which is the number of fermions in $\Delta\mathrm{HB}$ free hypermultiplets.

As an example, consider $\lambda_2 = m$ and $\lambda_1 = K - 2m > 0$, for which $\lambda_\rho^\vee = m\,\omega_2^\vee$ and $\mathfrak{g}_0 = \mathfrak{e}_7 \oplus \mathfrak{u}(1)$. As the highest root has grade $2m$, the grading is
\begin{equation}
    \bm{248} \,\rightarrow\, \bm{1}^{(-2m)} \oplus \bm{56}^{(-m)} \oplus \bm{133}^{(0)} \oplus \bm{1}^{(0)} \oplus \bm{56}^{(m)} \oplus \bm{1}^{(2m)} \,,
\end{equation}
and the decoupled modes transform as
\begin{equation}
    (\bm{2m}, \bm{1}) \oplus (\bm{m}, \bm{56}) \,,
\end{equation}
of $\mathfrak{su}(2)_R^{\text{IR}} \oplus \mathfrak{e}_7$, which contain $2m + 56m = 58m = 2\Delta\mathrm{HB}$ fermions. For $m = 1$, these are precisely the Nambu--Goldstone modes of the Higgsing of $\mathfrak{e}_8$ by its minimal nilpotent orbit, for which $\bm{248} \rightarrow (\bm{3}, \bm{1}) \oplus (\bm{2}, \bm{56}) \oplus (\bm{1}, \bm{133})$ under $\mathfrak{su}(2)_X \oplus \mathfrak{e}_7$; indeed, $\omega_2^\vee$ is the Cartan generator $h$ of the associated $\mathfrak{su}(2)_X$, and every vector of positive grade is a highest weight vector, such that the restriction to $\ker \operatorname{ad}_e$ in equation \eqref{eqn:nilpNGgraded} has no effect. For $m > 1$, on the other hand, the decoupled modes form $\mathfrak{su}(2)_R^{\text{IR}}$ multiplets which cannot arise from the moment map alone. More generally, we list $\mathfrak{f}_\rho$ and the decoupled modes for all homomorphisms with a single non-zero Kac label, other than $\lambda_1$, in Table \ref{tbl:decoupled1}.

\begin{table}[t]
    \centering
    \small
    \begin{threeparttable}
        \begin{tabular}{cc>{\raggedright\arraybackslash}p{9.8cm}}
            \toprule
            Non-zero $\lambda_i$ & $\mathfrak{f}_\rho$ & Decoupled modes \\\midrule
            $\lambda_2$ & $\mathfrak{e}_7$ & $(\bm{\lambda_2}, \bm{56}) \oplus (\bm{2\lambda_2}, \bm{1})$ \\\midrule
            $\lambda_3$ & $\mathfrak{su}(2) \oplus \mathfrak{e}_6$ & $(\bm{\lambda_3}, \bm{2}, \overline{\bm{27}}) \oplus (\bm{2\lambda_3}, \bm{1}, \bm{27}) \oplus (\bm{3\lambda_3}, \bm{2}, \bm{1})$ \\\midrule
            $\lambda_4$ & $\mathfrak{su}(3) \oplus \mathfrak{so}(10)$ & $(\bm{\lambda_4}, \bm{3}, \overline{\bm{16}}) \oplus (\bm{2\lambda_4}, \overline{\bm{3}}, \bm{10}) \oplus (\bm{3\lambda_4}, \bm{1}, \bm{16}) \oplus (\bm{4\lambda_4}, \bm{3}, \bm{1})$ \\\midrule
            $\lambda_5$ & $\mathfrak{su}(4) \oplus \mathfrak{su}(5)$ & $(\bm{\lambda_5}, \bm{4}, \bm{10}) \oplus (\bm{2\lambda_5}, \bm{6}, \overline{\bm{5}}) \oplus (\bm{3\lambda_5}, \overline{\bm{4}}, \bm{5}) \oplus (\bm{4\lambda_5}, \bm{1}, \overline{\bm{10}}) \oplus (\bm{5\lambda_5}, \bm{4}, \bm{1})$ \\\midrule
            $\lambda_6$ & $\mathfrak{su}(5) \oplus \mathfrak{su}(3) \oplus \mathfrak{su}(2)$ & $(\bm{\lambda_6}, \bm{5}, \overline{\bm{3}}, \bm{2}) \oplus (\bm{2\lambda_6}, \bm{10}, \bm{3}, \bm{1}) \oplus (\bm{3\lambda_6}, \overline{\bm{10}}, \bm{1}, \bm{2}) \oplus (\bm{4\lambda_6}, \overline{\bm{5}}, \overline{\bm{3}}, \bm{1}) \oplus (\bm{5\lambda_6}, \bm{1}, \bm{3}, \bm{2}) \oplus (\bm{6\lambda_6}, \bm{5}, \bm{1}, \bm{1})$ \\\midrule
            $\lambda_{4'}$ & $\mathfrak{su}(7) \oplus \mathfrak{su}(2)$ & $(\bm{\lambda_{4'}}, \bm{21}, \bm{2}) \oplus (\bm{2\lambda_{4'}}, \overline{\bm{35}}, \bm{1}) \oplus (\bm{3\lambda_{4'}}, \overline{\bm{7}}, \bm{2}) \oplus (\bm{4\lambda_{4'}}, \bm{7}, \bm{1})$ \\\midrule
            $\lambda_{2'}$ & $\mathfrak{so}(14)$ & $(\bm{\lambda_{2'}}, \overline{\bm{64}}) \oplus (\bm{2\lambda_{2'}}, \bm{14})$ \\\midrule
            $\lambda_{3'}$ & $\mathfrak{su}(8)$ & $(\bm{\lambda_{3'}}, \bm{56}) \oplus (\bm{2\lambda_{3'}}, \overline{\bm{28}}) \oplus (\bm{3\lambda_{3'}}, \bm{8})$ \\\bottomrule
        \end{tabular}
    \end{threeparttable}
    \caption{The semisimple part of the infrared flavor symmetry, $\mathfrak{f}_\rho$, and the decoupled modes of Proposal \ref{conj:ngdec}, as representations of $\mathfrak{su}(2)_R^{\text{IR}} \oplus \mathfrak{f}_\rho$, for the homomorphisms $\rho : \mathbb{Z}_K \rightarrow E_8$ with $\lambda_1 \neq 0$ and exactly one other non-zero Kac label. As the grading depends only on $\lambda_\rho^\vee$, the same modes decouple when $\lambda_1 = 0$, where the second column is the semisimple part of $\mathfrak{g}_0$. The representation of $\mathfrak{su}(2)_R^{\text{IR}}$ is denoted by its dimension, which is the grade, and the representations of $\mathfrak{f}_\rho$ are listed in the same order as the simple factors. The distinction between conjugate representations, such as $\bm{27}$ and $\overline{\bm{27}}$, is fixed only up to outer automorphisms of each simple factor of $\mathfrak{f}_\rho$.}
    \label{tbl:decoupled1}
\end{table}

The example with $m = 1$ is the simplest of the cases in which the two pictures can be compared directly. Whenever $\lambda_\rho^\vee$ coincides with the Cartan generator $h$ of an $\mathfrak{su}(2)_X$ subalgebra of $\mathfrak{e}_8$, that is, whenever the Kac labels of the non-affine nodes form the weighted Dynkin diagram of a nilpotent orbit $O_\rho$ of $\mathfrak{e}_8$ \cite{Collingwood_1993}, the flow triggered by $\rho$ and the nilpotent Higgsing of $\mathcal{O}_{N,K}$ by $O_\rho$ induce the same grading of $\mathfrak{e}_8$, and their decoupled modes differ only by the restriction to $\ker \operatorname{ad}_e$ in equation \eqref{eqn:nilpNGgraded}. As $\operatorname{ad}_e$ raises the grade by two, every vector of grade $q_{\max}$ or $q_{\max} - 1$, where $q_{\max}$ is the largest grade, is a highest weight vector. Counting the fermions irreducible representation by irreducible representation of $\mathfrak{su}(2)_X$, a $\bm{d}$ contributes $\sum q$ over its positive weights $q$ to $2\Delta\mathrm{HB}$, and $d - 1$ to $\dim O_\rho$, and the difference is $\sum (q - 2)$ over its weights $q \geq 3$; therefore
\begin{equation}\label{eqn:DHBvsdimO}
    2\Delta\mathrm{HB} - \dim O_\rho \,=\, \sum_{q \geq 3} \, (q - 2) \dim \mathfrak{g}_q \,.
\end{equation}
As the weighted Dynkin diagram of a nilpotent orbit $O$ is a dominant coweight, every nilpotent orbit of $\mathfrak{e}_8$ arises in this way, as $O_\rho$ for some $\rho$, once $K \geq \langle \theta, h \rangle$; this ranges from $K \geq 2$ for the minimal nilpotent orbit to $K \geq 58$ for the principal nilpotent orbit. The cases with $\lambda_1 \neq 0$ and $K \leq 4$ are those with a single non-zero label $\lambda_2$, $\lambda_{2'}$, $\lambda_3$, or $\lambda_{3'}$ equal to one, for which $O_\rho$ is the nilpotent orbit with Bala--Carter label $A_1$, $2A_1$, $3A_1$, or $4A_1$, respectively \cite{bala1976classesI,bala1976classesII}, and we compare the two flows for these in Table \ref{tbl:nilpcompare}. In each case, the infrared flavor symmetry of the nilpotent Higgsing, $\mathfrak{f}_{O_\rho}$, which is the centralizer of the whole $\mathfrak{su}(2)_X$ triple, is a subalgebra of $\mathfrak{f}_\rho$, which is the semisimple part of the centralizer of $h$ alone, and the inclusion is strict except for $\lambda_2 = 1$. For $\lambda_{2'} = 1$, the largest grade is two, and so the decoupled modes are the same as for nilpotent Higgsing, although they organize into representations of the larger algebra $\mathfrak{f}_\rho$: under $\mathfrak{so}(14) \rightarrow \mathfrak{so}(13)$, the modes $(\bm{1}, \overline{\bm{64}}) \oplus (\bm{2}, \bm{14})$ of Table \ref{tbl:decoupled1} become $(\bm{1}, \bm{64}) \oplus (\bm{2}, \bm{13}) \oplus (\bm{2}, \bm{1})$, which are the Nambu--Goldstone modes of the $2A_1$ Higgsing. For $\lambda_3 = 1$ and $\lambda_{3'} = 1$, the largest grade is three, and the decoupled modes of grade three form triplets of $\mathfrak{su}(2)_R^{\text{IR}}$; this is the simplest instance of the multiplets of dimension greater than two which we discuss in Section \ref{sec:towers}. These triplets are also Nambu--Goldstone modes of the nilpotent Higgsing. However, the vectors of grade one that are obtained from $\mathfrak{g}_3$ by the action of $\operatorname{ad}_f$ are not highest weight vectors, and they give rise to additional decoupled modes, which have no counterpart in nilpotent Higgsing; these are free hypermultiplets in the $(\bm{2}, \bm{1})$ of $\mathfrak{su}(2) \oplus \mathfrak{f}_4$ for $\lambda_3 = 1$, and in the $\bm{8}$ of $\mathfrak{sp}(4)$ for $\lambda_{3'} = 1$. Similarly, $\lambda_2 = 2$ is the weighted Dynkin diagram of the nilpotent orbit $A_2$, which has $\mathfrak{f}_{O_\rho} = \mathfrak{e}_6$ and $\dim O_\rho = 114$, whereas the decoupled modes $(\bm{2}, \bm{56}) \oplus (\bm{4}, \bm{1})$ of the $m = 2$ example above contain $116$ fermions; the difference is a doublet of $\mathfrak{su}(2)_R^{\text{IR}}$, which arises from the vector of grade two that is obtained from the vector of grade four by the action of $\operatorname{ad}_f$, in agreement with equation \eqref{eqn:DHBvsdimO}.

\begin{table}[t]
    \centering
    \begin{tabular}{ccccccc}
        \toprule
        Non-zero $\lambda_i$ & $O_\rho$ & $\mathfrak{f}_\rho$ & $\mathfrak{f}_{O_\rho}$ & $2\Delta\mathrm{HB}$ & $\dim O_\rho$ & $\sum_{q \geq 3} (q-2) \dim \mathfrak{g}_q$ \\\midrule
        $\lambda_2 = 1$ & $A_1$ & $\mathfrak{e}_7$ & $\mathfrak{e}_7$ & $58$ & $58$ & $0$ \\
        $\lambda_{2'} = 1$ & $2A_1$ & $\mathfrak{so}(14)$ & $\mathfrak{so}(13)$ & $92$ & $92$ & $0$ \\
        $\lambda_3 = 1$ & $3A_1$ & $\mathfrak{su}(2) \oplus \mathfrak{e}_6$ & $\mathfrak{su}(2) \oplus \mathfrak{f}_4$ & $114$ & $112$ & $2$ \\
        $\lambda_{3'} = 1$ & $4A_1$ & $\mathfrak{su}(8)$ & $\mathfrak{sp}(4)$ & $136$ & $128$ & $8$ \\\bottomrule
    \end{tabular}
    \caption{The homomorphisms $\rho$ with $\lambda_1 \neq 0$ and $K \leq 4$ for which $\lambda_\rho^\vee$ is the weighted Dynkin diagram of a nilpotent orbit $O_\rho$ of $\mathfrak{e}_8$. We compare the infrared flavor symmetry and the number of decoupled fermions of the flow triggered by $\rho$ with those of the nilpotent Higgsing by $O_\rho$; the difference is given by equation \eqref{eqn:DHBvsdimO}, that is, by the dimension of $\mathfrak{g}_3$, which is $(\bm{2}, \bm{1})$ of $\mathfrak{su}(2) \oplus \mathfrak{e}_6$ for $\lambda_3 = 1$, and $\bm{8}$ of $\mathfrak{su}(8)$ for $\lambda_{3'} = 1$.}
    \label{tbl:nilpcompare}
\end{table}

The main evidence for Proposal \ref{conj:ngdec}, however, comes from the anomaly polynomial: as we show in Section \ref{sec:anomalies}, restricting the anomaly polynomial of $\mathcal{O}_{N,K}(\varnothing, O)$ to the semisimple part of $\mathfrak{g}_0$ and to the infrared R-symmetry generated by $R_\rho$, and subtracting the contribution of the decoupled modes, reproduces the anomaly polynomial of $\mathcal{O}_{N,K}(\rho, O)$ exactly, and both parts of the proposal are necessary for this. Anomaly matching is, however, only justified if the vacuum which triggers the flow preserves $R_\rho$, and, for the flavor symmetry, only to the extent that it preserves the semisimple part of $\mathfrak{g}_0$; we construct a vacuum which meets both requirements in Section \ref{sec:vacuum}.

\subsection{Towers in the Higgs Branch Chiral Ring}\label{sec:towers}

Proposal \ref{conj:ngdec} specifies how the decoupled modes transform under the infrared symmetries, but not from which operators of the ultraviolet theory they descend. As the decoupled free hypermultiplets parametrize directions in the Higgs branch of $\mathcal{O}_{N,K}(\varnothing, O)$, their holomorphic components must arise from operators in its Higgs branch chiral ring, with their infrared R-charges given by their charges under $R_\rho$. Consider an adjoint-valued Higgs branch chiral ring operator of $\mathfrak{su}(2)_R$ weight $r$, and decompose it according to the grading in equation \eqref{eqn:intrograding}; the highest weight component along $\mathfrak{g}_p$ has charge
\begin{equation}\label{eqn:Rrhocharge}
    R_\rho \,=\, r - p \,.
\end{equation}
On the other hand, the holomorphic components of a decoupled mode $(\bm{q}, \bm{R})$ of grade $q$ form a multiplet of dimension $q$, with $R_\rho$-charges
\begin{equation}\label{eqn:modecharges}
    2 - q \,,\,\, 4 - q\,,\,\, \dots \,,\,\, q \,,
\end{equation}
all transforming in the same representation of the flavor symmetry. The question is which pairs $(r, p)$ supply these charges.

In nilpotent Higgsing, the answer is that all of them are supplied by the moment map, with weight $r = 2$, or, equivalently, spin one. The decoupled mode associated with a highest weight vector of grade $q$ in equation \eqref{eqn:nilpNGgraded} is assembled from the components of the moment map along the grades $p = -q+2, -q + 4, \dots, q$, which are $q$ of the $q + 1$ weights of the corresponding $\bm{d}_\ell$ of $\mathfrak{su}(2)_X$; by equation \eqref{eqn:Rrhocharge}, with $h$ in place of $\lambda_\rho^\vee$, these carry exactly the charges in equation \eqref{eqn:modecharges}, and, as $\mathfrak{su}(2)_X$ commutes with $\mathfrak{f}_O$, they all transform in the same representation $\bm{R}_\ell$. In other words, a single operator, spread across the grades of a single irreducible representation of $\mathfrak{su}(2)_X$, gives rise to a single decoupled multiplet, labeled by its highest weight vector.

For a homomorphism $\rho$, there is, in general, no $\mathfrak{su}(2)_X$ relating the different grades: the subspaces $\mathfrak{g}_p$ carry different representations of $\mathfrak{g}_0$, and no symmetry of the flow maps one into another. The natural way to assemble the multiplet is instead from a single grade, namely $p = q$, where, by equation \eqref{eqn:Rrhocharge}, the highest weight components of adjoint-valued operators of weights $r = 2, 4, \dots, 2q$ carry exactly the charges in equation \eqref{eqn:modecharges}, and all transform in the same representation of $\mathfrak{g}_0$, namely that of $\mathfrak{g}_{q}$. Thus, where in nilpotent Higgsing a single operator is spread over many grades, here a single grade is spread over many operators, and the Higgs branch chiral ring of $\mathcal{O}_{N,K}$ must then contain adjoint-valued operators of every even weight from $2$ up to twice the largest grade of a decoupled mode. As the largest grade is $K - \lambda_1 \leq K$, this requires adjoint-valued operators of all even weights up to $2K$, beyond the moment map. This is the counterpart, for the ultraviolet chiral ring, of the observation in Section \ref{sec:decoupled} that every vector of positive grade, rather than only the highest weight vectors, gives rise to a decoupled mode.

When $\lambda_\rho^\vee$ is itself the Cartan generator of an $\mathfrak{su}(2)$ subalgebra, as for the homomorphisms in Table \ref{tbl:nilpcompare}, both mechanisms are available in principle, and the decoupled modes that arise from highest weight vectors can be supplied by the moment map, as in nilpotent Higgsing. In general, however, the grading induced by $\lambda_\rho^\vee$ is too sparse for the moment map to suffice. For example, for $\lambda_2 = m$, the only grades are $0$, $\pm m$, and $\pm 2m$, and so the highest weight components of the moment map carry at most the five $R_\rho$-charges $2$, $2 \pm m$, and $2 \pm 2m$; for $m \geq 3$, the decoupled multiplet $(\bm{2m}, \bm{1})$, which requires the $2m$ charges $2 - 2m, 4 - 2m, \dots, 2m$, therefore cannot be assembled from the moment map alone, independently of which part of $\mathfrak{e}_7$ is preserved along the flow. The flows with $\lambda_3 = 1$ and $\lambda_{3'} = 1$, where the decoupled modes outnumber the Nambu--Goldstone modes of the nilpotent Higgsing, are the simplest instances in which operators of weight greater than two are expected to play a role. We are thus led to the following conjecture.

\begin{conj}\label{conj:O1rtowers}
    The Higgs branch chiral ring of the rank one $(\mathfrak{e}_8, \mathfrak{su}(K))$ orbi-instanton, $\mathcal{O}_{1,K}$, with $K \geq 1$, contains generators transforming in the representations
    \begin{equation}\label{eqn:BIGHBCR}
        \bigoplus_{s=1}^{K} \, (\bm{248}, \bm{1}, \bm{2s+1}) \,,
    \end{equation}
    of the $\mathfrak{e}_8 \oplus \mathfrak{su}(K+1) \oplus \mathfrak{su}(2)_R$ part of the manifest global symmetry.
\end{conj}
The generator labeled by $s$ has $\mathfrak{su}(2)_R$ weight $r = 2s$, such that the weights are even and range from $2$ to $2K$, and the generator with $r = 2$ is the moment map of $\mathfrak{e}_8$. These are the generators required above; that of weight $2K$ is required only by the homomorphisms with $\lambda_1 = 0$, for which the highest root has grade $K$. The towers for the rank $N$ orbi-instantons then follow via nilpotent Higgsing: $\mathcal{O}_{N,K}$ is obtained from $\mathcal{O}_{1,N+K-1}$ by giving a nilpotent vacuum expectation value to the moment map of the $\mathfrak{su}(N+K)$ flavor symmetry, valued in the nilpotent orbit $[N, 1^K]$. The operators in equation \eqref{eqn:BIGHBCR} are singlets of $\mathfrak{su}(N+K)$, and so they are neutral under the associated $\mathfrak{su}(2)_X$, and their R-charges are not shifted; we therefore expect that they give rise to adjoint-valued operators in the Higgs branch chiral ring of $\mathcal{O}_{N,K}$ with all even weights from $2$ to $2(N + K - 1)$, although these need not all remain generators. In particular, the operators of even weights up to $2K$, which are required by Proposal \ref{conj:ngdec}, are always present. The Higgs branch chiral ring of $\mathcal{O}_{1,K}$ may also contain adjoint-valued generators which transform non-trivially under $\mathfrak{su}(K+1)$; indeed, we find such generators for $\mathcal{O}_{1,2}$ and $\mathcal{O}_{1,4}$ in Section \ref{sec:HL_index}. These are not required by Proposal \ref{conj:ngdec}, and we do not conjecture a general form for them. They are, however, constrained by it, as is any Higgs branch chiral ring generator other than those in equation \eqref{eqn:BIGHBCR}, such as generators in other representations of $\mathfrak{e}_8$, whether or not they are charged under $\mathfrak{su}(K+1)$. In the infrared, a component with $R_\rho \leq 1$ can only belong to a decoupled multiplet, as the interacting infrared SCFT has no Higgs branch chiral ring operators of R-charge less than two other than the identity; this includes the components with $R_\rho = 0$, along which vacuum expectation values can lie, which sit inside the decoupled multiplets of even grade $q \geq 2$ in equation \eqref{eqn:modecharges}. As the decoupled modes are those of Proposal \ref{conj:ngdec}, all of which, in the assembly described above, descend from the towers, no component of any other generator can have $R_\rho \leq 1$, and these generators must therefore have sufficiently large R-charge. By equation \eqref{eqn:Rrhocharge}, the components of a generator of $\mathfrak{su}(2)_R$ weight $r$ transforming in a representation of $\mathfrak{e}_8$ whose largest grade is $q_{\max}$ have $R_\rho \geq r - q_{\max}$, and, as the $R_\rho$-charges are integers, we therefore require 
\begin{equation}\label{eqn:nontowerbound}
    r \,\geq\, q_{\max} + 2 \,,
\end{equation}
for every Higgs branch chiral ring generator outside of the towers. For generators transforming in the adjoint representation of $\mathfrak{e}_8$, $q_{\max} = K - \lambda_1 \leq K - 1$, and so equation \eqref{eqn:nontowerbound} holds for every $\rho$ with $\lambda_1 \neq 0$ provided that $r \geq K + 1$; for $\mathcal{O}_{1,4}$, for example, the $\mathfrak{su}(5)$-charged adjoint-valued generators that we find in Section \ref{sec:HL_index} have $r = 6$ and $r = 8$. When $\lambda_1 = 0$, on the other hand, $q_{\max} = K$, and equation \eqref{eqn:nontowerbound} becomes $r \geq K + 2$, which, for $\mathcal{O}_{1,4}$, is saturated by the generators with $r = 6$; the components of grade $K$ of such generators have $R_\rho = 2$, and they provide flavor currents for the emergent part of the infrared flavor symmetry. The absence of decoupled modes outside of the towers is consistent with the anomaly matching in Section \ref{sec:anomalies}, which includes the mixed anomalies between $\mathfrak{f}_\rho$ and $\mathfrak{su}(K)$, and which would be spoiled by any additional decoupled modes charged under $\mathfrak{su}(K)$.

We stress that the argument above concerns where the decoupled modes sit in the ultraviolet Higgs branch chiral ring, and not which operators acquire a vacuum expectation value. Nevertheless, equation \eqref{eqn:Rrhocharge} also governs the latter: a component can acquire a vacuum expectation value without breaking $R_\rho$ only if its $R_\rho$-charge vanishes, that is, only if $p = r$. The towers therefore play two roles along the flow. The components along $\mathfrak{g}_{q}$ of the operators of weight $r \leq 2q$ supply the decoupled modes of grade $q$, while the components along $\mathfrak{g}_{r}$ of the operator of weight $r$ are those which can carry an $R_\rho$-preserving vacuum expectation value; in particular, only through the towers can the vacuum reach the grades of $\mathfrak{e}_8$ above $2$. We use this in Section \ref{sec:vacuum} to construct an $R_\rho$-preserving vacuum for every $\rho$. Both the assembly of the decoupled modes and the existence of the towers can be tested against the Hall--Littlewood index. In Section \ref{sec:HLrho}, we show that, at the level of the index, the decoupled modes of grade $q$ arise from the components of grade $q$ of the generators of even weight $2$ to $2q$, and, in Section \ref{sec:HL_index}, we find the towers in equation \eqref{eqn:BIGHBCR} for $\mathcal{O}_{1,2}$ and $\mathcal{O}_{1,4}$, and their descendants for $\mathcal{O}_{2,3}$ and $\mathcal{O}_{3,2}$.

\section{The Anomaly Polynomial via Higgsing}\label{sec:anomalies}

In the previous section, we have argued that Proposal \ref{conj:ngdec}
determines the modes that decouple along a Higgs branch RG flow from the
orbi-instanton $\mathcal{O}_{N,K} = \mathcal{O}_{N,K}(\varnothing, [1^K])$ to
the SCFT $\mathcal{O}_{N,K}(\rho) = \mathcal{O}_{N,K}(\rho, [1^K])$ defined by a homomorphism
$\rho:\mathbb{Z}_K\to E_8$. In particular, the dominant coweight
$\lambda^\vee_\rho$ labeling the homomorphism completely fixes these decoupled
modes in a simple, Lie-algebraic way. We will now provide substantial further
evidence for the validity of that proposal by computing the anomaly polynomial
of these SCFTs. More specifically, through the discrete homomorphism, we will
show that the anomaly polynomial of $\mathcal{O}_{N,K}(\rho)$ can be
obtained from that of $\mathcal{O}_{N,K}$ by a simple
subtraction procedure, without needing to refer to the geometric construction.

The anomaly polynomial encodes certain properties of the protected sector of a
theory, in particular those related to anomalies, such as coefficients of
correlators involving the stress tensor or flavor currents
\cite{Cordova:2015fha, Chang:2017xmr}. For a 6d supersymmetric field theory, it
is a formal eight-form given in terms of the symmetry background fields and
takes the general form
\begin{equation}\label{eqn:I8-def}
    \begin{aligned}
        I_8 =&\, \frac{\alpha}{24} c_2(\mathsf{R})^2
            + \frac{\beta}{24} c_2(\mathsf{R})p_1(\mathsf{T})
            + \frac{\gamma}{24} p_1(\mathsf{T})^2
            + \frac{\delta}{24} p_2(\mathsf{T}) \\
        &+ \sum_a \Tr \mathsf{F}_a^2 \left(\kappa_a\, p_1(\mathsf{T})
            + \nu_a\, c_2(\mathsf{R})
            + \sum_b \frac{1}{2}\rho_{ab}\, \Tr \mathsf{F}_b^2 \right)
            + \sum_a \mu_a \Tr \mathsf{F}_a^4\,.
    \end{aligned}
\end{equation}
It depends on characteristic classes of the symmetry background fields, namely
the second Chern class of the R-symmetry background, $c_2(\mathsf{R})$, and the
Pontryagin classes $p_1(\mathsf{T})$ and $p_2(\mathsf{T})$ of the tangent
bundle of the spacetime background, as well as one-instanton-normalized traces
of background fields for the flavor symmetries, $\Tr \mathsf{F}_a^n$. We will
not discuss $\mathfrak{u}(1)$ factors here, although we give examples in
Appendix \ref{app:I8-lambda0} that include them.

As the scalar fields inside tensor multiplets are uncharged under the
R-symmetry, or under any flavor symmetry, a variation of 't Hooft anomaly
matching ensures that the anomaly polynomial is an invariant of the tensor
branch \cite{Intriligator:2014eaa, Ohmori:2014kda}. It is therefore a very
attractive quantity for studying 6d SCFTs: while the origin of the tensor
branch -- the conformal fixed point -- is highly non-perturbative, anomalies can be
computed at a point where a free-field description is available. The procedure
is then purely algorithmic and separated into two parts:
\begin{equation}\label{eqn:1-loop+GS}
    I_8 = I_8^\text{1-loop} + I_8^\text{GS}\,.
\end{equation}
The first is a standard ``one-loop'' computation: given the curve configuration
of a particular 6d SCFT, one sums over all supermultiplets. These anomalies
depend on characteristic classes \cite{AlvarezGaume:1983ig}, and more precisely
on the anomaly induced by the fermions inside each supermultiplet. If a fermion
is in a representation $\bm{R}$ of the flavor symmetry, and a $d$-dimensional
representation $\bm{d}$ of the $\mathfrak{su}(2)_R$ R-symmetry, one finds:
\begin{equation}\label{eqn:I8fermions}
    I_8^{\mathrm{fermion}} (\bm{R},\bm{d})
        = \frac{1}{2} \widehat{A}(\mathsf{T}) \, \text{ch}_{\bm{d}}(\mathsf{R})
        \,\text{ch}_{\bm{R}} (\mathsf{F}) \bigg|_8 \,.
\end{equation}
$\widehat{A}(\mathsf{T})$ is the A-roof genus, $\text{ch}_{\bm{R}}(\mathsf{F})$
and $\text{ch}_{\bm{d}}(\mathsf{R})$ the Chern characters in the appropriate
representations, and $|_8$ indicates that we must take the eight-form part of
the expression. In six dimensions, reading off the chirality and R-symmetry of
the relevant fermions in the hyper-, vector, and tensor multiplets, their
anomaly polynomials read:
\begin{equation}\label{eqn:I8-multiplet}
    \begin{gathered}
        I_8^\text{hyp.}(\mathsf{F}) = \widehat{A}(\mathsf{T})\,
            \text{ch}_{\bm{R}}(\mathsf{F}) \bigg|_8 \,,\qquad
        I_8^\text{vec.}(\mathsf{F}) = -\frac{1}{2}\widehat{A}(\mathsf{T})\,
            \text{ch}_{\bm{2}}(\mathsf{R})\, \text{ch}_{\bm{adj}}(\mathsf{F})
            \bigg|_8 \,, \\
        I_8^\text{tens.} = \left(\frac{1}{2}\widehat{A}(\mathsf{T})\,
            \text{ch}_{\bm{2}}(\mathsf{R}) - \frac{1}{8} L(\mathsf{T})
            \right)\bigg|_8 \,.
    \end{gathered}
\end{equation}
The Hirzebruch genus $L(\mathsf{T})$ in the tensor multiplet indicates the
contribution of its chiral two-form. The definition of the characteristic
classes and some of the necessary representation-theoretic relations can be
found in Appendix \ref{app:anomaly-polynomial}. We will furthermore follow the
same conventions as in references \cite{Baume:2021qho, Baume:2023onr}. Starting
with the tensor branch description, reading off all supermultiplets and their
flavor symmetries, and summing their anomaly polynomials, one obtains the
one-loop term $I_8^\text{1-loop}$ in equation \eqref{eqn:1-loop+GS}.

The resulting one-loop term will generically contain gauge anomalies. These can
then be canceled by a Green--Schwarz--West--Sagnotti mechanism -- or GS for
short -- mediated by tensor fields \cite{Green:1984bx, Sagnotti:1992qw}. The GS
term is fixed by the curve intersection and has the form 
\begin{equation}
    I_8^\text{GS} = -\frac{1}{2}(\eta^{-1})_{ij}I_4^iI_4^j\,.
\end{equation}
The four-form $I_4^i$ is related to the worldsheet anomaly of the tensionless
strings \cite{Shimizu:2016lbw}, and can be used to impose strong constraints on
the possible consistent SCFTs or little string theories
\cite{DelZotto:2018tcj, Kim:2019vuc, Baume:2024oqn}. While $I_4^i$ can be obtained
through anomaly inflow \cite{Ohmori:2014kda, Lawrie:2016axq}, for our purpose we
need only know that for SCFTs, it is fixed uniquely by demanding cancellation of
gauge anomalies in equation \eqref{eqn:1-loop+GS} to obtain a consistent theory.

For the cases we will consider here, the anomaly polynomial has a much finer
structure than the one suggested \emph{a priori} by the generic expressions
above. We will not need to understand the details of the algorithm used to find
$I_8$ for a generic quiver as we will instead make use of known closed-form
expressions, and we refer to, e.g., references \cite{Ohmori:2014kda,
Heckman:2018jxk, Baume:2021qho, Baume:2023onr} for details.

\paragraph{Conformal Matter:} Before turning to orbi-instantons, it is
instructive to consider rank $N$ conformal matter,
denoted $\mathcal{A}_{N-1}^{\mathfrak{su}(K)}$, as a simple example. This theory
is only made out of $N-1$ $(-2)$-curves with $\mathfrak{su}(K)$ algebras, and
bifundamental hypermultiplets at each intersection. We have already
encountered its tensor branch description in equation
\eqref{eqn:CM-quiver}.

Going through the algorithm \cite{Intriligator:2014eaa, Ohmori:2014kda}, one
finds that the anomaly polynomial of conformal matter has the following closed
form \cite{Ohmori:2014kda}: 
\begin{equation}\label{eqn:I8-CM}
    \begin{aligned}
        I_8(\mathcal{A}_{N-1}^{\mathfrak{su}(K)}&) =
        \, \frac{K^2 N (N^2-1)}{24} c_2(\mathsf{R})^2
            -\frac{NK}{2} c_2(\mathsf{R})
            \big(c_2(\mathsf{F}_l) + c_2(\mathsf{F}_{r})\big)
            - \frac{\big(c_2(\mathsf{F}_{l}) - c_2(\mathsf{F}_{r})\big)^2}{2N}\\
        & + (N-1)\,I_8^\text{tens.} + N\, K^2\, I^\text{hyp.}_\text{singl.}
            + N\,(K^2-1)\,I^\text{vec.}_\text{singl.}
            - \frac{1}{2}I_8^\text{vec.}(\mathsf{F}_l)
            -\frac{1}{2}I_8^\text{vec.}(\mathsf{F}_{r})\,.
    \end{aligned}
\end{equation}
We have denoted the background field strengths of the $\mathfrak{su}(K)$ flavor
symmetries on the left and right ends of the linear chain by
$\mathsf{F}_{l}, \mathsf{F}_{r}$, respectively. The first line of equation
\eqref{eqn:I8-CM} comes, up to terms absorbed in the last two terms of the second line, from the gauge-invariant part of the GS term, written in
terms of second Chern classes of the flavor backgrounds,
$c_2(\mathsf{F}) = \frac{1}{4}\Tr\mathsf{F}^2$. The second line comes from
the one-loop supermultiplet contributions: their gauge data has been canceled by
the GS term, and they effectively behave as if they were in the singlet
representation, which we denote by, e.g., $I^\text{vec.}_\text{singl.}$ -- their
expression is the same as in equation \eqref{eqn:I8-multiplet}, but without the
flavor Chern character. In addition, the GS term also cancels part of the
hypermultiplet contributions transforming in the fundamental of the flavor
symmetry, with the resulting expression recombining into that of a vector
multiplet.

The GS term depends on the shape of the quiver, and can be explained in
group-theoretic terms: we have seen that for conformal matter, the curves are
arranged like the Dynkin diagram of $A_{N-1}$, and the intersection pairing is
(minus) the Cartan matrix of that algebra: $\eta^{ij} = -C_{ij}$. The
gauge-invariant part of the GS term can then be rewritten as
\begin{equation}\label{GS-confmat}
    I_8^\text{GS} \supset \frac{1}{2} (J,J)_{A_{N-1}}\,,\qquad
    J = Kc_2(\mathsf{R})\varrho_{A_{N-1}} - c_2(\mathsf{F}_l)\omega_1
        - c_2(\mathsf{F}_r)\omega_{N-1}\,,
\end{equation}
where we have used the bilinear product $(\cdot, \cdot)_{\mathfrak{g}}$ of any
simple algebra $\mathfrak{g}$, and $\varrho_{\mathfrak{g}}$ its Weyl vector,
see Appendix \ref{appendix:grouptheory}. This form recasts all the $N$
dependence of equation \eqref{eqn:I8-CM} in terms of standard group-theoretic
quantities. The one-loop term depends on the rank of $A_{N-1}$, while the first
line depends on scalar products of weights.\footnote{To avoid confusion, from
now on, we reserve the pairing on the weight lattice
$\langle\cdot,\cdot\rangle$ and the fraktur font for the
$\mathfrak{e}_8$ or $\mathfrak{su}(K)$ flavor symmetries, while
quantities related to the curve intersection, such as the GS term, use
the bilinear form $(\cdot,\cdot)$ and Kac's notation for algebras
\cite{Kac:1990gs}, e.g., $A_{N-1}$ and $B_N$.} For instance, the $c_2(\mathsf{R})^2$ term
is obtained through the Freudenthal--de Vries strange formula for any simple
algebra $\mathfrak{g}$,
\begin{equation}\label{eqn:strange-formula}
    (\varrho_{\mathfrak{g}},\varrho_{\mathfrak{g}})_{\mathfrak{g}}
        = \frac{h^\vee\dim(\mathfrak{g})}{12}\,.
\end{equation}
The other terms follow from similar identities. The anomaly polynomial of
conformal matter therefore ultimately depends solely on simple group theory of
its $\mathfrak{su}(K)$ flavor symmetries and its shape $A_{N-1}$. The fact that
the anomaly polynomial only depends on the shape of the curve configuration and
the flavor symmetry extends to more involved SCFTs labeled by a pair
of ADE algebras encoding their shapes and flavor symmetries
\cite{Ohmori:2014kda, Baume:2023onr, Baume:2024oqn, Ahmed:2025fmq}.

Proposal \ref{conj:ngdec} being similar to the prescription for nilpotent Higgs
branch flows \cite{Baume:2023onr}, we now review how to obtain the anomaly
polynomial of such theories. The procedure for orbi-instantons Higgsed by
discrete homomorphisms will be very similar.

The $\mathfrak{su}(K)$ symmetry on each side of the conformal matter curve
configuration, see equation \eqref{eqn:CM-quiver}, can be broken by giving a
nilpotent vacuum expectation value to the moment map \cite{Heckman:2016ssk,
Mekareeya:2016yal}, and the resulting SCFT is denoted
$\mathcal{A}_{N-1}^{\mathfrak{su}(K)}(O_L, O_R)$. For simplicity, we will only
consider a breaking on the ``left'' side of the quiver. For the partition
$O_L=[K-2,1^2]$, the SCFT reached at the end of the RG flow is again a linear
chain but with a ramp of $\mathfrak{su}(k_i)$ algebras reaching a plateau at
$\mathfrak{su}(K)$. Following the discussion of nilpotent Higgsing in Section \ref{sec:Ftheory}, its tensor branch configuration is
\begin{equation}\label{eqn:broken-CM-quiver}
    \text{TB}\big(\mathcal{A}_{N-1}^{\mathfrak{su}(K)}([K-2,1^2], [1^K])\big) =
    [\mathfrak{su}(2)]\,
    \overset{\mathfrak{su}_3}{2}
    \overset{\mathfrak{su}_4}{2}\cdots
    \overset{\mathfrak{su}_{K-1}}{2}
    \overunderset{\mathfrak{su}_K}{[1]}{2}
    \underbrace{\overset{\mathfrak{su}_K}{2}\cdots\overset{\mathfrak{su}_K}{2}}_{N-K+1}\;[\mathfrak{su}(K)] \,.
\end{equation}
Instead of following the algorithm from the curve configuration, the anomaly
polynomial can be obtained by removing the modes decoupling along the RG flow.
To do so, we only need to know the representation in which these modes
transform, and to express the UV data in terms of the IR symmetries. For the
nilpotent orbit defined by the partition $[K-2, 1^2]$ we have the decomposition
\begin{equation}
    \begin{aligned}
        \mathfrak{su}(K)\quad&\to\quad \mathfrak{su}(2)_X
            \oplus \mathfrak{su}(2)\,,\\
        \bm{adj} \quad&\to\quad
        \bigoplus_{s=1}^{K-3}(\bm{2s+1},\bm{1})
        \oplus2\,(\bm{K-2},\bm{2}) \oplus
        (\bm{1},\bm{1})\oplus(\bm{1},\bm{3})\,.
    \end{aligned}
\end{equation}
The flavor symmetry $\mathfrak{f}_O = \mathfrak{su}(2)$ in the infrared is read
directly from the partition, see equation \eqref{eqn:fO}, and the
decomposition of the adjoint can be obtained following that of the fundamental
representation via equation \eqref{eqn:partition}.

The anomaly polynomial of conformal matter in equation \eqref{eqn:I8-CM} is
particularly amenable to finding the expression in the IR. We start by rewriting
the anomaly polynomial of conformal matter in terms of the decomposition
above. From
the properties of the Chern characters, see Appendix \ref{app:anomaly-polynomial}, we have
\begin{equation}\label{eqn:nilp-chern-replacements}
    \begin{aligned}
        \text{ch}_{\bm{adj}}(\mathsf{F}_l) &=
        \sum_{s=1}^{K-3}\text{ch}_{\bm{2s+1}}(\mathsf{F}_X)
        + 2\,\text{ch}_{\bm{K-2}}(\mathsf{F}_X)\,
            \text{ch}_{\bm{2}}(\mathsf{F}_{\mathfrak{su}_2})
        + 1 + \text{ch}_{\bm{adj}}(\mathsf{F}_{\mathfrak{su}_2})\,,\\
        c_2(\mathsf{F}_l) &=
        \left(\begin{smallmatrix}K-1\\3\end{smallmatrix}\right)\,
        c_2(\mathsf{F}_X) + c_2(\mathsf{F}_{\mathfrak{su}_2})\,.
    \end{aligned}
\end{equation}
As discussed at the beginning of Section \ref{sec:decoupled}, the nilpotent
vacuum expectation value breaks the $\mathfrak{su}(2)_R$ symmetry, and the
Cartan generator of the infrared R-symmetry is given by $R_\text{IR} =
R_\text{UV} - h_O$, with $h_O$ the Cartan generator of
$\mathfrak{su}(2)_X$ defining the nilpotent orbit. As the fundamental coweights
form a basis of the Cartan subalgebra, $h_O$ can be understood as a dominant
coweight $h_O=\sum_i h_i\omega_i^\vee$ with $h_i\in \{0,1,2\}$. The coefficients
$h_i$ form a so-called weighted Dynkin diagram and uniquely label any nilpotent
orbit; for those of classical type, $h_O$ is easily obtained from the partition,
and can be read off from tables in exceptional cases \cite{Collingwood_1993}.

Up to conjugation, the background field of the $\mathfrak{su}(2)$ R-symmetry is
$\mathsf{R} = u\,R/2$, with $R$ its Cartan generator and the coefficient $u$
parametrizing the background, the so-called Chern root, so that
$c_2(\mathsf{R})= \frac{1}{4}u^2$. Since only a precise combination
of $\mathfrak{su}(2)_R^\text{UV}\oplus\mathfrak{su}(2)_X$ survives, their
respective coefficients $u$ are constrained and must be related to that of the
IR background, and we must make the replacements:
\begin{equation}\label{eqn:nilp-c2-replacement}
    c_2(\mathsf{R}_\text{UV}) = c_2(\mathsf{F}_X) = c_2(\mathsf{R}_\text{IR})\,.
\end{equation}
For a nilpotent orbit $O$, the anomaly polynomial of
$\mathcal{A}_{N-1}^{\mathfrak{su}(K)}(O, [1^K])$ is then obtained from that of
the UV theory $\mathcal{A}_{N-1}^{\mathfrak{su}(K)}$, upon making the
replacements in equations \eqref{eqn:nilp-chern-replacements} and
\eqref{eqn:nilp-c2-replacement}, and removing the contributions of the
decoupled modes:
\begin{equation}\label{eqn:I8-breaking-OH}
    I_8\big(\mathcal{A}_{N-1}^{\mathfrak{su}(K)}(O, [1^K])\big)
        = I_8\big(\mathcal{A}_{N-1}^{\mathfrak{su}(K)}\big)
        \Big|_{\mathfrak{su}(2)_R^\text{IR}\oplus\mathfrak{f}_O}
        - I_8^{\text{dec.}}\,.
\end{equation}
The decoupled modes encoded in $I_8^\text{dec.}$ are obtained from the
branching of the adjoint representation, with the dimension of the
$\mathfrak{su}(2)_X$ representations lowered by one, see equation
\eqref{eqn:nilpNG}. For $O = [K-2,1^2]$, this corresponds to
\begin{equation}
    I_8^\text{dec.} = \frac{1}{2}\widehat{A}(\mathsf{T})\bigg(
        \sum_{s=1}^{K-3}\text{ch}_{\bm{2s}}(\mathsf{R}_\text{IR})
        + 2\,\text{ch}_{\bm{K-3}}(\mathsf{R}_\text{IR})
        \text{ch}_{\bm{2}}(\mathsf{F}_{\mathfrak{su}_2})
    \bigg)\bigg|_8\,.
\end{equation}

While the algorithm applied to the curve configuration leads to the same
result, equation \eqref{eqn:I8-breaking-OH} is in practice far more efficient,
as it only requires the adjoint decomposition induced by the nilpotent orbit.
Furthermore, even though we have used the special case of $\mathfrak{su}(K)$
conformal matter with $O=[K-2,1^2]$, this result holds for any nilpotently
Higgsed 6d $(1,0)$ SCFT \cite{Baume:2023onr}.\footnote{\label{ftn:nilp-index}For an arbitrary
nilpotent orbit inducing the decomposition $\mathfrak{g}\to
\mathfrak{su}(2)_X\oplus (\oplus_a\mathfrak{f}_a)$, the second Chern
class decomposes as $c_2(\mathsf{F}_{\mathfrak{g}}) = I_X
c_2(\mathsf{F}_X) + \sum_a I_ac_2(\mathsf{F}_{\mathfrak{f}_a})$, with
$I_X=\langle h_O, h_O^\vee\rangle/2$ and $I_a$ the embedding indices of the subalgebras, where $h_O^\vee=\sum_i h_i\,\omega_i$ is the weight with the same coefficients as $h_O$. If the subalgebra
is regular and $\mathfrak{g}$ is simply-laced, $I_a=1$. While this is the case for the example $O=[K-2,1^2]$, it
is not for most nilpotent orbits.} We stress that we have assumed throughout
the long-quiver regime, that is, $N>K$. For short quivers with $N\leq K$, the
question is more subtle as it may lead to symmetry enhancements, or the
would-be SCFT associated with a particular nilpotent orbit may not exist
\cite{Heckman:2018pqx, Baume:2023onr}.

\paragraph{Orbi-Instantons:} The anomaly polynomial of A-type orbi-instantons
can be computed similarly using the algorithm from the tensor branch
description. However, the resulting expression is quite involved, and we will
reproduce it here by gauging two SCFTs together in order to highlight some of
its properties.

Let us first consider a special case: the rank $N$ E-string. Its curve
configuration is \cite{Heckman:2013pva}:
\begin{equation}
    [\mathfrak{e}_8]\,\underbrace{1\,2\,2\,\cdots\,2}_N\, [\mathfrak{su}(2)] \,.
\end{equation}
This is the theory of $N$ M5-branes probing an M9-brane with no additional
orbifold. As an orbi-instanton, it can then be understood as the theory
$\mathcal{O}_{N-1,1}$, with the $\mathfrak{u}(1)$ symmetry enhancing to
$\mathfrak{su}(2)$. The case $N=1$ is also special, as a lone $(-1)$-curve only
has an $\mathfrak{e}_8$ symmetry.

It is convenient to interpret the curve configuration of the E-string
Lie-algebraically. A $(-1)$-curve attached to a linear chain of $N-1$
$(-2)$-curves has the same topology as a $B_N$ Dynkin diagram, and (minus) the
curve intersection matrix $\eta$ gives its \emph{symmetrized} Cartan matrix.
Indeed, its diagonal corresponds to the squared lengths of the simple roots: the
$(-1)$-curve is the short root of $B_N$ with $(\alpha_1,\alpha_1)_{B_N}=1$,
while the others are long and of squared length $(\alpha_i,\alpha_i)=2$,
$\forall\,i\neq1$. This allows us to write the GS term as a pairing on $B_N$:
\begin{equation}
    \begin{gathered}
        I_8^{\text{E-str},\,N} = \frac{N}{2}\widehat{A}(\mathsf{T})
            \text{ch}_{\bm{2}}(\mathsf{F}_{\mathfrak{su}_2})\bigg|_8
            + N\,I_8^\text{tens.} + \frac{1}{2} (J, J)_{B_N}\,,\\
        J = \big(c_2(\mathsf{R}) - c_2(\mathsf{F}_{\mathfrak{su}_2})\big)
            \,\varrho_{B_N}
            + \Big(c_2(\mathsf{R}) + c_2(\mathsf{F}_{\mathfrak{su}_2})
            - 2 c_2(\mathsf{F}_{\mathfrak{e}_8})
            - \frac{1}{2}p_1(\mathsf{T})\Big) \,\omega_1\,,
    \end{gathered}
\end{equation}
where $\varrho_{B_N}$ is the Weyl vector of $B_N$ and $\omega_1$ is the weight
corresponding to the $(-1)$-curve, which defines the spinor representation of
$\mathfrak{so}(2N+1)$. Using the expression for the pairing of $B_N$, e.g.\
equation \eqref{eqn:strange-formula}, one recovers the standard expression
\cite{Ohmori:2014pca}.\footnote{This expression includes the contribution of the free hypermultiplet associated with the center-of-mass motion of the M5-branes along the M9-brane.}

Having a closed-form expression for the simple case $\mathcal{O}_{N-1,1}$, we
move on to the generic orbi-instanton $\mathcal{O}_{N,K}$. In Section
\ref{sec:OIreview}, we have seen that its curve configuration consists of two
curves with trivial fibers, followed by a long ramp of $(-2)$-curves with
fibers associated with $\mathfrak{su}(m)$ algebras. The ramp itself is
precisely the tensor branch description of A-type conformal matter where a
nilpotent Higgsing is performed with $O=[K-2,1^2]$, see equation
\eqref{eqn:broken-CM-quiver}. The two undecorated curves, on the other hand, can
be thought of as a rank two E-string. The orbi-instanton can then be obtained
through a process called fusion \cite{Heckman:2018pqx}, where one gauges the
common $\mathfrak{su}(2)$ flavor, while introducing an additional $(-2)$-curve
to mediate the GS term canceling gauge anomalies. Schematically, we have:
\begin{equation}
    \text{TB}\big(\mathcal{O}_{N,K}\big) =
    [\mathfrak{e}_8]\,1\,2\,[\mathfrak{su}(2)]
    \quad\oplus\quad
    [\mathfrak{su}(2)]\,
    \overset{\mathfrak{su}_3}{2}
    \overset{\mathfrak{su}_4}{2}\cdots
    \overset{\mathfrak{su}_{K-1}}{2}
    \overunderset{\mathfrak{su}_K}{[1]}{2}
    \underbrace{\overset{\mathfrak{su}_K}{2}\cdots\overset{\mathfrak{su}_K}{2}}_{N-1}\;[\mathfrak{su}(K)] \,,
\end{equation}
where $\oplus$ denotes the fusion operation. The anomaly polynomial of
$\mathcal{O}_{N,K}$ is then the sum of those of the two theories, with an
additional tensor and vector multiplet to mediate the GS mechanism:
\begin{equation}
    I_8(\mathcal{O}_{N,K}) = I_8^{\text{E-str},\,2}
        + I_8\big(\mathcal{A}_{N+K-3}^{\mathfrak{su}(K)}([K-2,1^2], [1^K])\big)
        + \big[I_8^\text{tens.} + I_8^\text{vec.}(\mathsf{F}_{\mathfrak{su}_2})
        + I_8^\text{GS}\big]\,.
\end{equation}
The terms in square brackets are those that are introduced by fusion, with the form of
the GS term determined uniquely by demanding that the resulting expression does
not depend on the now-dynamical field strength $\mathsf{F}_{\mathfrak{su}_2}$.
One then finds an expression involving a closed form similar to those of
conformal matter and E-string SCFTs:
\begin{equation}\label{eqn:I8-OI}
    \begin{aligned}
        I_8(\mathcal{O}_{N,K}) =\;& \frac{1}{2}(J,J)_{B_{N+K}}
            - \frac{1}{2}\,c_2(\mathsf{F}_{\mathfrak{su}_K})
            \big(c_2(\mathsf{F}_{\mathfrak{su}_K})
            + K\,c_2(\mathsf{R})\big)\\
        & - \frac{K(K^2-1)}{6}\,c_2(\mathsf{R})
            \Big(c_2(\mathsf{F}_{\mathfrak{e}_8})
            + \frac{1}{4}p_1(\mathsf{T})\Big)
            - \frac{K(K^2-1)(K^2-9)}{60}\,c_2(\mathsf{R})^2\\
        & + (N+K)\,I_8^\text{tens.} + n_H\,I^\text{hyp.}_\text{singl.}
            + n_V'\,I^\text{vec.}_\text{singl.}
            - \frac{1}{2}I_8^\text{vec.}(\mathsf{F}_{\mathfrak{su}_K})\,.
    \end{aligned}
\end{equation}
The numerology of the $K$-dependence of each term can again be related to
Lie-algebraic quantities of $\mathfrak{su}(K)$, and the pairing is now that of
$B_{N+K}$, whose rank is the number of curves. The change from $A_{N-1}$ with
conformal matter to $B_{N+K}$ for orbi-instantons can be understood in the
M-theory picture: the introduction of the M9-brane makes one of the M5-branes
fractionate into $K+1$ components \cite{DelZotto:2014hpa, Mekareeya:2017sqh}. In addition, the four-form participating in the GS term is then given by
\begin{equation}
    J = K\,c_2(\mathsf{R})\,\varrho_{B_{N+K}}
        - \Big(2c_2(\mathsf{F}_{\mathfrak{e}_8}) + \frac{1}{2}p_1(\mathsf{T})
        + (K^2-2)\,c_2(\mathsf{R})\Big)\omega_1
        - c_2(\mathsf{F}_{\mathfrak{su}_K})\,\omega_{N+K}\,.
\end{equation}
Here, $\varrho_{B_{N+K}}$ is the Weyl vector of $B_{N+K}$, and $\omega_1$ and
$\omega_{N+K}$ are its fundamental weights associated with the $(-1)$-curve and
with the curve adjacent to the $\mathfrak{su}(K)$ flavor, respectively. We have
also introduced the coefficients
\begin{equation}
    n_H = \Big(N + \frac{K}{3}\Big)K^2 + \frac{2K}{3}\,,\qquad
    n_V' = \Big(N + \frac{K}{3}\Big)(K^2-1) - \frac{K-1}{2}\,,
\end{equation}
where $n_H$ is the number of hypermultiplets on the tensor branch, including
the two of the rank two E-string. The quantity $n_V'$ exceeds the number of
vector multiplets on the tensor branch by $\frac{K^2-1}{2}$ due to the term
$-\frac{1}{2}I_8^\text{vec.}(\mathsf{F}_{\mathfrak{su}_K})$.

\subsection{Discrete Homomorphism Higgsing}

As for the SCFT $\mathcal{O}_{N,K}$, it is possible to find a closed form for
the anomaly polynomial of the SCFT obtained by turning on a non-trivial
discrete homomorphism $\rho:\mathbb{Z}_K\to E_8$. An algorithm was devised in
reference \cite{Mekareeya:2017jgc} to obtain the curve configuration directly
from the dominant coweight $\lambda^\vee_\rho$ defining the homomorphism. This
map was used to guess the IR anomaly polynomial for Higgs branch flows
triggered by discrete homomorphisms of $E_8$, and has been recently verified
from a precise anomaly inflow computation \cite{Zhang:2026eir}. In the notation
defined above it is given by: 
\begin{equation}\label{eqn:I8-homed}
    \begin{aligned}
        I_8\big(\mathcal{O}_{N,K}&(\rho,[1^K])\big) =\;
            \frac{1}{2}(J^{(\rho)}, J^{(\rho)})_{B_{N+K}}
            - \frac{1}{2}\,c_2(\mathsf{F}_{\mathfrak{su}_K})
            \big(c_2(\mathsf{F}_{\mathfrak{su}_K})
            + K\,c_2(\mathsf{R})\big)\\
        & - \frac{K(K^2-1)}{6}\,c_2(\mathsf{R})
            \Big(I_\rho\,c_2(\mathsf{R})
            + \frac{1}{4}p_1(\mathsf{T})\Big)
            - \frac{K(K^2-1)(K^2-9)}{60}\,c_2(\mathsf{R})^2\\
        & + (N+K)\,I_8^\text{tens.} + n_H\,I^\text{hyp.}_\text{singl.}
            + n_V'\,I^\text{vec.}_\text{singl.}
            - \frac{1}{2}I_8^\text{vec.}(\mathsf{F}_{\mathfrak{su}_K})\\
        & - \frac{1}{2}\sum_{\alpha>0}
            \widehat{A}(\mathsf{T})\,
            \text{ch}_{\bm{q}_\alpha}(\mathsf{R})\bigg|_8
            + (\mathsf{F}_{\mathfrak{f}_\rho}\text{-dependent terms})\,.
    \end{aligned}
\end{equation}
We will ignore terms involving the flavor field strength
$\mathsf{F}_{\mathfrak{f}_\rho}$ for a moment, as they were not considered in
\cite{Mekareeya:2017jgc, Zhang:2026eir}. In the last line, the sum is over the
positive roots of $\mathfrak{e}_8$, and to make the relation with Proposal
\ref{conj:ngdec} apparent, we have defined the following quantities:
\begin{equation}\label{eqn:broken-quantities}
    \begin{gathered}
        I_\rho = \frac{1}{2}\langle\lambda^\vee_\rho, \lambda_\rho\rangle\,,
        \qquad
        q_\alpha = \langle\lambda^\vee_\rho, \alpha\rangle\,,\\
        J^{(\rho)} = K\,c_2(\mathsf{R})\,\varrho_{B_{N+K}}
        - \bigg(\frac{1}{2}p_1(\mathsf{T})
        + \big(K^2-2+2I_\rho\big)\,c_2(\mathsf{R})\bigg)\,
        \omega_1 - c_2(\mathsf{F}_{\mathfrak{su}_K})\,\omega_{N+K}\,.
    \end{gathered}
\end{equation}
Here, $\lambda_\rho = \sum_i\lambda_i\,\omega_i$ is the weight with the same
coefficients as the coweight $\lambda^\vee_\rho$.
These three quantities are reminiscent of what we have found in the case of
nilpotent Higgsing. $I_\rho$ is the equivalent of the $\mathfrak{su}(2)_X$
embedding index $I_X$, see footnote \ref{ftn:nilp-index}, and can loosely be
understood as the ``embedding index'' of $\mathbb{Z}_K$ into the group $E_8$,
while $J^{(\rho)}$ is the orbi-instanton analogue of the four-form $J$ of equation
\eqref{GS-confmat} after the branching induced by a nilpotent orbit.
Furthermore, we stress that while the curve configuration of the IR theory does
not necessarily have $N+K$ curves, in the expression above both $N$ and $K$
refer to the data of the UV theory $\mathcal{O}_{N,K}$.

The resemblance between the anomaly polynomials of the UV and IR theories is
therefore not a coincidence, and can easily be reproduced with our proposal
through a simple subtraction technique, similar to what we reviewed for
nilpotent Higgsings in equation \eqref{eqn:I8-breaking-OH}. To see this, we
consider the $\mathbb{Z}$-grading induced by the coweight $\lambda^\vee_\rho$
defined in equation \eqref{eqn:intrograding}. The quantity $q_\alpha$ in
equation \eqref{eqn:broken-quantities} is precisely the grade of the root
$\alpha$ of $\mathfrak{e}_8$. The sum in the last line of equation \eqref{eqn:I8-homed} is
therefore precisely the contribution of the decoupled modes.

As a cross check, the coefficient $\delta$ of the anomaly polynomial given in
equation \eqref{eqn:I8-def} -- multiplying the second Pontryagin class
$p_2(\mathsf{T})$ -- is well known to be related to the dimension of the Higgs
branch of a 6d SCFT \cite{Ohmori:2015pua, Ohmori:2015pia}. In our case, we have
\begin{equation}
    \dim \text{HB}\big(\mathcal{O}_{N,K}(\rho,[1^K])\big) = -60 \,\delta
        = 30 (N+K) + \frac{(K-1)(K+2)}{2}
        - \langle\lambda^\vee_\rho, \varrho \rangle\,,
\end{equation}
where we have used that the Weyl vector $\varrho$ of $\mathfrak{e}_8$ is the
half-sum of the positive roots, see Appendix \ref{appendix:grouptheory}. The
pairing is the change in the Higgs branch dimension, which matches the
discussion at the beginning of Section \ref{sec:checks}. To be explicit, the sum in the last
line of equation \eqref{eqn:I8-homed} is $-I_8^\text{dec.}$, with
\begin{equation}\label{I8-decoupling-homs}
    I_8^\text{dec.} = \frac{1}{2}\sum_{q_i>0}
        \widehat{A}(\mathsf{T})\text{ch}_{\bm{q}_i}(\mathsf{R})
        \text{ch}_{\bm{R}_i}(\mathsf{F}_{\mathfrak{f}_\rho})\bigg|_8 =
        \frac{1}{2}\sum_{\alpha>0}
            \widehat{A}(\mathsf{T})\,
            \text{ch}_{\bm{q}_\alpha}(\mathsf{R})\bigg|_8
            + (\mathsf{F}_{\mathfrak{f}_\rho}\text{-dep. terms})\,,
\end{equation}
where $(q_i, \bm{R}_i)$ are the grades and representations appearing in the
$\mathbb{Z}$-grading induced by $\lambda^\vee_\rho$, see Proposal
\ref{conj:ngdec}.

To match the remainder of equation \eqref{eqn:I8-homed} with our proposal, we
must find how the IR R-symmetry is obtained. By inspection, it is easy to
convince oneself that the terms $I_\rho\,c_2(\mathsf{R})$ in equation
\eqref{eqn:I8-homed} follow from the decomposition of the second Chern class
$c_2(\mathsf{F}_{\mathfrak{e}_8})$ into the IR data.
We recall that given an irreducible representation $\bm{R}$ of a
simple algebra $\mathfrak{g}$, the Chern character is invariant under
conjugation, and can therefore be written in terms of the components of the
background field strength along the Cartan subalgebra:
\begin{equation}
    \text{ch}_{\bm{R}}(\mathsf{F}) = \text{tr}_{\bm{R}} e^{i \mathsf{F}}
        = \sum_{\nu\in\text{Wt}(\bm{R})}
        e^{i \langle \mathsf{F}, \,\nu\rangle}\,,
    \qquad
    \mathsf{F} = \sum_{i=1}^{\rk(\mathfrak{g})} \mathsf{F}_i \, \omega_i^\vee\,,
\end{equation}
where $\text{Wt}(\bm{R})$ is the weight system of the representation, and the
coweights $\omega_i^\vee$ form a basis of the Cartan subalgebra of
$\mathfrak{g}$. The coefficients $\mathsf{F}_i$ define a particular
configuration for the flavor background. For the second Chern class this means
that
\begin{equation}\label{eqn:c2-roots}
    c_2(\mathsf{F}) = \frac{1}{4}\Tr \mathsf{F}^2
        = -\frac{1}{2h^\vee}\text{ch}_{\bm{adj}}(\mathsf{F})\Big|_4
        = \frac{1}{2 h^\vee}\sum_{\alpha>0}
        \langle \mathsf{F}, \alpha\rangle^2\,,
\end{equation}
with the sum taken over positive roots of $\mathfrak{g}$. In the present case,
the UV backgrounds are given by
\begin{equation}
    \mathsf{R}_\text{UV} = \frac{1}{2}u_\text{UV}\, R_\text{UV}\,, \qquad
    \mathsf{F}_{\mathfrak{e}_8} = u_\rho\, \lambda^\vee_\rho
        + \mathsf{F}_{\mathfrak{f}_\rho}\,.
\end{equation}
$R_{\text{UV}}$ is the Cartan generator of $\mathfrak{su}(2)_R^\text{UV}$ and
$u_\text{UV}$ the component of its background, $u_\rho$ the component of the
background associated with the Cartan element $\lambda_\rho^\vee$ of
$\mathfrak{e}_8$ defining the homomorphism, and
$\mathsf{F}_{\mathfrak{f}_\rho}$ is the background of the centralizer of
$\lambda^\vee_\rho$. We recall that we do not consider Abelian factors. Now,
via Proposal \ref{conj:ngdec}, we know the combination that survives along the
RG flow. This forces the components of the $\mathfrak{su}(2)_R$ and
$\mathfrak{u}(1)_\rho$ backgrounds, with $\mathfrak{u}(1)_\rho$ generated by
$\lambda^\vee_\rho$, to be related:
\begin{equation}
    R_\rho = R_\text{UV} - \lambda^\vee_\rho
    \quad\Rightarrow\quad
    u_\text{UV} = u_\text{IR} = -2 u_\rho\,.
\end{equation}
Here, $u_\text{IR}$ is the component of the $\mathfrak{u}(1)$ background
surviving the flow and giving rise to the Cartan generator of the R-symmetry
background of the IR SCFT. At the level of the second Chern classes, using
equation \eqref{eqn:c2-roots}, the UV data can be recast into that of the IR
theory:
\begin{equation}\label{eqn:replacement-I8-homs}
    \begin{aligned}
        c_2(\mathsf{R}_\text{UV}) &= \frac{1}{4}u_\text{UV}^2
            = \frac{1}{4}u_\text{IR}^2 = c_2(\mathsf{R}_\text{IR})\,,\\
        c_2(\mathsf{F}_{\mathfrak{e}_8}) &= \frac{1}{2h^\vee}\sum_{\alpha>0}
            \big(\langle \lambda^\vee_\rho, \alpha\rangle\, u_\rho\big)^2
            + c_2(\mathsf{F}_{\mathfrak{f}_\rho})
            = I_\rho\, c_2(\mathsf{R}_\text{IR})
            + c_2(\mathsf{F}_{\mathfrak{f}_\rho})\,,
    \end{aligned}
\end{equation}
where for any simple algebra, the Killing form can be used to recast the sum
over positive roots as $\sum_{\alpha>0}\langle\lambda^\vee_\rho,\alpha\rangle^2
= h^\vee \langle\lambda^\vee_\rho,\lambda_\rho\rangle$. By inspection, we see
that equation \eqref{eqn:replacement-I8-homs} is precisely the replacement that
leads to the $I_\rho\, c_2(\mathsf{R})$ terms in the IR polynomial given in
equation \eqref{eqn:I8-homed}.

Taking into account the decoupled modes, this shows that given a discrete
homomorphism, the anomaly polynomial of the associated IR SCFT can be obtained
in terms of the UV theory as:
\begin{equation}\label{eqn:IRanpol_sub}
    I_8\big(\mathcal{O}_{N,K}(\rho,[1^K])\big)
        = I_8\big(\mathcal{O}_{N,K}\big)
        \Big|_{\mathfrak{su}(2)_R^\text{IR}\oplus\mathfrak{f}_\rho}
        - I_8^\text{dec.}\,,
\end{equation}
with the replacement in the UV anomaly polynomial given by equation
\eqref{eqn:replacement-I8-homs}, and the decoupled modes in equation
\eqref{I8-decoupling-homs}.

The derivation of the replacement rule in equation \eqref{eqn:IRanpol_sub}
follows the same logic as in the nilpotent orbit case found in reference
\cite{Baume:2023onr} and reviewed above. In that case, one simply replaces the
coweight $\lambda^\vee_\rho$ by the so-called weighted Dynkin diagram, a
coweight defining the Cartan generator $h_O$. For the theory
$\mathcal{O}_{N,K}(\rho, O)$ that is reached through both a discrete
homomorphism for the $\mathfrak{e}_8$ flavor and a nilpotent Higgsing of
$\mathfrak{su}(K)$, one successively applies equations
\eqref{eqn:I8-breaking-OH} and \eqref{eqn:IRanpol_sub}. This can be understood
as the two-step breaking
$\mathcal{O}_{N,K}\to\mathcal{O}_{N,K}(\varnothing, O)\to\mathcal{O}_{N,K}(\rho, O)$.
Note that the quiver must be long enough so that the two breakings do not
involve common curves, which roughly imposes $N\gtrsim K$. If not, the
interaction between the two Higgsings will lead to additional subtleties. We
leave a complete study of these for future work.

While our argument shows that our proposal reproduces exactly the IR anomaly
polynomial found in references \cite{Mekareeya:2017jgc, Zhang:2026eir}, we have
also verified equation \eqref{eqn:IRanpol_sub} directly against the tensor
branch, including terms involving the flavor background omitted in the original
result. For each of the $17341$ coweights $\lambda_\rho^\vee$ defining a homomorphism with $\lambda_1 \neq 0$ and $K
\leq 30$, for every $K$ for which they exist, and for $N = 1, 2$, we have
determined the anomaly polynomials of $\mcO_{N,K}$ and of $\mcO_{N,K}(\rho)$
from their tensor branch descriptions \cite{Mekareeya:2017jgc,Frey:2018vpw},
via the method of \cite{Ohmori:2014kda,Intriligator:2014eaa}. In each of these
$180408$ cases, restricting the former to $\ff_\rho$ and to $R_\rho$, and
subtracting the contribution of the decoupled modes of Proposal
\ref{conj:ngdec}, reproduces the latter exactly, for all terms involving the
R-symmetry, the gravitational background, and the non-Abelian flavor
symmetries, including the mixed terms between $\ff_\rho$ and $\fsu(K)$. We give
explicit examples in Section \ref{sec:I8examples}. This is a sharp test of both
parts of the proposal: replacing $R_\rho$ by $R -
2\lambda_\rho^\vee$, or
assigning the decoupled modes of grade $q$ to the $(q+1)$-dimensional
representation of $\mathfrak{su}(2)_R^\IR$, spoils the agreement.

One feature of this comparison deserves comment. The tensor branch
configurations which begin with
\begin{equation}
    \overset{\fsp_k}{1} \,\, \overset{\fsu_{2k+8}}{2} \,\, \cdots \,,
\end{equation}
where all $2k+8$ fundamental hypermultiplets of $\fsp_k$ are gauged, and where,
for $k = 0$, the $(-1)$-curve supports an E-string, each arise from two distinct
homomorphisms, related by
$(\lambda_{4'}, \lambda_{2'}, \lambda_{3'}) \leftrightarrow \big(\lambda_{3'}, \lambda_{2'} + \tfrac{1}{2}(\lambda_{4'} - \lambda_{3'}), \lambda_{4'}\big)$,
with all other Kac labels unchanged; such a partner exists if and only if
$\lambda_{4'} - \lambda_{3'}$ is even and non-zero, and
$2\lambda_{2'} \geq \lambda_{3'} - \lambda_{4'}$. For most pairs,
$\lambda_{4'} - \lambda_{3'} = \pm 2$, and the relation reduces to
$(\lambda_{4'}, \lambda_{2'}, \lambda_{3'}) \leftrightarrow (\lambda_{4'} - 2, \lambda_{2'} + 1, \lambda_{3'} + 2)$;
the first pair with $|\lambda_{4'} - \lambda_{3'}| = 4$ is that of
$\lambda_{4'} = 4$ and of $\lambda_{2'} = 2$, $\lambda_{3'} = 4$, which exist
for $K \geq 17$. There are no other coincidences among the tensor branches of
the $\mcO_{N,K}(\rho)$ with $\lambda_1 \neq 0$ and $K \leq 30$. In such a
configuration the discrete $\theta$-angle of $\fsp_k$ is physical, and the two
homomorphisms correspond to the two SCFTs with the same tensor branch
\cite{Mekareeya:2017jgc,Distler:2022yse}.
For $k = 0$, the two SCFTs are distinguished already by their non-Abelian flavor
symmetry: the $\fsu_8$ is embedded in $\fe_8$ either via $\fe_7$, with commutant
$\fsu(2)$, or via $\fsu(9)$, with commutant $\fu(1)$, and correspondingly
$\ff_\rho$ contains an additional $\fsu(2)$ factor for precisely one of the two
homomorphisms. As the anomaly polynomial is insensitive to the $\theta$-angle,
both homomorphisms in each pair with $k \geq 1$ must, and do, reproduce the same
anomalies.

We have also carried out this comparison for the homomorphisms with $\lambda_1
= 0$, with $\ff_\rho$ replaced by the semisimple part of $\mathfrak{g}_0$, as
explained in Section \ref{sec:decoupled}. There are $20955$ such homomorphisms
with $K \leq 30$, and, for each of them, and for $N = 1, 2$, restricting the
anomaly polynomial of $\mcO_{N,K}$ to $R_\rho$ and to the semisimple part of
$\mathfrak{g}_0$, and subtracting the contribution of the decoupled modes,
reproduces exactly the anomaly polynomial of $\mcO_{N,K}(\rho)$ determined from
its tensor branch description, where the background for $\ff_\rho$ is
restricted to the semisimple part of $\mathfrak{g}_0$. As before,
replacing $R_\rho$ by $R - 2\lambda_\rho^\vee$, or
assigning the decoupled modes of grade $q$ to the $(q+1)$-dimensional
representation of $\mathfrak{su}(2)_R^\IR$, spoils the agreement. The simple factor of $\ff_\rho$
which contains the affine node is tested, in this way, only through a subalgebra
whose rank is smaller by one, and which is embedded with embedding index one;
this is sufficient to test every term involving the second Chern class of this
factor, unless the affine node is an isolated node of the zero-labeled
subdiagram. In the latter case, the factor is an $\mathfrak{su}(2)$ which
intersects $\mathfrak{g}_0$ only in its Cartan subalgebra, as for
$\lambda_2 = 1$ and $K = 2$, and its anomalies are not constrained by the flow.
The correct anomaly
polynomial for the full enhanced symmetry can in some cases be found without further
computations, but requires taking into account the Abelian factors. As we will
see in the next section, equation \eqref{eqn:IRanpol_sub} does not determine the
anomalies of the enhanced symmetry, or of all the Abelian factors, because the vacuum of the UV
SCFT does not preserve them, and we
cannot use 't Hooft anomaly matching to obtain them. As obtaining Abelian
symmetries from the curve configuration is more subtle than their non-Abelian
counterparts, we have not considered them here. For completeness, in Appendix
\ref{app:I8-lambda0}, we give two examples that include them: one where the
full IR anomaly polynomial can be recovered without any additional computation,
and one where it cannot.

Finally, we note that the anomaly polynomial can also be used to extract the
$a$-coefficient related to the Weyl anomaly associated with the trace of the
stress tensor: $\langle T^\mu_\mu\rangle = a E_6 + \dots$, where $E_6$ is the
Euler density. It has been shown that this coefficient can be read off from the
anomaly polynomial, $a \propto \alpha-\beta + \gamma+3\delta/8$
\cite{Cordova:2015fha}, and satisfies the weak monotonicity theorem,
$a_\text{UV} > a_\text{IR}$, for large classes of Higgs branch RG flows
\cite{Heckman:2015axa, Mekareeya:2016yal}, and in particular for A-type
orbi-instantons, where it follows from the dominance order of coweights
\cite{Fazzi:2023ulb}. From our point of view, Proposal \ref{conj:ngdec} gives a
simple physical argument. First, an RG flow between the SCFTs defined by two
discrete homomorphisms $\rho_\text{UV}$ and $\rho_\text{IR}$ exists if their
coweights satisfy $\lambda^\vee_{\rho_\text{UV}} <
\lambda^\vee_{\rho_\text{IR}}$ under the dominance order. When $\rho_\text{UV}$ is trivial, it
follows by inspection that decomposing the UV anomaly polynomial into the IR data will always
give a negative contribution to $a$ as long as $N> K$. It remains to remove the
contribution of the decoupled modes. Since they are physical modes, this always
lowers $a$ as well, confirming the expectation that $a$ is a measure of the
degrees of freedom of a theory.

\subsection{Examples}\label{sec:I8examples}

To illustrate how Proposal \ref{conj:ngdec} and the subtraction procedure we
found in equation \eqref{eqn:IRanpol_sub} lead to the correct result, we now go
through specific examples. In particular, we will obtain the expression of the
anomaly polynomial that includes the semisimple part of the flavor symmetry
$\mathfrak{f}_\rho\subsetneq \mathfrak{g}_0$, contributions that were not taken
into account in previous analyses \cite{Mekareeya:2017jgc, Zhang:2026eir}. For
simplicity, we will only consider cases with $\lambda_1\neq0$, as there is
otherwise a symmetry enhancement in the IR theory. For completeness, we go
through examples analogous to those in this section, but with $\lambda_1=0$, in
Appendix \ref{app:I8-lambda0} to highlight the subtleties of flavor
enhancements.

\paragraph{Breaking via \texorpdfstring{$\lambda_\rho^\vee = m\, \omega_2^\vee$}{λ=mω2}:} We start with
the discrete homomorphism labeled by the coweight
$\lambda^\vee_\rho = m \omega_2^\vee$. We have already encountered this example
in Section \ref{sec:Kac}, see the discussion around equation
\eqref{eqn:Kace7}. The centralizer of the coweight is in that case
$\mathfrak{g}_0 = \mathfrak{e}_7\oplus\mathfrak{u}(1)$. This induces a
decomposition of the adjoint representation
\begin{equation}
    \begin{aligned}
        \mathfrak{e}_8\quad&\longrightarrow\quad\mathfrak{e}_7\,,\\
        \bm{248} \quad & \longrightarrow \quad \bm{1}^{(-2m)}
            \oplus \bm{56}^{(-m)}
            \oplus\big(\bm{133}^{(0)}\oplus\bm{1}^{(0)}\big) \oplus\bm{56}^{(m)}
        \oplus\bm{1}^{(2m)}\,,
    \end{aligned}
\end{equation}
where, as before, we ignore the Abelian factor, and the superscripts denote
the $\mathbb{Z}$-grading. The decomposition of the second Chern class requires
the quantity $I_\rho$, which can be directly computed from the coweight
associated with the discrete homomorphism, see equation
\eqref{eqn:broken-quantities}:
\begin{equation}
    I_\rho = \frac{m^2}{2} \langle \omega_2^\vee, \omega_2\rangle = m^2\,.
\end{equation}
For simplicity, we specialize to the case $K=4$ and $m=1$, where the tensor
branch description of the IR theory is given by:
\begin{equation}
    \text{TB}\big(\mathcal{O}_{N,4}(\rho, [1^4])\big) \quad=\quad
    [\fe_7]\,1\,
    \underset{[1]}{\overset{\fsu_2}{2}}\,
    \overset{\fsu_3}{2}\,
    \underset{[1]}{\overset{\fsu_4}{2}}\,
    \underbrace{\overset{\fsu_4}{2}\cdots
    \overset{\fsu_4}{2}}_{N-1}\,[\fsu(4)]\,.
\end{equation}
The generalization to arbitrary $K>2m$ is straightforward, but results in
unwieldy expressions that are not particularly illuminating. Starting with the
anomaly polynomial of $\mathcal{O}_{N,K}$ in equation \eqref{eqn:I8-OI}, we
first write it in terms of the IR data, which amounts to the following
replacement of the second Chern class:
\begin{equation}\label{eqn:ex-e7-c2}
    c_2(\mathsf{F}_{\fe_8}) = c_2(\mathsf{R}) + c_2(\mathsf{F}_{\fe_7})\,.
\end{equation}
We have directly used that the R-symmetry backgrounds of the UV and IR theories
are identified, $\mathsf{R}_\text{UV} = \mathsf{R}_\text{IR} = \mathsf{R}$, see equation
\eqref{eqn:replacement-I8-homs}, and we will write the IR background simply as
$\mathsf{R}$ to avoid cluttering. We then need the decoupled modes, which are
obtained from the adjoint decomposition above:
\begin{equation}\label{eqn:ex-e7-dec}
    I_8^\text{dec.} = \frac{1}{2}\bigg(\widehat{A}(\mathsf{T})\big(
        \text{ch}_{\bm{2}}(\mathsf{R})
        + \text{ch}_{\bm{56}}(\mathsf{F}_{\mathfrak{e}_7})
    \big)\bigg)\bigg|_8\,.
\end{equation}
The subtraction procedure then leads to the expression
\begin{equation}
    \begin{aligned}
        I_8(\mcO_{N,4}&(\rho)) =\;
            \frac{32N^3+192N^2+369N+272}{12}\,c_2(\mathsf{R})^2
            - \frac{12N^2+55N+64}{24}\,c_2(\mathsf{R})\,p_1(\mathsf{T})\\
        & - c_2(\mathsf{R})\Big(\frac{N^2+4N+5}{2}\,\Tr\mathsf{F}_{\fe_7}^2
            + \frac{2N+3}{2}\,\Tr\mathsf{F}_{\fsu_4}^2\Big)\\
        & + \frac{p_1(\mathsf{T})}{48}\Big(3(N+3)\,\Tr\mathsf{F}_{\fe_7}^2
            + 5\,\Tr\mathsf{F}_{\fsu_4}^2\Big)
            + \frac{3N+10}{576}\big(7\,p_1(\mathsf{T})^2
            - 4\,p_2(\mathsf{T})\big)\\
        & + \frac{1}{32}\Big((N+2)\big(\Tr\mathsf{F}_{\fe_7}^2\big)^2
            + \big(\Tr\mathsf{F}_{\fe_7}^2
            + \Tr\mathsf{F}_{\fsu_4}^2\big)^2\Big)
            + \frac{1}{6}\,\Tr\mathsf{F}_{\fsu_4}^4\,.
    \end{aligned}
\end{equation}
It is straightforward to show that this is precisely the same result as if one
uses the tensor branch description to obtain the anomaly polynomial.

\paragraph{Breaking via \texorpdfstring{$\lambda_\rho^\vee = \omega_{3'}^\vee +
\omega_{4'}^\vee$}{λ=ω3'+ω4'}:} We now consider a case where in the IR theory,
$\mathfrak{f}_\rho$ has multiple non-Abelian factors. For $K=8$, the IR flavor
symmetry is $\mathfrak{f}_\rho = \mathfrak{su}(6)\oplus \mathfrak{su}(2)$, and
the tensor branch is given by the curve configuration:
\begin{equation}
    \text{TB}\big(\mathcal{O}_{N,8}(\rho)\big) \quad=\quad [\fsu(2)]\,1\,
    \underset{[\fsu(6)]}{\overset{\fsu_7}{2}}\,
    \underset{[1]}{\overset{\fsu_8}{2}}\,
    \underbrace{\overset{\fsu_8}{2}\cdots
        \overset{\fsu_8}{2}}_{N-1}\,[\fsu(8)]\,.
\end{equation}
The decomposition of the adjoint representation is in that case more involved
than in the previous example, and we find:
\begin{equation}\label{eqn:example-2-I8}
    \begin{aligned}
        \bm{248}\,\rightarrow\;&
            (\bm{35},\bm{1})^{(0)} \oplus (\bm{1},\bm{3})^{(0)} \oplus 2\cdot(\bm{1},\bm{1})^{(0)}
            \oplus \Big[(\bm{6},\bm{2})^{(1)} \oplus (\bm{6},\bm{1})^{(1)} \oplus (\bm{15},\bm{2})^{(2)}\\
        & \oplus (\bm{20},\bm{1})^{(3)} \oplus (\overline{\bm{15}},\bm{1})^{(4)} \oplus (\overline{\bm{6}},\bm{2})^{(5)}
         \oplus (\bm{1},\bm{2})^{(6)} \oplus (\bm{1},\bm{1})^{(6)} \oplus (\bm{6},\bm{1})^{(7)} \oplus \text{c.c.}\Big]\,.
    \end{aligned}
\end{equation}
From there, it is easy to see that the replacement for the second Chern class
is once again found from
$\lambda_\rho^\vee =\omega_{3'}^\vee + \omega_{4'}^\vee$, with $I_\rho = 21$, so
that:
\begin{equation}
    c_2(\mathsf{F}_{\fe_8}) = 21\,c_2(\mathsf{R}) + c_2(\mathsf{F}_{\fsu_6})
        + c_2(\mathsf{F}_{\fsu_2})\,.
\end{equation}
Since $\langle\lambda^\vee_\rho,\varrho\rangle=159$, many more modes decouple
along the RG flow than in the previous example, as can be seen from the
decomposition of the adjoint. Through the subtraction procedure, the anomaly
polynomial is given by:
\begin{equation}
    \begin{aligned}
        I_8(\mcO_{N,8}&(\rho)) =\;
            \frac{128N^3+576N^2+801N+367}{12}\,c_2(\mathsf{R})^2
            \\ & - \frac{24N^2+103N+77}{24}\,c_2(\mathsf{R})\,p_1(\mathsf{T})\\
        & - c_2(\mathsf{R})\Big((N+1)(N+2)\,\Tr\mathsf{F}_{\fsu_6}^2
            + \frac{(2N+3)^2}{4}\,\Tr\mathsf{F}_{\fsu_2}^2
            + 2(N+1)\,\Tr\mathsf{F}_{\fsu_8}^2\Big)\\
        & + \frac{p_1(\mathsf{T})}{96}\Big((6N+13)\,\Tr\mathsf{F}_{\fsu_6}^2
            + 6(N+2)\,\Tr\mathsf{F}_{\fsu_2}^2
            + 14\,\Tr\mathsf{F}_{\fsu_8}^2\Big)\\
        & + \frac{1}{32}\Big(N\big(\Tr\mathsf{F}_{\fsu_6}^2
            + \Tr\mathsf{F}_{\fsu_2}^2\big)^2
            + \big(\Tr\mathsf{F}_{\fsu_2}^2\big)^2
            + \big(\Tr\mathsf{F}_{\fsu_6}^2 + \Tr\mathsf{F}_{\fsu_2}^2
            + \Tr\mathsf{F}_{\fsu_8}^2\big)^2\Big)\\
        & + \frac{15N+58}{2880}\big(7\,p_1(\mathsf{T})^2
            - 4\,p_2(\mathsf{T})\big)
            + \frac{7}{24}\,\Tr\mathsf{F}_{\fsu_6}^4
            + \frac{1}{3}\,\Tr\mathsf{F}_{\fsu_8}^4\,.
    \end{aligned}
\end{equation}
Once again, this is precisely the same answer as if one used the algorithm on
the tensor branch. This also illustrates that to obtain the anomaly polynomial,
including terms related to $\mathfrak{f}_\rho$, it is not necessary to have any
knowledge of the geometric construction. The knowledge of the coweight
$\lambda_\rho^\vee$, and the induced decomposition of the adjoint
representation, is sufficient.

\section{\texorpdfstring{\boldmath{$R_\rho$}}{R rho}-preserving Vacua}\label{sec:vacuum}

In Section \ref{sec:anomalies}, we have seen that the anomaly polynomial of $\mcO_{N,K}(\rho, O)$ is reproduced by subtracting the decoupled modes of Proposal \ref{conj:ngdec} from the anomaly polynomial of $\mcO_{N,K}(\varnothing, O)$, once the Cartan generator of the infrared R-symmetry is identified with the ultraviolet generator
\begin{equation}\label{eqn:Rrho}
    R_\rho \,=\, R - \lambda_\rho^\vee \,.
\end{equation}
In this section, we turn this around and ask what such an identification requires of the renormalization group flow itself. We argue that it requires the existence of a vacuum, among those that flow to $\mcO_{N,K}(\rho, O)$, which preserves $R_\rho$, and we explain how the towers of Higgs branch chiral ring generators of Conjecture \ref{conj:O1rtowers} make such vacua possible. Any $R_\rho$-preserving vacuum on the appropriate symplectic leaf suffices for anomaly matching of the terms involving the R-symmetry; the flavor anomalies, on the other hand, can only be matched for the part of $\mathfrak{f}_\rho$ that the vacuum preserves. We then propose a specific $R_\rho$-preserving vacuum for every $\rho$, which is determined intrinsically by the Kac labels, and which is singled out, within the family of $R_\rho$-preserving vacua that we consider, by preserving as much of the flavor symmetry as possible, such that the non-Abelian flavor anomalies can be matched as well, and we study its properties: the symmetry that it preserves, how many of the decoupled modes can be accounted for as Nambu--Goldstone modes of the symmetries that it breaks, and the extent to which it is unique. Throughout this section, we focus on the flows
\begin{equation}
    \mcO_{1,K} \,\,\longrightarrow\,\, \mcO_{1,K}(\rho) \,,
\end{equation}
as the Higgs branch chiral ring generators of the rank $N$ orbi-instantons follow from those of $\mcO_{1,N+K-1}$ via nilpotent Higgsing of the $\fsu(N+K)$ flavor symmetry, as discussed in Section \ref{sec:towers}. We emphasize from the outset that what follows is a proposed explanation, which is self-consistent and passes a number of non-trivial checks, rather than a derivation; we return to this point in Section \ref{sec:conc}.

\subsection{Anomaly Matching and \texorpdfstring{$R_\rho$}{R rho}-preserving Vacua}\label{sec:whyRrho}

A Higgs branch renormalization group flow is specified by a choice of vacuum, $v$, on the Higgs branch of the ultraviolet SCFT. The Higgs branch is a symplectic singularity, and as such it admits a finite stratification into symplectic leaves; the low-energy physics at $v$ depends only on the leaf to which $v$ belongs, and the Higgs branch of the infrared SCFT is the transverse slice to that leaf \cite{Bourget:2019aer}. We write $\mathcal{L}_\rho$ for the leaf of the Higgs branch of $\mcO_{1,K}$ whose transverse slice is the Higgs branch of $\mcO_{1,K}(\rho)$. The infrared SCFT, and therefore also the decoupled modes and the infrared anomalies, is the same for every $v \in \mathcal{L}_\rho$.

't Hooft anomaly matching relates the anomalies of the ultraviolet and the infrared theories for those symmetries which are preserved by the vacuum. If a symmetry $\mathfrak{l}$ of $\mcO_{1,K}$ is unbroken at $v$, then
\begin{equation}\label{eqn:tHooftv}
    I_8^\UV \big|_{\mathfrak{l}} \,=\, I_8^\IR \big|_{\mathfrak{l}} + I_8^{\text{dec}} \big|_{\mathfrak{l}} \,,
\end{equation}
where $I_8^{\text{dec}}$ is the contribution of the modes that decouple along the flow. The superconformal R-symmetry is the problematic symmetry here. The Cartan generator, $R$, of $\mathfrak{su}(2)_R$ acts on the Higgs branch, in a fixed complex structure, as the $\mathbb{C}^*$-action that makes the Higgs branch into a cone: a holomorphic function which is the highest weight component of a weight $r$ representation of $\mathfrak{su}(2)_R$ has charge $r > 0$. Therefore, $R$ is broken at every vacuum other than the origin, and the infrared R-symmetry must either be emergent, or be identified with a combination of $R$ and of the flavor symmetries which is unbroken at $v$. Only in the latter case does equation \eqref{eqn:tHooftv} determine the infrared anomalies involving $c_2(R)$ in terms of the ultraviolet ones. As the second Chern class of an $\mathfrak{su}(2)$ bundle is determined by its restriction to the Cartan torus, it is sufficient that the $\mathfrak{u}(1)$ generated by the Cartan of the infrared R-symmetry descends from an unbroken symmetry of the ultraviolet theory. This leads us to the following definition.

\begin{defn}\label{def:Rrhovac}
    An \emph{$R_\rho$-preserving vacuum} is a point $v \in \mathcal{L}_\rho$ which is fixed by the $\mathfrak{u}(1)$ generated by $R_\rho$ in equation \eqref{eqn:Rrho}.
\end{defn}

\noindent At such a vacuum, only the combination $R_\rho$ is unbroken, while $R$ and $\lambda_\rho^\vee$ are each broken separately. If $v$ is an $R_\rho$-preserving vacuum, then, for any $g \in E_8$, $g \cdot v$ preserves $g R_\rho g^{-1}$; the existence of an $R_\rho$-preserving vacuum is thus a statement about the conjugacy class of $\lambda_\rho^\vee$, that is, about $\rho$, as it should be. Furthermore, since all points of $\mathcal{L}_\rho$ lead to the same infrared theory, a single $R_\rho$-preserving vacuum is sufficient. With this definition, the match of the terms involving $c_2(R)$ found in Section \ref{sec:anomalies} is precisely 't Hooft anomaly matching for $\mathfrak{u}(1)_{R_\rho}$, provided that $\mathcal{L}_\rho$ contains an $R_\rho$-preserving vacuum. Conversely, if no such vacuum existed, the infrared R-symmetry would be emergent, or identified with a different combination of $R$ and of the flavor symmetries, along every flow to $\mcO_{1,K}(\rho)$, and the agreement would be a coincidence. We take the agreement, for every $\rho$ that we have considered, as evidence that $R_\rho$-preserving vacua exist. Note that, for the terms involving $c_2(R)$, any $R_\rho$-preserving vacuum on $\mathcal{L}_\rho$ suffices, irrespective of which flavor symmetries it preserves. The same reasoning applied to the flavor symmetry is more restrictive: the anomalies of $\mathfrak{f}_\rho$, including the mixed anomalies with the R-symmetry, follow from those of the ultraviolet theory by 't Hooft anomaly matching only to the extent that the vacuum preserves $\mathfrak{f}_\rho$, together with $R_\rho$. As we will see below, the $R_\rho$-preserving vacua that we construct do not, in general, preserve all of $\mathfrak{f}_\rho$, and what one can ask for instead is a vacuum whose unbroken flavor symmetry is large enough to determine the anomalies of all of $\mathfrak{f}_\rho$. We now turn to the question of what $R_\rho$-preserving vacua look like, and then to the construction of such a vacuum.

As we saw in Section \ref{sec:towers}, the highest weight component along $\mathfrak{g}_p$ of an adjoint-valued Higgs branch chiral ring generator of $\mathfrak{su}(2)_R$ weight $r$ has charge $r - p$ under $R_\rho$, as in equation \eqref{eqn:Rrhocharge}. Therefore, a vacuum preserves $R_\rho$ only if
\begin{equation}\label{eqn:selectionrule}
    \langle X_r \rangle \,\in\, \mathfrak{g}_{r} \,,
\end{equation}
for each such generator $X_r$. In particular, the $\fe_8$ moment map, which has weight two, can acquire a vacuum expectation value only in $\mathfrak{g}_{2}$. Write
\begin{equation}
    T_r \,\in\, (\bm{248}, \bm{1}, \bm{r+1}) \,,
\end{equation}
for the generators in Conjecture \ref{conj:O1rtowers}, so that $T_2$ is the $\fe_8$ moment map, and $T_r$ has weight $r$. The selection rule in equation \eqref{eqn:selectionrule} allows $T_r$ to acquire a vacuum expectation value in $\mathfrak{g}_{r}$, and so the towers allow a vacuum to reach the grades of $\fe_8$ up to that of the highest root, $K - \lambda_1$.

To make this precise, we consider the following class of vacua. Let $(e_r, h_r, f_r)$, for $r = 2, 4, \cdots$, be a collection of $\mathfrak{su}(2)$ triples in $\fe_8$, with $[h_r, e_r] = 2e_r$, which mutually commute, and such that
\begin{equation}\label{eqn:sumh}
    \lambda_\rho^\vee \,=\, \sum_{r} \frac{r}{2} \, h_r \,.
\end{equation}
Then $e_r \in \mathfrak{g}_{r}$, and the vacuum
\begin{equation}\label{eqn:vacclass}
    \langle T_r \rangle \,=\, e_r \,,
\end{equation}
preserves $R_\rho$. In fact, each $e_r$ is separately invariant under $R - \tfrac{r}{2}\,h_r$, as $e_r$ has weight $r$ under $\mathfrak{su}(2)_R$ and weight $2$ under $h_r$; the condition in equation \eqref{eqn:sumh} ensures that $R_\rho$ is the common unbroken combination. This is the natural generalization, at the level of the vacuum, of nilpotent Higgsing as described in Section \ref{sec:decoupled}, which is the special case of equation \eqref{eqn:sumh} where only $r = 2$ appears and $\lambda_\rho^\vee$ is replaced by $h$.

The condition that a vacuum preserves $R_\rho$ is a strong one, but it does not, by itself, single out a unique vacuum. Consider, for example, $\lambda_2 = 2$, for which $\lambda_\rho^\vee = 2\theta^\vee$, where $\theta$ is the highest root, and $\mathfrak{f}_\rho = \fe_7$. One choice, in the class in equation \eqref{eqn:vacclass}, is to give a vacuum expectation value to $T_4$ along $E_{\theta}$, the root vector of $\theta$, with $h_4 = \theta^\vee$; this preserves the whole of $\fe_7$. Another is to give a vacuum expectation value only to the moment map, along the principal nilpotent element of an $\mathfrak{su}(3)$ subalgebra whose simple roots, $\beta_1$ and $\beta_2$, satisfy $\beta_1 + \beta_2 = \theta$, with $h_2 = 2(\beta_1^\vee + \beta_2^\vee) = \lambda_\rho^\vee$; this is a nilpotent vacuum expectation value of the moment map in the orbit $O_\rho = A_2$ of Section \ref{sec:checks}, and it also preserves $R_\rho$, but it preserves only $\mathfrak{f}_{O_\rho} = \fe_6 \subset \fe_7$. We do not know whether the latter vacuum lies on $\mathcal{L}_\rho$ or on a different symplectic leaf; however, as we will see from the comparison with nilpotent Higgsing in Section \ref{sec:HLrho}, our proposal would imply that it does. If it does, it is just as good as the former for matching the anomalies involving the R-symmetry, but it allows the flavor anomalies to be matched only for $\fe_6 \subset \fe_7$. In what follows, we propose a particular $R_\rho$-preserving vacuum in the class of equation \eqref{eqn:vacclass}, defined directly in terms of the Kac labels. It should be thought of as a convenient representative rather than as the unique vacuum that triggers the flow: we choose it because, for every homomorphism with $K \leq 30$, it preserves the largest flavor symmetry among the vacua in this class that we enumerate in Section \ref{sec:uniqueness}, which, as we explain in Section \ref{sec:proposedvacuum}, is what allows the anomalies of the whole of $\mathfrak{f}_\rho$ to be matched.

\subsection{A Proposed Vacuum}\label{sec:proposedvacuum}

The vacuum that we propose is constructed from the grading alone, and so the construction is the same for every $\rho$. Recall from Section \ref{sec:Kac} that the degree zero part of the grading, $\mathfrak{g}_0$, is the sum of its center, $\mathfrak{z}(\mathfrak{g}_0)$, which is spanned by the fundamental coweights $\omega_i^\vee$ of the non-affine nodes with $\lambda_i \neq 0$, and of its semisimple part, whose Dynkin diagram is the zero-labeled subdiagram of the non-affine nodes, and which is $\mathfrak{f}_\rho$ when $\lambda_1 \neq 0$, as in equation \eqref{eqn:fixedpoint}. Let $w_\rho$ be the longest element of the Weyl group of $\mathfrak{g}_0$. The Cartan subalgebra of $\fe_8$ decomposes orthogonally as the sum of $\mathfrak{z}(\mathfrak{g}_0)$ and of the Cartan subalgebra of the semisimple part of $\mathfrak{g}_0$; $w_\rho$ acts trivially on the former, and as $-\tau_\rho$ on the latter, where $\tau_\rho$ is the diagram automorphism of the zero-labeled subdiagram of the non-affine nodes induced by the longest element. The automorphism $\tau_\rho$ is non-trivial on each component of type $A_n$ with $n \geq 2$, $D_{n}$ with $n$ odd, and $E_6$. We define
\begin{equation}\label{eqn:Phirho}
    \Phi_\rho \,=\, \big\{ \alpha \in \Phi \,\big|\, w_\rho(\alpha) = \alpha \,, \,\, \langle \alpha, \lambda_\rho^\vee \rangle \in 2\mathbb{Z} \big\} \,,
\end{equation}
the set of roots of $\fe_8$ which are fixed by $w_\rho$ and which have even grade. None of these roots has grade zero, as no root of $\mathfrak{g}_0$ is fixed by $w_\rho$, and they lie in the fixed subspace of $w_\rho$, which has dimension
\begin{equation}\label{eqn:krho}
    k_\rho \,=\, \#\{ i \neq 1 \,|\, \lambda_i \neq 0 \} \,+\, \#\{\text{pairs of nodes exchanged by } \tau_\rho \} \,.
\end{equation}
The second term receives a contribution of $\lfloor n/2 \rfloor$ from each $A_n$ component of this subdiagram, $1$ from each $D_n$ component with $n$ odd, and $2$ from each $E_6$ component. Our proposal is then the following.
\begin{proposal}\label{prop:vacuum}
    Let $\rho \in \operatorname{Hom}(\mathbb{Z}_K, E_8)$ be non-trivial. There exist $k_\rho$ mutually orthogonal roots $\beta_1, \cdots, \beta_{k_\rho} \in \Phi_\rho$ such that
    \begin{equation}\label{eqn:lamdecomp}
        \lambda_\rho^\vee \,=\, \sum_{i=1}^{k_\rho} c_i \, \beta_i^\vee \,, \qquad c_i \,=\, \tfrac{1}{2} \langle \beta_i, \lambda_\rho^\vee \rangle \,\in\, \mathbb{Z}_{>0} \,,
    \end{equation}
    and the Higgs branch renormalization group flow $\mcO_{1,K} \rightarrow \mcO_{1,K}(\rho)$ is triggered by the vacuum expectation values
    \begin{equation}\label{eqn:VEV}
        \langle T_r \rangle \,=\, \sum_{i \,:\, 2c_i = r} E_{\beta_i} \,.
    \end{equation}
\end{proposal}
\noindent As the $\beta_i$ are mutually orthogonal roots of a simply-laced algebra, neither $\beta_i + \beta_j$ nor $\beta_i - \beta_j$ is a root, and so the triples $(E_{\beta_i}, \beta_i^\vee, E_{-\beta_i})$ mutually commute. The vacuum in equation \eqref{eqn:VEV} therefore belongs to the class in equation \eqref{eqn:vacclass}, with $e_r = \sum_{2c_i = r} E_{\beta_i}$ and $h_r = \sum_{2c_i = r} \beta_i^\vee$, and it preserves $R_\rho$.\footnote{The overall sign of $h_r$ is a matter of convention; we have chosen the vacuum expectation values to lie in the positively graded part of $\fe_8$, in accordance with the selection rule in equation \eqref{eqn:selectionrule}.} We have verified that an expansion of the form in equation \eqref{eqn:lamdecomp} exists for each of the $20955$ non-trivial homomorphisms $\rho : \mathbb{Z}_{30} \rightarrow E_8$, which, as $\lambda_\rho^\vee$ depends only on the non-affine Kac labels, account for every non-trivial homomorphism with $K \leq 30$, and that the number of roots that appear is always exactly $k_\rho$, as given in equation \eqref{eqn:krho}.

Let us illustrate Proposal \ref{prop:vacuum} with some examples. First, consider $\lambda_2 = m$ and $\lambda_1 = K - 2m$, which we have already encountered in Section \ref{sec:intro}. The zero-labeled subdiagram of the non-affine nodes is $E_7$, whose longest element is $-1$, so $k_\rho = 1$, and $\Phi_\rho = \{\pm\theta\}$. As $\lambda_\rho^\vee = m\,\omega_2^\vee = m\,\theta^\vee$, the proposed vacuum is
\begin{equation}
    \langle T_{2m} \rangle \,=\, E_{\theta} \,.
\end{equation}
That is, the vacuum expectation value always lies along the minimal nilpotent orbit of $\fe_8$, but it is carried by the generator of weight $2m$ in the tower; for $m = 1$, it is the familiar minimal nilpotent vacuum expectation value of the moment map. The $\fe_7$ subalgebra, which is the whole of $\mathfrak{f}_\rho$ when $\lambda_1 \neq 0$, is preserved for every $m$. Next, consider $\lambda_{4'} = 1$, for which $\mathfrak{f}_\rho = \fsu(7) \oplus \fsu(2)$, and the diagram automorphism of the $A_6$ component exchanges three pairs of nodes, so that $k_\rho = 1 + 3 = 4$. In this case, one finds
\begin{equation}
    \lambda_\rho^\vee \,=\, \beta_1^\vee + \beta_2^\vee + \beta_3^\vee + 2\beta_4^\vee \,,
\end{equation}
and so the moment map acquires a vacuum expectation value along the three mutually orthogonal roots $\beta_1, \beta_2, \beta_3$, of grade two, while $T_4$ acquires a vacuum expectation value along $\beta_4$, of grade four. As a final example, for $\lambda_6 = 1$, where $\mathfrak{f}_\rho = \fsu(5) \oplus \fsu(3) \oplus \fsu(2)$ and $k_\rho = 1 + 2 + 1 = 4$, we find $\lambda_\rho^\vee = \beta_1^\vee + \beta_2^\vee + 2\beta_3^\vee + 3\beta_4^\vee$, and three distinct generators, $T_2$, $T_4$, and $T_6$, acquire vacuum expectation values. We list the proposed vacua for all coweights with $K_{\text{min}} \leq 7$ in Table \ref{tbl:vacua}, where $K_{\text{min}}$ denotes the smallest $K$ for which the coweight defines a homomorphism with $\lambda_1 \neq 0$.

\begin{table}[!htbp]
    \centering
    \renewcommand{\arraystretch}{1.25}
    \footnotesize
    \begin{tabular}{cccccccc}
        \toprule
        $\lambda_\rho^\vee$ & $K_{\text{min}}$ & $\mathfrak{f}_\rho$ & $k_\rho$ & Vacuum & $\mathfrak{f}_\rho^{\text{vac}}$ & $b_\rho$ & $2\Delta\mathrm{HB}$ \\
        \midrule
        $\omega^\vee_{2}$ & 3 & $\mathfrak{e}_{7}$ & 1 & $(1_{1})$ & $\mathfrak{e}_{7}$ & 58 & 58 \\
        $\omega^\vee_{2'}$ & 3 & $\fso(14)$ & 2 & $(2_{1})$ & $\fso(13)$ & 92 & 92 \\
        $\omega^\vee_{3}$ & 4 & $\fsu(2) \oplus \mathfrak{e}_{6}$ & 3 & $(3_{1})$ & $\fsu(2) \oplus \mathfrak{f}_{4}$ & 112 & 114 \\
        $\omega^\vee_{3'}$ & 4 & $\fsu(8)$ & 4 & $(4_{1})$ & $\fsp(4)$ & 128 & 136 \\
        $2\omega^\vee_{2}$ & 5 & $\mathfrak{e}_{7}$ & 1 & $(1_{2})$ & $\mathfrak{e}_{7}$ & 58 & 116 \\
        $2\omega^\vee_{2'}$ & 5 & $\fso(14)$ & 2 & $(2_{2})$ & $\fso(13)$ & 92 & 184 \\
        $\omega^\vee_{2} + \omega^\vee_{2'}$ & 5 & $\fso(12)$ & 2 & $(1_{1}, 1_{2})$ & $\fso(12)$ & 104 & 150 \\
        $\omega^\vee_{4}$ & 5 & $\fsu(3) \oplus \fso(10)$ & 3 & $(2_{1}, 1_{2})$ & $\fsu(2) \oplus \fso(9)$ & 130 & 168 \\
        $\omega^\vee_{4'}$ & 5 & $\fsu(7) \oplus \fsu(2)$ & 4 & $(3_{1}, 1_{2})$ & $\fsp(3) \oplus \fsu(2)$ & 146 & 182 \\
        $\omega^\vee_{2'} + \omega^\vee_{3'}$ & 6 & $\fsu(7)$ & 5 & $(3_{1}, 2_{2})$ & $\fsp(3)$ & 163 & 228 \\
        $\omega^\vee_{2} + \omega^\vee_{3}$ & 6 & $\mathfrak{e}_{6}$ & 4 & $(3_{1}, 1_{2})$ & $\mathfrak{f}_{4}$ & 141 & 172 \\
        $\omega^\vee_{2} + \omega^\vee_{3'}$ & 6 & $\fsu(7)$ & 5 & $(4_{1}, 1_{2})$ & $\fsp(3)$ & 157 & 194 \\
        $\omega^\vee_{3} + \omega^\vee_{2'}$ & 6 & $\fsu(2) \oplus \fso(10)$ & 3 & $(1_{1}, 2_{2})$ & $\fsu(2) \oplus \fso(9)$ & 130 & 206 \\
        $\omega^\vee_{5}$ & 6 & $\fsu(4) \oplus \fsu(5)$ & 4 & $(2_{1}, 2_{2})$ & $\fsp(2) \oplus \fsp(2)$ & 152 & 220 \\
        $2\omega^\vee_{2} + \omega^\vee_{2'}$ & 7 & $\fso(12)$ & 2 & $(1_{1}, 1_{3})$ & $\fso(12)$ & 104 & 208 \\
        $2\omega^\vee_{3}$ & 7 & $\fsu(2) \oplus \mathfrak{e}_{6}$ & 3 & $(3_{2})$ & $\fsu(2) \oplus \mathfrak{f}_{4}$ & 112 & 228 \\
        $2\omega^\vee_{3'}$ & 7 & $\fsu(8)$ & 4 & $(4_{2})$ & $\fsp(4)$ & 128 & 272 \\
        $3\omega^\vee_{2}$ & 7 & $\mathfrak{e}_{7}$ & 1 & $(1_{3})$ & $\mathfrak{e}_{7}$ & 58 & 174 \\
        $3\omega^\vee_{2'}$ & 7 & $\fso(14)$ & 2 & $(2_{3})$ & $\fso(13)$ & 92 & 276 \\
        $\omega^\vee_{2} + 2\omega^\vee_{2'}$ & 7 & $\fso(12)$ & 2 & $(1_{2}, 1_{3})$ & $\fso(12)$ & 104 & 242 \\
        $\omega^\vee_{2} + \omega^\vee_{4}$ & 7 & $\fsu(2) \oplus \fso(10)$ & 3 & $(2_{1}, 1_{3})$ & $\fsu(2) \oplus \fso(9)$ & 130 & 226 \\
        $\omega^\vee_{2} + \omega^\vee_{4'}$ & 7 & $\fsu(6) \oplus \fsu(2)$ & 4 & $(3_{1}, 1_{3})$ & $\fsp(3) \oplus \fsu(2)$ & 146 & 240 \\
        $\omega^\vee_{3} + \omega^\vee_{3'}$ & 7 & $\fsu(2) \oplus \fsu(6)$ & 4 & $(1_{1}, 3_{2})$ & $\fsu(2) \oplus \fsp(3)$ & 146 & 250 \\
        $\omega^\vee_{4'} + \omega^\vee_{2'}$ & 7 & $\fsu(7)$ & 5 & $(3_{1}, 1_{2}, 1_{3})$ & $\fsp(3)$ & 169 & 274 \\
        $\omega^\vee_{4} + \omega^\vee_{2'}$ & 7 & $\fsu(3) \oplus \fso(8)$ & 3 & $(1_{1}, 1_{2}, 1_{3})$ & $\fsu(2) \oplus \fso(8)$ & 140 & 260 \\
        $\omega^\vee_{6}$ & 7 & $\fsu(5) \oplus \fsu(3) \oplus \fsu(2)$ & 4 & $(2_{1}, 1_{2}, 1_{3})$ & $\fsp(2) \oplus \fsu(2) \oplus \fsu(2)$ & 160 & 270 \\
        \bottomrule
    \end{tabular}
    \caption{The proposed $R_\rho$-preserving vacua for all $\rho \in \operatorname{Hom}(\mathbb{Z}_K, E_8)$ with $\lambda_1 \neq 0$ and $K_{\text{min}} = K - \lambda_1 + 1 \leq 7$; as $\lambda_\rho^\vee$ depends only on the non-affine Kac labels, each row applies to all $K \geq K_{\text{min}}$, and the same vacuum is proposed for $K = K_{\text{min}} - 1$, where $\lambda_1 = 0$ and the third column is the semisimple part of $\mathfrak{g}_0$. The column ``Vacuum'' lists $(n_s)$, meaning that $T_{2s}$ acquires a vacuum expectation value along $n$ mutually orthogonal roots, as in equation \eqref{eqn:VEV}. We write $\mathfrak{f}_\rho^{\text{vac}} \subseteq \mathfrak{f}_\rho$ for the semisimple subalgebra preserved by the vacuum, which has rank $8 - k_\rho$, and $b_\rho$ for the number of broken generators of $\fe_8$, that is, the complex dimension of the $E_8$-orbit of the vacuum expectation values. The number of decoupled fermions is $2\Delta\mathrm{HB}$, and $b_\rho \leq 2\Delta\mathrm{HB}$ in all cases.}
    \label{tbl:vacua}
\end{table}

The vacuum in Proposal \ref{prop:vacuum} does not, in general, preserve all of $\mathfrak{f}_\rho$. We write $\mathfrak{f}_\rho^{\text{vac}}$ for the semisimple part of the subalgebra of $\mathfrak{g}_0$ which stabilizes the vacuum expectation values. Each $\beta_i$ belongs to $\Phi_\rho$, and so each $\beta_i^\vee$ lies in the $(+1)$-eigenspace of $w_\rho$; as the $k_\rho$ coroots $\beta_i^\vee$ are mutually orthogonal, and therefore linearly independent, they span this eigenspace. An element $H$ of the Cartan subalgebra of $\fe_8$ preserves the vacuum in equation \eqref{eqn:VEV} if and only if $\langle \beta_i, H \rangle = 0$ for each $i$, that is, if and only if $H$ is orthogonal to the $(+1)$-eigenspace of $w_\rho$, and so the preserved Cartan generators are those in the $(-1)$-eigenspace, which has dimension $8 - k_\rho$. For every homomorphism with $K \leq 30$, we find that $\mathfrak{f}_\rho^{\text{vac}}$ has rank $8 - k_\rho$, and therefore that the $(-1)$-eigenspace of $w_\rho$ is a Cartan subalgebra of $\mathfrak{f}_\rho^{\text{vac}}$; in particular, the stabilizer of the vacuum in $\mathfrak{g}_0$ contains no $\mathfrak{u}(1)$ factor in addition to $\mathfrak{f}_\rho^{\text{vac}}$. As can be seen in Table \ref{tbl:vacua}, $\mathfrak{f}_\rho^{\text{vac}}$ is often a familiar subalgebra of $\mathfrak{f}_\rho$; for example, $\mathfrak{f}_\rho^{\text{vac}} = \fsp(4) \subset \fsu(8) = \mathfrak{f}_\rho$ for $\lambda_{3'} = 1$, and $\mathfrak{f}_\rho^{\text{vac}} = \mathfrak{f}_4 \subset \fe_6 = \mathfrak{f}_\rho$ for $\lambda_2 = \lambda_3 = 1$. In all cases, each simple factor of $\mathfrak{f}_\rho^{\text{vac}}$ is embedded with embedding index one in a simple factor of $\mathfrak{f}_\rho$.

The remainder of $\mathfrak{g}_0$, including its center, is then an emergent symmetry of the infrared SCFT.\footnote{In particular, the $\mathfrak{u}(1)$ factors of $\mathfrak{g}_0$, which appear in the flavor symmetry of $\mathcal{O}_{N,K}(\rho, O)$ as in Section \ref{sec:Kac}, are not inherited from the ultraviolet: the center of $\mathfrak{g}_0$ lies in the $(+1)$-eigenspace of $w_\rho$, and so it is broken by the vacuum. For $\lambda_\rho^\vee$ itself, this does not depend on the choice of vacuum, as an $R_\rho$-preserving vacuum which also preserved $\lambda_\rho^\vee$ would preserve $R$, and it would therefore be the origin. Thus, of the eight Cartan generators of $\mathfrak{g}_0$, only the $8 - k_\rho$ of $\mathfrak{f}_\rho^{\text{vac}}$ are inherited from the ultraviolet. We see in Appendix \ref{app:O12flows} how the flavor current of such an emergent Cartan generator can arise from the tower of Conjecture \ref{conj:O1rtowers}. We note that, in the first example of Appendix \ref{app:I8-lambda0}, the subtraction procedure of Section \ref{sec:anomalies} nevertheless reproduces the anomalies of the $\mathfrak{u}(1)$ factor of $\mathfrak{g}_0$ that is orthogonal to $\lambda_\rho^\vee$, which is not accounted for by anomaly matching at this vacuum.} This is not in tension with the anomaly matching of Section \ref{sec:anomalies}, and it is here that the choice of vacuum matters. Any $R_\rho$-preserving vacuum on $\mathcal{L}_\rho$ would account for the terms involving only the R-symmetry and the gravitational background, but the flavor anomalies are matched only for the preserved flavor symmetry. 't Hooft anomaly matching at the vacuum in equation \eqref{eqn:VEV} applies to $\mathfrak{f}_\rho^{\text{vac}} \oplus \mathfrak{u}(1)_{R_\rho}$, and the decoupled modes of Proposal \ref{conj:ngdec} restrict consistently to representations of $\mathfrak{f}_\rho^{\text{vac}}$. As $\mathfrak{f}_\rho^{\text{vac}}$ is embedded with index one, the quadratic Casimirs of the semisimple part of $\mathfrak{g}_0$ restrict to those of $\mathfrak{f}_\rho^{\text{vac}}$ with unit coefficient, and the restriction of the quartic invariants is injective; the non-Abelian anomalies of $\mathfrak{f}_\rho^{\text{vac}}$ therefore determine those of the whole of the semisimple part of $\mathfrak{g}_0$, which is the full $\mathfrak{f}_\rho$ when $\lambda_1 \neq 0$.\footnote{When $\lambda_1 = 0$, the simple factor of $\mathfrak{f}_\rho$ which contains the affine node is strictly larger than its intersection with $\mathfrak{g}_0$, and its anomalies are constrained only through this intersection, as discussed in Section \ref{sec:anomalies}.} The match found in Section \ref{sec:anomalies} is therefore a consequence of the match for $\mathfrak{f}_\rho^{\text{vac}}$, as it must be if the remainder of the flavor symmetry is only an infrared symmetry. This is what distinguishes the vacuum of Proposal \ref{prop:vacuum}: a less symmetric $R_\rho$-preserving vacuum, such as the $\fsu(3)$ vacuum for $\lambda_2 = 2$ described in Section \ref{sec:whyRrho}, would equally explain the anomalies involving the R-symmetry, but it would, in general, determine only part of the flavor anomalies of $\mathfrak{f}_\rho$.

The vacuum also allows us to make the counting argument of Section \ref{sec:intro} precise. The broken generators of $\fe_8$ at the vacuum span the tangent space to its $E_8$-orbit, whose complex dimension we denote by $b_\rho$; the associated Nambu--Goldstone bosons, together with their quasi-Nambu--Goldstone (super)partners, thus account for $b_\rho$ of the $2\Delta\mathrm{HB}$ complex scalars in the decoupled hypermultiplets.\footnote{For nilpotent Higgsing, the orbit of the vacuum expectation value is the whole of the symplectic leaf, and the Nambu--Goldstone modes fill out half as many hypermultiplets as the complex dimension of the orbit. Here, the orbit is, in general, a proper subvariety of $\mathcal{L}_\rho$, and a decoupled hypermultiplet may contain both a complex scalar along the orbit and one transverse to it; in particular, $b_\rho$ can be odd, as it is for several of the homomorphisms in Table \ref{tbl:vacua}.} We list $b_\rho$ in Table \ref{tbl:vacua}. For $\lambda_2 = m$, the vacuum expectation value lies along the minimal nilpotent orbit for every $m$, and thus $b_\rho = 58$, independent of $m$; it is only for $m = 1$, where the vacuum expectation value is the minimal nilpotent vacuum expectation value of the moment map, that all $2\Delta\mathrm{HB} = 58$ of them can be accounted for as Nambu--Goldstone modes. For $m > 1$, the remaining $58(m-1)$ are not associated with broken generators of $\fe_8$; rather, the infrared R-symmetry multiplets of the decoupled modes are assembled, as explained in Section \ref{sec:towers}, from the higher weight generators in the towers. More generally, we find $b_\rho \leq 2\Delta\mathrm{HB}$ for every homomorphism with $K \leq 30$, with equality only for $\lambda_\rho^\vee = \omega_2^\vee$ and $\lambda_\rho^\vee = \omega_{2'}^\vee$. For the four homomorphisms in Table \ref{tbl:nilpcompare}, this can be understood directly: there, the vacuum in Proposal \ref{prop:vacuum} involves only the moment map, and it is the nilpotent element of $O_\rho$, such that $\mathfrak{f}_\rho^{\text{vac}} = \mathfrak{f}_{O_\rho}$ and $b_\rho = \dim O_\rho$, and equation \eqref{eqn:DHBvsdimO} shows that $b_\rho = 2\Delta\mathrm{HB}$ exactly when there are no decoupled modes of grade three or more.
We emphasize, however, that $b_\rho$ is a property of the chosen point of $\mathcal{L}_\rho$, rather than of the flow: as we discuss next, there exist homomorphisms for which the proposed vacuum belongs to a continuous family of $R_\rho$-preserving vacua along which $b_\rho$ varies. Only the total number of decoupled fermions, $2\Delta\mathrm{HB}$, is an invariant of the flow.

\subsection{Uniqueness and Moduli}\label{sec:uniqueness}

To what extent is the vacuum in Proposal \ref{prop:vacuum} singled out? To address this question, we have considered a more general family of vacua in the class of equation \eqref{eqn:vacclass}, where, for each $r$, $e_r$ is the principal nilpotent element of a regular semisimple subalgebra of $\fe_8$ of ADE type, whose simple roots all have grade $r$, and where the subalgebras associated with different $r$ are mutually orthogonal. The vacuum of Proposal \ref{prop:vacuum} is the special case where each of these subalgebras is a sum of copies of $\fsu(2)$, and the alternative vacuum for $\lambda_2 = 2$ discussed in Section \ref{sec:whyRrho} is the case of a single $\fsu(3)$. For each homomorphism with $K \leq 30$, we have enumerated all such vacua, up to the action of the Weyl group of $\mathfrak{g}_0$, and computed the dimension of the subalgebra of $\mathfrak{g}_0$ that each preserves. We find:
\begin{itemize}
    \item In every case, the largest preserved subalgebra is $\mathfrak{f}_\rho^{\text{vac}}$, and it is attained by the vacuum of Proposal \ref{prop:vacuum}. That is, the proposed vacuum is always the most symmetric vacuum in this family.
    \item For $10764$ of the $20955$ homomorphisms, the most symmetric vacuum is unique up to conjugation. Furthermore, in each of these cases it is rigid: the orbit of the vacuum under the centralizer of $\mathfrak{f}_\rho^{\text{vac}}$ in $\mathfrak{g}_0$ is open in the subspace of $\bigoplus_r \mathfrak{g}_{r}$ fixed by $\mathfrak{f}_\rho^{\text{vac}}$, and so there are no deformations of the vacuum preserving $\mathfrak{f}_\rho^{\text{vac}}$ and $R_\rho$.
    \item For the remaining $10191$ homomorphisms, the expansion in equation \eqref{eqn:lamdecomp} is not unique, and there are several distinct most symmetric vacua. These are the homomorphisms for which $\Phi_\rho$ has a component of type $D_4$, $D_6$, or $D_8$; these first appear for $K = 10$, $K = 18$, and $K = 29$, respectively.
\end{itemize}
The origin of the non-uniqueness is simple. Within a root system of type $D_4$, there are three sets of four mutually orthogonal roots, corresponding to the three ways of pairing up the four orthonormal directions, and within $D_6$ there are, similarly, fifteen sets of six mutually orthogonal roots. When $\lambda_\rho^\vee$ restricted to such a component of $\Phi_\rho$ admits integral expansions in several of these sets, Proposal \ref{prop:vacuum} yields several vacua, which generally involve different generators of the tower. For example, for $\lambda_{2'} = \lambda_{3'} = 2$ and $\lambda_1 \neq 0$, which requires $K \geq 11$, we have $\mathfrak{f}_\rho = \fsu(7)$ and $\Phi_\rho$ is of type $A_1 \oplus D_4$; there are three expansions as in equation \eqref{eqn:lamdecomp}, for which the multisets of $c_i$ are
\begin{equation}
    \{1, 3, 3, 3, 4\} \,, \qquad \{1, 1, 1, 4, 5\} \,, \qquad \{2, 2, 2, 4, 4\} \,,
\end{equation}
and, in addition, the vacuum in which the moment map acquires a vacuum expectation value along the principal nilpotent element of the $\fso(8)$ subalgebra associated with the $D_4$, and $T_8$ along the root of the $A_1$, is equally symmetric. Each of these four vacua preserves an $\fsp(3)$ subalgebra of $\mathfrak{g}_0$, embedded with embedding index one.

These do not appear, however, to represent genuinely distinct choices. In each of the $10191$ cases, the subspace of $\bigoplus_r \mathfrak{g}_{r}$ fixed by $\mathfrak{f}_\rho^{\text{vac}}$ is strictly larger than the orbit of the centralizer of $\mathfrak{f}_\rho^{\text{vac}}$ in $\mathfrak{g}_0$, so that the most symmetric vacua come in continuous families, with between $4$ and $48$ moduli. In $8307$ of the $10191$ cases, all of the vacua in Proposal \ref{prop:vacuum} preserve literally the same subalgebra $\mathfrak{f}_\rho^{\text{vac}}$, and they lie in a single linear family of $\mathfrak{f}_\rho^{\text{vac}}$-invariant, $R_\rho$-preserving vacua, whose generic point also preserves exactly $\mathfrak{f}_\rho^{\text{vac}}$. In the remaining $1884$ cases, the vacua preserve two different, but isomorphic, copies of $\mathfrak{f}_\rho^{\text{vac}}$, under which each $\mathfrak{g}_q$ decomposes identically, and we expect that the two copies are conjugate in $\mathfrak{g}_0$, as is the case for $\lambda_{2'} = \lambda_{3'} = 2$,\footnote{There, the vacuum with $\{1, 3, 3, 3, 4\}$ preserves a different copy of $\fsp(3) \subset \fsu(7)$ from that preserved by the others. As the only non-trivial seven-dimensional representation of $\fsp(3)$ is $\bm{6} \oplus \bm{1}$, any two $\fsp(3)$ subalgebras of $\fsu(7)$ are related by a change of basis of the $\bm{7}$, and are thus conjugate.} in which case these vacua again lie in a single family. Whenever this is the case, the choice among the vacua of Proposal \ref{prop:vacuum} is a choice of point on a continuous family of $R_\rho$-preserving vacua, which we expect to lead to the same infrared physics, and any one of them suffices for the purposes of Section \ref{sec:whyRrho}. Along such a family, the number of broken generators, $b_\rho$, varies; for example, for $\lambda_2 = \lambda_3 = 2$, it is $141$ at each of the vacua of Proposal \ref{prop:vacuum}, and $169$ at a generic point of the family.

\section{Higgs Branch Flows and the Hall--Littlewood Index}\label{sec:HLmethod}

We have proposed which modes decouple along the Higgs branch renormalization group flow triggered by a homomorphism $\rho$, and we have checked this proposal against the anomaly polynomial. In addition, from the knowledge of the decoupled modes, we have argued for the existence of a tower of adjoint-valued generators in the Higgs branch chiral ring of the orbi-instantons. In this section, we consider a different, and possibly deeper, check of the proposal, which allows us to actually find the tower of operators that we predict, and to track the decoupling explicitly. To achieve this, we consider the torus compactification of the 6d SCFTs, which leads to 4d $\mathcal{N}=2$ SCFTs of class $\mathcal{S}$, as reviewed in Section \ref{sec:OIreview}. In 4d, we can use the superconformal index to study the Higgs branch operators of the theory, and thus to monitor the microscopic aspects of the Higgs branch flows that we are interested in.

We start by reviewing the superconformal index \cite{Romelsberger:2005eg,Kinney:2005ej}, its Hall--Littlewood limit \cite{Gadde:2011uv}, and its computation for class $\mathcal{S}$ theories \cite{Gadde:2009kb,Gadde:2011ik,Gaiotto:2012xa}. Having established the background and conventions, we show how to perform a Higgs branch flow at the level of the index, first for nilpotent orbits, where it is the Hall--Littlewood counterpart of the residue prescription of \cite{Gaiotto:2012uq,Gaiotto:2012xa}, and then for homomorphisms $\rho: \mathbb{Z}_K \rightarrow E_8$, where Proposal \ref{conj:ngdec} supplies the necessary input. In Section \ref{sec:HL_index}, we then find the towers of Conjecture \ref{conj:O1rtowers} in the Hall--Littlewood indices of several orbi-instantons, and verify our proposal for the decoupled modes explicitly along two flows from $\mathcal{O}_{1,4}$.

\subsection{The Hall--Littlewood Index of Class \texorpdfstring{$\mathcal{S}$}{S} Theories}\label{sec:HLclassS}

The compactification of a 6d $(1,0)$ SCFT on a torus preserves all of the supersymmetry, and leads to a 4d $\mathcal{N}=2$ SCFT with the same Higgs branch chiral ring. For the $\mathcal{O}_{N,K}(\rho, O)$, the resulting 4d SCFT is the class $\mathcal{S}$ theory of type $\mathfrak{su}(N_\mathcal{S})$ given in equation \eqref{eqn:OIrhoclassS}, and, in a number of cases, it also has a description as a class $\mathcal{S}$ theory of exceptional type \cite{Baume:2021qho}. Throughout this section, we write $\mathfrak{g}$ for the type of the class $\mathcal{S}$ theory, which is either $\mathfrak{su}(M)$ or $\mathfrak{e}_n$, and, as in Section \ref{sec:OIreview}, we consider only spheres with three regular untwisted punctures, $\mathcal{S}_\mathfrak{g}\langle C_{0,3} \rangle \{ P_1, P_2, P_3 \}$. Each puncture is labeled by a nilpotent orbit of $\mathfrak{g}$, which we write as a partition when $\mathfrak{g} = \mathfrak{su}(M)$ and via its Bala--Carter label when $\mathfrak{g}$ is exceptional, or equivalently by the associated embedding $\mathfrak{su}(2)_X \hookrightarrow \mathfrak{g}$, which induces
\begin{equation}\label{eqn:puncturebranching}
    \begin{aligned}
        \mathfrak{g} & \,\longrightarrow\, \mathfrak{su}(2)_X \oplus \mathfrak{f}_P \,,\\
        \bm{adj} & \,\longrightarrow\, \bigoplus_i \, (\bm{d}_i,\bm{R}_i) \,.
    \end{aligned}
\end{equation}
Here, $\mathfrak{f}_P$ is the flavor symmetry associated with the puncture, so that the flavor symmetry that is manifest from the class $\mathcal{S}$ description is $\bigoplus_a \mathfrak{f}_{P_a}$, and we write $h_P$ for the Cartan generator of $\mathfrak{su}(2)_X$. When the puncture is labeled by the trivial nilpotent orbit, the puncture is full and contributes a factor $\mathfrak{f}_P = \mathfrak{g}$ to the flavor symmetry; a puncture labeled by any other nilpotent orbit can be understood as the endpoint of a Higgs branch renormalization group flow, triggered by a nilpotent vacuum expectation value for the moment map of the flavor symmetry of a full puncture, which we return to in Section \ref{sec:HLnilp}. For $\mathfrak{g} = \mathfrak{su}(M)$, the remnant flavor symmetry is easily computed from the partition:\footnote{Neglecting the $\mathfrak{u}(1)$ factors.}
\begin{equation}
    P = [M^{m_M}, \cdots, 1^{m_1}] \,:
    \qquad \mathfrak{su}(M) \,\rightarrow\, \mathfrak{su}(2)_X \oplus \bigoplus_i \mathfrak{su}(m_i) \,,
    \qquad \bm{M} \,\rightarrow\, \bigoplus_i \, (\bm{i},\bm{m}_i) \,,
\end{equation}
from which the decomposition of the adjoint in equation \eqref{eqn:puncturebranching} follows.

The superconformal index $\mathcal{I}[\mathcal{T}]$ of a 4d $\mathcal{N}=2$ SCFT $\mathcal{T}$ \cite{Romelsberger:2005eg,Kinney:2005ej} is defined as a generalization of the Witten index where we introduce fugacities for all of the commuting symmetries of the theory. It is the trace over the states in radial quantization, or, equivalently, the partition function of the theory on $S^3\times S^1$ with suitable background fields, and, as it only receives contributions from protected operators, it is invariant on the conformal manifold of the theory. It takes the form
\begin{equation}
    \mathcal{I}[\mathcal{T}](p,q,t;\mathbf{a}) \,=\, \operatorname{Tr} \, (-1)^{F}\, p^{\frac{1}{2}(\Delta+2j_1-R-r)}q^{\frac{1}{2}(\Delta-2j_1-R-r)}t^{R/2+r} \, \mathbf{a}^{f} \,,
\end{equation}
where $\Delta$ is the conformal dimension, $j_1$ and $j_2$ are the Cartan generators of the $\mathfrak{su}(2)_1 \oplus \mathfrak{su}(2)_2$ isometry of $S^3$, $r$ and $R$ are the generators of the $\mathfrak{u}(1)_r$ and the Cartan of the $\mathfrak{su}(2)_R$ R-symmetry, respectively (the generator $r$ of $\mathfrak{u}(1)_r$ appears only here, and is unrelated to the $\mathfrak{su}(2)_R$ weight $r$ used elsewhere), and $\mathbf{a}^f$ is shorthand for the fugacities for the Cartan generators of the flavor symmetry. For our purposes, we are interested in the Hall--Littlewood limit of the index \cite{Gadde:2011uv}, which is obtained from the full superconformal index by taking
\begin{equation}
    p,q\rightarrow 0 \,, \qquad t=\tau^2 \text{ fixed} \,.
\end{equation}
In this limit, the index only receives contributions from the superconformal primaries of the multiplets $\hat{\mathcal{B}}_R$ and $\mathcal{D}_{R(0,j_2)}$, in the notation of \cite{Dolan:2002zh}. The Higgs branch chiral ring is made up of the superconformal primaries of the $\hat{\mathcal{B}}_R$ multiplets, which are counted by the Hilbert series of the Higgs branch, $\operatorname{HS}(\mathcal{M}_H)$, and so, when the $\mathcal{D}_{R(0,j_2)}$ sector of the theory is trivial, the Hall--Littlewood index and the Hilbert series are equal. This is the case for class $\mathcal{S}$ theories of genus zero with regular untwisted punctures \cite{Gadde:2011uv,Cremonesi:2014vla,Kang:2022zsl}, and thus for all of the theories that we consider here. We can therefore write
\begin{equation}\label{eqn:HLHS}
    \operatorname{HS}(\mathcal{M}_H)(\tau;\mathbf{a}) \,=\, \mathcal{I}_\text{HL}(\tau;\mathbf{a}) \,=\, \sum_{r,\nu} n_{r,\nu} \, \chi_\nu^{\mathfrak{f}}(\mathbf{a}) \, \tau^{r} \,,
\end{equation}
where $n_{r,\nu}$ is the number of independent Higgs branch operators with $\mathfrak{su}(2)_R$ weight $r$ in the irreducible representation of the flavor symmetry $\mathfrak{f}$ with highest weight $\nu$, and $\chi_\nu^{\mathfrak{f}}(\mathbf{a})$ is the corresponding character. In particular, the moment maps appear at order $\tau^2$, and a free hypermultiplet contributes at order $\tau$.

Class $\mathcal{S}$ theories are, in general, non-Lagrangian, but, as shown in \cite{Gadde:2009kb,Gadde:2011ik,Gaiotto:2012xa}, we are nevertheless able to compute their superconformal index, as it is captured by a correlator in an appropriate 2d topological quantum field theory on the Riemann surface. The index of a class $\mathcal{S}$ theory on a Riemann surface of genus $g$ with $n$ punctures takes the form
\begin{equation}\label{eqn:classSindex}
    \mathcal{I} \,=\, \sum_\nu C_\nu^{2g-2+n} \prod_{a=1}^n \psi^{(P_a)}_\nu(\mathbf{a}_a) \,,
\end{equation}
where the sum runs over the dominant weights $\nu$ of $\mathfrak{g}$, each puncture is associated with a wavefunction $\psi^{(P_a)}_\nu(\mathbf{a}_a)$, which depends on the fugacities $\mathbf{a}_a$ for $\mathfrak{f}_{P_a}$, and the structure constants $C_\nu$ can be determined in terms of the wavefunctions. For the full superconformal index, the wavefunctions are complicated functions, related to the eigenfunctions of the Hamiltonians of integrable systems \cite{Gaiotto:2012xa}; in the Hall--Littlewood limit, they are instead given in terms of the Hall--Littlewood polynomials
\begin{equation}\label{eqn:HLpoly}
    P_\nu(t;\mathbf{a}) \,=\, \frac{1}{\mathcal{W}_\nu(t)}\sum_{w\in W}\mathbf{a}^{w\nu}\prod_{\alpha\in\Phi^+}\frac{1-t\,\mathbf{a}^{-w\alpha}}{1-\mathbf{a}^{-w\alpha}} \,, \qquad
    \mathcal{W}_\nu(t) \,=\, \sum_{w\in \operatorname{Stab}_W(\nu)}t^{\ell(w)} \,,
\end{equation}
where $W$ is the Weyl group of $\mathfrak{g}$, $\operatorname{Stab}_W(\nu)$ is the stabilizer of $\nu$, and $\ell(w)$ is the length of the Weyl group element $w$. The $\mathcal{W}_\nu(t)$ depend only on the stabilizer of $\nu$, and so there is only a finite number of them. We give some of the properties of the Hall--Littlewood polynomials in Appendix \ref{appendix:HLpoly}. They are orthogonal under the Hall--Littlewood measure:
\begin{equation}
    \begin{gathered}
        \int \dd\mu_\text{HL}(t;\mathbf{a}) \, P_\nu(t;\mathbf{a}) \, P_\mu(t;\mathbf{a}^{-1}) \,=\, \frac{\delta_{\nu\mu}}{\mathcal{W}_\nu(t)} \,, \\
        \dd\mu_\text{HL}(t;\mathbf{a}) \,=\, \dd\mu_{\mathrm{Haar}}(\mathbf{a}) \, \operatorname{PE}\big[t\big(\chi_{\bm{adj}}(\mathbf{a}) - \operatorname{rk}(\mathfrak{g})\big)\big] \,,
    \end{gathered}
\end{equation}
where $\dd\mu_{\mathrm{Haar}}$ is the Haar measure of the Lie group $G$ associated with $\mathfrak{g}$, and $\operatorname{PE}$ is the plethystic exponential. The wavefunction of a full puncture is then 
\begin{equation}\label{eqn:fullwavefunction}
    \psi_\nu(\mathbf{a}) \,=\, \mathcal{K}(\tau;\mathbf{a}) \, \widetilde{P}_\nu(\tau^2;\mathbf{a}) \,, \qquad \mathcal{K}(\tau;\mathbf{a}) \,=\, (1-\tau^2)^{\operatorname{rk}(\mathfrak{g})/2}\operatorname{PE}\big[\tau^2 \chi_{\bm{adj}}(\mathbf{a})\big] \,,
\end{equation}
where $\mathcal{K}$ is the so-called $K$-factor, $\widetilde{P}_\nu = \mathcal{W}_\nu^{1/2} P_\nu$ are the Hall--Littlewood polynomials normalized to be orthonormal under the Hall--Littlewood measure, and the $\operatorname{PE}$ in the $K$-factor is the contribution of the moment map of $\mathfrak{g}$, at order $\tau^2$. The wavefunction of a puncture labeled by any other nilpotent orbit $P$ is obtained by decomposing the Hall--Littlewood polynomial according to equation \eqref{eqn:puncturebranching} and setting the $\mathfrak{su}(2)_X$ fugacity to $\tau$, while the $K$-factor is replaced by the contribution of the highest weight components, under $\mathfrak{su}(2)_X$, of the moment map, each of which appears at order $\tau^{d_i+1}$ \cite{Gadde:2011uv,Gaiotto:2012uq}; we explain the relation between the two $K$-factors in Section \ref{sec:HLnilp}. That is,
\begin{equation}\label{eqn:Pwavefunction}
    \psi^{(P)}_\nu(\mathbf{a}) \,=\, (1-\tau^2)^{\operatorname{rk}(\mathfrak{g})/2}\,\mathcal{W}_\nu(\tau^2)^{1/2}\,\Psi^{(P)}_\nu(\tau;\mathbf{a}) \,,
\end{equation}
where we have defined the ``Hall--Littlewood block''
\begin{equation}\label{eqn:Hl-block}
    \Psi_\nu^{(P)}(\tau;\mathbf{a}) \,=\, \operatorname{PE}\bigg[\sum_i \tau^{d_i+1}\chi_{\bm{R}_i}(\mathbf{a})\bigg] \, P_\nu\big(\tau^2;\tau^{h_P}\mathbf{a}\big) \,,
\end{equation}
which depends only on $\tau$, and not on $t$ and the fugacity for $\mathfrak{su}(2)_X$ separately. Finally, the structure constants are fixed by the principal nilpotent orbit, which corresponds to the absence of a puncture, $C_\nu = 1/\psi_\nu^{(\text{prin})}$; in this case, $h_\text{prin} = 2\varrho^\vee$, where $\varrho^\vee$ is the Weyl covector of $\mathfrak{g}$, and the adjoint decomposes into the irreducible representations of $\mathfrak{su}(2)_X$ of dimensions $2\delta_j - 1$, where the $\delta_j$, $j = 1, \cdots, \operatorname{rk}(\mathfrak{g})$, are the degrees of the Casimir invariants of $\mathfrak{g}$, so that
\begin{equation}
    \Psi_\nu^{(\text{prin})}(\tau) \,=\, \frac{P_\nu\big(\tau^2;\tau^{2\varrho^\vee}\big)}{(1-\tau^2)^{\operatorname{rk}(\mathfrak{g})}\,\mathcal{W}(\tau^2)} \,, \qquad \mathcal{W}(t) \,=\, \prod_{j=1}^{\operatorname{rk}(\mathfrak{g})} \frac{1-t^{\delta_j}}{1-t} \,,
\end{equation}
with $\mathcal{W}(t)$ the Poincar\'e polynomial of the Weyl group of $\mathfrak{g}$. The specialization of the Hall--Littlewood polynomial to the principal nilpotent orbit has a closed form, which we give in Appendix \ref{appendix:HLpoly}. Putting all of this together, the Hall--Littlewood index of the class $\mathcal{S}$ theories of interest to us, $\mathcal{S}_\mathfrak{g}\langle C_{0,3} \rangle \{ P_1, P_2, P_3 \}$, is
\begin{equation}
    \mathcal{I}_\text{HL}(\tau;\mathbf{a}_1,\mathbf{a}_2,\mathbf{a}_3) \,=\, (1-\tau^2)^{\operatorname{rk}(\mathfrak{g})} \sum_{\nu}\mathcal{W}_\nu(\tau^2)\,\frac{\prod_{a=1}^3 \Psi_\nu^{(P_a)}(\tau;\mathbf{a}_a)}{\Psi^{(\text{prin})}_\nu(\tau)} \,.
\end{equation}
Using the definitions above and the specialization to the principal nilpotent orbit, the division by $\Psi^{(\text{prin})}_\nu$ can be carried out explicitly, and the index takes the form
\begin{equation}\label{eqn:HLtrinion}
    \mathcal{I}_\text{HL}
    \,=\, (1-\tau^2)^{2\operatorname{rk}(\mathfrak{g})} \sum_{\nu}
    \tau^{2\langle \nu, \varrho^\vee\rangle}\,\mathcal{W}_\nu(\tau^2)^2
    \prod_{a=1}^3 \operatorname{PE}\bigg[\sum_i
    \tau^{d^{(a)}_i+1}\chi_{\bm{R}^{(a)}_i}(\mathbf{a}_a)\bigg] \,
    P_\nu\big(\tau^2;\tau^{h_{P_a}}\mathbf{a}_a\big) \,.
\end{equation}
Here, $d^{(a)}_i$ and $\bm{R}^{(a)}_i$ are the data of the decomposition in equation \eqref{eqn:puncturebranching} for the puncture $P_a$. As a simple check of the normalization, for $\mathfrak{g} = \mathfrak{su}(2)$ with three full punctures, equation \eqref{eqn:HLtrinion} reproduces the index of the four free hypermultiplets in the trifundamental representation of $\mathfrak{su}(2)^3$. In practice, for the theories of interest to us, only finitely many $\nu$ contribute to equation \eqref{eqn:HLtrinion} up to any given order in $\tau$, and the difficulty lies in finding the branching of the plethystic exponentials and of the Hall--Littlewood polynomials under equation \eqref{eqn:puncturebranching}.

\subsection{Nilpotent Higgsing and the Index}\label{sec:HLnilp}

Before turning to the flows triggered by a homomorphism $\rho$, let us recall how a Higgs branch renormalization group flow can be implemented at the level of the superconformal index, when everything about the flow is known. Consider a flow triggered by a vacuum expectation value for a Higgs branch chiral ring operator $\mathcal{O}$, and assume that the superconformal R-symmetry of the infrared SCFT is a combination of the ultraviolet R-symmetry and of the Cartan generators of the ultraviolet flavor symmetry, so that none of the symmetries to which the index is sensitive are emergent. As $\mathcal{O}$ acquires a vacuum expectation value, it is neutral under the infrared R-symmetry. If we specialize the flavor fugacities of the ultraviolet index such that they track the infrared R-symmetry, then $\mathcal{O}$ and all of its powers contribute at the same order, and the index develops a pole. The residue at this pole, suitably normalized, is the index of the infrared SCFT, from which the free hypermultiplets that decouple along the flow have been removed \cite{Gaiotto:2012uq,Gaiotto:2012xa}.\footnote{Poles at which the fugacities are further shifted by powers of $p$ and $q$ instead lead to the index of the infrared SCFT in the presence of a surface defect \cite{Gaiotto:2012xa}; we do not need these here.} This residue prescription requires, as input, only the charges of $\mathcal{O}$, which fix both the infrared R-symmetry and the location of the pole; the decoupled modes are then determined by the residue.

Nilpotent Higgsing is the case in which all of this is under control, and in which the flow can be realized directly in class $\mathcal{S}$, as the partial closure of a puncture. Consider the class $\mathcal{S}$ theory on a sphere with three regular untwisted punctures, one of which is labeled by the nilpotent orbit $P$,
\begin{equation}
    \mathcal{T}_P \,=\, \mathcal{S}_\mathfrak{g}\langle C_{0,3} \rangle \{ P, P_2, P_3 \} \,,
\end{equation}
and write $\mathcal{T}_0$ for the theory in which $P$ is replaced by the trivial nilpotent orbit, that is, by a full puncture. Giving a nilpotent vacuum expectation value, valued in $P$, to the moment map of the $\mathfrak{g}$ flavor symmetry associated with the full puncture of $\mathcal{T}_0$ triggers a Higgs branch renormalization group flow to $\mathcal{T}_P$. As reviewed in Section \ref{sec:decoupled}, the Cartan generator of the infrared R-symmetry is $R - h_P$, and the decoupled modes are the Nambu--Goldstone modes in equation \eqref{eqn:nilpNG}, which transform as $\bigoplus_i (\bm{d}_i - \bm{1}, \bm{R}_i)$ of $\mathfrak{su}(2)_R^{\text{IR}} \oplus \mathfrak{f}_P$, in terms of the decomposition in equation \eqref{eqn:puncturebranching}. In the Hall--Littlewood limit, tracking the infrared R-symmetry amounts to setting the fugacity for $\mathfrak{su}(2)_X$ to $\tau^{-1}$, or, equivalently by the Weyl reflection of $\mathfrak{su}(2)_X$, to $\tau$, that is, to specializing the fugacities of the full puncture as $\mathbf{a} \rightarrow \tau^{h_P}\mathbf{a}$, where, on the right-hand side, $\mathbf{a}$ denotes the fugacities for $\mathfrak{f}_P$. Under this specialization, the Hall--Littlewood polynomial becomes $P_\nu(\tau^2;\tau^{h_P}\mathbf{a})$, as in the Hall--Littlewood block in equation \eqref{eqn:Hl-block}, while the $K$-factor of the full puncture decomposes, via the $\mathfrak{su}(2)$ character identity
\begin{equation}
    \tau^2 \chi_{\bm{d}}(\tau) \,=\, \tau^2 \sum_{n=0}^{d-1}\tau^{d-1-2n} \,=\, \tau^{d+1} + \tau\,\chi_{\bm{d-1}}(\tau) \,,
\end{equation}
into
\begin{equation}
    \operatorname{PE}\big[\tau^2 \chi_{\bm{adj}}(\tau^{h_P}\mathbf{a})\big] \,=\, \operatorname{PE}\bigg[\sum_i \tau^{d_i+1}\chi_{\bm{R}_i}(\mathbf{a})\bigg] \operatorname{PE}\bigg[\sum_i \tau\,\chi_{\bm{d_i-1}}(\tau)\,\chi_{\bm{R}_i}(\mathbf{a})\bigg] \,.
\end{equation}
Comparing with equations \eqref{eqn:fullwavefunction} and \eqref{eqn:Pwavefunction}, we find that the wavefunctions satisfy
\begin{equation}
    \psi_\nu(\tau^{h_P}\mathbf{a}) \,=\, \operatorname{PE}\bigg[\sum_i \tau\,\chi_{\bm{d_i-1}}(\tau)\,\chi_{\bm{R}_i}(\mathbf{a})\bigg] \, \psi^{(P)}_\nu(\mathbf{a}) \,,
\end{equation}
and, as the prefactor is independent of $\nu$, it factors out of the sum in equation \eqref{eqn:HLtrinion}:
\begin{equation}\label{eqn:ind_dec_nilp}
    \mathcal{I}_\text{HL}[\mathcal{T}_P](\tau;\mathbf{a},\mathbf{a}_2,\mathbf{a}_3) \,=\, \frac{\mathcal{I}_\text{HL}[\mathcal{T}_0](\tau;\tau^{h_P}\mathbf{a},\mathbf{a}_2,\mathbf{a}_3)}{\operatorname{PE}\Big[\sum_i \tau\,\chi_{\bm{d_i-1}}(\tau)\,\chi_{\bm{R}_i}(\mathbf{a})\Big]} \,.
\end{equation}
The denominator is precisely the contribution of the Nambu--Goldstone modes in equation \eqref{eqn:nilpNG}, graded by the infrared R-symmetry $R - h_P$ inherited from the ultraviolet: a mode in the $(d-1)$-dimensional representation of $\mathfrak{su}(2)_R^{\text{IR}}$ contributes $\tau\,\chi_{\bm{d-1}}(\tau)$. When $d_i \geq 3$, this includes terms at order $\tau^0$ or below; those at order $\tau^0$ are the components of the moment map with vanishing infrared R-charge, along which the vacuum expectation value lies, and they are responsible for the pole of the ultraviolet index at the specialized fugacities. Dividing by this factor is therefore the Hall--Littlewood counterpart of taking the residue,\footnote{The numerator and the denominator of equation \eqref{eqn:ind_dec_nilp} separately diverge at the specialized fugacities, on account of these terms at order $\tau^0$. The equation is to be understood as the limit $z \rightarrow \tau$ of the ratio in which the fugacities of the full puncture are specialized to $z^{h_P}\mathbf{a}$, with $z$ generic, and in which $\tau\,\chi_{\bm{d_i-1}}(\tau)$ is replaced by $\tau^2\big(\chi_{\bm{d_i}}(z) - z^{d_i-1}\big)$ in the denominator.} and equation \eqref{eqn:ind_dec_nilp} is the relation between the wavefunctions of the full puncture and of the puncture labeled by $P$ \cite{Gadde:2011uv,Gaiotto:2012uq}. Equivalently, in terms of the plethystic logarithm,
\begin{equation}\label{eqn:PLnilp}
    \operatorname{PL}\big[\mathcal{I}_\text{HL}[\mathcal{T}_0]\big]\Big|_{\mathbf{a} \rightarrow \tau^{h_P}\mathbf{a}} \,=\, \operatorname{PL}\big[\mathcal{I}_\text{HL}[\mathcal{T}_P]\big] + \sum_i \tau\,\chi_{\bm{d_i-1}}(\tau)\,\chi_{\bm{R}_i}(\mathbf{a}) \,,
\end{equation}
and all of the decoupled modes arise from the moment map of $\mathfrak{g}$, which contributes at order $\tau^2$ in the ultraviolet index.

This is the counterpart, for the index, of the procedure for the anomaly polynomial in Section \ref{sec:anomalies}. There, the ultraviolet anomaly polynomial is rewritten in terms of the infrared symmetries, identifying $c_2(\mathsf{R}_\text{UV}) = c_2(\mathsf{F}_X) = c_2(\mathsf{R}_\text{IR})$, and the contribution of the Nambu--Goldstone modes is subtracted, as in equation \eqref{eqn:I8-breaking-OH}. Here, the ultraviolet index is rewritten in terms of the infrared symmetries, setting the fugacity for $\mathfrak{su}(2)_X$ to $\tau$, and the contribution of the Nambu--Goldstone modes is divided out. For the Higgs branch renormalization group flows triggered by a homomorphism $\rho : \mathbb{Z}_K \rightarrow E_8$, neither the infrared R-symmetry nor the decoupled modes are known a priori. Proposal \ref{conj:ngdec} provides both, and in the next subsection we use them to formulate the analogous prescription for the index.

\subsection{Higgsing by a Homomorphism \texorpdfstring{$\rho$}{rho}}\label{sec:HLrho}

We now formulate the analogous prescription for the Higgs branch renormalization group flow from $\mathcal{O}_{N,K}$ to $\mathcal{O}_{N,K}(\rho)$, triggered by a homomorphism $\rho : \mathbb{Z}_K \rightarrow E_8$. The Hall--Littlewood index of $\mathcal{O}_{N,K}$ can be computed from its class $\mathcal{S}$ description of type $\mathfrak{su}(6(N+K))$, or from that of exceptional type when one exists, and, while the $\mathfrak{e}_8$ flavor symmetry need not be manifest, the punctures make manifest a subalgebra of the flavor symmetry of the same rank, as discussed in Section \ref{sec:OIreview}. The index therefore depends on fugacities for the whole Cartan subalgebra of $\mathfrak{e}_8$, and these are all that we need. We write the fugacities for the Cartan subalgebra of $\mathfrak{e}_8$, which is also the Cartan subalgebra of $\mathfrak{g}_0$, as $x^{\lambda_\rho^\vee}\mathbf{b}$, where $x$ is an auxiliary fugacity for the grade,\footnote{As $\lambda_\rho^\vee$ itself lies in this Cartan subalgebra, $x$ could be absorbed into $\mathbf{b}$ at this stage; it becomes an independent fugacity once $\mathbf{b}$ is restricted, as we do below, to the Cartan subalgebra of $\mathfrak{f}_\rho^{\text{vac}}$, which does not contain $\lambda_\rho^\vee$.} so that, in terms of the decomposition in equation \eqref{eqn:intrograding},
\begin{equation}
    \chi_{\bm{248}}(x^{\lambda_\rho^\vee}\mathbf{b}) \,=\, \sum_i x^{q_i}\,\chi_{\bm{R}_i}(\mathbf{b}) \,.
\end{equation}
By Proposal \ref{conj:ngdec}, the infrared R-symmetry is $R_\rho = R - \lambda_\rho^\vee$, and so, as the Hall--Littlewood index counts operators with weight $\tau^{R}$, tracking the infrared R-symmetry amounts to replacing $x \rightarrow \tau^{-1} x$: a component of grade $q$ of an operator at order $\tau^{r}$ is moved to order $\tau^{r-q}$. After this replacement, the power of $\tau$ tracks $R_\rho$, while $x$ tracks $\lambda_\rho^\vee$ alone, which is broken at an $R_\rho$-preserving vacuum; indeed, the components along which the vacuum expectation values lie are moved to order $\tau^0$, where they appear with a non-trivial power of $x$. The fugacity $x$ is therefore not a fugacity for any symmetry of the infrared SCFT, and it must be set to one. More generally, the vacuum of Proposal \ref{prop:vacuum} preserves only the subalgebra $\mathfrak{f}_\rho^{\text{vac}}$ of $\mathfrak{f}_\rho$, as discussed in Section \ref{sec:vacuum}, and so we restrict $\mathbf{b}$ to the Cartan subalgebra of $\mathfrak{f}_\rho^{\text{vac}}$. Dividing out the contribution of the decoupled modes in equation \eqref{eqn:decoupled}, exactly as in equation \eqref{eqn:ind_dec_nilp}, we are led to
\begin{equation}\label{eqn:ind_dec_rho}
    \mathcal{I}_\text{HL}[\mathcal{O}_{N,K}(\rho)](\tau;\mathbf{b},\dots) \,=\, \frac{\mathcal{I}_\text{HL}[\mathcal{O}_{N,K}](\tau;\tau^{-\lambda_\rho^\vee}\mathbf{b},\dots)}{\operatorname{PE}\Big[\sum_{q_i > 0} \tau\,\chi_{\bm{q}_i}(\tau)\,\chi_{\bm{R}_i}(\mathbf{b})\Big]} \,,
\end{equation}
where the ellipsis denotes the fugacities for the $\mathfrak{su}(K)$ flavor symmetry, which are untouched.\footnote{The nilpotent Higgsing of $\mathfrak{su}(K)$ can then be performed as in Section \ref{sec:HLnilp}, when $N$ is sufficiently large that the two Higgsings do not interfere, as discussed in Section \ref{sec:OIreview}.} As for equation \eqref{eqn:ind_dec_nilp}, the numerator and the denominator separately diverge, and equation \eqref{eqn:ind_dec_rho} is to be understood as the limit $x \rightarrow 1$ of the ratio in which $x$ is retained, that is, with $\tau^{-\lambda_\rho^\vee}$ replaced by $(x/\tau)^{\lambda_\rho^\vee}$ in the numerator, and with the contribution of a decoupled mode of grade $q_i$ multiplied by $x^{q_i}$ in the denominator. Equivalently, in terms of the plethystic logarithm,
\begin{equation}\label{eqn:PLrho}
    \operatorname{PL}\big[\mathcal{I}_\text{HL}[\mathcal{O}_{N,K}]\big]\Big|_{x \rightarrow \tau^{-1}} \,=\, \operatorname{PL}\big[\mathcal{I}_\text{HL}[\mathcal{O}_{N,K}(\rho)]\big] + \sum_{q_i > 0} \tau\,\chi_{\bm{q}_i}(\tau)\,\chi_{\bm{R}_i}(\mathbf{b}) \,.
\end{equation}
The decoupled modes arise from the components of positive grade, which transform in the representations $\bm{R}_i$, and which are moved to lower order by the shift. It is often useful to retain $x$ on the ultraviolet side as a formal label for the grade, as we do in Section \ref{sec:HLlambda2}, as it indicates which components of which operators can make up the decoupled modes: a decoupled mode of grade $q_i$ can then be written with $x^{q_i}$.\footnote{This label need not be unique: when components of different grade that transform in the same representation of $\mathfrak{f}_\rho^{\text{vac}}$ are moved to the same order by the shift, the index alone does not determine which of them makes up the decoupled mode. For the flow from $\mathcal{O}_{1,2}$ with $\lambda_2 = 1$ in Appendix \ref{app:O12flows}, for example, the decoupled mode of grade two has a component at order $\tau^2$, at which both the component of the moment map along $\lambda_\rho^\vee$, of grade zero, and the component of grade $2$ of the generator of weight four are singlets of $\mathfrak{e}_7$. The $\mathfrak{g}_2$ flavor symmetry, which is preserved by the vacuum but is not contained in $\mathfrak{e}_8$, identifies the decoupled mode with the former, which carries $x^0$ rather than $x^{2}$.} We emphasize, however, that the remainder of $\mathfrak{f}_\rho$ is an emergent symmetry of the infrared SCFT, and that the dependence of the index of $\mathcal{O}_{N,K}(\rho)$ on the associated fugacities is not captured by equation \eqref{eqn:ind_dec_rho}.

The structure of equation \eqref{eqn:PLrho} is the same as that of equation \eqref{eqn:PLnilp}, with one important difference: the decoupled modes no longer arise only from the moment map. A term of grade $q$ at order $\tau^{r}$ in the plethystic logarithm of the index of $\mathcal{O}_{N,K}$ is moved to order $\tau^{r-q}$, and so the contribution
\begin{equation}
    \tau\,\chi_{\bm{q}}(\tau) \,=\, \sum_{r = 2, 4, \dots, 2q} \tau^{r-q} \,,
\end{equation}
of a decoupled mode of grade $q$ requires components of grade $q$ at each of the orders $\tau^2, \tau^4, \cdots, \tau^{2q}$, that is, adjoint-valued generators of every even weight from $2$ to $2q$. These are precisely the towers in Conjecture \ref{conj:O1rtowers}, as explained in Section \ref{sec:towers}. When $q$ is even, the term with $r = q$ is at order $\tau^0$: these are the components with $R_\rho = 0$ of the generator of weight $q$, along which the $R_\rho$-preserving vacuum of Section \ref{sec:vacuum} lies, and, as in Section \ref{sec:HLnilp}, they are responsible for the pole of the ultraviolet index at the specialized fugacities.

From the point of view of Section \ref{sec:HLnilp}, equation \eqref{eqn:ind_dec_rho} is what the residue prescription \cite{Gaiotto:2012uq,Gaiotto:2012xa} gives if the infrared R-symmetry is $R_\rho$, with no admixture of an emergent symmetry, and if the decoupled modes are those of Proposal \ref{conj:ngdec}. Unlike for nilpotent Higgsing, however, neither of these inputs is established independently, and equation \eqref{eqn:ind_dec_rho} relies, in addition, on the vacuum expectation values lying along unobstructed directions of the Higgs branch. We therefore regard it as a consequence of Proposal \ref{conj:ngdec}, rather than as a derivation of it.

The simplest situation in which equation \eqref{eqn:ind_dec_rho} can be compared directly with equation \eqref{eqn:ind_dec_nilp} is when the $\mathfrak{e}_8$ flavor symmetry is manifest on a full puncture of a class $\mathcal{S}$ description of exceptional type, and $\lambda_\rho^\vee$ is the weighted Dynkin diagram of a nilpotent orbit $O_\rho$ of $\mathfrak{e}_8$, as in Section \ref{sec:checks}. Then $\lambda_\rho^\vee = h_P$ for the puncture $P$ labeled by $O_\rho$, the two specializations of the fugacities coincide up to the Weyl reflection of $\mathfrak{su}(2)_X$, and the two denominators differ only by the decoupled modes that are not Nambu--Goldstone modes of $O_\rho$, that is, by the vectors of positive grade that are not highest weight vectors, which are counted by equation \eqref{eqn:DHBvsdimO}. When there are no such modes, as for $\lambda_2 = 1$ and $\lambda_{2'} = 1$, the flow triggered by $\rho$ is simply the partial closure of the full puncture to $P$, and equation \eqref{eqn:ind_dec_rho} reduces to the known relation between the wavefunctions of the two punctures. When there are, equation \eqref{eqn:ind_dec_rho} asserts that the class $\mathcal{S}$ theory in which the full puncture is replaced by $P$ is not $\mathcal{O}_{N,K}(\rho)$ itself, but contains, in addition, the remaining decoupled modes; for $\lambda_3 = 1$ and $\lambda_{3'} = 1$, these are free hypermultiplets, which arise from the components of grade $3$ of the generator of weight four in the tower. We carry out this comparison for $\mathcal{O}_{1,4}$ in Section \ref{sec:HLlambda2}, and we list the indices for further homomorphisms in Appendix \ref{appendix:O14O23-breakings}. In each case, the puncture $P$ makes manifest only $\mathfrak{f}_\rho^{\text{vac}}$, and the two sides can be compared only as representations of $\mathfrak{f}_\rho^{\text{vac}}$; for $\lambda_{2'} = 1$, for example, this is $\fso(13)$, and, of the $\fso(14)$ flavor symmetry of the infrared SCFT, only this $\fso(13)$ is inherited from $\mathfrak{f}_\rho = \fso(14) \subset \fe_8$, while the remainder is emergent, as discussed in Section \ref{sec:proposedvacuum}. A similar comparison can be made when the vacuum expectation value is that of the moment map of the flavor symmetry of a puncture other than a full puncture, as we discuss for $\mathcal{O}_{1,2}$ in Appendix \ref{app:O12flows}. For a general homomorphism $\rho$, on the other hand, $\lambda_\rho^\vee$ is not the Cartan generator of any $\mathfrak{su}(2)$ subalgebra of $\mathfrak{e}_8$, and the flow is not related to the closure of a puncture.

\section{Examples from the Hall--Littlewood Index}\label{sec:HL_index}

In this section, we apply the methods of Section \ref{sec:HLmethod} to orbi-instantons whose Hall--Littlewood index we can compute to high order. We first test Conjecture \ref{conj:O1rtowers} against the Hall--Littlewood indices of $\mathcal{O}_{1,2}$ and $\mathcal{O}_{1,4}$, and the towers of the higher rank orbi-instantons against those of $\mathcal{O}_{2,3}$ and $\mathcal{O}_{3,2}$.
For $\mathcal{O}_{1,4}$, we also show that none of the generators outside of the tower can decouple along any of the flows triggered by a non-trivial homomorphism $\rho : \mathbb{Z}_4 \rightarrow E_8$, and that, when $\lambda_1 = 0$, they supply the additional flavor currents of the infrared SCFT. We then track the decoupled modes explicitly along one of these flows, with $\lambda_1 = 2$ and $\lambda_2 = 1$, and along the flow with $\lambda_1 = 0$ and $\lambda_2 = 2$. For the flows with $\lambda_1 = 0$, the enhancement of the flavor symmetry is considerably easier to see in the Hall--Littlewood index than in the anomaly polynomial: the additional flavor currents appear directly at order $\tau^2$, whereas, as we discuss in Appendix \ref{app:I8-lambda0}, the subtraction procedure of Section \ref{sec:anomalies} recovers the anomalies of the enhanced flavor symmetry only in some cases.

\subsection{Seeing the Towers in the Higgs Branch Chiral Ring}\label{sec:HLtowers}

The class $\mathcal{S}$ description of type $\mathfrak{su}(6(N+K))$ in equation \eqref{eqn:OIclassS} makes the computation of the Hall--Littlewood index of $\mathcal{O}_{N,K}$ very demanding, even for small $N$ and $K$, due to the high rank. However, for some of the orbi-instantons with small $N$ and $K$, the torus compactification also has a description as a class $\mathcal{S}$ theory of exceptional type \cite{Baume:2021qho}, of much lower rank. Even so, the computation of the Hall--Littlewood index of these exceptional class $\mathcal{S}$ theories remains a formidable task: each Hall--Littlewood polynomial in equation \eqref{eqn:HLpoly} involves a sum over the Weyl group, which has order $2\,903\,040$ for $E_7$ and $696\,729\,600$ for $E_8$, and the number of dominant weights contributing to equation \eqref{eqn:HLtrinion} grows rapidly with the order in $\tau$. We explain how we perform these computations in practice in Appendix \ref{appendix:HLpoly}. The rank one orbi-instantons that we consider are
\begin{equation}\label{eqn:O12O14classS}
    \begin{aligned}
        \mathcal{O}_{1,2} &\,\, \xrightarrow{\,\,T^2\,\,} \,\, \mathcal{S}_{\mathfrak{e}_7}\langle C_{0,3} \rangle \{ 0, 2A_2, E_7(a_1) \} \,, \\
        \mathcal{O}_{1,4} &\,\, \xrightarrow{\,\,T^2\,\,} \,\, \mathcal{S}_{\mathfrak{e}_8}\langle C_{0,3} \rangle \{ 0, A_4, E_8(a_1) \} \,.
    \end{aligned}
\end{equation}
We consider these first. For $\mathcal{O}_{1,K}$, the $\mathfrak{su}(K) \oplus \mathfrak{u}(1)$ flavor symmetry enhances to $\mathfrak{su}(K+1)$, as can be seen from the $K+1$ fundamental hypermultiplets of the $\mathfrak{su}(K)$ gauge algebra on the final $(-2)$-curve in the tensor branch configuration
\begin{equation}
    [\mathfrak{e}_8] \,1\,2\,\overset{\mathfrak{su}_2}{2}\cdots\overset{\mathfrak{su}_{K}}{2} \, [\mathfrak{su}(K+1)] \,,
\end{equation}
and so the flavor symmetry of $\mathcal{O}_{1,K}$ contains $\mathfrak{e}_8 \oplus \mathfrak{su}(K+1)$, which is the symmetry under which the generators in Conjecture \ref{conj:O1rtowers} transform. For $\mathcal{O}_{1,2}$, the punctures make manifest $\mathfrak{e}_7 \oplus \mathfrak{g}_2 \oplus \mathfrak{su}(2)$, and $\mathfrak{e}_7 \oplus \mathfrak{su}(2)$ enhances to $\mathfrak{e}_8$; in this case, the $\mathfrak{su}(3)$ flavor symmetry further enhances to $\mathfrak{g}_2$, under which the representations of $\mathfrak{su}(3)$ combine as $\bm{7} = \bm{1} \oplus \bm{3} \oplus \overline{\bm{3}}$ and $\bm{14} = \bm{8} \oplus \bm{3} \oplus \overline{\bm{3}}$. For $\mathcal{O}_{1,4}$, the full puncture makes the $\mathfrak{e}_8$ manifest, and the $A_4$ puncture carries the $\mathfrak{su}(5)$.

We compute the Hall--Littlewood index from equation \eqref{eqn:HLtrinion}, and we present it to order $\tau^{10}$ for $\mathcal{O}_{1,2}$, and to order $\tau^{14}$ for $\mathcal{O}_{1,4}$; as the index is equal to the Hilbert series of the Higgs branch, we can read off the generators of the Higgs branch chiral ring, and the relations between them, from its plethystic logarithm. At low orders, the positive terms correspond to generators and the negative terms to relations, assuming that there are no cancellations between them. For $\mathcal{O}_{1,2}$, we find\footnote{For ease of presentation, we display the plethystic logarithms only to manageable orders; the ancillary files contain them to order $\tau^{30}$ for $\mathcal{O}_{1,2}$, and to order $\tau^{40}$ for $\mathcal{O}_{1,4}$, $\mathcal{O}_{2,3}$, and $\mathcal{O}_{3,2}$. As we explain in each case below, the terms at these higher orders do not modify the comparisons that we perform.}
\begin{equation}\label{eqn:PLO12}
    \begin{aligned}
        \operatorname{PL}[\mathcal{I}_{\mathcal{O}_{1,2}}] &= \tau^{2}\big[ (\bm{248},\bm{1}) + (\bm{1},\bm{14}) \big] + \tau^{4}\big[ (\bm{248},\bm{7}) - (\bm{1},\bm{1}) \big] + \tau^{6}\big[ -(\bm{248},\bm{7}) - (\bm{1},\bm{7}) \big] \\
        &{}+ \tau^{8}\big[ (\bm{1},\bm{7}) - (\bm{27000},\bm{1}) - (\bm{30380},\bm{7}) - (\bm{3875},\bm{27}) - (\bm{248},\bm{7}) \\
        &\qquad - (\bm{248},\bm{14}) - (\bm{1},\bm{27}) - (\bm{1},\bm{1}) \big] \\
        &{}+ \tau^{10}\big[ (\bm{27000},\bm{1}) + (\bm{30380},\bm{7}-\bm{1}) 
        \\&\qquad+{} (\bm{3875},\bm{7}+\bm{27}) + (\bm{248},\bm{1}+2\,\bm{7}+\bm{14}+\bm{27}) \\
        &\qquad + (\bm{1},\bm{1}+\bm{7}+\bm{14}+\bm{27}) - (\bm{147250},\bm{14}) \big] + O(\tau^{12}) \,,
    \end{aligned}
\end{equation}
where each term is written as a representation of $\mathfrak{e}_8 \oplus \mathfrak{g}_2$, at order $\tau^{r}$, where $r$ is the $\mathfrak{su}(2)_R$ weight. Decomposing under $\mathfrak{g}_2 \supset \mathfrak{su}(3)$, the generators at orders $\tau^2$ and $\tau^4$ contain $(\bm{248}, \bm{1}, \bm{3})$ and $(\bm{248}, \bm{1}, \bm{5})$ of $\mathfrak{e}_8 \oplus \mathfrak{su}(3) \oplus \mathfrak{su}(2)_R$, which is the tower predicted by Conjecture \ref{conj:O1rtowers} for $K = 2$. The tower ends at weight $2K$: the terms at order $\tau^6$ which transform in the adjoint representation of $\mathfrak{e}_8$ appear with a negative sign, and so they are relations, rather than generators of weight six.\footnote{At order $\tau^{10}$, the plethystic logarithm contains terms of both signs, including terms which transform in the adjoint representation of $\mathfrak{e}_8$, and, as generators and relations can then cancel, we do not attempt to interpret them.} We follow the Hall--Littlewood index along the flows from $\mathcal{O}_{1,2}$ in Appendix \ref{app:O12flows}.

We now turn to $\mathcal{O}_{1,4}$, where Conjecture \ref{conj:O1rtowers} predicts a longer tower, with $K = 4$, and where we present the Hall--Littlewood index to higher order. We find
\begin{equation}\label{eqn:PLO14}
    \begin{aligned}
        \operatorname{PL}[\mathcal{I}_{\mathcal{O}_{1,4}}] &= \tau^{2}\big[ (\bm{248},\bm{1}) + (\bm{1},\bm{24}) \big] + \tau^{4}\big[ (\bm{248},\bm{1}) + (\bm{1},\bm{F}) \big] \\
        &{}+ \tau^{6}\big[ (\bm{248},\bm{1}+\bm{F}) + (\bm{1},\bm{T}) \big] + \tau^{8}\big[ (\bm{248},\bm{1}+\bm{T}) - (\bm{1},\bm{1}) \big] \\
        &{}+ \tau^{10}\big[ (\bm{3875},\bm{T}) - (\bm{248},\bm{1}) - (\bm{1},\bm{1}+\bm{F}+\bm{T}) \big] \\
        &{}- \tau^{12}\big[ 3\,(\bm{248},\bm{T}) + \big((\bm{248},\bm{1}) + (\bm{1},\bm{1})\big) \otimes \big((\bm{248},\bm{1}) + 2\,(\bm{1},\bm{F})\big) \\
        &\qquad + \big((\bm{3875},\bm{1}) + (\bm{1},\bm{1})\big) \otimes (\bm{1},\bm{S}) + (\bm{1},\bm{1}+\wedge^2\bm{F}) \big] \\
        &{}- \tau^{14}\big[ (\bm{248},\bm{1}) \otimes \big((\bm{248},\bm{1}) + 2\,(\bm{1},\bm{1})\big) \otimes (\bm{1},\bm{1}+\bm{F}+\bm{T}) + (\bm{248},\bm{1}) \\
        &\qquad + \big(2\,(\bm{248},\bm{1}) + (\bm{1},\bm{1})\big) \otimes (\bm{1},\bm{24}) + (\bm{248},\bm{F}\otimes\bm{T}) + (\bm{1},\bm{T}_3) \\
        &\qquad + \big((\bm{3875},\bm{1}) + (\bm{1},\bm{1})\big) \otimes (\bm{1},\bm{F}\otimes\bm{T}-\bm{T}_3) \big] + O(\tau^{16}) \,,
    \end{aligned}
\end{equation}
where each term is now written as a representation of $\mathfrak{e}_8 \oplus \mathfrak{su}(5)$, and we have defined
\begin{equation}
    \bm{F} = \bm{5} + \overline{\bm{5}} \,, \qquad
    \bm{T} = \bm{10} + \overline{\bm{10}} \,, \qquad
    \bm{S} = \bm{15} + \overline{\bm{15}} \,, \qquad
    \bm{T}_3 = \bm{45} + \overline{\bm{45}} \,.
\end{equation}
At orders $\tau^2$, $\tau^4$, $\tau^6$, and $\tau^8$, we find generators in the representations $(\bm{248}, \bm{1}, \bm{3})$, $(\bm{248}, \bm{1}, \bm{5})$, $(\bm{248}, \bm{1}, \bm{7})$, and $(\bm{248}, \bm{1}, \bm{9})$ of $\mathfrak{e}_8 \oplus \mathfrak{su}(5) \oplus \mathfrak{su}(2)_R$, and there are no further generators of this form up to order $\tau^{14}$. This is precisely the tower predicted by Conjecture \ref{conj:O1rtowers} for $K = 4$, with even weights from $2$ to $8$, and, as for $\mathcal{O}_{1,2}$, the tower ends at weight $2K$.

In both cases, we also find adjoint-valued generators that transform non-trivially under $\mathfrak{su}(K+1)$. For $\mathcal{O}_{1,4}$, these are $(\bm{248}, \bm{5} \oplus \overline{\bm{5}}, \bm{7})$ and $(\bm{248}, \bm{10} \oplus \overline{\bm{10}}, \bm{9})$, at orders $\tau^6$ and $\tau^8$, and, for $\mathcal{O}_{1,2}$, the generators at order $\tau^4$ contain $(\bm{248}, \bm{3} \oplus \overline{\bm{3}}, \bm{5})$. We observe that, in both cases, the $\mathfrak{su}(K+1)$-charged adjoint-valued generators up to weight $2K$ take the form
\begin{equation}\label{eqn:sucharged}
    \bigoplus_{p=1}^{\lfloor (K+1)/2 \rfloor} \, \big(\bm{248}, \wedge^p (\bm{K+1}) \oplus \wedge^{K+1-p} (\bm{K+1}), \bm{K + 2p + 1}\big) \,,
\end{equation}
of $\mathfrak{e}_8 \oplus \mathfrak{su}(K+1) \oplus \mathfrak{su}(2)_R$, where the sum contains only a single copy of $\wedge^{p}(\bm{K+1})$ when $2p = K + 1$; it would be interesting to test whether this pattern persists for larger $K$. The pattern does extend to $K = 1$: the Higgs branch of $\mathcal{O}_{1,1}$, which is the rank two E-string, is the reduced moduli space of two $E_8$ instantons, whose generators are $(\bm{248}, \bm{1}, \bm{3})$ and $(\bm{1}, \bm{3}, \bm{3})$, at order $\tau^2$, and $(\bm{248}, \bm{2}, \bm{4})$, at order $\tau^3$ \cite{Hanany:2012dm}. The first of these is the tower of Conjecture \ref{conj:O1rtowers} for $K = 1$, which consists only of the moment map, and the last is equation \eqref{eqn:sucharged} with $p = 1$. As discussed in Section \ref{sec:towers}, such generators are not required by Proposal \ref{conj:ngdec}, but they are constrained by it: none of their components can belong to a decoupled multiplet, and so they must satisfy equation \eqref{eqn:nontowerbound}, which, for adjoint-valued generators, holds for every $\rho$ with $\lambda_1 \neq 0$ provided that $r \geq K + 1$, and for every $\rho$ with $\lambda_1 = 0$ provided that $r \geq K + 2$. The generators in equation \eqref{eqn:sucharged} have $r = K + 2p \geq K + 2$, and so they are consistent with this bound for every $p$ and for every $\rho$; they saturate it when $p = 1$ and $\lambda_1 = 0$, as we see explicitly in Section \ref{sec:HLZ2}.

The remaining generators outside of the tower transform either trivially under $\mathfrak{e}_8$ or in larger representations of $\mathfrak{e}_8$, and they are constrained by equation \eqref{eqn:nontowerbound} in the same way. For $\mathcal{O}_{1,4}$, there are four non-trivial homomorphisms $\rho : \mathbb{Z}_4 \rightarrow E_8$ with $\lambda_1 \neq 0$, for which a single one of $\lambda_2$, $\lambda_3$, $\lambda_{2'}$, or $\lambda_{3'}$ is non-zero and equal to one. For these, the largest grade in the $\bm{248}$ is $2$, $3$, $2$, and $3$, respectively, and the largest grade in the $\bm{3875}$ is $2$, $4$, $4$, and $5$. The $\mathfrak{e}_8$-singlet generators, $(\bm{1}, \bm{24})$, $(\bm{1}, \bm{F})$, and $(\bm{1}, \bm{T})$, at orders $\tau^2$, $\tau^4$, and $\tau^6$, have $q_{\max} = 0$ and satisfy equation \eqref{eqn:nontowerbound} trivially, and the generator $(\bm{3875}, \bm{T})$ at order $\tau^{10}$, which has $r = 10$, satisfies it for each of the four homomorphisms. The closest to violating the bound are thus the $(\bm{248}, \bm{F})$ for $\lambda_3 = 1$ and $\lambda_{3'} = 1$, whose components all have $R_\rho \geq 3$. The relations, up to order $\tau^{14}$, are similarly harmless: the most constraining of them arise from $\bm{248} \otimes \bm{248}$ at order $\tau^{12}$, which contains the $\bm{27000}$, whose largest grade is twice that of the $\bm{248}$, and so all of their components have $R_\rho \geq 6$. Up to this order, therefore, the only components of the Higgs branch chiral ring generators of $\mathcal{O}_{1,4}$ with $R_\rho \leq 1$, along any of the four flows, are those of the tower, and these assemble into the decoupled modes of Proposal \ref{conj:ngdec}, as we see explicitly for $\lambda_1 = 2$ and $\lambda_2 = 1$ in Section \ref{sec:HLlambda2}. In particular, there are no candidate decoupled modes charged under $\mathfrak{su}(5)$, or arising from representations of $\mathfrak{e}_8$ other than the adjoint.

The five remaining non-trivial homomorphisms $\rho : \mathbb{Z}_4 \rightarrow E_8$ have $\lambda_1 = 0$, and we list them in Table \ref{tbl:Z4lambda0}. For each of them, the largest grade in the $\bm{248}$ is four, and so the components of the generators outside of the tower all have $R_\rho \geq 2$; the decoupled modes can therefore, once again, arise only from the tower. The bound in equation \eqref{eqn:nontowerbound} is now saturated, as anticipated in Section \ref{sec:towers}. The components of grade $4$ of the generators $(\bm{248}, \bm{F})$ at order $\tau^6$ have $R_\rho = 2$, and, for $\lambda_{2'} = 2$, where the largest grade in the $\bm{3875}$ is eight, so does the component of grade $8$ of the generator $(\bm{3875}, \bm{T})$ at order $\tau^{10}$. After the replacement $x \rightarrow \tau^{-1} x$ of Section \ref{sec:HLrho}, these components appear at order $\tau^2$, together with the components of grade zero of the moment maps of $\mathfrak{e}_8$ and of $\mathfrak{su}(5)$, and so they must be flavor currents of the infrared SCFT. This is exactly what is required. As the quivers of the infrared SCFTs are short, their flavor symmetries, which we read off from the tensor branch configurations in Table \ref{tbl:Z4lambda0}, are enhanced, and, in each of the five cases, the terms at order $\tau^2$ that remain once the decoupled modes are removed agree with the adjoint representation of the enhanced flavor symmetry, while no terms remain at lower order.\footnote{As in Section \ref{sec:HLrho}, the comparison is as representations of $\mathfrak{f}_\rho^{\text{vac}} \oplus \mathfrak{su}(5)$. The relations in equation \eqref{eqn:PLO14} contribute only at order $\tau^4$ or higher, as do the terms at orders $\tau^{16}$ to $\tau^{40}$, which we do not display.} The clearest example is $\lambda_{2'} = 2$, for which the tensor branch of the infrared SCFT consists of a single $(-1)$-curve supporting an $\mathfrak{sp}(2)$ gauge algebra, and the twelve fundamental hypermultiplets are rotated by an $\mathfrak{so}(24)$ flavor symmetry. Under $\mathfrak{so}(24) \rightarrow \mathfrak{so}(14) \oplus \mathfrak{su}(5) \oplus \mathfrak{u}(1)$, the adjoint representation decomposes as
\begin{equation}\label{eqn:so24adj}
    \bm{276} \,\rightarrow\, (\bm{91},\bm{1}) \oplus (\bm{1},\bm{1}) \oplus (\bm{1},\bm{24}) \oplus (\bm{14},\bm{F}) \oplus (\bm{1},\bm{T}) \,,
\end{equation}
where we have suppressed the $\mathfrak{u}(1)$ charges, and where, as only $\mathfrak{so}(13) \subset \mathfrak{so}(14)$ is preserved by the vacuum, the terms are compared after restriction to $\mathfrak{so}(13)$. The first three terms are the components of grade zero of the moment maps, as the semisimple part of $\mathfrak{g}_0$ is $\mathfrak{so}(14)$; the fourth arises from $(\bm{248},\bm{F})$, as $\mathfrak{g}_{4}$ is the $\bm{14}$ of $\mathfrak{so}(14)$; and the last arises from $(\bm{3875},\bm{T})$. The flavor currents of the infrared SCFT are thus assembled from generators at three different orders in the ultraviolet Higgs branch chiral ring, one of which does not transform in the adjoint representation of $\mathfrak{e}_8$. We follow the flow with $\lambda_2 = 2$ to higher order in Section \ref{sec:HLZ2}.

\begin{table}[t]
    \centering
    \small
    \renewcommand{\arraystretch}{1.4}
    \begin{tabular}{ccccc}
        \toprule
        Non-zero $\lambda_i$ & $\mathfrak{f}_\rho$ & Tensor branch & Flavor symmetry & $\mathfrak{g}_{4}$ \\\midrule
        $\lambda_2 = 2$ & $\mathfrak{e}_7 \oplus \mathfrak{su}(2)$ & $1\,\overset{\mathfrak{su}_2}{2}\,\overset{\mathfrak{su}_4}{2}$ & $\mathfrak{e}_7 \oplus \mathfrak{su}(6)$ & $\bm{1}$ \\
        $\lambda_2 = \lambda_{2'} = 1$ & $\mathfrak{so}(12) \oplus \mathfrak{su}(2)$ & $\overset{\mathfrak{sp}_1}{1}\,\overset{\mathfrak{su}_4}{2}$ & $\mathfrak{so}(12) \oplus \mathfrak{su}(6) \oplus \mathfrak{u}(1)$ & $\bm{1}$ \\
        $\lambda_4 = 1$ & $\mathfrak{su}(4) \oplus \mathfrak{so}(10)$ & $1\,\overset{\mathfrak{su}_4}{2}$ & $\mathfrak{so}(10) \oplus \mathfrak{su}(8)$ & $(\bm{3}, \bm{1})$ \\
        $\lambda_{4'} = 1$ & $\mathfrak{su}(8) \oplus \mathfrak{su}(2)$ & $\overset{\mathfrak{su}_4}{1}$ & $\mathfrak{su}(12) \oplus \mathfrak{su}(2)$ & $(\bm{7}, \bm{1})$ \\
        $\lambda_{2'} = 2$ & $\mathfrak{so}(16)$ & $\overset{\mathfrak{sp}_2}{1}$ & $\mathfrak{so}(24)$ & $\bm{14}$ \\\bottomrule
    \end{tabular}
    \caption{The five homomorphisms $\rho : \mathbb{Z}_4 \rightarrow E_8$ with $\lambda_1 = 0$, together with the tensor branch configuration and the flavor symmetry of $\mathcal{O}_{1,4}(\rho)$. The last column is $\mathfrak{g}_{4}$, as a representation of the semisimple part of $\mathfrak{g}_0$, which is $\mathfrak{e}_7$, $\mathfrak{so}(12)$, $\mathfrak{su}(3) \oplus \mathfrak{so}(10)$, $\mathfrak{su}(7) \oplus \mathfrak{su}(2)$, and $\mathfrak{so}(14)$, respectively; the components of grade $4$ of the generators $(\bm{248}, \bm{F})$ provide the flavor currents $(\mathfrak{g}_{4}, \bm{F})$ of the infrared SCFT.}
    \label{tbl:Z4lambda0}
\end{table}

We can also test the towers of the orbi-instantons of higher rank. As explained in Section \ref{sec:towers}, $\mathcal{O}_{N,K}$ is obtained from $\mathcal{O}_{1,N+K-1}$ by the nilpotent Higgsing of the $\mathfrak{su}(N+K)$ flavor symmetry associated with the orbit $[N, 1^K]$, and we expect that the tower of $\mathcal{O}_{1,N+K-1}$ gives rise to adjoint-valued operators of $\mathcal{O}_{N,K}$ with all even weights from $2$ to $2(N+K-1)$. For $N + K = 5$, two such theories also have class $\mathcal{S}$ descriptions of type $\mathfrak{e}_8$ \cite{Baume:2021qho}:
\begin{equation}\label{eqn:O23O32classS}
    \begin{aligned}
        \mathcal{O}_{2,3} &\,\, \xrightarrow{\,\,T^2\,\,} \,\, \mathcal{S}_{\mathfrak{e}_8}\langle C_{0,3} \rangle \{ 0, A_4 + A_1, E_8(a_1) \} \,, \\
        \mathcal{O}_{3,2} &\,\, \xrightarrow{\,\,T^2\,\,} \,\, \mathcal{S}_{\mathfrak{e}_8}\langle C_{0,3} \rangle \{ 0, A_4 + A_2, E_8(a_1) \} \,,
    \end{aligned}
\end{equation}
which differ from that of $\mathcal{O}_{1,4}$ in equation \eqref{eqn:O12O14classS} only in the puncture that carries the $\mathfrak{su}(5)$ flavor symmetry, in accordance with the nilpotent Higgsing of $\mathfrak{su}(5)$. The flavor symmetry of $\mathcal{O}_{2,3}$ is $\mathfrak{e}_8 \oplus \mathfrak{su}(3) \oplus \mathfrak{u}(1)$, while, for $\mathcal{O}_{3,2}$, the $\mathfrak{u}(1)$ enhances to $\mathfrak{su}(2)$ \cite{Baume:2021qho}, and the flavor symmetry is $\mathfrak{e}_8 \oplus \mathfrak{su}(2) \oplus \mathfrak{su}(2)$. Setting the $\mathfrak{u}(1)$ fugacity to one for $\mathcal{O}_{2,3}$, we find
\begin{equation}\label{eqn:PLO23}
    \begin{aligned}
        \operatorname{PL}[\mathcal{I}_{\mathcal{O}_{2,3}}] &= \tau^{2}\big[ (\bm{248},\bm{1}) + (\bm{1},\bm{8}) + (\bm{1},\bm{1}) \big] + \tau^{3}\big[ 2\,(\bm{1},\bm{1}) + (\bm{1},\bm{3}+\overline{\bm{3}}) \big] \\
        &{}+ \tau^{4}\big[ (\bm{248},\bm{1}) + (\bm{1},\bm{1}) + (\bm{1},\bm{3}+\overline{\bm{3}}) \big] + \tau^{5}\big[ 2\,(\bm{248},\bm{1}) + 2\,(\bm{1},\bm{1}) + (\bm{1},\bm{3}+\overline{\bm{3}}) \big] \\
        &{}+ \tau^{6}\big[ (\bm{248},\bm{1}+\bm{3}+\overline{\bm{3}}) + 2\,(\bm{1},\bm{1}) + (\bm{1},\bm{3}+\overline{\bm{3}}) \big] \\
        &{}+ \tau^{7}\big[ (\bm{248},2\cdot\bm{1}+\bm{3}+\overline{\bm{3}}) + (\bm{1},\bm{3}+\overline{\bm{3}}) \big] + \tau^{8}\big[ (\bm{248},3\cdot\bm{1}+\bm{3}+\overline{\bm{3}}) - (\bm{1},\bm{1}) \big] \\
        &{}+ \tau^{9}\big[ (\bm{3875},\bm{3}+\overline{\bm{3}}) + (\bm{248},\bm{3}+\overline{\bm{3}}) - 2\,(\bm{1},\bm{1}) - (\bm{1},\bm{3}+\overline{\bm{3}}) \big] \\
        &{}+ \tau^{10}\big[ (\bm{3875},\bm{3}+\overline{\bm{3}}) - (\bm{248},\bm{1}) - 6\,(\bm{1},\bm{1}) - 2\,(\bm{1},\bm{3}+\overline{\bm{3}}) \big] + O(\tau^{11}) \,,
    \end{aligned}
\end{equation}
where each term is written as a representation of $\mathfrak{e}_8 \oplus \mathfrak{su}(3)$,\footnote{We give the terms up to order $\tau^{14}$ in equation \eqref{eq:index_O23_full}.} and
\begin{equation}\label{eqn:PLO32}
    \begin{aligned}
        \operatorname{PL}[\mathcal{I}_{\mathcal{O}_{3,2}}] &= \tau^{2}\big[ (\bm{248},\bm{1},\bm{1}) + (\bm{1},\bm{3},\bm{1}) + (\bm{1},\bm{1},\bm{3}) \big] + \tau^{4}\big[ (\bm{248},\bm{1},\bm{3}) + (\bm{1},\bm{1},\bm{5}) \\
        &\qquad + (\bm{1},\bm{2},\bm{6}) \big] + \tau^{6}\big[ (\bm{248},\bm{1},\bm{5}) + (\bm{248},\bm{2},\bm{4}) + (\bm{1},\bm{1},\bm{7}) + (\bm{1},\bm{2},\bm{2}) \big] \\
        &{}+ \tau^{8}\big[ (\bm{3875},\bm{2},\bm{2}) + (\bm{248},\bm{1},\bm{7}) + (\bm{248},\bm{2},\bm{2}) - (\bm{1},\bm{1},\bm{1}) - (\bm{1},\bm{1},\bm{5}) \big] \\
        &{}- \tau^{10}\big[ (\bm{3875},\bm{2},\bm{2}) + (\bm{248},\bm{1},\bm{3}+\bm{5}+\bm{7}) + (\bm{248},\bm{2},2\cdot\bm{2}+\bm{4}) \\
        &\qquad + (\bm{1},\bm{1},\bm{3}+\bm{5}+2\cdot\bm{7}) + (\bm{1},\bm{2},2\cdot\bm{2}+\bm{4}+\bm{6}) \big] + O(\tau^{12}) \,,
    \end{aligned}
\end{equation}
where each term is written as a representation of $\mathfrak{e}_8 \oplus \mathfrak{su}(2) \oplus \mathfrak{su}(2)$, with the second $\mathfrak{su}(2)$ the enhancement of the $\mathfrak{u}(1)$. We collect the adjoint-valued generators in Table \ref{tbl:adjgens}, together with those of $\mathcal{O}_{1,4}$. In both cases, there are adjoint-valued generators at orders $\tau^2$, $\tau^4$, $\tau^6$, and $\tau^8$ with components that are neutral under the flavor symmetry other than $\mathfrak{e}_8$, that is, adjoint-valued operators of all even weights from $2$ to $2(N + K - 1) = 8$, as expected. In fact, all of the adjoint-valued generators in Table \ref{tbl:adjgens} are those obtained from the adjoint-valued generators of $\mathcal{O}_{1,4}$, including the $\mathfrak{su}(5)$-charged generators in equation \eqref{eqn:sucharged}, by decomposing $\mathfrak{su}(5)$ according to the orbit $[N, 1^K]$ and setting the fugacity of the associated $\mathfrak{su}(2)_X$ to $\tau$, as for the nilpotent Higgsing of a puncture in Section \ref{sec:HLnilp}. For example, for $\mathcal{O}_{3,2}$, $\bm{5} \rightarrow (\bm{3}, \bm{1}) \oplus (\bm{1}, \bm{2})$ under $\mathfrak{su}(2)_X \oplus \mathfrak{su}(2)$, and the triplet of the enhanced $\mathfrak{su}(2)$ at order $\tau^4$ is made up of the generator of weight four in the tower, together with the components of lowest weight under $\mathfrak{su}(2)_X$ of $(\bm{248}, \bm{5} \oplus \overline{\bm{5}}, \bm{7})$. The towers of $\mathcal{O}_{2,3}$ and $\mathcal{O}_{3,2}$ are thus inherited from that of $\mathcal{O}_{1,4}$, as anticipated in Section \ref{sec:towers}, and the $\mathfrak{su}(5)$-charged generators of $\mathcal{O}_{1,4}$ are necessary to account for the remaining adjoint-valued generators.

\begin{table}
    \centering
    \renewcommand{\arraystretch}{1.3}
    \begin{tabular}{cccc}
        \toprule
        Order & $\mathcal{O}_{1,4}$ & $\mathcal{O}_{2,3}$ & $\mathcal{O}_{3,2}$ \\
        \midrule
        $\tau^2$ & $\bm{1}$ & $\bm{1}$ & $(\bm{1}, \bm{1})$ \\
        $\tau^3$ & -- & -- & -- \\
        $\tau^4$ & $\bm{1}$ & $\bm{1}$ & $(\bm{1}, \bm{3})$ \\
        $\tau^5$ & -- & $2 \cdot \bm{1}$ & -- \\
        $\tau^6$ & $\bm{1} \oplus \bm{5} \oplus \overline{\bm{5}}$ & $\bm{1} \oplus \bm{3} \oplus \overline{\bm{3}}$ & $(\bm{1}, \bm{5}) \oplus (\bm{2}, \bm{4})$ \\
        $\tau^7$ & -- & $2 \cdot \bm{1} \oplus \bm{3} \oplus \overline{\bm{3}}$ & -- \\
        $\tau^8$ & $\bm{1} \oplus \bm{10} \oplus \overline{\bm{10}}$ & $3 \cdot \bm{1} \oplus \bm{3} \oplus \overline{\bm{3}}$ & $(\bm{1}, \bm{7}) \oplus (\bm{2}, \bm{2})$ \\
        $\tau^9$ & -- & $\bm{3} \oplus \overline{\bm{3}}$ & -- \\
        \bottomrule
    \end{tabular}
    \caption{The adjoint-valued generators of $\mathcal{O}_{1,4}$, $\mathcal{O}_{2,3}$, and $\mathcal{O}_{3,2}$ that appear in the plethystic logarithm of the Hall--Littlewood index up to order $\tau^9$. Each entry is the representation of $\mathfrak{su}(5)$, $\mathfrak{su}(3)$, and $\mathfrak{su}(2) \oplus \mathfrak{su}(2)$, respectively, which is tensored with the $\bm{248}$ of $\mathfrak{e}_8$; for $\mathcal{O}_{3,2}$, the second $\mathfrak{su}(2)$ is the enhancement of the $\mathfrak{u}(1)$.}
    \label{tbl:adjgens}
\end{table}

\subsection{Higgsing \texorpdfstring{$\mathcal{O}_{1,4}$ with $\lambda_1 = 2$ and $\lambda_2 = 1$}{O₁,₄ with λ₁ = 2 and λ₂ = 1}}\label{sec:HLlambda2}

We now apply the prescription of Section \ref{sec:HLrho}, following the Hall--Littlewood index along one of the flows from $\mathcal{O}_{1,4}$, and tracking explicitly how the decoupled modes of Proposal \ref{conj:ngdec} arise from the ultraviolet Higgs branch chiral ring. As we saw in Section \ref{sec:HLtowers}, there are four non-trivial homomorphisms $\rho : \mathbb{Z}_4 \rightarrow E_8$ with $\lambda_1 \neq 0$; we collect their flavor symmetries and decoupled modes in Table \ref{tab:O14allowednoe}. Here, we consider only the homomorphism with $\lambda_1 = 2$ and $\lambda_2 = 1$, for which $\mathfrak{f}_\rho = \mathfrak{e}_7$, and we treat the other three in Appendix \ref{appendix:O14O23-breakings}.
\begin{table}[t]
    \centering
    \small
    \renewcommand{\arraystretch}{1.4}
    \begin{tabular}{ccc}
        \toprule
        Non-zero $\lambda_i$ & $\mathfrak{f}_\rho \oplus \mathfrak{u}(1)$ & Decoupled modes \\\midrule
        $\lambda_1 = 2$, $\lambda_2 = 1$ & $\mathfrak{e}_7 \oplus \mathfrak{u}(1)$ & $(\bm{1}, \bm{56}) \oplus (\bm{2}, \bm{1})$ \\
        $\lambda_1 = 1$, $\lambda_3 = 1$ & $\mathfrak{su}(2) \oplus \mathfrak{e}_6 \oplus \mathfrak{u}(1)$ & $(\bm{1}, \bm{2}, \overline{\bm{27}}) \oplus (\bm{2}, \bm{1}, \bm{27}) \oplus (\bm{3}, \bm{2}, \bm{1})$ \\
        $\lambda_1 = 2$, $\lambda_{2'} = 1$ & $\mathfrak{so}(14) \oplus \mathfrak{u}(1)$ & $(\bm{1}, \overline{\bm{64}}) \oplus (\bm{2}, \bm{14})$ \\
        $\lambda_1 = 1$, $\lambda_{3'} = 1$ & $\mathfrak{su}(8) \oplus \mathfrak{u}(1)$ & $(\bm{1}, \bm{56}) \oplus (\bm{2}, \overline{\bm{28}}) \oplus (\bm{3}, \bm{8})$ \\\bottomrule
    \end{tabular}
    \caption{The four non-trivial homomorphisms $\rho : \mathbb{Z}_4 \rightarrow E_8$ with $\lambda_1 \neq 0$, the subalgebra $\mathfrak{g}_0 = \mathfrak{f}_\rho \oplus \mathfrak{u}(1)$ of degree zero of the grading that they induce, and the decoupled modes of Proposal \ref{conj:ngdec}, as representations of $\mathfrak{su}(2)_R^{\text{IR}} \oplus \mathfrak{f}_\rho$, as in Table \ref{tbl:decoupled1}.}
    \label{tab:O14allowednoe}
\end{table}

For $\lambda_1 = 2$ and $\lambda_2 = 1$, the vacuum of Proposal \ref{prop:vacuum} preserves the whole of $\mathfrak{f}_\rho = \mathfrak{e}_7$, and the decoupled modes are $(\bm{1}, \bm{56}) \oplus (\bm{2}, \bm{1})$, as listed in Table \ref{tab:O14allowednoe}. The tensor branch configuration of the infrared SCFT is
\begin{equation}
    \mathcal{O}_{1,4}(\rho) : \quad [\mathfrak{e}_7] \, 1 \, \underset{[1]}{\overset{\mathfrak{su}_2}{2}} \, \overset{\mathfrak{su}_3}{2} \, \overset{\mathfrak{su}_4}{2} \, [\mathfrak{su}(5)] \,,
\end{equation}
and its flavor symmetry is $\mathfrak{e}_7 \oplus \mathfrak{su}(5) \oplus \mathfrak{u}(1)$. Its torus compactification also has a description as a class $\mathcal{S}$ theory of type $\mathfrak{e}_8$ \cite{Baume:2021qho},
\begin{equation}
    \mathcal{O}_{1,4}(\rho) \,\, \xrightarrow{\,\,T^2\,\,} \,\, \mathcal{S}_{\mathfrak{e}_8}\langle C_{0,3} \rangle \{ A_1, A_4, E_8(a_1) \} \,,
\end{equation}
which differs from that of $\mathcal{O}_{1,4}$ in equation \eqref{eqn:O12O14classS} only in that the full puncture is replaced by the $A_1$ puncture, whose flavor symmetry is $\mathfrak{e}_7$. As explained at the end of Section \ref{sec:HLrho}, this is the partial closure of the full puncture associated with the minimal nilpotent orbit of $\mathfrak{e}_8$, with $h_P = \lambda_\rho^\vee$, and the agreement that we find below is therefore guaranteed by the relation between the wavefunctions of the two punctures. We nevertheless present it in detail, as it is a non-trivial check on the two indices, which we compute independently, and as it shows explicitly which components of which ultraviolet operators make up the decoupled modes. We compute the Hall--Littlewood index of the infrared SCFT directly from equation \eqref{eqn:HLtrinion}; setting the fugacity for the $\mathfrak{u}(1)$ to one, we find
\begin{equation}\label{eqn:PLO14l2}
    \begin{aligned}
        \operatorname{PL}[\mathcal{I}_{\mathcal{O}_{1,4}(\rho)}] &= \tau^{2}\big[ (\bm{133},\bm{1}) + (\bm{1},\bm{1}) + (\bm{1},\bm{24}) \big] + 2\,\tau^{3}\,(\bm{56},\bm{1}) \\
        &{}+ \tau^{4}\big[ (\bm{133},\bm{1}) + (\bm{1},3\cdot\bm{1}+2\,\bm{F}) \big] + \tau^{5}\,(\bm{56},2\cdot\bm{1}+\bm{F}) \\
        &{}+ \tau^{6}\big[ (\bm{133},\bm{1}+\bm{F}) + (\bm{1},3\cdot\bm{1}+\bm{F}+2\,\bm{T}) \big] + \tau^{7}\,(\bm{56},2\cdot\bm{1}+\bm{F}+\bm{T}) \\
        &{}+ \tau^{8}\big[ (\bm{133},\bm{1}+2\,\bm{T}) + (\bm{1},\bm{F}+\bm{T}-\bm{1}) \big] \\
        &{}+ \tau^{9}\big[ (\bm{912},\bm{T}) + 2\,(\bm{56},\bm{T}-\bm{1}) \big] \\
        &{}+ \tau^{10}\big[ (\bm{133}+\bm{1539},\bm{T}) - (\bm{56},\bm{1}) \otimes (\bm{56},\bm{1}) \\
        &\qquad - (\bm{133},3\cdot\bm{1}+\bm{S}) - (\bm{1},5\cdot\bm{1}+4\,\bm{F}+3\,\bm{T}) \big] + O(\tau^{11}) \,,
    \end{aligned}
\end{equation}
where each term is written as a representation of $\mathfrak{e}_7 \oplus \mathfrak{su}(5)$, and $\bm{F}$, $\bm{T}$, and $\bm{S}$ are as in equation \eqref{eqn:PLO14}.

We now obtain this from the Hall--Littlewood index of $\mathcal{O}_{1,4}$ in equation \eqref{eqn:PLO14}. Under $\mathfrak{e}_8 \rightarrow \mathfrak{e}_7 \oplus \mathfrak{u}(1)$, the representations that appear there decompose as
\begin{equation}
    \begin{aligned}
        \bm{248} &\,\rightarrow\, \bm{133} \oplus (x + x^{-1})\,\bm{56} \oplus (x^2 + 1 + x^{-2})\,\bm{1} \,, \\
        \bm{3875} &\,\rightarrow\, \bm{1539} \oplus \bm{1} \oplus (x + x^{-1})\,(\bm{912} \oplus \bm{56}) \oplus (x^2 + 1 + x^{-2})\,\bm{133} \,,
    \end{aligned}
\end{equation}
where we have introduced an auxiliary fugacity $x$ for the grade induced by $\lambda_\rho^\vee$, rather than for the $\mathfrak{u}(1)$ charge. Organizing the plethystic logarithm of the index of $\mathcal{O}_{1,4}$ in equation \eqref{eqn:PLO14} by grade, we find
\begin{equation}\label{eqn:PLO14branch}
    \operatorname{PL}[\mathcal{I}_{\mathcal{O}_{1,4}}] \,=\, \sum_{q=-4}^{4} x^q\, \mathcal{P}_q + \cdots \,, \qquad \mathcal{P}_{-q} = \mathcal{P}_q \,,
\end{equation}
where
\begin{equation}\label{eqn:PLO14grades}
    \begin{aligned}
        \mathcal{P}_0 &= \tau^{2}\big[ (\bm{133},\bm{1}) + (\bm{1},\bm{1}) + (\bm{1},\bm{24}) \big] + \tau^{4}\big[ (\bm{133},\bm{1}) + (\bm{1},\bm{1}+\bm{F}) \big] \\
        &\quad + \tau^{6}\big[ (\bm{133},\bm{1}+\bm{F}) + (\bm{1},\bm{1}+\bm{F}+\bm{T}) \big] + \tau^{8}\big[ (\bm{133},\bm{1}+\bm{T}) + (\bm{1},\bm{T}) \big] \\
        &\quad + \tau^{10}\big[ (\bm{133},\bm{T}) + (\bm{1539},\bm{T}) - (\bm{133},\bm{1}) - (\bm{1},2\cdot\bm{1}+\bm{F}) \big] + O(\tau^{12}) \,, \\
        \mathcal{P}_1 &= (\tau^{2} + \tau^{4})\,(\bm{56},\bm{1}) + \tau^{6}\,(\bm{56},\bm{1}+\bm{F}) + \tau^{8}\,(\bm{56},\bm{1}+\bm{T}) \\
        &\quad + \tau^{10}\big[ (\bm{912},\bm{T}) + (\bm{56},\bm{T}) - (\bm{56},\bm{1}) \big] + O(\tau^{12}) \,, \\
        \mathcal{P}_2 &= (\tau^{2} + \tau^{4})\,(\bm{1},\bm{1}) + \tau^{6}\,(\bm{1},\bm{1}+\bm{F}) + \tau^{8}\,(\bm{1},\bm{1}+\bm{T}) \\
        &\quad + \tau^{10}\big[ (\bm{133},\bm{T}) - (\bm{1},\bm{1}) \big] + O(\tau^{12}) \,, \\
        \mathcal{P}_3 &= -2\,\tau^{12}\,(\bm{56},\bm{1}) + O(\tau^{14}) \,, \\
        \mathcal{P}_4 &= -\tau^{12}\,(\bm{1},\bm{1}) + O(\tau^{14}) \,.
    \end{aligned}
\end{equation}
The terms with $|q| = 3$ and $|q| = 4$ arise from the relations $(\bm{248},\bm{1}) \otimes (\bm{248},\bm{1})$ at order $\tau^{12}$, and the ellipsis in equation \eqref{eqn:PLO14branch} denotes terms with $|q| \geq 5$, which arise only at order $\tau^{20}$ or higher, beyond the order displayed in equation \eqref{eqn:PLO14}. Following Section \ref{sec:HLrho}, we now replace $x \rightarrow \tau^{-1} x$, which trades the ultraviolet R-symmetry for $R_\rho$, and which takes $x^q\, \mathcal{P}_q \rightarrow \tau^{-q} x^q\, \mathcal{P}_q$. The terms with positive grade are thereby moved to lower order; in particular, the relations in $\mathcal{P}_{3}$ and $\mathcal{P}_{4}$ now contribute at orders $\tau^9$ and $\tau^8$, respectively. Collecting terms and setting $x = 1$, we find
\begin{equation}\label{eqn:PLO14shift}
    \operatorname{PL}[\mathcal{I}_{\mathcal{O}_{1,4}}]\big|_{x \rightarrow \tau^{-1}} \,=\, \tau \big[ (\bm{56},\bm{1}) + (\tau + \tau^{-1})\,(\bm{1},\bm{1}) \big] + \operatorname{PL}[\mathcal{I}_{\mathcal{O}_{1,4}(\rho)}] + O(\tau^{10}) \,,
\end{equation}
that is, every term from order $\tau^2$ to order $\tau^9$ agrees exactly with the Hall--Littlewood index of the infrared SCFT in equation \eqref{eqn:PLO14l2}.\footnote{The terms at orders $\tau^{16}$ to $\tau^{40}$ in equation \eqref{eqn:PLO14}, which we do not display, do not contribute at these orders, as none of them is moved below order $\tau^{12}$. We expect the same of the terms beyond order $\tau^{40}$, as the lowest order to which a term is moved grows with its order.} The only difference is the first term, which arises from the terms of $\mathcal{P}_{1}$ and $\mathcal{P}_{2}$ at order $\tau^2$, and from that of $\mathcal{P}_{2}$ at order $\tau^4$. Retaining $x$ as a label for the grade, its coefficient is $x\,\chi_{\bm{1}}(\tau)\,(\bm{56},\bm{1}) + x^{2}\,\chi_{\bm{2}}(\tau)\,(\bm{1},\bm{1})$, where $\chi_{\bm{d}}(\tau)$ is the character of the $d$-dimensional representation of $\mathfrak{su}(2)_R^{\text{IR}}$. This is precisely the contribution of the decoupled modes $(\bm{1}, \bm{56}) \oplus (\bm{2}, \bm{1})$ of Proposal \ref{conj:ngdec}, listed in Table \ref{tab:O14allowednoe}, with the power of $x$ given by their grade.\footnote{At order $\tau^2$, the term of $\mathcal{P}_{2}$ at order $\tau^4$, which is the component of grade $2$ of the generator of weight four in the tower, and the component of the moment map along $\lambda_\rho^\vee$, in $\mathcal{P}_0$, are both singlets of $\mathfrak{e}_7 \oplus \mathfrak{su}(5)$. One linear combination of them is the decoupled mode, and the other is the flavor current of the $\mathfrak{u}(1)$ of the infrared SCFT, and the index does not distinguish between them. For the analogous flow from $\mathcal{O}_{1,2}$, which we discuss in Appendix \ref{app:O12flows}, the $\mathfrak{g}_2$ flavor symmetry identifies the decoupled mode with the component along $\lambda_\rho^\vee$.} These are free hypermultiplets, which decouple from the interacting infrared SCFT, and the Hall--Littlewood index of $\mathcal{O}_{1,4}$ thus reorganizes, as expected, into that of $\mathcal{O}_{1,4}(\rho)$ together with that of the decoupled modes.

\subsection{Higgsing \texorpdfstring{$\mathcal{O}_{1,4}$ with $\lambda_1 = 0$ and $\lambda_2 = 2$}{O₁,₄ with λ₁ = 0 and λ₂ = 2}}\label{sec:HLZ2}
We now apply the prescription of Section \ref{sec:HLrho} to a second flow from $\mathcal{O}_{1,4}$, that triggered by $\lambda_1 = 0$ and $\lambda_2 = 2$, for which part of the flavor symmetry of the infrared SCFT is emergent. We compare it with the flow triggered by $\lambda_1 = 2$ and $\lambda_2 = 1$, which we studied in Section \ref{sec:HLlambda2}: in both cases, the $\mathfrak{e}_7$ subalgebra of $\mathfrak{e}_8$ is preserved, but, for the latter, $\mathfrak{f}_\rho = \mathfrak{e}_7$, while, for the former, $\mathfrak{f}_\rho = \mathfrak{e}_7 \oplus \mathfrak{su}(2)$, and the flavor symmetry of the infrared SCFT is enhanced. The two flows from $\mathcal{O}_{1,2}$, which are triggered by the homomorphisms $\rho : \mathbb{Z}_2 \rightarrow E_8$ with $\lambda_2 = 1$ and with $\lambda_{2'} = 1$, also have $\lambda_1 = 0$; as the quivers of the infrared SCFTs are short, their flavor symmetries are further enhanced, and we discuss them in Appendix \ref{app:O12flows}.

For $\lambda_1 = 0$ and $\lambda_2 = 2$, the coweight is $\lambda_\rho^\vee = 2\theta^\vee$, which is twice that of the flow with $\lambda_1 = 2$ and $\lambda_2 = 1$, and so the grading is that of Section \ref{sec:HLlambda2} with every grade doubled,
\begin{equation}
    \bm{248} \,\rightarrow\, \bm{133} \oplus \bm{1} \oplus (x^2 + x^{-2})\,\bm{56} \oplus (x^4 + x^{-4})\,\bm{1} \,.
\end{equation}
This doubling is particular to this example, and it is not a consequence of $\lambda_1 = 0$: in general, what distinguishes $\lambda_1 = 0$ is that $\langle \theta, \lambda_\rho^\vee \rangle = K$, such that $E_{\pm\theta}$ has grade $\pm K$. For example, the flow from $\mathcal{O}_{1,2}$ with $\lambda_1 = 0$ and $\lambda_2 = 1$, which we discuss in Appendix \ref{app:O12flows}, has $\lambda_\rho^\vee = \theta^\vee$, and its grading is that of Section \ref{sec:HLlambda2}. The decoupled modes are $(\bm{2}, \bm{56}) \oplus (\bm{4}, \bm{1})$, and $\mathfrak{f}_\rho = \mathfrak{e}_7 \oplus \mathfrak{su}(2)$, where the $\mathfrak{su}(2)$ is associated with the affine node and is emergent. The tensor branch configuration of the infrared SCFT is
\begin{equation}
    \mathcal{O}_{1,4}(\rho) : \quad [\mathfrak{e}_7] \, 1 \, \overset{\mathfrak{su}_2}{2} \, \overset{\mathfrak{su}_4}{2} \, [\mathfrak{su}(6)] \,,
\end{equation}
whose Higgs branch has dimension $101$, which is smaller than that of $\mathcal{O}_{1,4}$ by $58 = (2 \cdot 56 + 4 \cdot 1)/2$, as required by equation \eqref{eqn:introDHB}, and whose flavor symmetry is $\mathfrak{e}_7 \oplus \mathfrak{su}(6)$. Its torus compactification has a description as a class $\mathcal{S}$ theory of type $\mathfrak{e}_7$ \cite{Baume:2021qho},
\begin{equation}
    \mathcal{O}_{1,4}(\rho) \,\, \xrightarrow{\,\,T^2\,\,} \,\, \mathcal{S}_{\mathfrak{e}_7}\langle C_{0,3} \rangle \{ 0, A_2, E_7(a_1) \} \,,
\end{equation}
and, computing its Hall--Littlewood index directly from equation \eqref{eqn:HLtrinion}, we find
\begin{equation}\label{eqn:PLO14l2eq2}
    \begin{aligned}
        \operatorname{PL}[\mathcal{I}_{\mathcal{O}_{1,4}(\rho)}] \,=\,\,& \tau^{2}\big[ (\bm{133},\bm{1}) + (\bm{1},\bm{35}) \big] + \tau^{4}\big[ (\bm{133},\bm{1}) + (\bm{56},\bm{6} + \overline{\bm{6}}) + (\bm{1},\bm{15} + \overline{\bm{15}}) \big] \\
        &{}+ \tau^{6}\big[ (\bm{133},\bm{1} + \bm{15} + \overline{\bm{15}}) + (\bm{56},\bm{20}) \big] + O(\tau^{8}) \,,
    \end{aligned}
\end{equation}
of $\mathfrak{e}_7 \oplus \mathfrak{su}(6)$.

We now obtain this from the Hall--Littlewood index of $\mathcal{O}_{1,4}$. As the grade induced by $\lambda_\rho^\vee = 2\theta^\vee$ is twice that induced by $\theta^\vee$, the decomposition of the plethystic logarithm in equation \eqref{eqn:PLO14} by grade is that of equation \eqref{eqn:PLO14branch} with every power of $x$ doubled,
\begin{equation}\label{eqn:PLO14l2eq2branch}
    \operatorname{PL}[\mathcal{I}_{\mathcal{O}_{1,4}}] \,=\, \sum_{q=-4}^{4} x^{2q}\, \mathcal{P}_q + \cdots \,,
\end{equation}
where the $\mathcal{P}_q$ are as in equation \eqref{eqn:PLO14grades}. The replacement $x \rightarrow \tau^{-1} x$ now takes $x^{2q}\,\mathcal{P}_q \rightarrow \tau^{-2q} x^{2q}\,\mathcal{P}_q$, and so every term is moved twice as far as for $\lambda_1 = 2$ and $\lambda_2 = 1$. In particular, the relations at order $\tau^{12}$ in $\mathcal{P}_{3}$ and $\mathcal{P}_{4}$ now contribute at orders $\tau^6$ and $\tau^4$, respectively, and, to reach order $\tau^6$, we also require the terms of $\mathcal{P}_{4}$ at order $\tau^{14}$. These arise only from the relations $-(\bm{248},\bm{1}) \otimes (\bm{248},\bm{1}) \otimes (\bm{1},\bm{1}+\bm{F}+\bm{T})$ in equation \eqref{eqn:PLO14}, and we find
\begin{equation}
    \mathcal{P}_{\pm 4} \,=\, -\tau^{12}\,(\bm{1},\bm{1}) - \tau^{14}\,(\bm{1},\bm{1}+\bm{F}+\bm{T}) + O(\tau^{16}) \,.
\end{equation}
After the replacement $x \rightarrow \tau^{-1} x$, and setting $x = 1$, the terms up to order $\tau^6$ are
\begin{equation}\label{eqn:PLO14l2eq2orders}
    \begin{aligned}
        \tau^{-2} &: \quad (\bm{1},\bm{1}) \,, \\
        \tau^{0} &: \quad (\bm{56},\bm{1}) + (\bm{1},\bm{1}) \,, \\
        \tau^{2} &: \quad \big[ (\bm{133},\bm{1}) + (\bm{1},\bm{1}) + (\bm{1},\bm{24}) \big] + (\bm{56},\bm{1}) + (\bm{1},\bm{1}+\bm{F}) \,, \\
        \tau^{4} &: \quad (\bm{56},\bm{1}) + \big[ (\bm{133},\bm{1}) + (\bm{1},\bm{1}+\bm{F}) \big] + (\bm{56},\bm{1}+\bm{F}) + (\bm{1},\bm{1}+\bm{T}) - (\bm{1},\bm{1}) \,, \\
        \tau^{6} &: \quad (\bm{1},\bm{1}) + (\bm{56},\bm{1}) + \big[ (\bm{133},\bm{1}+\bm{F}) + (\bm{1},\bm{1}+\bm{F}+\bm{T}) \big] + (\bm{56},\bm{1}+\bm{T}) \\
        &\qquad + \big[ (\bm{133},\bm{T}) - (\bm{1},\bm{1}) \big] - 2\,(\bm{56},\bm{1}) - (\bm{1},\bm{1}+\bm{F}+\bm{T}) \,,
    \end{aligned}
\end{equation}
where each successive term at a given order, enclosed in square brackets where necessary, is the contribution of a single $\mathcal{P}_q$, in order of increasing $q$; for example, the terms at order $\tau^4$ arise from $\mathcal{P}_{-1}$, $\mathcal{P}_0$, $\mathcal{P}_{1}$, $\mathcal{P}_{2}$, and $\mathcal{P}_{4}$, in turn. The decoupled modes can again be read off directly. The singlets of $\mathcal{P}_{2}$ at orders $\tau^2$, $\tau^4$, $\tau^6$, and $\tau^8$, which are the components of grade $4$ of the moment map and of the generators of weights four, six, and eight in the tower, are moved to orders $\tau^{-2}$, $\tau^0$, $\tau^2$, and $\tau^4$, where they make up $\tau\,\chi_{\bm{4}}(\tau)\,(\bm{1},\bm{1})$, the contribution of the decoupled mode $(\bm{4},\bm{1})$; similarly, the $(\bm{56},\bm{1})$ of $\mathcal{P}_{1}$ at orders $\tau^2$ and $\tau^4$ make up $\tau\,\chi_{\bm{2}}(\tau)\,(\bm{56},\bm{1})$, the contribution of $(\bm{2},\bm{56})$.\footnote{As in Section \ref{sec:HLlambda2}, the index does not distinguish between singlets of $\mathfrak{e}_7 \oplus \mathfrak{su}(5)$ at the same order; at order $\tau^2$, for example, the singlet of $\mathcal{P}_{2}$ could equally be exchanged with that of $\mathcal{P}_0$, which is the component of the moment map along $\lambda_\rho^\vee$.} Once these are removed, the remaining terms are
\begin{equation}
    \begin{aligned}
        &\tau^{2}\big[ (\bm{133},\bm{1}) + (\bm{1},\bm{1}+\bm{F}+\bm{24}) \big] + \tau^{4}\big[ (\bm{133},\bm{1}) + (\bm{56},2\cdot\bm{1}+\bm{F}) + (\bm{1},\bm{F}+\bm{T}) \big] \\
        &{}+ \tau^{6}\big[ (\bm{133},\bm{1}+\bm{F}+\bm{T}) + (\bm{56},\bm{T}) \big] \,,
    \end{aligned}
\end{equation}
which are exactly the terms of equation \eqref{eqn:PLO14l2eq2} under $\mathfrak{su}(6) \rightarrow \mathfrak{su}(5)$, for which $\bm{6} \rightarrow \bm{5} \oplus \bm{1}$, $\bm{15} \rightarrow \bm{10} \oplus \bm{5}$, $\bm{20} \rightarrow \bm{10} \oplus \overline{\bm{10}}$, and $\bm{35} \rightarrow \bm{24} \oplus \bm{5} \oplus \overline{\bm{5}} \oplus \bm{1}$. In summary, we find
\begin{equation}\label{eqn:PLO14l2eq2shift}
    \operatorname{PL}[\mathcal{I}_{\mathcal{O}_{1,4}}]\big|_{x \rightarrow \tau^{-1}} \,=\, \tau\,\chi_{\bm{4}}(\tau)\,(\bm{1},\bm{1}) + \tau\,\chi_{\bm{2}}(\tau)\,(\bm{56},\bm{1}) + \operatorname{PL}[\mathcal{I}_{\mathcal{O}_{1,4}(\rho)}] + O(\tau^{8}) \,,
\end{equation}
as representations of $\mathfrak{e}_7 \oplus \mathfrak{su}(5) \subset \mathfrak{e}_7 \oplus \mathfrak{su}(6)$, where the first two terms are the contributions of the decoupled modes.\footnote{The terms at orders $\tau^{16}$ to $\tau^{40}$ in equation \eqref{eqn:PLO14}, which we do not display, again do not contribute at these orders, as none of them is moved below order $\tau^{8}$.} That is, every term from order $\tau^{-2}$ to order $\tau^6$ is as predicted by Proposal \ref{conj:ngdec}.

Compared to the flow triggered by $\lambda_1 = 2$ and $\lambda_2 = 1$, the doubling of the grades has two effects. First, the components along $E_{\theta}$ are moved further: the component of the moment map now appears at order $\tau^{-2}$, and the term at order $\tau^0$ of the decoupled mode $(\bm{4}, \bm{1})$ is the component of the generator of weight four in the tower, in accordance with the vacuum $\langle T_4 \rangle = E_{\theta}$ of Section \ref{sec:proposedvacuum}. Second, the relations at orders $\tau^{12}$ and $\tau^{14}$ in equation \eqref{eqn:PLO14} now contribute already at orders $\tau^4$ and $\tau^6$, and they are necessary for the agreement. In equation \eqref{eqn:PLO14l2eq2orders}, the component of $-(\bm{248},\bm{1}) \otimes (\bm{248},\bm{1})$ at order $\tau^{12}$ along $E_{\theta} \otimes E_{\theta}$, which has grade $8$, cancels the singlet of $\mathcal{P}_0$ at order $\tau^4$; similarly, at order $\tau^6$, the components of grade $6$ of the same term cancel the $(\bm{56},\bm{1})$ of $\mathcal{P}_1$ and of $\mathcal{P}_{-1}$, and the components of grade $8$ of the relations at order $\tau^{14}$ cancel the $(\bm{1},\bm{1}+\bm{F}+\bm{T})$ of $\mathcal{P}_0$. In addition, the $\mathfrak{su}(5)$ flavor symmetry of $\mathcal{O}_{1,4}$ enhances to $\mathfrak{su}(6)$; at order $\tau^2$, the additional flavor currents in the $\bm{5} \oplus \overline{\bm{5}}$ of $\mathfrak{su}(5)$ arise from the components of grade $4$ of the generator $(\bm{248},\bm{F})$ at order $\tau^6$, which saturates the bound in equation \eqref{eqn:nontowerbound}.

\section{Discussion}\label{sec:conc}

In this work, we have studied the Higgs branch renormalization group flows between the A-type orbi-instantons, $\mathcal{O}_{N,K}(\varnothing, O) \rightarrow \mathcal{O}_{N,K}(\rho, O)$, which are triggered by a homomorphism $\rho : \mathbb{Z}_K \rightarrow E_8$, and for which, unlike for nilpotent Higgsing, no microscopic description was known. We have proposed that the Cartan generator of the infrared R-symmetry is $R_\rho = R - \lambda_\rho^\vee$, where $\lambda_\rho^\vee$ is the dominant coweight of $\mathfrak{e}_8$ associated with $\rho$, and that the modes which decouple along the flow are the vectors of positive grade in the $\mathbb{Z}$-grading of $\mathfrak{e}_8$ induced by $\lambda_\rho^\vee$, with a vector of grade $q$ transforming in the $q$-dimensional representation of the infrared R-symmetry. This is what one obtains from the familiar description of nilpotent Higgsing if the Cartan generator of $\mathfrak{su}(2)_X$ is replaced by $\lambda_\rho^\vee$, and the restriction to highest weight vectors is dropped; as a consequence, the decoupled modes cannot, in general, all be Nambu--Goldstone modes. We have shown that the proposal reproduces the anomaly polynomials of the infrared SCFTs, and we have verified this against the tensor branch descriptions for every non-trivial homomorphism with $K \leq 30$, for $N = 1, 2$. We have then argued that the proposal requires the Higgs branch chiral ring of the orbi-instanton to contain towers of adjoint-valued generators, which supply both the decoupled modes and the operators that can acquire a vacuum expectation value without breaking $R_\rho$, and we have found these towers in the Hall--Littlewood indices of $\mathcal{O}_{1,2}$, $\mathcal{O}_{1,4}$, $\mathcal{O}_{2,3}$, and $\mathcal{O}_{3,2}$. We have also proposed an explicit $R_\rho$-preserving vacuum, in which the generators of the towers acquire nilpotent vacuum expectation values along mutually orthogonal roots, and we have formulated the flows at the level of the Hall--Littlewood index, where they are the analogue, for discrete homomorphisms, of the Higgsing of a puncture, and verified this formulation explicitly along several flows from $\mathcal{O}_{1,2}$, $\mathcal{O}_{1,4}$, and $\mathcal{O}_{2,3}$. Several of these steps are proposals rather than derivations, and they raise a number of questions, to which we turn anon.

Let us begin with the vacuum. The picture developed in Section \ref{sec:vacuum} is self-consistent, but it is not a proof. The most important gap is that the Higgs branch chiral ring of the orbi-instanton is not known, beyond the generators that we have conjectured, and so we cannot verify directly that the vacuum in equation \eqref{eqn:VEV} lies on the Higgs branch, let alone on $\mathcal{L}_\rho$. The relations in the chiral ring could, in principle, forbid the simultaneous vacuum expectation values of several generators of the tower. The class $\mathcal{S}$ descriptions of the torus compactifications of $\mcO_{1,K}$ help only in special cases. As discussed in Section \ref{sec:HLrho}, when the $\fe_8$ flavor symmetry is manifest on a full puncture and $\lambda_\rho^\vee$ is the weighted Dynkin diagram of a nilpotent orbit, the flow triggered by $\rho$ is related to the partial closure of that puncture; the vacuum in equation \eqref{eqn:VEV} is, however, the corresponding nilpotent vacuum expectation value of the $\fe_8$ moment map only when all of the coefficients in equation \eqref{eqn:lamdecomp} are equal to one, as for the orbits $A_1$, $2A_1$, $3A_1$, and $4A_1$. In general, however, the $\fe_8$ flavor symmetry is enhanced in class $\mathcal{S}$, rather than manifest, and $\lambda_\rho^\vee$ is not the Cartan generator of any $\mathfrak{su}(2)$ subalgebra of $\fe_8$, and so the flows triggered by $\rho$ are not realized as partial closures of punctures. Similarly, the existence of $R_\rho$-preserving vacua outside of the most symmetric family, such as the $\fsu(3)$ vacuum for $\lambda_2 = 2$, raises the question of which symplectic leaves they belong to. A natural approach to these questions would be through the hyperk\"ahler geometry of the Higgs branch: a point fixed by $\mathfrak{u}(1)_{R_\rho}$ is a critical point of the associated moment map, and one might hope to characterize the $R_\rho$-preserving points of $\mathcal{L}_\rho$ in the spirit of the Kempf--Ness theorem \cite{KempfNess,Ness1984}.

A direct determination of the Higgs branch chiral ring of the orbi-instantons would close this gap, and it would also allow Conjecture \ref{conj:O1rtowers} to be tested beyond the handful of theories for which a class $\mathcal{S}$ description of exceptional type makes the Hall--Littlewood index tractable. The Higgs branches of the orbi-instantons have been proposed to be the Coulomb branches of 3d $\mathcal{N}=4$ magnetic quivers \cite{Cabrera:2019izd,Lawrie:2023uiu}, and it would be interesting to extract the towers, for general $N$ and $K$, from the Coulomb branch Hilbert series of these quivers. The same analysis would determine the generators outside of the towers, for which we have not attempted to conjecture a general form. We have seen that these are far from irrelevant: the $\mathfrak{su}(K+1)$-charged adjoint-valued generators of $\mathcal{O}_{1,2}$ and $\mathcal{O}_{1,4}$ saturate the bound in equation \eqref{eqn:nontowerbound} when $\lambda_1 = 0$, and their components then provide the flavor currents of the emergent part of the infrared flavor symmetry, as we have seen explicitly for the flow from $\mathcal{O}_{1,4}$ in Section \ref{sec:HLZ2} and for the flows from $\mathcal{O}_{1,2}$ in Appendix \ref{app:O12flows}. More generally, in many of the flows that we have studied, only a proper subalgebra of $\mathfrak{f}_\rho$ is preserved by the vacuum, and it would be interesting to identify, in the ultraviolet chiral ring, the operators which become the flavor currents of the remainder.

There is also a more conceptual question. In the M-theory description, the homomorphism $\rho$ specifies the flat connection at infinity of the $E_8$-bundle on the M9-brane, and the natural datum is the semisimple element $g = \exp(2\pi i \lambda_\rho^\vee/K)$; in the vacuum that we have proposed, on the other hand, the vacuum expectation values are nilpotent, and $\lambda_\rho^\vee$ appears only through the combination of the coroots along which they lie. Is there a direct relation between the two, in which the nilpotent vacuum expectation values of the towers of generators are determined by the flat connection, in the same way that the nilpotent orbit of $\mathfrak{su}(K)$ is determined by the boundary conditions of the 7d gauge theory supported on the orbifold singularity? An answer to this question may also explain the physical origin of the decoupled modes which are not Nambu--Goldstone modes, and of the towers themselves.

Throughout this work, we have considered flows which begin at the trivial homomorphism. The orbi-instantons $\mathcal{O}_{N,K}(\rho, O)$ at fixed $N$ and $K$ form a partially ordered set under Higgs branch renormalization group flows \cite{Fazzi:2022hal,Fazzi:2023ulb,Lawrie:2023uiu}, and it would be interesting to extend our proposal to the flow between two non-trivial homomorphisms, $\rho$ and $\rho'$. In that case, the flavor symmetry of the ultraviolet SCFT is $\mathfrak{f}_\rho$, rather than $\mathfrak{e}_8$, and part of it may be emergent, such that the infrared R-symmetry cannot simply be read off from a grading of $\mathfrak{e}_8$. A strong constraint is that the flows compose: the decoupled modes of the flow from the trivial homomorphism to $\rho'$ must be those of the flow to $\rho$ together with those of the flow from $\rho$ to $\rho'$, each restricted to the symmetries preserved along the whole flow. It would be interesting to understand whether this determines the infrared R-symmetry and the decoupled modes along every edge of the Hasse diagram, and how the answer is related to the description of the elementary transitions in terms of the foliation of the Higgs branch by symplectic leaves \cite{Bourget:2019aer,Bourget:2024mgn}.

There are several further directions in which our analysis can be extended. We have not considered the Abelian flavor symmetries systematically, and we have assumed that $N$ is sufficiently large that the Higgsing by $\rho$ does not interfere with the nilpotent Higgsing of $\mathfrak{su}(K)$ by $O$; for short quivers the two interact, and the flavor symmetry can enhance, as we have seen for $\mathcal{O}_{1,2}$ in Appendix \ref{app:O12flows}. The orbi-instantons associated with the orbifolds $\mathbb{C}^2/\Gamma$ of D-type and E-type are labeled by homomorphisms $\Gamma \rightarrow E_8$ \cite{Frey:2018vpw}; as $\Gamma$ is non-Abelian, such a homomorphism is not specified by a single coweight, and it is not clear what replaces the grading on which our proposal rests. The orbi-instantons are also the building blocks of the heterotic ALE instanton little string theories, which involve a pair of homomorphisms, and whose Higgs branches have been studied in \cite{DelZotto:2023nrb,Mansi:2023faa,Lawrie:2023uiu}. Moreover, the torus compactifications of the orbi-instantons give rise to all of the A-type class $\mathcal{S}$ theories \cite{Giacomelli:2024ycb}, where the $\mathfrak{e}_8$ flavor symmetry is not associated with any single puncture, and the prescription of Section \ref{sec:HLrho} is a prediction for the Hall--Littlewood indices of these 4d $\mathcal{N}=2$ SCFTs; it would be interesting to understand whether it extends to the full superconformal index, as the residue prescription of \cite{Gaiotto:2012xa} does for the closure of a puncture.

Finally, the Hall--Littlewood index, and thus the Higgs branch regarded as a variety, captures only a part of the protected operator content of the 4d $\mathcal{N}=2$ SCFTs that arise from the torus compactification. It has recently been proposed that the $1/4$-BPS spectrum of a 4d $\mathcal{N}=2$ SCFT is encoded in a filtered graded affine scheme, that is, in a commutative ring with nilpotent elements, equipped with a grading and a compatible filtration, whose reduced spectrum is the Higgs branch, and from which the Macdonald index can be recovered \cite{Kang:2025zub,Kang:2026nge,Kang:2026ona,Kang:2026ney,SUPERPOINT,Kang:2026jnv}. In this framework, nilpotent Higgsing has a simple description: for the Argyres--Douglas theories $\mathcal{D}_p(G)$, the ring is the Jacobian ring of an invariant potential, and the Higgs branch renormalization group flows are realized by restricting the same potential to the corresponding Slodowy slice \cite{Kang:2026ona,Kang:2026ney,Kang:2026jnv}. It would be interesting to determine the filtered graded affine schemes associated with the torus compactifications of the orbi-instantons, in which the towers of generators of Conjecture \ref{conj:O1rtowers} should appear together with the relations among them, and to understand the operation on the scheme which corresponds to the flow triggered by a homomorphism $\rho$. As there is no Slodowy slice associated with $\rho$, this operation would be a new ingredient, for which a natural starting point is the regrading of the ring by $R_\rho$ in equation \eqref{eqn:introRIR}; it would also provide the refinement of the prescription in equation \eqref{eqn:ind_dec_rho} from the Hall--Littlewood index to the Macdonald index. We leave these questions for future work.

\subsection*{Acknowledgments}

The authors thank Sebastiano Garavaglia, William Harding, Fabio Mantegazza, Noppadol Mekareeya, and Sara Pasquetti for useful discussions. G.B.~also thanks the Milano Bicocca Theory Group and in particular Sara Pasquetti for hospitality on several occasions during the completion of this project. The authors acknowledge the Deutsche Forschungsgemeinschaft under Germany's Excellence Strategy - EXC 2121 ``Quantum Universe'' - 390833306 and the Collaborative Research Center - SFB 1624 ``Higher Structures, Moduli Spaces, and Integrability'' - 506632645.

\appendix

\section{Lie Algebras and Orbi-Instantons}\label{appendix:grouptheory}

In this appendix, we collect various results on semisimple Lie algebras that are
used in the main text, and we fix our conventions. We consider a semisimple Lie
algebra $\mathfrak{g}$ with Cartan subalgebra $\mathfrak{h}$, root system
$\Phi$, and simple roots $\{\alpha_1, \dots, \alpha_{\rk\mathfrak{g}}\}$,
such that
\begin{equation}
    \mathfrak{g} \,=\, \mathfrak{h} \oplus \bigoplus_{\alpha\in\Phi}
    \mathfrak{g}_\alpha \,.
\end{equation}
The root lattice is $Q = \operatorname{span}_{\mathbb{Z}}(\{\alpha_1,\cdots,\alpha_{\rk\mathfrak{g}}\})$. A particular
role is played by the highest root $\theta\in\Phi$ in this work. In the
simple-root basis, its coefficients are the marks $a_i$, $\theta = \sum_i a_i
\alpha_i$. For $\mathfrak{e}_8$, they are also used as the labels $i$, see
the discussion around equation \eqref{eqn:introKacdiagram}.

On $\mathfrak{h}^*$, we use the invariant bilinear form $(\cdot,\cdot)$, which,
together with the simple coroots
$\alpha_i^\vee = 2\alpha_i/(\alpha_i,\alpha_i)$, defines the Cartan matrix
\begin{equation}\label{eqn:app-bilinear}
    C_{ij} \,=\, (\alpha_i, \alpha_j^\vee)\,.
\end{equation}
We normalize the roots such that the long simple roots have
$(\alpha_i,\alpha_i)=2$. Using $D = \text{diag}[(\alpha_i,\alpha_i)/2]$, the
inner product of simple roots gives the symmetrized Cartan matrix,
$(\alpha_i,\alpha_j) = (C\,D)_{ij}$. The fundamental weights $\omega_i$ span the
weight lattice $P$, and the coweight lattice
$P^\vee = \operatorname{span}_{\mathbb{Z}} \{\omega_1^\vee, \dots, \omega_{\rk\mathfrak{g}}^\vee\} \subset \mathfrak{h}$,
dual to the root lattice $Q$, is spanned by the fundamental coweights. We write
$\langle\cdot,\cdot\rangle$ for the natural pairing between $\mathfrak{h}^*$ and
$\mathfrak{h}$, in which the fundamental weights and coweights are dual to the
simple coroots and roots, respectively,
\begin{equation}\label{eqn:app-pairing}
    \langle \omega_i, \alpha_j^\vee \rangle \,=\, \delta_{ij} = \langle \alpha_i, \omega_j^\vee \rangle \,.
\end{equation}
We write this pairing with its arguments in either order. Then $\alpha_i = \sum_j C_{ij}\,\omega_j$, which gives equation
\eqref{eqn:pairings}: $\langle \alpha_i, \alpha_j^\vee \rangle = C_{ij}$ and
$\langle \omega_i, \omega_j^\vee \rangle = (C^{-1})_{ij}$. For two weights
$\lambda = \sum_i\lambda_i\omega_i$ and $\kappa = \sum_i\kappa_i\omega_i$, we
have, together with a coweight $\mu^\vee = \sum_i\mu_i\omega_i^\vee$,
\begin{equation}\label{eqn:app-forms}
    (\lambda, \kappa) = \sum_{i,j}\lambda_i\,(C^{-1}D)_{ij}\,\kappa_j \,,\qquad
    \langle \lambda, \mu^\vee \rangle = \sum_{i,j}\lambda_i (C^{-1})_{ij} \mu_j \,.
\end{equation}
For $\mathfrak{su}(K)$ and $\mathfrak{e}_8$, the two agree, but they differ for
non-simply-laced algebras such as $B_N$. Our convention is chosen so that for
the quivers studied in this work, i.e., A-type conformal matter and
orbi-instantons, the symmetrized Cartan matrix corresponds to (minus) the
curve intersection matrix $\eta^{ij} = -(C\,D)_{ij}$.

We also often use the Weyl vector $\varrho$, half the sum of the positive roots:
\begin{equation}
    \varrho_{\mathfrak{g}} = \frac{1}{2}\sum_{\alpha>0}\alpha = \sum_{i,j} (C^{-1})_{ij}\,\alpha_j = \sum_{i} \omega_i\,.
\end{equation}
Depending on context, the simple-root or fundamental-weight bases may simplify
computations. For $\mathfrak{e}_8$, the coefficients in the former are those
appearing in equation \eqref{eqn:introDHB}.

\subsection{Trace Relations and the Anomaly Polynomial}\label{app:anomaly-polynomial}

The anomaly polynomial of a six-dimensional SCFT is written in terms of
characteristic classes via the Atiyah--Singer theorem, which gives the
contributions of chiral fermions \cite{AlvarezGaume:1983ig}. The gravitational
part is expressed through the A-roof genus $\widehat{A}(\mathsf{T})$ and the
Hirzebruch $L$-genus $L(\mathsf{T})$,
\begin{equation}
    \begin{aligned}
        \widehat{A}(\mathsf{T}) &= 1 - \frac{p_1(\mathsf{T})}{24}
            + \frac{7p_1(\mathsf{T})^2 - 4p_2(\mathsf{T})}{5760}
            + \dots\,,\\
        L(\mathsf{T}) &= 1 + \frac{p_1(\mathsf{T})}{3}
            + \frac{7p_2(\mathsf{T}) - p_1(\mathsf{T})^2}{45} + \dots \,,
    \end{aligned}
\end{equation}
with $\mathsf{T}$ the tangent bundle of the background spacetime, and
$p_1(\mathsf{T}), p_2(\mathsf{T})$ the first and second Pontryagin classes.
For the gauge and flavor symmetries, on the other hand, the relevant quantity
is the Chern character, which depends on a representation $\bm{R}$ of a simple
gauge or flavor algebra:
\begin{equation}
    \text{ch}_{\bm{R}}(\mathsf{F}) = \text{tr}_{\bm{R}}\, e^{i\mathsf{F}}
        = \dim(\bm{R})
        - \frac{1}{2}\,\text{tr}_{\bm{R}}\mathsf{F}^2
        - \frac{i}{6}\,\text{tr}_{\bm{R}}\mathsf{F}^3
        + \frac{1}{24}\,\text{tr}_{\bm{R}}\mathsf{F}^4 + \dots\,,
\end{equation}
where $\mathsf{F}$ is the background field strength, and the traces are taken
in the representation $\bm{R}$. The Chern character is particularly amenable to
the Lie-algebraic manipulations appearing in this work, as it respects the
structure of the representation ring:
$\text{ch}_{\bm{R}_1\oplus\bm{R}_2}(\mathsf{F}) =
\text{ch}_{\bm{R}_1}(\mathsf{F}) + \text{ch}_{\bm{R}_2}(\mathsf{F})$ and
$\text{ch}_{\bm{R}_1\otimes\bm{R}_2}(\mathsf{F}) =
\text{ch}_{\bm{R}_1}(\mathsf{F})\,\text{ch}_{\bm{R}_2}(\mathsf{F})$, such that
if $\bm{R}_1\otimes\bm{R}_2 = \bigoplus_i m_i\bm{R}_i$, then
$\text{ch}_{\bm{R}_1}(\mathsf{F})\,\text{ch}_{\bm{R}_2}(\mathsf{F}) = \sum_i
m_i\,\text{ch}_{\bm{R}_i}(\mathsf{F})$. Furthermore, it behaves well under the
decomposition into subalgebras: given $\mathfrak{f}\subset\mathfrak{g}$ and the
branching rule $\bm{R}\to\bigoplus_i n_i\bm{R}_i$ of a representation of
$\mathfrak{g}$ into representations of $\mathfrak{f}$, the Chern character
decomposes as $\text{ch}_{\bm{R}}(\mathsf{F}_{\mathfrak{g}}) = \sum_i
n_i\,\text{ch}_{\bm{R}_i}(\mathsf{F}_{\mathfrak{f}})$, with
$\mathsf{F}_{\mathfrak{g}}$ restricted to $\mathfrak{f}$. We use these
properties extensively in Section \ref{sec:anomalies} to test our proposal and
find the IR anomaly polynomial without explicitly referring to the geometry of
the SCFT.

It is also common practice to convert traces over a representation $\bm{R}$ into
one-instanton-normalized traces, $\Tr \mathsf{F}^n$, via the relations
\begin{equation}
    \text{tr}_{\bm{R}} \mathsf{F}^2 = A_{\bm{R}}\, \Tr \mathsf{F}^2\,,
    \qquad
    \text{tr}_{\bm{R}} \mathsf{F}^4 = B_{\bm{R}}\, \Tr \mathsf{F}^4
        + C_{\bm{R}} \big(\Tr \mathsf{F}^2\big)^2 \,.
\end{equation}
We use a convention where the normalization of the quadratic coefficient is set
by the adjoint representation,
$\text{tr}_{\bm{adj}}\mathsf{F}^2 = h^\vee\,\Tr\mathsf{F}^2$, that is
$A_{\bm{adj}} = h^\vee$, and, for the classical algebras, that of the quartic
coefficient by the fundamental (or vector for $\mathfrak{so}(n)$)
representation $\bm{F}$,
$\text{tr}_{\bm{F}}\mathsf{F}^4 = \Tr\mathsf{F}^4$, that is $B_{\bm{F}} = 1$.
As the coefficients $A_{\bm{R}}$, $B_{\bm{R}}$, and $C_{\bm{R}}$ are closely
related to Casimir invariants, the absence of an independent quartic Casimir for
the exceptional algebras, as well as for $\mathfrak{su}(2)$ and
$\mathfrak{su}(3)$, implies $B_{\bm{R}} = 0$; the normalization of $C_{\bm{R}}$
is then fixed by that of $A_{\bm{adj}} = h^\vee$.

For general representations, the trace-relation coefficients can be obtained
from pairings on the weight lattice of the algebra; see, for example, Appendix
A of \cite{Baume:2023onr} for a summary. However, for the subalgebras of
$\mathfrak{e}_8$ appearing in this work, it is easy to show that, since the
subalgebras are regular, besides the adjoint, only standard representations are
involved in the representation branching, and the relevant coefficients can be
found in Appendix F of the review \cite{Heckman:2018jxk}.

In the case of $\mathfrak{su}(2)$, there is a simple closed form for any
$d$-dimensional representation, which is particularly useful for the Chern
characters involving the $\mathfrak{su}(2)_R$ R-symmetry:
\begin{equation}
    \text{ch}_{\bm{d}}(\mathsf{R}) = d - \frac{d(d^2-1)}{6}\,c_2(\mathsf{R})
        + \frac{d(d^2-1)(3d^2-7)}{360}\,c_2(\mathsf{R})^2 + \dots \,,
\end{equation}
where $\mathsf{R}$ is the background field strength of the R-symmetry, and
$c_2(\mathsf{R})$ the second Chern class of the corresponding bundle.

In terms of the quantities above, the contributions of free $(1,0)$ hyper-,
vector, and tensor multiplets are given by \cite{Ohmori:2014kda}
\begin{equation}\label{eqn:I8free}
    \begin{gathered}
        I_8^\text{hyp.} = \widehat{A}(\mathsf{T})\,
            \text{ch}_{\bm{R}}(\mathsf{F})\bigg|_8 \,,\qquad
        I_8^\text{vec.} = -\frac{1}{2}\, \widehat{A}(\mathsf{T})\,
            \text{ch}_{\bm{2}}(\mathsf{R})\,
            \text{ch}_{\bm{adj}}(\mathsf{F})\bigg|_8 \,,\\
        I_8^\text{tens.} = \bigg(\frac{1}{2}\,\widehat{A}(\mathsf{T})\,
            \text{ch}_{\bm{2}}(\mathsf{R}) - \frac{1}{8}\,L(\mathsf{T})
            \bigg)\bigg|_8 \,.
    \end{gathered}
\end{equation}
For hypermultiplets, $I^\text{hyp.}_8$ is the contribution of a full
hypermultiplet in the representation $\overline{\bm{R}}\oplus\bm{R}$. If the
representation is pseudo-real, $\overline{\bm{R}}=\bm{R}$, the contribution
of the corresponding half-hypermultiplet is
$\frac{1}{2}I_8^\text{hyp.}(\bm{R})$.

\subsection{Hall--Littlewood Polynomials}\label{appendix:HLpoly}

Hall--Littlewood polynomials $P_\nu(t; \mathbf{a})$ generalize the Weyl
characters $\chi_\nu(\mathbf{a})$, which form a basis of Weyl-invariant
polynomials, and depend in addition on a
formal variable $t$. We give here their definition and some of their properties
useful in this work. The interested reader can find
additional details and proofs in references
\cite{macdonald1998symmetric, Stembridge:2005, Nelsen:2003}.

For a semisimple algebra, the Hall--Littlewood polynomial associated with a
dominant weight $\nu$ is defined as \cite{Macdonald:2000}:
\begin{equation}\label{eqn-app:HLpoly}
    P_\nu(t;\mathbf{a}) = \frac{1}{\mathcal{W}_\nu(t)}
    \sum_{w\in W}\mathbf{a}^{w\nu}\prod_{\alpha\in\Phi^+}
    \frac{1-t\,\mathbf{a}^{-w\alpha}}{1-\mathbf{a}^{-w\alpha}}\,,\qquad
    \mathcal{W}_\nu(t) = \sum_{w\in \operatorname{Stab}_W(\nu)}t^{\ell(w)}\,.
\end{equation}
The sum is performed over the Weyl group $W$, generated by the simple
reflections $s_i$, that is, the reflections through the hyperplanes orthogonal
to the simple roots $\alpha_i$. The set of positive roots is denoted $\Phi^+$
and $\mathcal{W}_{\nu}(t)$ is the Poincar\'e polynomial of the stabilizer of
$\nu$, with
$\mathcal{W}(t)=\mathcal{W}_{\nu=0}(t)$ that of $\mathfrak{g}$, and $\ell(w)$ the
length of the Weyl group element.

These polynomials appear naturally in the Hall--Littlewood index, where it is
convenient to use the triangular decomposition with respect to the dominance
order of dominant weights:\footnote{We recall that two distinct dominant
weights satisfy the dominance order $\nu<\mu$ if their difference can be
written as a non-negative integer combination of simple roots:
$\mu-\nu = \sum_i k_i\,\alpha_i$, $k_i\in\mathbb{Z}_{\geq0}$.}
\begin{equation}
    P_\nu(t;\mathbf{a}) = \chi_{\nu}(\mathbf{a})
    + \sum_{\mu<\nu} c_{\nu\mu}(t)\,\chi_{\mu}(\mathbf{a})\,.
\end{equation}
In particular, $P_\nu(0; \mathbf{a}) = \chi_{\nu}(\mathbf{a})$. This formula is
particularly useful to branch the polynomial, which is needed to compute the
index, as the Weyl characters behave well under subalgebra decomposition. The
decomposition under the principal orbit deserves particular attention, as it
has a closed form. It breaks
$\mathfrak{g}\to\mathfrak{su}(2)_X\oplus \varnothing$, and corresponds to the replacement
$\mathbf{a}^\alpha = t^{\langle \alpha, \varrho^\vee\rangle}$, with
$\varrho^\vee$ the Weyl covector. From equation \eqref{eqn-app:HLpoly}, we
have
\begin{equation}\label{eqn-app:HLpoly-prin}
    P^\text{(prin)}_\nu(t) = P_\nu(t;t^{\varrho^\vee}) = \frac{1}{\mathcal{W}_\nu(t)} \sum_{w\in W}t^{\langle w\nu, \varrho^\vee\rangle}\prod_{\alpha\in\Phi^+}
    \frac{1-t^{1-\langle w\alpha, \varrho^\vee\rangle}}{1-t^{-\langle w\alpha, \varrho^\vee\rangle}}\,.
\end{equation}
Every term of the sum over the Weyl group vanishes except that of the longest
element $w_0$. Indeed, it is well known that for $w\neq w_0$, there is always a
positive root that is sent to a simple root $w\alpha = \alpha_i$. Furthermore,
$w\alpha$ is always a root, whose height $\langle w\alpha, \varrho^\vee\rangle$ is non-zero, and the denominator cannot vanish. Since by definition
of the Weyl covector, $\langle \alpha_i, \varrho^\vee\rangle=1$ for any simple
root, the sum collapses to a single contribution associated with $w_0$. Using
$w_0^2=1$ and $w_0 \varrho^\vee =- \varrho^\vee $, we obtain
\begin{equation}\label{eqn-app:HLpoly-prin-closed}
    P^\text{(prin)}_\nu(t) = \frac{1}{\mathcal{W}_\nu(t)} t^{-\langle \nu, \varrho^\vee\rangle}\prod_{\alpha\in\Phi^+}
    \frac{1-t^{1+\langle \alpha, \varrho^\vee\rangle}}{1-t^{\langle \alpha, \varrho^\vee\rangle}} = t^{-\langle \nu, \varrho^\vee\rangle} \frac{\mathcal{W}(t)}{\mathcal{W}_\nu(t)} \,,
\end{equation}
where we have used Macdonald's formula to express the Poincar\'e polynomial in terms of the
positive roots.

Despite this simplification, the definition of the Hall--Littlewood polynomial
in equation \eqref{eqn-app:HLpoly} is impractical for computing physical
quantities such as the index. Indeed, it requires a sum over the complete Weyl
group. For $\mathfrak{e}_8$, $|W|= 696\,729\,600$, which combined with a
product over the $120$ positive roots makes a direct evaluation prohibitive on
most computers. For any dominant weight $\nu = \sum_i \nu_i\,\omega_i$, the
polynomial can be rewritten as a sum over the quotient $W/W_\nu$, with $W_\nu =
\operatorname{Stab}_W(\nu) = \{w\in W| w\nu = \nu\}$, which reduces the number
of needed Weyl group elements when some of the entries $\nu_i$ vanish:
\begin{equation}\label{eqn:app-HL-reduced-weyl}
    P_\nu(t;\mathbf{a}) = \sum_{w\in W/W_\nu}\mathbf{a}^{w\nu}
    \prod_{\substack{\alpha\in\Phi^+\\ \langle\nu,\alpha^\vee\rangle>0}}
    \frac{1-t\,\mathbf{a}^{-w\alpha}}{1-\mathbf{a}^{-w\alpha}}\,.
\end{equation}
Observe that in that case $\mathcal{W}_\nu(t)$ is absent, which explains the
usual choice of normalization in equation \eqref{eqn-app:HLpoly}. If the weight
has many zero coefficients, this reduces the number of terms considerably.
However, it is not efficient enough to compute the Hall--Littlewood index to
any significant order.

In this work, we have used an approach relying on their properties as
Weyl-invariant functions. In some cases $P_\nu(t;\mathbf{a})$ takes a very
simple form, for instance when the dominant weight $\nu$ defines a minuscule
representation, or for the adjoint representation of an ADE algebra, whose
highest weight is the highest root $\theta$:
\begin{equation}
    P_\nu(t; \mathbf{a}) = \chi_\nu(\mathbf{a})\,,\qquad
    P_\theta(t; \mathbf{a}) = \chi_{\bm{adj}}(\mathbf{a})
    - \sum_{i=1}^{\rk(\mathfrak{g})} t^{\delta_i-1}\,,
\end{equation}
with $\delta_i$ the degrees of the Casimir invariants of $\mathfrak{g}$. While
for $\mathfrak{e}_8$ only the trivial representation is minuscule, $P_{\nu=0} =
1$, we can use the polynomial of the adjoint as a seed to construct that of
larger weights in a fashion generalizing Pieri's rule
\cite{macdonald1998symmetric} for any semisimple algebra. Here we will only
give the salient points of the procedure, and leave details to reference
\cite{Nelsen:2003}. We start with the non-normalized Hall--Littlewood
polynomial\footnote{Not to be confused with $\widetilde{P}_\nu(t;\mathbf{a}) =
\sqrt{\mathcal{W}_\nu(t)}P_{\nu}(t;\mathbf{a})$ used in the main text,
which is normalized so that it forms an orthonormal basis under the
Hall--Littlewood measure. $\widehat{P}_\nu$ is only used in this appendix.}
\begin{equation}\label{eqn-app:HLnonnorm}
    \widehat{P}_\nu(t;\mathbf{a}) = \mathcal{W}_\nu(t)\, P_\nu(t;\mathbf{a})
    = \sum_{w\in W}\mathbf{a}^{w\nu}\prod_{\alpha\in\Phi^+}
    \frac{1-t\,\mathbf{a}^{-w\alpha}}{1-\mathbf{a}^{-w\alpha}}\,.
\end{equation}
As the characters are Weyl invariant, the product of $\widehat{P}_\nu$ with a
character $\chi_\gamma$ can be written as
\begin{equation}
    \chi_\gamma(\mathbf{a}) \widehat{P}_{\nu}(t;\mathbf{a})
    = \sum_{\eta\in\text{Wt}(\bm{R}_{\gamma})}
    m_\eta \widehat{P}_{\nu+\eta}(t;\mathbf{a})\,,
\end{equation}
with $m_\eta$ the multiplicity of $\eta$ in the weight system of the
representation $\bm{R}_{\gamma}$. Observe that this equation involves
$\widehat{P}_{\kappa}$ with $\kappa$ that is not necessarily dominant. The
advantage of $\widehat{P}_\nu$ over $P_\nu$ is that when $\langle
\kappa,\alpha_i^\vee\rangle = -m<0$, it follows a straightening rule similar to
that for Weyl characters,
$\chi_\kappa(\mathbf{a})=-\chi_{\kappa+(m-1)\alpha_i}(\mathbf{a})$. The
addition of the variable $t$ leads to a more complicated relation:
\begin{equation}
    \widehat{P}_\kappa(t;\mathbf{a}) = t \widehat{P}_{s_i\kappa}(t;\mathbf{a})
    - (1-t)\sum_{j=1}^{m-1} \widehat{P}_{\kappa+ j\,\alpha_i}(t;\mathbf{a})\,.
\end{equation}
The upshot is that, applied repeatedly, this gives a way to recast
$\widehat{P}_\kappa$ into a sum involving only dominant weights, and the
procedure terminates after a finite number of steps:
\begin{equation}\label{eqn-app:HLstraightening}
    \widehat{P}_{\kappa}
    = \sum_{\nu \text{ dom.}} \widetilde{c}_{\kappa\nu}(t) \widehat{P}_\nu\,.
\end{equation}
Going back to normalized Hall--Littlewood polynomials, we can now obtain a way
to find them by recurrence. Assuming we know $P_\mu$ and $P_\nu$ for every
$\nu<\mu+\gamma$, with $\mu$ and $\gamma$ dominant, we have the recurrence
relation
\begin{equation}
    P_{\mu + \gamma}(t;\mathbf{a}) = \chi_\gamma(\mathbf{a})\, P_\mu(t;\mathbf{a})
    - \sum_{\nu<{\mu + \gamma}} b_{\nu}(t)\, P_\nu(t;\mathbf{a})\,,
\end{equation}
where the $\widetilde{c}_{\mu+\eta,\nu}(t)$ are the straightening coefficients
of equation \eqref{eqn-app:HLstraightening}, with
$\widetilde{c}_{\kappa\nu} = \delta_{\kappa\nu}$ for dominant $\kappa$, and
\begin{equation}
    b_\nu(t) = \frac{\mathcal{W}_\nu(t)}{\mathcal{W}_\mu(t)}
    \sum_{\eta\in\text{Wt}(\bm{R}_{\gamma})}
	m_\eta\,\widetilde{c}_{\mu+\eta,\nu}(t)\,.
\end{equation}

This is far more efficient than computing the sum over Weyl group elements as it
reduces to finding the weight system of $\bm{R}_\gamma$ and taking tensor
products of irreducible representations -- for which fast algorithms exist --
and performing addition of polynomials. The procedure described above is
implemented in \texttt{pynkin v0.2.0} \cite{pynkin}, which we have used to find
Hall--Littlewood polynomials and perform their branching under the nilpotent
orbits. For instance, for the weight $\nu = 8\theta = 8 \omega_2$ of
$\mathfrak{e}_8$ corresponding to the irreducible representation $\bm{26\,
284\, 473\, 168\, 750}$, the Hall--Littlewood polynomial $P_{8\theta}$ -- as
well as those of the weights $\mu<8\theta$ which are generated during the
recurrence -- are found in about ten minutes on a standard laptop. On the other
hand, the sum over the Weyl group, even using equation
\eqref{eqn:app-HL-reduced-weyl}, quickly runs out of memory. This enables the
computation of the index for class $\mathcal{S}$ theories of any ADE type to
orders that are impossible to reach via the Weyl sum.

\section{Anomaly Polynomials when \texorpdfstring{$\lambda_1=0$}{λ₁ = 0}}\label{app:I8-lambda0}

In Section \ref{sec:anomalies}, we have found that when $\lambda_1\neq0$ the
anomaly polynomial can be obtained by a simple subtraction procedure, including
terms related to the semisimple part $\mathfrak{f}_\rho$ of the flavor
symmetry. We give additional examples when $\lambda_1=0$, where we show that,
decomposing $\mathfrak{f}_\rho$ in terms of the semisimple part of
$\mathfrak{g}_0$, the anomaly polynomial can be recovered
exactly. Furthermore, in some cases, it is possible to recover the full,
flavor-enhanced anomaly polynomial. To understand them, however, we need to
deal with Abelian factors, as they are involved in the enhancement. In the
sequel, we always write $\mathfrak{f}_\rho^\text{naive}$ for the semisimple part
of $\mathfrak{g}_0$, and when $\lambda_1 = 0$, we have
$\mathfrak{f}_\rho^\text{naive}\subset\mathfrak{f}_\rho\subset
\mathfrak{g}_{-K}\oplus\mathfrak{g}_0\oplus\mathfrak{g}_K$ as the flavor
enhances.

In six dimensions, taking $\mathfrak{u}(1)$ flavor symmetries into account adds
a layer of complexity, as these symmetries can be broken by an ABJ anomaly. It
appears in the anomaly polynomial as terms of the form
$I\supset Q_{ai} \widetilde{\mathsf{P}}_a \Tr \mathsf{G}_i^3$, where
$\mathsf{G}_i$ is a non-Abelian \emph{gauge} field strength, and
$\widetilde{\mathsf{P}}_a$ that of the Abelian flavor background. If one finds such a term, it means that the would-be symmetry is broken
by quantum effects. If there are multiple factors, it is sometimes possible to
rotate to a new basis $\mathsf{P}_a$ such that a subset satisfies
$Q_{ai}\mathsf{P}_a = 0$, in which case the flavor symmetry associated with
$\mathsf{P}_a$ is genuine \cite{Apruzzi:2020eqi}.

Generically, each hypermultiplet charged under an $\mathfrak{su}(k)$ with
$k\geq3$ gives rise to a candidate $\mathfrak{u}(1)$ symmetry. In the basis
free of ABJ anomalies, this means that multiple hypermultiplets can be charged
under the symmetry, and the $\mathfrak{u}(1)$ is said to be ``delocalized''
over the quiver. We will not give details here and merely quote the result; see
\cite{Ahmed:2023lhj} for a recent discussion of $\mathfrak{u}(1)$ symmetries
appearing in orbi-instantons.

For the orbi-instanton $\mathcal{O}_{N,K}$, one finds that the $\mathfrak{u}(1)$
symmetry is delocalized over the $\mathfrak{su}(K)$ plateau, with the following
charges for the hypermultiplets:
\begin{equation}
    \begin{tikzpicture}[baseline=(c1.base),
        every node/.style={inner sep=1.5pt}]
        \node (e) {$[\fe_8]$};
        \node (c1) [right=0mm of e] {$1$};
        \node (c2) [right=0mm of c1] {$2$};
        \node (c3) [right=4mm of c2] {$\overset{\fsu_2}{2}$};
        \node (c4) [right=4mm of c3] {$\cdots$};
        \node (c5) [right=4mm of c4] {$\overset{\fsu_K}{2}$};
        \node (c6) [right=8mm of c5] {$\overset{\fsu_K}{2}$};
        \node (c7) [right=8mm of c6] {$\cdots$};
        \node (c8) [right=8mm of c7] {$\overset{\fsu_K}{2}$};
        \node (f) [right=8mm of c8] {$[\fsu(K)]$};
        \node (d) [below=6mm of c5] {$[1]$};
        \draw (c2) -- (c3) -- (c4) -- (c5);
        \draw[blue, thick] (c5) -- node[right]{\scriptsize $K$} (d);
        \draw[blue, thick] (c5) -- node[above]{\scriptsize $-1$} (c6)
            -- node[above]{\scriptsize $-1$} (c7)
            -- node[above]{\scriptsize $-1$} (c8)
            -- node[above]{\scriptsize $-1$} (f);
    \end{tikzpicture} \,,
\end{equation}
where we have indicated hypermultiplets with a line along with their charge for
clarity. Computing the anomaly polynomial follows the standard algorithm, and
in the ABJ-free basis we find:
\begin{align}
    I_8(\mcO_{N,K}) =\;& \tfrac{1}{2}(J,J)_{B_{N+K}}
        - \frac{K(K^2-1)}{6}c_2(\mathsf{R})
        \Big(c_2(\mathsf{F}_{\fe_8}) + \tfrac{1}{4}p_1(\mathsf{T})\Big)
        - \frac{K(K^2-1)(K^2-9)}{60}c_2(\mathsf{R})^2 \notag\\
    & + (N+K)\,I_8^\text{tens.}
        + \Big(N(K^2-1) + \frac{(K-1)(K-2)(2K+3)}{6}\Big)
        I^\text{vec.}_\text{singl.} \label{eqn:app-I8-OI-U}\\
    & + \widehat{A}(\mathsf{T})\Big(\frac{K(K^2-1)}{3}
        + K\,e^{iK\mathsf{P}_D} + K^2(N-1)\,e^{-i\mathsf{P}_D}
        + K\,\text{ch}_{\overline{\bm{K}}}(\mathsf{F}_{\fsu_K})\,
        e^{-i\mathsf{P}_D}\Big)\Big|_8\,, \notag
\end{align}
where $\mathsf{P}_D$ is the background field strength of the delocalized
$\mathfrak{u}(1)$, and the quantity $J$ of the GS term is now:
\begin{equation}
    \begin{aligned}
        J =\;& K\,c_2(\mathsf{R})\,\varrho_{B_{N+K}}
            - \Big(2c_2(\mathsf{F}_{\fe_8}) + \frac{1}{2}p_1(\mathsf{T})
            + (K^2-2)\,c_2(\mathsf{R})\Big)\omega_1
            - c_2(\mathsf{F}_{\fsu_K})\,\omega_{N+K}\\
        & - K\,\mathsf{P}_D^2\bigg(\sum_{i=K+1}^{N+K}\omega_i
            + \frac{(K-1)}{2}\,\omega_{K+1}\bigg)\,.
    \end{aligned}
\end{equation}
The notation is the same as in Section \ref{sec:anomalies}. Under an RG flow
associated with a discrete homomorphism, the $\mathfrak{u}(1)\oplus
\mathfrak{su}(K)$ flavor is unaffected, and neither is involved in the
subtraction procedure. However, $\mathsf{P}_D$ may participate in the
enhancements. To see this, we will consider discrete homomorphisms similar to
those in Section \ref{sec:I8examples}, but where $\lambda_1=0$.

\paragraph{Enhancement with \texorpdfstring{$K=7$}{K=7} and \texorpdfstring{$\lambda_\rho^\vee= \omega_{3'}^\vee + \omega_{4'}^\vee$}{λ=ω3'+ω4'}:} 
This is the second example of Section \ref{sec:I8examples},
now with $K=7$ instead of $K=8$ to ensure $\lambda_1=0$. We then have the
enhancement $\mathfrak{f}_\rho^\text{naive} =
\mathfrak{su}(6)\oplus\mathfrak{su}(2)\to \mathfrak{f}_\rho =
\mathfrak{su}(7)_\text{enh.}\oplus \mathfrak{su}(2)$, which can be seen from the tensor
branch:
\begin{equation}\label{eqn:enhancement-K=7-quiver}
    \begin{tikzpicture}[baseline=(c1.base),
        every node/.style={inner sep=1.5pt}]
        \node (e) {$[\fsu(2)\oplus \mathfrak{u}(1)_E]$};
        \node (c1) [right=0mm of e] {$\overset{\vphantom{\fsu_7}}{1}$};
        \node (c2) [right=0mm of c1] {$\overset{\fsu_7}{2}$};
        \node (c3) [right=7mm of c2] {$\overset{\fsu_7}{2}$};
        \node (c4) [right=7mm of c3] {$\cdots$};
        \node (c5) [right=7mm of c4] {$\overset{\fsu_7}{2}$};
        \node (f) [right=7mm of c5] {$[\fsu(7)]$};
        \node (d) [below=6mm of c2] {$[\fsu(7)_\text{enh.}]$};
        \draw[blue, thick] (c2) -- node[right]{\scriptsize $1$} (d);
        \draw[blue, thick] (c2) -- node[above]{\scriptsize $-1$} (c3)
            -- node[above]{\scriptsize $-1$} (c4)
            -- node[above]{\scriptsize $-1$} (c5)
            -- node[above]{\scriptsize $-1$} (f);
    \end{tikzpicture} \,.
\end{equation}
The $\fu(1)_E$ finds its origin in the E-string, as 
$\mathfrak{su}(2)\oplus\mathfrak{u}(1)_E\subset \mathfrak{e}_8$ is the
commutant of the gauged $\mathfrak{su}(7)$ subalgebra. We denote the enhanced
flavor $\mathfrak{su}(7)_\text{enh.}$ to avoid confusion with the usual
$\mathfrak{su}(K=7)$ that plays no role in this particular breaking.

The $\mathbb{Z}$-grading of the adjoint representation under $\fg_0\supset\mathfrak{f}_\rho^\text{naive}\oplus\mathfrak{u}(1)_E$ only
depends on $\lambda^\vee_\rho$, and is therefore that of equation
\eqref{eqn:example-2-I8}. Reintroducing $\mathfrak{u}(1)_E$, the decomposition
of the second Chern class is now:
\begin{equation}
    c_2(\mathsf{F}_{\fe_8}) = 21\,c_2(\mathsf{R}) + c_2(\mathsf{F}_{\fsu_6})
        + c_2(\mathsf{F}_{\fsu_2}) + 7\,\mathsf{P}_E^2\,,
\end{equation}
where $\mathsf{P}_E$ is the background of the $\fu(1)_E\subset\fg_0$ generated
by $E = 4\,\omega_{3'}^\vee - 3\,\omega_{4'}^\vee$, and orthogonal to
$\lambda^\vee_\rho$ as required. The decoupled modes are given by equation
\eqref{I8-decoupling-homs}, where each mode now also carries a factor
$e^{iq_E\mathsf{P}_E}$, with $q_E = \langle E,\alpha\rangle = 4n_{3'} -
3n_{4'}$ the charge of the root $\alpha = \sum_i n_i\alpha_i$. Starting from
equation \eqref{eqn:app-I8-OI-U} with $K=7$, the subtraction procedure gives an
anomaly polynomial $I_8^\text{sub.}$. The contributions of the ramp and of the
decoupled modes combine, and the result can be written as a pairing over
$B_{N+1}$, that is over the $N+1$ curves of the infrared quiver above:
\begin{equation}\label{eqn:app-K7-Isub}
    \begin{aligned}
        I_8^\text{sub.} =\;& \frac{1}{2}(J^\text{sub.}, J^\text{sub.})_{B_{N+1}}
            + (N+1)\,I_8^\text{tens.} + 48N\, I^\text{vec.}_\text{singl.}\\
        & + \widehat{A}(\mathsf{T})\bigg(
            7\,\big[\text{ch}_{\overline{\bm{6}}}(\mathsf{F}_{\fsu_6})
            + e^{7i\mathsf{P}_D}\big]
            + 49(N-1)\,e^{-i\mathsf{P}_D}
            + 7\,\text{ch}_{\overline{\bm{7}}}(\mathsf{F}_{\fsu_7})\,
            e^{-i\mathsf{P}_D}\bigg)\bigg|_8\,,
    \end{aligned}
\end{equation}
where we keep the same notation as in Section \ref{sec:anomalies} for the
pairing related to the GS term, and we defined:
\begin{equation}\label{eqn:app-K7-Jsub}
    \begin{aligned}
        J^\text{sub.} =\;& 7\,c_2(\mathsf{R})\,\varrho_{B_{N+1}}
            - \big(5\,c_2(\mathsf{R}) + 2\,c_2(\mathsf{F}_{\fsu_2})
            + 14\,\mathsf{P}_E^2
            + \frac{1}{2}p_1(\mathsf{T})\big)\omega_1\\
        & - \big[c_2(\mathsf{F}_{\fsu_6}) + 21\,\mathsf{P}_D^2\big]
            \omega_2
            - 7\,\mathsf{P}_D^2\sum_{i=2}^{N+1}\omega_i
            - c_2(\mathsf{F}_{\fsu_7})\,\omega_{N+1}\,.
    \end{aligned}
\end{equation}

$I_8^\text{sub.}$ is written in terms of the background $\mathsf{P}_D$ of the
ultraviolet delocalized $\fu(1)_D$. The delocalized $\fu(1)$ of the infrared
theory, with the charges of equation \eqref{eqn:enhancement-K=7-quiver}, is
different, and we denote it $\fu(1)'_D$, with background $\mathsf{P}'_D$. It
commutes with $\fsu(7)_\text{enh.}$, whose background we denote
$\mathsf{F}_\text{enh.}$. To compare the two, we decompose
\begin{equation}\label{eqn:decomp-fund-su7}
    \fsu(7)_\text{enh.}\to\fsu(6)\oplus\fu(1)_H\,,\qquad
    \overline{\bm{7}}\to\overline{\bm{6}}_{-1}\oplus\bm{1}_{6}\,,
\end{equation}
where the subscripts are the charges under the generator $H$ of $\fu(1)_H$.
The hypermultiplets that are not on the ramp, including the original dangling
hypermultiplet, are not affected by the flow, and therefore keep their
$\fu(1)_D$ charges, $-1$ and $7$, respectively. The dangling multiplet becomes
the singlet under the decomposition in equation \eqref{eqn:decomp-fund-su7}.
Since $\fu(1)_D$ commutes with $\fsu(6)\subset\fe_8$, the $\bm{6}$ has a common
charge $q$, and the absence of an ABJ anomaly at the first $\fsu(7)$ gauge node,
$6q + 7 - 7 = 0$, imposes $q = 0$. This gives us a relation between the charges,
namely $Q_D = Q'_D + H$.

The background $\mathsf{P}_D$ thus switches on both $\fu(1)'_D$ and $H$: the
subtraction sees both $\mathsf{P}'_D=\mathsf{P}_D$ and
$\mathsf{P}_H=\mathsf{P}_D$, with $\mathsf{P}_H$ the background of $\fu(1)_H$.
The seven hypermultiplets in the fundamental of $\fsu(7)_\text{enh.}$ couple to
the backgrounds as in the subtraction: six of them form a $\bm{6}$ of $\fsu(6)$
with $\fu(1)_D$ charge $0$, and the remaining one has charge $7$. This gives the
replacements
\begin{equation}
    c_2(\mathsf{F}_\text{enh.}) = c_2(\mathsf{F}_{\fsu_6})
        + 21\,\mathsf{P}_D^2\,,\qquad
    \text{ch}_{\overline{\bm{7}}}(\mathsf{F}_\text{enh.})\,e^{i\mathsf{P}'_D}
        = \text{ch}_{\overline{\bm{6}}}(\mathsf{F}_{\fsu_6})
        + e^{7i\mathsf{P}_D}\,,
\end{equation}
which are precisely the terms in square brackets in $I_8^\text{sub.}$ and
$J^\text{sub.}$.

Since $\fsu(6)$ is visible in the subtraction, these relations can be
inverted, and the subtraction procedure gives the full anomaly polynomial,
including the enhanced and Abelian terms.

\paragraph{Enhancement with \texorpdfstring{$K=4$}{K=4} and \texorpdfstring{$\lambda_\rho^\vee= m\omega_{2}^\vee$}{λ=mω2}:}
Unfortunately, it is not always possible to obtain the complete anomaly
polynomial. To see this, we come back to the example $\lambda_\rho^\vee = m
\omega_2^\vee$ with $K=4$. With the Abelian factors, we have
\begin{equation}\label{eqn:app-K4-TB}
    \begin{aligned}
        m=1:\quad &
        \begin{tikzpicture}[baseline=(c1.base),
            every node/.style={inner sep=1.5pt}]
            \node (e) {$[\fe_7]$};
            \node (c1) [right=0mm of e] {$\overset{\vphantom{\fsu_2}}{1}$};
            \node (c2) [right=0mm of c1] {$\overset{\fsu_2}{2}$};
            \node (c3) [right=7mm of c2] {$\overset{\fsu_3}{2}$};
            \node (c4) [right=7mm of c3] {$\overset{\fsu_4}{2}$};
            \node (c5) [right=7mm of c4] {$\overset{\fsu_4}{2}$};
            \node (c6) [right=7mm of c5] {$\cdots$};
            \node (c7) [right=7mm of c6] {$\overset{\fsu_4}{2}$};
            \node (f) [right=7mm of c7] {$[\fsu(4)]$};
            \node (d1) [below=6mm of c2] {$[1]$};
            \node (d2) [below=6mm of c4] {$[1]$};
            \draw[ForestGreen, thick] (c2) -- node[right]{\scriptsize $6$} (d1);
            \draw[ForestGreen, thick] (c2)
                -- node[above]{\scriptsize $-2$} (c3)
                -- node[above]{\scriptsize $-1$} (c4);
            \draw[blue, thick] (c4) -- node[right]{\scriptsize
                ${\color{blue}4}$, ${\color{ForestGreen}-3}$} (d2);
            \draw[blue, thick] (c4) -- node[above]{\scriptsize $-1$} (c5)
                -- node[above]{\scriptsize $-1$} (c6)
                -- node[above]{\scriptsize $-1$} (c7)
                -- node[above]{\scriptsize $-1$} (f);
        \end{tikzpicture} \,, \\[2mm]
        m=2:\quad &
        \begin{tikzpicture}[baseline=(c1.base),
            every node/.style={inner sep=1.5pt}]
            \node (e) {$[\fe_7]$};
            \node (c1) [right=0mm of e] {$\overset{\vphantom{\fsu_2}}{1}$};
            \node (c2) [right=0mm of c1] {$\overset{\fsu_2}{2}$};
            \node (c4) [right=7mm of c2] {$\overset{\fsu_4}{2}$};
            \node (c5) [right=7mm of c4] {$\overset{\fsu_4}{2}$};
            \node (c6) [right=7mm of c5] {$\cdots$};
            \node (c7) [right=7mm of c6] {$\overset{\fsu_4}{2}$};
            \node (f) [right=7mm of c7] {$[\fsu(4)]$};
            \node (d) [below=6mm of c4] {$[\fsu(2)]$};
            \draw (c2) -- (c4);
            \draw[blue, thick] (c4) -- node[right]{\scriptsize $2$} (d);
            \draw[blue, thick] (c4) -- node[above]{\scriptsize $-1$} (c5)
                -- node[above]{\scriptsize $-1$} (c6)
                -- node[above]{\scriptsize $-1$} (c7)
                -- node[above]{\scriptsize $-1$} (f);
        \end{tikzpicture} \,,
    \end{aligned}
\end{equation}
with $N$ curves carrying $\fsu(4)$ in both cases. The case $m=1$ has
$\lambda_1=2$, and we include it for comparison with the enhanced case $m=2$,
for which $\lambda_1=0$. The charges in blue are those
of the delocalized $\fu(1)$, with background $\mathsf{P}_D$ for $m=1$ and
$\mathsf{P}'_D$ for $m=2$, and those in green are those of $\fu(1)_E$, with
background $\mathsf{P}_E$, normalized such that charges are integers.

As we have seen in Section \ref{sec:vacuum}, the vacuum only preserves a
subalgebra $\mathfrak{f}_\rho^\text{vac}\subset\mathfrak{g}_0$, and as far as
the subtraction procedure goes, we can treat the enhanced case at the same time
as $K>2m$. The replacement rule for the second Chern class and the decoupled
modes are given by equations \eqref{eqn:replacement-I8-homs} and
\eqref{I8-decoupling-homs}, with $I_\rho = m^2$, and with the $\bm{56}$ and the
singlet of $\fe_7$ at grades $m$ and $2m$, see Section \ref{sec:I8examples}:
\begin{equation}
    c_2(\mathsf{F}_{\fe_8}) = m^2\,c_2(\mathsf{R})
        + c_2(\mathsf{F}_{\fe_7})\,,\qquad
    I_8^\text{dec.} = \frac{1}{2}\,\widehat{A}(\mathsf{T})\Big(
        \text{ch}_{\bm{m}}(\mathsf{R})\,
        \text{ch}_{\bm{56}}(\mathsf{F}_{\fe_7})
        + \text{ch}_{\bm{2m}}(\mathsf{R})\Big)\Big|_8\,.
\end{equation}
We immediately see that, contrary to the example above, we are missing the
Abelian factor in the decomposition $\mathfrak{e}_8\to \mathfrak{e}_7\oplus
\mathfrak{u}(1)_E$. This comes from the fact that, since $\mathfrak{e}_7$ has
rank seven, we cannot write a generator of $\mathfrak{u}(1)_E$ that is
perpendicular to $\lambda^\vee_\rho$, and can only perform the decomposition
$\mathfrak{e}_8\to\mathfrak{f}_\rho^\text{vac}=\mathfrak{e}_7$. One may then
ask whether it is possible to recover terms related to $\mathfrak{u}(1)_E$ in
the anomaly polynomial similarly to the previous example.

A computation
from the tensor branch description shows that, for $m=1$, the anomaly
polynomial, including the $\mathfrak{u}(1)_E$ factor, is given by
\begin{equation}
    \begin{aligned}
        I_8\big(\mcO_{N,4}(\rho)\big) =\;& \frac{1}{2}(J,J)_{B_{N+3}}
            + (N+3)\,I_8^\text{tens.}
            + (15N+11)\,I^\text{vec.}_\text{singl.}\\
        & + \widehat{A}(\mathsf{T})\Big(2\,e^{6i\mathsf{P}_E}
            + 6\,e^{-2i\mathsf{P}_E} + 12\,e^{-i\mathsf{P}_E}
            + 4\,e^{i(4\mathsf{P}_D-3\mathsf{P}_E)}\\
        & \qquad
            + 16(N-1)\,e^{-i\mathsf{P}_D}
            + 4\,\text{ch}_{\overline{\bm{4}}}(\mathsf{F}_{\fsu_4})\,
            e^{-i\mathsf{P}_D}\Big)\Big|_8\,,
    \end{aligned}
\end{equation}
with the GS term now more complicated, as each hypermultiplet of the ramp has
a different charge:
\begin{equation}
    \begin{aligned}
        J =\;& c_2(\mathsf{R})\Big(2\,\omega_1 + 2\,\omega_2 + 3\,\omega_3
            + 4\sum_{i=4}^{N+3}\omega_i\Big)
            - \Big(2\,c_2(\mathsf{F}_{\fe_7})
            + \frac{1}{2}p_1(\mathsf{T})\Big)\omega_1
            - c_2(\mathsf{F}_{\fsu_4})\,\omega_{N+3}\\
        & - 4\,\mathsf{P}_D^2\Big(\sum_{i=4}^{N+3}\omega_i
            + \frac{3}{2}\,\omega_4\Big)
            - 24\,\mathsf{P}_E^2\,\omega_2 - 6\,\mathsf{P}_E^2\,\omega_3
            + \big(12\,\mathsf{P}_D\mathsf{P}_E - 6\,\mathsf{P}_E^2\big)
            \omega_4\,.
    \end{aligned}
\end{equation}
Setting $\mathsf{P}_E=0$ gives exactly $I_8^\text{sub.}$, but none of the terms
involving $\mathsf{P}_E$ can be obtained from the subtraction. This shows a
general behavior: a non-trivial discrete homomorphism with $\lambda_1\neq0$
always has Abelian factors, but the subtraction procedure cannot recover all of
them: one is always missing, as one direction
of $\mathfrak{g}_0$ cannot be made orthogonal to $\lambda_\rho^\vee$.

Furthermore, even in the case $m=2$, we cannot uniquely recover the terms
involving the enhanced $\mathfrak{su}(2)$ flavor using the same reasoning as in
the first example. Indeed, from the tensor branch, one finds
\begin{equation}
    \begin{aligned}
        I_8\big(\mcO_{N,4}(\rho)\big) =\;& \frac{1}{2}(J,J)_{B_{N+2}}
            + (N+2)\,I_8^\text{tens.}
            + (15N+3)\,I^\text{vec.}_\text{singl.}\\
        & + 4\widehat{A}(\mathsf{T})\Big(2
            + \,\text{ch}_{\overline{\bm{2}}}(\mathsf{F}_{\fsu_2})\,
            e^{2i\mathsf{P}'_D}
            + 4(N-1)\,e^{-i\mathsf{P}'_D}
            + \,\text{ch}_{\overline{\bm{4}}}(\mathsf{F}_{\fsu_4})\,
            e^{-i\mathsf{P}'_D}\Big)\Big|_8\,,
    \end{aligned}
\end{equation}
with
\begin{equation}\label{eqn:app-m=2-J}
    \begin{aligned}
        J =\;& c_2(\mathsf{R})\Big(2\,\omega_1 + 2\,\omega_2
            + 4\sum_{i=3}^{N+2}\omega_i\Big)
            - \Big(2\,c_2(\mathsf{F}_{\fe_7})
            + \frac{1}{2}p_1(\mathsf{T})\Big)\omega_1
            - c_2(\mathsf{F}_{\fsu_4})\,\omega_{N+2}\\
        & - \big[c_2(\mathsf{F}_{\fsu_2}) + 2\,\mathsf{P}_D'^2\big]\omega_3
            - 4\,\mathsf{P}_D'^2\sum_{i=3}^{N+2}\omega_i\,.
    \end{aligned}
\end{equation}
The delocalized $\mathfrak{u}(1)$ has different charge assignments and
background $\mathsf{P}'_D$. Comparing this expression with the anomaly
polynomial $I_8^\text{sub.}$ obtained via the subtraction procedure, one must set $\mathsf{P}'_D = \mathsf{P}_D$, and make the replacements
$c_2(\mathsf{F}_{\fsu_2}) = 4\,\mathsf{P}_D^2$ and
$\text{ch}_{\overline{\bm{2}}}(\mathsf{F}_{\fsu_2})\,e^{2i\mathsf{P}'_D}= 1+
e^{4i\mathsf{P}_D}$. Contrary to the case of $\fsu(7)_\text{enh.}$, however,
these relations cannot be inverted: no non-Abelian factor of the subtraction is
contained in $\fsu(2)$. $I_8^\text{sub.}$ therefore determines the anomaly
polynomial only up to terms proportional to $c_2(\mathsf{F}_{\fsu_2}) -
4\,\mathsf{P}_D'^2$, such as a shift of the coefficient of
$c_2(\mathsf{F}_{\fsu_2})$ in the square bracket in equation
\eqref{eqn:app-m=2-J}.

For the Hall--Littlewood index, the enhancement and the Abelian symmetries are
always visible from the contribution of their moment map at order $\tau^2$. For
the anomaly polynomial, while we have not systematically studied them, we
observed that if the Abelian symmetry is $\fu(1)_D$ or is orthogonal to
$\lambda_\rho^\vee$, it can always be recovered by the subtraction procedure.
Furthermore, if part of the flavor is enhanced to $\mathfrak{su}(n)$ with $n>4$, then its
contribution to the anomaly polynomial can also be obtained without looking at
the IR description.\footnote{When the enhancement is from $\fsu(n-1)\oplus\fu(1)$, as for $\fsu(7)_\text{enh.}$ above, the condition $n>4$ ensures that $\fsu(n-1)\subset\ff_\rho^\text{naive}$ has an independent quartic Casimir invariant, and the terms involving the background of $\fsu(n)$ are then fixed by their restriction to $\fsu(n-1)$.} Otherwise, in the examples we considered, the knowledge of
the tensor branch description is necessary to obtain the complete anomaly
polynomial.

\section{Further Examples of \texorpdfstring{$E_8$}{E8} Flows}\label{app:more-flows}

In this appendix we collect additional examples validating our proposal. In all but one of these cases an E-type class $\mathcal{S}$ description is available and we can compute the index of the Higgsed theory directly. This can be precisely matched starting from the index of the unbroken theory and running the prescription described in Section \ref{sec:HLrho}. In particular, we will consider the theories
\begin{equation}
    \begin{aligned}
        \mcO_{1,4} :& \quad [\fe_8] \, 1 \, 2 \, \overunderset{\fsu_2}{}{2} \, \overset{\fsu_3}{2}\,\overset{\fsu_4}{2} \, [\fsu(5)] \,,
        \qquad &&\text{class } \mathcal{S} : \quad
        \mathcal{S}_{\fe_8}\langle C_{0,3} \rangle \{0,A_4,E_8(a_1)\} \,;
        \\
        \mcO_{2,3} :& \quad [\fe_8] \, 1 \, 2 \, \overunderset{\fsu_2}{}{2} \, \overunderset{\fsu_3}{[1]}{2}\,\overset{\fsu_3}{2} \, [\fsu(3)] \,,
        \qquad &&\text{class } \mathcal{S} : \quad
        \mathcal{S}_{\fe_8}\langle C_{0,3} \rangle \{0,A_4+A_1,E_8(a_1)\} \,;
        \\
        \mcO_{1,2} :& \quad [\fe_8] \, 1 \, 2 \, \overunderset{\fsu_2}{}{2} \, [\fg_2] \,,
        \qquad &&\text{class } \mathcal{S} : \quad
        \mathcal{S}_{\fe_7}\langle C_{0,3} \rangle \{0,2A_2,E_7(a_1)\} \,.
    \end{aligned}
\end{equation}
We start with the example of $\mcO_{1,2}$. This theory has a rich enhancement structure that allows us to validate our proposals in a very special setup. In this case we show in detail how the prescription to Higgs the index still holds even in the presence of so many enhancing symmetries and discuss the relation between class $\mathcal{S}$ puncture closure and discrete embeddings of the orbi-instanton. Then we move on to the other theories. For these cases we have checked that we can reproduce via Higgsing the indices of theories in Table \ref{tab:oi-ind-brakings}. Furthermore, even if we do not show explicitly the procedure at work, we list their indices in Appendix \ref{appendix:O14O23-breakings}.

\subsection{Flows from \texorpdfstring{$\mathcal{O}_{1,2}$}{O₁,₂} with \texorpdfstring{$\lambda_1 = 0$}{λ₁ = 0}}\label{app:O12flows}

We apply the prescription of Section \ref{sec:HLrho} to the two flows from $\mathcal{O}_{1,2}$, which are triggered by the homomorphisms $\rho : \mathbb{Z}_2 \rightarrow E_8$ with $\lambda_2 = 1$ and with $\lambda_{2'} = 1$, and which both have $\lambda_1 = 0$. The $\mathfrak{e}_8$ flavor symmetry of $\mathcal{O}_{1,2}$ is not manifest on a full puncture in equation \eqref{eqn:O12O14classS}, and so, unlike in Section \ref{sec:HLlambda2}, neither of these flows is the partial closure of a full puncture of type $\mathfrak{e}_8$; we return to their relation to the closure of the punctures of type $\mathfrak{e}_7$ below. The tensor branch configurations of the infrared SCFTs are
\begin{equation}\label{eqn:O12Z2TB}
    \lambda_2 = 1 \,: \quad [\mathfrak{e}_7] \,\, 1 \,\, \overset{\mathfrak{su}_2}{2} \,\, [\mathfrak{so}(7)] \,, \qquad\qquad \lambda_{2'} = 1 \,: \quad \overset{\mathfrak{sp}_1}{1} \,\, [\mathfrak{so}(20)] \,,
\end{equation}
whose Higgs branches have dimension $63$ and $46$, respectively; these are smaller than the dimension of the Higgs branch of $\mathcal{O}_{1,2}$, which is $92$, by $29$ and by $46$, as required by equation \eqref{eqn:introDHB}. In both cases, the flavor symmetry $\mathfrak{f}_\rho \oplus \mathfrak{su}(2)$ is enhanced, as the quivers are short: $\mathfrak{e}_7 \oplus \mathfrak{su}(2) \oplus \mathfrak{su}(2)$ enhances to $\mathfrak{e}_7 \oplus \mathfrak{so}(7)$, and $\mathfrak{so}(16) \oplus \mathfrak{su}(2)$ enhances to $\mathfrak{so}(20)$.

Consider first $\lambda_2 = 1$. The adjoint representation of $\mathfrak{e}_8$ decomposes as in Section \ref{sec:HLlambda2}, and the decoupled modes are $(\bm{1}, \bm{56}) \oplus (\bm{2}, \bm{1})$. Organizing the plethystic logarithm in equation \eqref{eqn:PLO12} by grade, replacing $x \rightarrow \tau^{-1} x$, and setting $x = 1$, we find
\begin{equation}\label{eqn:PLO12l2}
    \begin{aligned}
        \operatorname{PL}[\mathcal{I}_{\mathcal{O}_{1,2}}]\big|_{x \rightarrow \tau^{-1}} \,=\,\,& \tau \big[ (\bm{56},\bm{1}) + (\tau + \tau^{-1})\,(\bm{1},\bm{1}) \big] \\
        &{}+ \tau^{2}\big[ (\bm{133},\bm{1}) + (\bm{1},\bm{14}) + (\bm{1},\bm{7}) \big] + \tau^{3}\,(\bm{56},\bm{1}+\bm{7}) + O(\tau^{4}) \,,
    \end{aligned}
\end{equation}
where each term is written as a representation of $\mathfrak{e}_7 \oplus \mathfrak{g}_2$.\footnote{As in Section \ref{sec:HLlambda2}, the terms at orders $\tau^{12}$ to $\tau^{30}$ in equation \eqref{eqn:PLO12}, which we do not display, do not contribute at these orders, nor at those of equation \eqref{eqn:PLO12fixture} below, as none of them is moved below order $\tau^{7}$.} The first line is precisely the contribution of the decoupled modes. At order $\tau^2$, the $\bm{14}$ and the $\bm{7}$ of $\mathfrak{g}_2$ combine into the adjoint representation of $\mathfrak{so}(7)$, and, at order $\tau^3$, the $\bm{1}$ and the $\bm{7}$ combine into the spinor representation, such that
\begin{equation}\label{eqn:PLO12l2IR}
    \operatorname{PL}[\mathcal{I}_{\mathcal{O}_{1,2}(\rho)}] \,=\, \tau^{2}\big[ (\bm{133},\bm{1}) + (\bm{1},\bm{21}) \big] + \tau^{3}\,(\bm{56},\bm{8}) + O(\tau^{4}) \,,
\end{equation}
of $\mathfrak{e}_7 \oplus \mathfrak{so}(7)$. These are the moment map of the enhanced flavor symmetry in equation \eqref{eqn:O12Z2TB}, and a generator which is consistent with the tensor branch description, where the $\mathfrak{su}(2)$ gauge algebra couples the $\bm{56}$ of $\mathfrak{e}_7$ from the E-string to the half-hypermultiplets in the $(\bm{2}, \bm{8})$ of $\mathfrak{su}(2) \oplus \mathfrak{so}(7)$. The origin of the additional flavor currents is as described in Section \ref{sec:towers}: the $(\bm{1}, \bm{7})$ at order $\tau^2$ arises from the components of grade $2$ of the generator $(\bm{248}, \bm{7})$ at order $\tau^4$, which saturates the bound in equation \eqref{eqn:nontowerbound}. We also see that the infrared $\mathfrak{so}(7)$, and in particular its subalgebra $\mathfrak{su}(2) \subset \mathfrak{f}_\rho$ associated with the affine node, is distinct from the $\mathfrak{su}(2)$ subalgebra of $\mathfrak{e}_8$ generated by $E_{\pm\theta}$. The vacuum expectation value of the moment map along $E_{\theta}$ preserves the $\mathfrak{g}_2$, and so the decoupled mode $(\bm{2}, \bm{1})$ in the first line of equation \eqref{eqn:PLO12l2} is a singlet of $\mathfrak{g}_2$. Its term at order $\tau^0$ is the component of the moment map along $E_{\theta}$, and, as the $(\bm{1}, \bm{7})$ contains no singlet of $\mathfrak{g}_2$, its term at order $\tau^2$ is the component along $\lambda_\rho^\vee$; the component along $E_{-\theta}$ has $R_\rho = 4$. In particular, the component of grade $2$ of the generator of weight four in the tower, which is the singlet of $\mathfrak{su}(3)$ in the $(\bm{1}, \bm{7})$, does not decouple. Rather, it is the flavor current of the Cartan generator of $\mathfrak{so}(7)$ that is not contained in $\mathfrak{g}_2$. This Cartan generator is emergent, as it must be, since $\lambda_\rho^\vee$ is broken by the vacuum.

Although the $\mathfrak{e}_8$ flavor symmetry is not manifest, this flow is nevertheless related to the partial closure of a puncture. The $\mathfrak{su}(2)$ generated by $E_{\pm\theta}$ is the $\mathfrak{su}(2)$ factor of the flavor symmetry $\mathfrak{g}_2 \oplus \mathfrak{su}(2)$ of the $2A_2$ puncture, and a nilpotent vacuum expectation value for its moment map closes the $2A_2$ puncture to the $(A_3 + A_1)''$ puncture, whose flavor symmetry is $\mathfrak{so}(7)$. The relation between the wavefunctions of these two punctures removes only the Nambu--Goldstone modes of this $\mathfrak{su}(2)$, which make up the decoupled mode $(\bm{2}, \bm{1})$, and so the resulting class $\mathcal{S}$ theory, $\mathcal{S}_{\mathfrak{e}_7}\langle C_{0,3} \rangle \{ 0, (A_3 + A_1)'', E_7(a_1) \}$, must contain, in addition to $\mathcal{O}_{1,2}(\rho)$, the $28$ free hypermultiplets of the decoupled mode $(\bm{1}, \bm{56})$; indeed, its Higgs branch has dimension $91 = 63 + 28$. Computing the Hall--Littlewood index of this class $\mathcal{S}$ theory directly from equation \eqref{eqn:HLtrinion}, we find
\begin{equation}\label{eqn:PLO12fixture}
    \begin{aligned}
        \operatorname{PL}[\mathcal{I}] \,=\,\,& \tau\,(\bm{56},\bm{1}) + \tau^{2}\big[ (\bm{133},\bm{1}) + (\bm{1},\bm{21}) \big] + \tau^{3}\,(\bm{56},\bm{8}) \\
        &{}+ \tau^{4}\big[ (\bm{133},\bm{7}) - (\bm{1},\bm{1}) \big] - \tau^{5}\,(\bm{56},\bm{8}) \\
        &{}- \tau^{6}\big[ (\bm{1539},\bm{7}) + (\bm{1463},\bm{1}) + (\bm{133},\bm{7}+\bm{35}) + (\bm{1},2\,\bm{7}+\bm{21}) \big] + O(\tau^{7}) \,,
    \end{aligned}
\end{equation}
where each term is written as a representation of $\mathfrak{e}_7 \oplus \mathfrak{so}(7)$. The first term is the contribution of the free hypermultiplets, and the terms at orders $\tau^2$ and $\tau^3$ are precisely those in equation \eqref{eqn:PLO12l2IR}. The terms at orders $\tau^4$, $\tau^5$, and $\tau^6$ are reproduced from equation \eqref{eqn:PLO12} in the same way, where now the terms at orders $\tau^6$, $\tau^8$, and $\tau^{10}$ also contribute, and they extend equation \eqref{eqn:PLO12l2IR} to higher order.

For $\lambda_{2'} = 1$, the adjoint representation decomposes under $\mathfrak{e}_8 \rightarrow \mathfrak{so}(14) \oplus \mathfrak{u}(1)$ as
\begin{equation}
    \bm{248} \,\rightarrow\, \bm{91} \oplus \bm{1} \oplus x\,\overline{\bm{64}} \oplus x^{-1}\,\bm{64} \oplus (x^2 + x^{-2})\,\bm{14} \,,
\end{equation}
and the decoupled modes are $(\bm{1}, \overline{\bm{64}}) \oplus (\bm{2}, \bm{14})$. Proceeding in the same way, we find
\begin{equation}\label{eqn:PLO12l2p}
    \begin{aligned}
        \operatorname{PL}[\mathcal{I}_{\mathcal{O}_{1,2}}]\big|_{x \rightarrow \tau^{-1}} \,=\,\,& \tau \big[ (\bm{64},\bm{1}) + (\tau + \tau^{-1})\,(\bm{13}+\bm{1},\bm{1}) \big] \\
        &{}+ \tau^{2}\big[ (\bm{78},\bm{1}) + (\bm{13},\bm{7}) + (\bm{1},\bm{14}) + (\bm{1},\bm{7}) \big] + \tau^{3}\,(\bm{64},\bm{1}+\bm{7}) \\
        &{}- \tau^{4}\big[ (\bm{90},\bm{1}) + (\bm{13},\bm{7}) + (\bm{1},\bm{27}) + (\bm{1},\bm{1}) \big] + O(\tau^{5}) \,,
    \end{aligned}
\end{equation}
where each term is now written as a representation of $\mathfrak{so}(13) \oplus \mathfrak{g}_2$.\footnote{Here, none of the terms at orders $\tau^{12}$ to $\tau^{30}$ in equation \eqref{eqn:PLO12} is moved below order $\tau^{6}$.} The first line is again the contribution of the decoupled modes, and the remaining terms are
\begin{equation}
    \operatorname{PL}[\mathcal{I}_{\mathcal{O}_{1,2}(\rho)}] \,=\, \tau^{2}\,\bm{190} + \tau^{3}\,\bm{512} - \tau^{4}\,\bm{209} + O(\tau^{5}) \,,
\end{equation}
of $\mathfrak{so}(20)$, under the decomposition $\mathfrak{so}(20) \rightarrow \mathfrak{so}(13) \oplus \mathfrak{so}(7) \rightarrow \mathfrak{so}(13) \oplus \mathfrak{g}_2$. That is, we find the moment map of $\mathfrak{so}(20)$, together with a generator in a spinor representation at order $\tau^3$, which is the additional generator that was proposed in \cite{Hanany:2018uhm} to appear on the Higgs branch of $\mathfrak{sp}(1)$ with ten fundamental hypermultiplets at the superconformal point. At order $\tau^4$, we find relations in the traceless symmetric representation, $\bm{209}$, of $\mathfrak{so}(20)$. We have written equation \eqref{eqn:PLO12l2p} in terms of $\mathfrak{so}(13)$, rather than $\mathfrak{so}(14)$, for a reason: once the decoupled modes are removed, the terms at order $\tau^2$ do not form a representation of $\mathfrak{so}(14) \oplus \mathfrak{g}_2$ with non-negative multiplicities. This is the statement, at the level of the index, that the vacuum preserves only $\mathfrak{f}_\rho^{\text{vac}} = \mathfrak{so}(13)$, as in Table \ref{tbl:vacua}, and that the remainder of the infrared flavor symmetry is emergent. Unlike for $\lambda_2 = 1$, this flow does not lead to a class $\mathcal{S}$ theory with which we can compare. Up to conjugation in $E_8$, the vacuum expectation values lie along $E_{\theta}$ and along a root vector of the $\mathfrak{e}_7$ flavor symmetry of the full puncture, and closing both punctures accordingly leads to $\mathcal{S}_{\mathfrak{e}_7}\langle C_{0,3} \rangle \{ A_1, (A_3 + A_1)'', E_7(a_1) \}$, for which infinitely many terms of the sum in equation \eqref{eqn:HLtrinion} contribute at a fixed order in $\tau$, such that the Hall--Littlewood index is not well-defined. The agreement that we have found for $\lambda_{2'} = 1$ is therefore not guaranteed by a relation between wavefunctions.

In summary, the two flows from $\mathcal{O}_{1,2}$ are rather special compared to those from $\mathcal{O}_{1,4}$ in Section \ref{sec:HL_index}, as the quivers of the infrared SCFTs are short, and the flavor symmetry $\mathfrak{f}_\rho \oplus \mathfrak{su}(2)$ is enhanced to $\mathfrak{e}_7 \oplus \mathfrak{so}(7)$ for $\lambda_2 = 1$, and to $\mathfrak{so}(20)$ for $\lambda_{2'} = 1$. Nevertheless, they illustrate two further features of the prescription. First, the $\mathfrak{e}_8$ flavor symmetry of $\mathcal{O}_{1,2}$ is not manifest on a full puncture, and the flow with $\lambda_2 = 1$ is instead related to the closure of the $2A_2$ puncture to the $(A_3 + A_1)''$ puncture. The $\mathfrak{g}_2$ flavor symmetry of the $2A_2$ puncture, which is not contained in $\mathfrak{e}_8$, is preserved by the vacuum, and it identifies the decoupled mode with the component of the moment map along $\lambda_\rho^\vee$, while the component of grade $2$ of the generator of weight four in the tower becomes the flavor current of an emergent Cartan generator of $\mathfrak{so}(7)$. Second, for $\lambda_{2'} = 1$, the terms of the index at order $\tau^2$ do not form a representation of $\mathfrak{so}(14) \oplus \mathfrak{g}_2$ once the decoupled modes are removed; this is the statement, at the level of the index, that the vacuum preserves only $\mathfrak{f}_\rho^{\text{vac}} = \mathfrak{so}(13)$.

\begin{landscape}
  \begin{table}[p]
    \centering
    \setlength{\tabcolsep}{4pt}
    \renewcommand{\arraystretch}{1.05}
    \footnotesize
    \begin{adjustbox}{max width=\linewidth, max totalheight=0.9\textheight, center}
    \begin{tabular}{cccccc}
        \toprule
        Theory & $\lambda^\vee_\rho$ & Tensor Branch & $\mathfrak{f}$ & $\mathfrak{f}_\rho^{\text{vac}}$ & fixture
        \\ \midrule
        $\mcO_{1,4}$ &
        $\kacdiagram[0.75]{4}{0}{0}{0}{0}{0}{0}{0}{0}$ &
        $[\fe_8] \,1\,2\,\overset{\fsu_2}{2} \,\overset{\fsu_3}{2} \,\overset{\fsu_4}{2} \,[\fsu(5)]$
        & $\fe_8\oplus\fsu(5)$ & $\fe_8$ & $\mathcal{S}_{\fe_8}\langle C_{0,3} \rangle \{0,A_4,E_8(a_1)\}_I$
        \\
        $\mcO_{1,4}(\omega^\vee_{2})$ &
        $\kacdiagram[0.75]{2}{1}{0}{0}{0}{0}{0}{0}{0}$ &
        $[\fe_7] \,1\,\overunderset{\fsu_2}{[1]}{2} \,\overset{\fsu_3}{2} \,\overset{\fsu_4}{2} \,[\fsu(5)]$
        & $\fe_7\oplus\fsu(5)\oplus\fu(1)$ & $\fe_7$ & $\mathcal{S}_{\fe_8}\langle C_{0,3} \rangle \{A_1,A_4,E_8(a_1)\}_I$
        \\
        $\mcO_{1,4}(\omega^\vee_{2'})$ &
        $\kacdiagram[0.75]{2}{0}{0}{0}{0}{0}{0}{1}{0}$ &
        $[\fso(14)] \,\overset{\fsu_2}{1} \,\overset{\fsu_3}{2} \,\overset{\fsu_4}{2} \,[\fsu(5)]$
        & $\fso(14)\oplus\fsu(5)\oplus\fu(1)$ & $\fso(13)$ & $\mathcal{S}_{\fe_8}\langle C_{0,3} \rangle \{2A_1,A_4,E_8(a_1)\}_I$
        \\
        $\mcO_{1,4}(\omega^\vee_3)$ &
        $\kacdiagram[0.75]{1}{0}{1}{0}{0}{0}{0}{0}{0}$ &
        $[\fe_6]1\,\underset{[\fsu(2)]}{\overset{\fsu_3}{2}}\,\overset{\fsu_4}{2}[\fsu(5)]$
        & $\fe_6\oplus\fsu(2)\oplus\fsu(5)\oplus\fu(1)$ & $\ff_4\oplus\fsu(2)$ & $\mathcal{S}_{\fe_8}\langle C_{0,3} \rangle \{3A_1,A_4,E_8(a_1)\}_M$
        \\
        $\mcO_{1,4}(\omega^\vee_{3'})$ &
        $\kacdiagram[0.75]{1}{0}{0}{0}{0}{0}{0}{0}{1}$ &
        $[\fsu(8)] \,\overset{\fsu_3}{1} \,\overset{\fsu_4}{2} \,[\fsu(5)]$
        & $\fsu(8)\oplus\fsu(5)\oplus\fu(1)$ & $\fsp(4)$ & $\mathcal{S}_{\fe_8}\langle C_{0,3} \rangle \{4A_1,A_4,E_8(a_1)\}_M$
        \\
        $\mcO_{1,4}(2\omega^\vee_2)$ &
        $\kacdiagram[0.75]{0}{2}{0}{0}{0}{0}{0}{0}{0}$ &
        $[\fe_7] \, 1 \, \overunderset{\fsu_2}{}{2} \, \overset{\fsu_4}{2} \, [\fsu(6)]$
        & $\fe_7\oplus\fsu(6)$ & $\fe_7$ & $\mathcal{S}_{\fe_7}\langle C_{0,3} \rangle \{0,A_2,E_7(a_1)\}_I$
        \\
        $\mcO_{1,4}(\omega^\vee_2+\omega^\vee_{2'})$ &
        $\kacdiagram[0.75]{0}{1}{0}{0}{0}{0}{0}{1}{0}$ &
        $[\fso(12)] \, \overset{\fsu_2}{1} \, \overset{\fsu_4}{2} \, [\fsu(6)]$
        & $\fso(12)\oplus\fsu(6)\oplus\fu(1)$ & $\fso(12)$ & $\mathcal{S}_{\fe_7}\langle C_{0,3} \rangle \{A_1,A_2,E_7(a_1)\}_I$
        \\
        $\mcO_{1,4}(\omega^\vee_4)$ &
        $\kacdiagram[0.75]{0}{0}{0}{1}{0}{0}{0}{0}{0}$ &
        $[\fso(10)] \, 1 \, \overset{\fsu_4}{2} \, [\fsu(8)]$
        & $\fso(10)\oplus\fsu(8)$ & $\fsu(2)\oplus\fso(9)$ & $\mathcal{S}_{\fe_7}\langle C_{0,3} \rangle \{2A_1,A_2,E_7(a_1)\}_I$
        \\ \midrule
        $\mcO_{2,3}$ &
        $\kacdiagram[0.75]{3}{0}{0}{0}{0}{0}{0}{0}{0}$&
        $[\fe_8] \, 1\,2 \, \overunderset{\fsu_2}{}{2} \, \overunderset{\fsu_3}{[1]}{2}\,\overset{\fsu_3}{2} \, [\fsu(3)]$
        & $\fe_8\oplus\fsu(3)\oplus\fu(1)$ & $\fe_8$ & $\mathcal{S}_{\fe_8}\langle C_{0,3} \rangle \{0,A_4+A_1,E_8(a_1)\}_I$
        \\
        $\mcO_{2,3}(\omega_2^\vee)$ &
        $\kacdiagram[0.75]{1}{1}{0}{0}{0}{0}{0}{0}{0}$&
        $[\fe_7] \, 1 \, \overunderset{\fsu_2}{[1]}{2} \, \overunderset{\fsu_3}{[1]}{2}\,\overset{\fsu_3}{2} \, [\fsu(3)]$
        & $\fe_7\oplus\fsu(3)\oplus\fu(1)^{\oplus2}$ & $\fe_7$ & $\mathcal{S}_{\fe_8}\langle C_{0,3} \rangle \{A_1,A_4+A_1,E_8(a_1)\}_I$
        \\
        $\mcO_{2,3}(\omega_{2'}^\vee)$ &
        $\kacdiagram[0.75]{1}{0}{0}{0}{0}{0}{0}{1}{0}$&
        $[\fso(14)] \, \overunderset{\fsu_2}{}{1} \, \overunderset{\fsu_3}{[1]}{2}\,\overset{\fsu_3}{2} \, [\fsu(3)]$
        & $\fso(14)\oplus\fsu(3)\oplus\fu(1)^{\oplus2}$ & $\fso(13)$ & $\mathcal{S}_{\fe_8}\langle C_{0,3} \rangle \{2A_1,A_4+A_1,E_8(a_1)\}_I$
        \\
        $\mcO_{2,3}(\omega^\vee_3)$ &
        $\kacdiagram[0.75]{0}{0}{1}{0}{0}{0}{0}{0}{0}$&
        $[\fe_6] \, 1 \, \overunderset{\fsu_3}{[\fsu(3)]}{2}\,\overset{\fsu_3}{2} \, [\fsu(3)]$
        & $\fe_6\oplus\fsu(3)\oplus\fsu(3)\oplus\fu(1)$ & $\ff_4\oplus\fsu(2)$ & $\mathcal{S}_{\fe_8}\langle C_{0,3} \rangle \{3A_1,A_4+A_1,E_8(a_1)\}_M$
        \\
        $\mcO_{2,3}(\omega^\vee_{3'})$ &
        $\kacdiagram[0.75]{0}{0}{0}{0}{0}{0}{0}{0}{1}$&
        $[\fsu(9)] \, \overset{\fsu_3}{1}\,\overset{\fsu_3}{2} \, [\fsu(3)]$
        & $\fsu(9)\oplus\fsu(3)\oplus\fu(1)$ & $\fsp(4)$ & $\mathcal{S}_{\fe_8}\langle C_{0,3} \rangle \{4A_1,A_4+A_1,E_8(a_1)\}_M$
        \\ \bottomrule

    \end{tabular}
    \end{adjustbox}
    \caption{Breakings of orbi-instantons for which we could compute the index realized as an E-type class $\mathcal{S}$ fixture. For the fixture we specify the E-type algebra and the punctures through their Bala--Carter classification \cite{bala1976classesI,bala1976classesII}. The labels $I,M$ stand for Interacting and Mixed, respectively; in the second case there is a decoupled hypermultiplet sector.}
    \label{tab:oi-ind-brakings}
\end{table}

\end{landscape}

\providecommand{\idxbox}[1]{\makebox[2.7em][l]{#1}}

\subsection{Indices for \texorpdfstring{$E_8$}{E₈} Breakings of \texorpdfstring{$\mcO_{1,4}$}{O₁,₄} and \texorpdfstring{$\mcO_{2,3}$}{O₂,₃}} \label{appendix:O14O23-breakings}

We now focus on the Higgs branch flows breaking the $E_8$ flavor symmetry of
the orbi-instantons
\begin{equation}\label{eqn-app:quiver-O14-O23}
    \begin{aligned}
        \mcO_{1,4} :& \quad [\fe_8] \, 1 \, 2 \, \overunderset{\fsu_2}{}{2} \, \overset{\fsu_3}{2}\,\overset{\fsu_4}{2} \, [\fsu(5)] \,,
        \qquad \text{class } \mathcal{S} : \quad
        \mathcal{S}_{\fe_8}\langle C_{0,3} \rangle \{0,A_4,E_8(a_1)\} \,,
        \\
        \mcO_{2,3} :& \quad [\fe_8] \, 1 \, 2 \, \overunderset{\fsu_2}{}{2} \, \overunderset{\fsu_3}{[1]}{2}\,\overset{\fsu_3}{2} \, [\fsu(3)] \,,
        \qquad \text{class } \mathcal{S} : \quad
        \mathcal{S}_{\fe_8}\langle C_{0,3} \rangle \{0,A_4+A_1,E_8(a_1)\} \,.
    \end{aligned}
\end{equation}
For the orbi-instanton $\mathcal{O}_{1,4}$, whose flavor is
$\mathfrak{e}_8\oplus \mathfrak{su}(5)$, its index is computed as
before. Up to order $\tau^{14}$ we find
\begingroup\small\allowdisplaybreaks[4]
\begin{alignat}{1}
    \idxbox{\rlap{$\operatorname{PL}\big[\mathcal{I}_{\mcO_{1,4}}\big]\;=$}}  & \rule{300pt}{0pt} \notag\\*[3pt]
    \idxbox{$\phantom{+}\tau^{2\hphantom{0}}\bigl[$} & (\bm{248},\bm{1}) + (\bm{1},\bm{24})\,\bigr] \notag\\[3pt]
    \idxbox{$+\tau^{4\hphantom{0}}\bigl[$} & (\bm{248},\bm{1}) + (\bm{1},\bm{5}+\overline{\bm{5}})\,\bigr] \notag\\[3pt]
    \idxbox{$+\tau^{6\hphantom{0}}\bigl[$} & (\bm{248},\bm{1}) + (\bm{248},\bm{5}+\overline{\bm{5}}) + (\bm{1},\bm{10}+\overline{\bm{10}})\,\bigr] \notag\\[3pt]
    \idxbox{$+\tau^{8\hphantom{0}}\bigl[$} & (\bm{248},\bm{1}) + (\bm{248},\bm{10}+\overline{\bm{10}}) - (\bm{1},\bm{1})\,\bigr] \notag\\[3pt]
    \idxbox{$+\tau^{10}\bigl[$} & \mathord{-}\,(\bm{1},\bm{1}) - (\bm{1},\bm{5}+\overline{\bm{5}}) - (\bm{1},\bm{10}+\overline{\bm{10}}) - (\bm{248},\bm{1}) + (\bm{3875},\bm{10}+\overline{\bm{10}})\,\bigr] \notag\\[3pt]
    \idxbox{$+\tau^{12}\bigl[$} & \mathord{-}\,3(\bm{1},\bm{1}) - 2(\bm{1},\bm{5}+\overline{\bm{5}}) - (\bm{1},\bm{10}+\overline{\bm{10}}) - (\bm{1},\bm{15}+\overline{\bm{15}}) - (\bm{1},\bm{24}) \notag\\*
    \idxbox{} & \hspace*{9.44pt}\llap{$\mathord{-}\,$}2(\bm{248},\bm{1}) - 2(\bm{248},\bm{5}+\overline{\bm{5}}) - 3(\bm{248},\bm{10}+\overline{\bm{10}}) - (\bm{3875},\bm{1}) \notag\\*
    \idxbox{} & \hspace*{9.44pt}\llap{$\mathord{-}\,$}(\bm{3875},\bm{15}+\overline{\bm{15}}) - (\bm{27000},\bm{1}) - (\bm{30380},\bm{1})\,\bigr] \notag\\[3pt]
    \idxbox{$+\tau^{14}\bigl[$} & \mathord{-}\,(\bm{1},\bm{1}) - 2(\bm{1},\bm{5}+\overline{\bm{5}}) - 2(\bm{1},\bm{10}+\overline{\bm{10}}) - (\bm{1},\bm{24}) - (\bm{1},\bm{40}+\overline{\bm{40}}) \notag\\*
    \idxbox{} & \hspace*{9.44pt}\llap{$\mathord{-}\,$}(\bm{1},\bm{45}+\overline{\bm{45}}) - 4(\bm{248},\bm{1}) - 4(\bm{248},\bm{5}+\overline{\bm{5}}) - 4(\bm{248},\bm{10}+\overline{\bm{10}}) \notag\\*
    \idxbox{} & \hspace*{9.44pt}\llap{$\mathord{-}\,$}2(\bm{248},\bm{24}) - (\bm{248},\bm{40}+\overline{\bm{40}}) - (\bm{248},\bm{45}+\overline{\bm{45}}) - (\bm{3875},\bm{1}) \notag\\*
    \idxbox{} & \hspace*{9.44pt}\llap{$\mathord{-}\,$}2(\bm{3875},\bm{5}+\overline{\bm{5}}) - 2(\bm{3875},\bm{10}+\overline{\bm{10}}) - (\bm{3875},\bm{40}+\overline{\bm{40}}) \notag\\*
    \idxbox{} & \hspace*{9.44pt}\llap{$\mathord{-}\,$}(\bm{27000},\bm{1}) - (\bm{27000},\bm{5}+\overline{\bm{5}}) - (\bm{27000},\bm{10}+\overline{\bm{10}}) - (\bm{30380},\bm{1}) \notag\\*
    \idxbox{} & \hspace*{9.44pt}\llap{$\mathord{-}\,$}(\bm{30380},\bm{5}+\overline{\bm{5}}) - (\bm{30380},\bm{10}+\overline{\bm{10}})\,\bigr] \notag\\[3pt]
    \idxbox{\rlap{$+\,O(\tau^{16})\,.$}} &  \label{eq:index_O14_full}
\end{alignat}
\endgroup
For $\mcO_{2,3}$, unlike for $\mcO_{1,4}$, the $\mathfrak{u}(1)$ associated
with the dangling hypermultiplet does not recombine with the non-Abelian flavor
symmetry on the right of the quiver. In addition, from equation
\eqref{eqn-app:quiver-O14-O23} we see that $\mcO_{2,3}$ can also be understood
as a nilpotent Higgsing of $\mathcal{O}_{1,4}$. Using the nilpotent orbit
$O=[2,1^{3}]$, this breaks the flavor on the right as
$\fsu(5)\to\fsu(3)\oplus\fu(1)$. We therefore find a singlet at order $\tau^2$
indicating the presence of a moment map for this $\mathfrak{u}(1)$ factor:
\begingroup\small\allowdisplaybreaks[4]
\begin{alignat}{1}
    \idxbox{\rlap{$\operatorname{PL}\big[\mathcal{I}_{\mcO_{2,3}}\big]\;=$}} & \rule{300pt}{0pt} \notag\\*[3pt]
    \idxbox{$\phantom{+}\tau^{2\hphantom{0}}\bigl[$} & (\bm{1},\bm{1}) + (\bm{248},\bm{1}) + (\bm{1},\bm{8})\,\bigr] \notag\\[3pt]
    \idxbox{$+\tau^{3\hphantom{0}}\bigl[$} & 2(\bm{1},\bm{1}) + (\bm{1},\bm{3}+\overline{\bm{3}})\,\bigr] \notag\\[3pt]
    \idxbox{$+\tau^{4\hphantom{0}}\bigl[$} & (\bm{1},\bm{1}) + (\bm{248},\bm{1}) + (\bm{1},\bm{3}+\overline{\bm{3}})\,\bigr] \notag\\[3pt]
    \idxbox{$+\tau^{5\hphantom{0}}\bigl[$} & 2(\bm{1},\bm{1}) + 2(\bm{248},\bm{1}) + (\bm{1},\bm{3}+\overline{\bm{3}})\,\bigr] \notag\\[3pt]
    \idxbox{$+\tau^{6\hphantom{0}}\bigl[$} & 2(\bm{1},\bm{1}) + (\bm{248},\bm{1}+\bm{3}+\overline{\bm{3}}) + (\bm{1},\bm{3}+\overline{\bm{3}})\,\bigr] \notag\\[3pt]
    \idxbox{$+\tau^{7\hphantom{0}}\bigl[$} & (\bm{248},2\cdot\bm{1}+\bm{3}+\overline{\bm{3}}) + (\bm{1},\bm{3}+\overline{\bm{3}})\,\bigr] \notag\\[3pt]
    \idxbox{$+\tau^{8\hphantom{0}}\bigl[$} & (\bm{248},3\cdot\bm{1}+\bm{3}+\overline{\bm{3}}) - (\bm{1},\bm{1})\,\bigr] \notag\\[3pt]
    \idxbox{$+\tau^{9\hphantom{0}}\bigl[$} & (\bm{3875},\bm{3}+\overline{\bm{3}}) + (\bm{248},\bm{3}+\overline{\bm{3}}) - 2(\bm{1},\bm{1}) - (\bm{1},\bm{3}+\overline{\bm{3}})\,\bigr] \notag\\[3pt]
    \idxbox{$+\tau^{10}\bigl[$} & (\bm{3875},\bm{3}+\overline{\bm{3}}) - 6(\bm{1},\bm{1}) - 2(\bm{1},\bm{3}+\overline{\bm{3}}) - (\bm{248},\bm{1})\,\bigr] \notag\\[3pt]
    \idxbox{$+\tau^{11}\bigl[$} & \mathord{-}\,6(\bm{1},\bm{1}) - 4(\bm{1},\bm{3}+\overline{\bm{3}}) - 4(\bm{248},\bm{1}) - 3(\bm{248},\bm{3}+\overline{\bm{3}})\,\bigr] \notag\\[3pt]
    \idxbox{$+\tau^{12}\bigl[$} & \mathord{-}\,10(\bm{1},\bm{1}) - 5(\bm{1},\bm{3}+\overline{\bm{3}}) - (\bm{1},\bm{6}+\overline{\bm{6}}) - (\bm{1},\bm{8}) - 3(\bm{3875},\bm{1}) \notag\\*
    \idxbox{} & \hspace*{9.44pt}\llap{$\mathord{-}\,$}(\bm{3875},\bm{3}+\overline{\bm{3}}+\bm{6}+\overline{\bm{6}}) - (\bm{30380},\bm{1}) - 10(\bm{248},\bm{1}) - 7(\bm{248},\bm{3}+\overline{\bm{3}}) \notag\\*
    \idxbox{} & \hspace*{9.44pt}\llap{$\mathord{-}\,$}(\bm{27000},\bm{1})\,\bigr] \notag\\[3pt]
    \idxbox{$+\tau^{13}\bigl[$} & \mathord{-}\,12(\bm{1},\bm{1}) - 8(\bm{1},\bm{3}+\overline{\bm{3}}) - (\bm{1},\bm{6}+\overline{\bm{6}}) - 2(\bm{1},\bm{8}) - 16(\bm{248},\bm{1}) \notag\\*
    \idxbox{} & \hspace*{9.44pt}\llap{$\mathord{-}\,$}11(\bm{248},\bm{3}+\overline{\bm{3}}) - (\bm{248},\bm{6}+\overline{\bm{6}}) - 2(\bm{248},\bm{8}) - 6(\bm{3875},\bm{1}) \notag\\*
    \idxbox{} & \hspace*{9.44pt}\llap{$\mathord{-}\,$}4(\bm{3875},\bm{3}+\overline{\bm{3}}) - (\bm{3875},\bm{6}+\overline{\bm{6}}) - 2(\bm{27000},\bm{1}) - (\bm{27000},\bm{3}+\overline{\bm{3}}) \notag\\*
    \idxbox{} & \hspace*{9.44pt}\llap{$\mathord{-}\,$}2(\bm{30380},\bm{1}) - (\bm{30380},\bm{3}+\overline{\bm{3}})\,\bigr] \notag\\[3pt]
    \idxbox{$+\tau^{14}\bigl[$} & \mathord{-}\,11(\bm{1},\bm{1}) - 9(\bm{1},\bm{3}+\overline{\bm{3}}) - 2(\bm{1},\bm{6}+\overline{\bm{6}}) - 4(\bm{1},\bm{8}) - 20(\bm{248},\bm{1}) \notag\\*
    \idxbox{} & \hspace*{9.44pt}\llap{$\mathord{-}\,$}17(\bm{248},\bm{3}+\overline{\bm{3}}) - (\bm{248},\bm{6}+\overline{\bm{6}}) - 5(\bm{248},\bm{8}) - 10(\bm{3875},\bm{1}) \notag\\*
    \idxbox{} & \hspace*{9.44pt}\llap{$\mathord{-}\,$}9(\bm{3875},\bm{3}+\overline{\bm{3}}) - (\bm{3875},\bm{6}+\overline{\bm{6}}) - 3(\bm{3875},\bm{8}) - 4(\bm{27000},\bm{1}) \notag\\*
    \idxbox{} & \hspace*{9.44pt}\llap{$\mathord{-}\,$}2(\bm{27000},\bm{3}+\overline{\bm{3}}) - 4(\bm{30380},\bm{1}+\bm{3}+\overline{\bm{3}}) - (\bm{147250},\bm{3}+\overline{\bm{3}})\,\bigr] \notag\\[3pt]
    \idxbox{\rlap{$+\,O(\tau^{15})\,.$}} &  \label{eq:index_O23_full}
\end{alignat}
\endgroup

We have checked that discrete homomorphism Higgsing of these indices
reproduces the indices of the theories in Table~\ref{tab:oi-ind-brakings}, where,
as explained in Section \ref{sec:HLrho}, the two sides are compared as
representations of $\mathfrak{f}_\rho^{\text{vac}}$. We do
not go over the complete procedure here, as it is completely analogous to what
was done in the main text. We nonetheless list the resulting indices below,
since their computation to such high orders is noteworthy in
itself.\footnote{Abelian fugacities are suppressed throughout. Moreover, for $\mcO_{1,4}(\omega^\vee_{2'})$ and $\mcO_{1,4}(\omega^\vee_{3})$, we label the representations of $\fso(14)$ and of $\fe_6$ by their dimensions only, and we do not distinguish a complex representation from its conjugate, as the two are not distinguished by $\mathfrak{f}_\rho^{\text{vac}}$.}

\subsubsection{Breakings of \texorpdfstring{$\mathcal{O}_{1,4}$}{O₁,₄}}

For the flow given by $\lambda_\rho^\vee=\omega^\vee_{2'}$ the semisimple part of the IR symmetry is $\ff_\rho=\fso(14)$, although the vacuum only preserves $\mathfrak{f}_\rho^{\text{vac}}=\fso(13)$. The torus compactification has a description as the $\fe_8$ class $\mathcal{S}$ interacting fixture $\mcS_{\fe_8}\langle C_{0,3} \rangle\{2A_1,A_4,E_8(a_1)\}$ with manifest flavor symmetry $\fso(13)\oplus\fsu(5)$ which we recombine into $\fso(14)\oplus\fsu(5)\oplus\fu(1)$. At order $\tau^2$ we see the moment maps of $\fso(14)$ and $\fsu(5)$ plus a singlet coming from the $\fu(1)$. The decoupled modes are (see Table \ref{tab:O14allowednoe}) $(\bm{1},\overline{\bm{64}})\oplus(\bm{2},\bm{14})$ which reproduce the change in Higgs branch dimension $\Delta \HB=46$ computed using equation \eqref{eqn:introDHB}.
\begingroup\small\allowdisplaybreaks[4]
\begin{alignat}{1}
    \idxbox{\rlap{$\operatorname{PL}\big[\mathcal{I}_{\mcO_{1,4}(\omega^\vee_{2'})}\big]\;=$}} & \rule{300pt}{0pt} \notag\\*[3pt]
    \idxbox{$\phantom{+}\tau^{2\hphantom{0}}\bigl[$} & 1 + (\bm{91},\bm{1}) + (\bm{1},\bm{24})\,\bigr] \notag\\[3pt]
    \idxbox{$+\tau^{3\hphantom{0}}\bigl[$} & 2(\bm{64},\bm{1})\,\bigr] \notag\\[3pt]
    \idxbox{$+\tau^{4\hphantom{0}}\bigl[$} & 1 + (\bm{91},\bm{1}) + (\bm{14},\bm{5}+\overline{\bm{5}}) + 2(\bm{14},\bm{1}) + (\bm{1},\bm{5}+\overline{\bm{5}})\,\bigr] \notag\\[3pt]
    \idxbox{$+\tau^{5\hphantom{0}}\bigl[$} & (\bm{64},\bm{5}+\overline{\bm{5}}) + 2(\bm{64},\bm{1})\,\bigr] \notag\\[3pt]
    \idxbox{$+\tau^{6\hphantom{0}}\bigl[$} & 1 + (\bm{91},\bm{5}+\overline{\bm{5}}) + (\bm{91},\bm{1}) + (\bm{14},\bm{10}+\overline{\bm{10}}) + 2(\bm{14},\bm{1}) \notag\\*
    \idxbox{} & \llap{$\mathord{+}\,$}2(\bm{1},\bm{10}+\overline{\bm{10}}) + (\bm{1},\bm{5}+\overline{\bm{5}})\,\bigr] \notag\\[3pt]
    \idxbox{$+\tau^{7\hphantom{0}}\bigl[$} & 2(\bm{64},\bm{10}+\overline{\bm{10}}) + (\bm{64},\bm{5}+\overline{\bm{5}}) + 2(\bm{64},\bm{1})\,\bigr] \notag\\[3pt]
    \idxbox{$+\tau^{8\hphantom{0}}\bigl[$} & \mathord{-}\,1 + (\bm{364},\bm{10}+\overline{\bm{10}}) + (\bm{91},\bm{10}+\overline{\bm{10}}) + (\bm{14},\bm{10}+\overline{\bm{10}}) \notag\\*
    \idxbox{} & \hspace*{9.44pt}\llap{$\mathord{+}\,$}(\bm{14},\bm{5}+\overline{\bm{5}}) + (\bm{1},\bm{10}+\overline{\bm{10}}) - (\bm{104},\bm{1}) - (\bm{1},\bm{15}+\overline{\bm{15}})\,\bigr] \notag\\[3pt]
    \idxbox{$+\tau^{9\hphantom{0}}\bigl[$} & (\bm{832},\bm{10}+\overline{\bm{10}}) + 2(\bm{64},\bm{10}+\overline{\bm{10}}) - 2(\bm{832},\bm{1}) - (\bm{64},\bm{15}+\overline{\bm{15}}) \notag\\*
    \idxbox{} & \llap{$\mathord{-}\,$}2(\bm{64},\bm{1})\,\bigr] \notag\\[3pt]
    \idxbox{$+\tau^{10}\bigl[$} & \mathord{-}\,3 + (\bm{1001},\bm{10}+\overline{\bm{10}}) - (\bm{2002},\bm{1}) - (\bm{1716},\bm{1}) - 2(\bm{896},\bm{1}) \notag\\*
    \idxbox{} & \hspace*{9.44pt}\llap{$\mathord{-}\,$}(\bm{364},\bm{15}+\overline{\bm{15}}) - 3(\bm{364},\bm{1}) - (\bm{104},\bm{5}+\overline{\bm{5}}) - (\bm{104},\bm{1}) \notag\\*
    \idxbox{} & \hspace*{9.44pt}\llap{$\mathord{-}\,$}(\bm{91},\bm{5}+\overline{\bm{5}}) - 2(\bm{91},\bm{1}) - (\bm{14},\bm{15}+\overline{\bm{15}}) - 3(\bm{14},\bm{10}+\overline{\bm{10}}) \notag\\*
    \idxbox{} & \hspace*{9.44pt}\llap{$\mathord{-}\,$}3(\bm{14},\bm{5}+\overline{\bm{5}}) - 5(\bm{14},\bm{1}) - (\bm{1},\bm{40}+\overline{\bm{40}}) - 2(\bm{1},\bm{10}+\overline{\bm{10}}) \notag\\*
    \idxbox{} & \hspace*{9.44pt}\llap{$\mathord{-}\,$}3(\bm{1},\bm{5}+\overline{\bm{5}})\,\bigr] \notag\\[3pt]
    \idxbox{\rlap{$+\,O(\tau^{11})\,.$}} &  \label{eq:PL_O14_w1w3p}
\end{alignat}
\endgroup
The homomorphism labeled by the coweight $\lambda_\rho^\vee=\omega^\vee_{3}$ preserves the semisimple factor $\ff_\rho=\fe_6\oplus\fsu(2)$, while the vacuum only preserves $\mathfrak{f}_\rho^{\text{vac}}=\ff_4\oplus\fsu(2)$. The corresponding class $\mathcal{S}$ mixed fixture $\mcS_{\fe_8}\langle C_{0,3} \rangle\{3A_1,A_4,E_8(a_1)\}$ only has manifest symmetry $\ff_4\oplus\fsu(2)\oplus\fsu(5)$, and contains a free hypermultiplet sector in the $(\bm{1},\bm{2},\bm{1})$. We subtract this contribution and recombine the representations into ones of $\fe_6\oplus\fsu(2)\oplus\fsu(5)\oplus\fu(1)$. The decoupled modes are $(\bm{1},\bm{2},\overline{\bm{27}})\oplus(\bm{2},\bm{1},\bm{27})\oplus(\bm{3},\bm{2},\bm{1})$, in agreement with $\Delta\HB=57$. At order $\tau^2$ we see the moment maps of $\fe_6$, $\fsu(2)$ and $\fsu(5)$ plus a singlet coming from the $\fu(1)$.
\begingroup\small\allowdisplaybreaks[4]
\begin{alignat}{1}
    \idxbox{\rlap{$\operatorname{PL}\big[\mathcal{I}_{\mcO_{1,4}(\omega^\vee_3)}\big]\;=$}} & \rule{300pt}{0pt} \notag\\*[3pt]
    \idxbox{$\phantom{+}\tau^{2\hphantom{0}}\bigl[$} & 1 + (\bm{78},\bm{1},\bm{1}) + (\bm{1},\bm{3},\bm{1}) + (\bm{1},\bm{1},\bm{24})\,\bigr] \notag\\[3pt]
    \idxbox{$+\tau^{3\hphantom{0}}\bigl[$} & 2(\bm{27},\bm{2},\bm{1}) + (\bm{1},\bm{2},\bm{5}+\overline{\bm{5}})\,\bigr] \notag\\[3pt]
    \idxbox{$+\tau^{4\hphantom{0}}\bigl[$} & 1 + (\bm{78},\bm{1},\bm{1}) + (\bm{27},\bm{1},\bm{5}+\overline{\bm{5}}) + 2(\bm{27},\bm{1},\bm{1}) + (\bm{1},\bm{3},\bm{1}) \notag\\*
    \idxbox{} & \llap{$\mathord{+}\,$}(\bm{1},\bm{1},\bm{5}+\overline{\bm{5}})\,\bigr] \notag\\[3pt]
    \idxbox{$+\tau^{5\hphantom{0}}\bigl[$} & (\bm{27},\bm{2},\bm{5}+\overline{\bm{5}}) + 2(\bm{27},\bm{2},\bm{1}) + (\bm{1},\bm{2},\bm{10}+\overline{\bm{10}}) + 2(\bm{1},\bm{2},\bm{1})\,\bigr] \notag\\[3pt]
    \idxbox{$+\tau^{6\hphantom{0}}\bigl[$} & (\bm{78},\bm{1},\bm{5}+\overline{\bm{5}}) + (\bm{78},\bm{1},\bm{1}) + 2(\bm{27},\bm{1},\bm{10}+\overline{\bm{10}}) + 2(\bm{27},\bm{1},\bm{1}) \notag\\*
    \idxbox{} & \llap{$\mathord{+}\,$}(\bm{1},\bm{3},\bm{5}+\overline{\bm{5}}) + (\bm{1},\bm{1},\bm{10}+\overline{\bm{10}}) + (\bm{1},\bm{1},\bm{5}+\overline{\bm{5}})\,\bigr] \notag\\[3pt]
    \idxbox{$+\tau^{7\hphantom{0}}\bigl[$} & (\bm{78},\bm{2},\bm{10}+\overline{\bm{10}}) + (\bm{27},\bm{2},\bm{10}+\overline{\bm{10}}) + (\bm{27},\bm{2},\bm{5}+\overline{\bm{5}}) \notag\\*
    \idxbox{} & \llap{$\mathord{+}\,$}(\bm{1},\bm{2},\bm{10}+\overline{\bm{10}})\,\bigr] \notag\\[3pt]
    \idxbox{$+\tau^{8\hphantom{0}}\bigl[$} & \mathord{-}\,2 + (\bm{351},\bm{1},\bm{10}+\overline{\bm{10}}) + (\bm{78},\bm{1},\bm{10}+\overline{\bm{10}}) + (\bm{27},\bm{3},\bm{10}+\overline{\bm{10}}) \notag\\*
    \idxbox{} & \hspace*{9.44pt}\llap{$\mathord{+}\,$}(\bm{27},\bm{1},\bm{10}+\overline{\bm{10}}) + (\bm{27},\bm{1},\bm{5}+\overline{\bm{5}}) - (\bm{650},\bm{1},\bm{1}) - 2(\bm{27},\bm{3},\bm{1}) \notag\\*
    \idxbox{} & \hspace*{9.44pt}\llap{$\mathord{-}\,$}(\bm{27},\bm{1},\bm{15}+\overline{\bm{15}}) - 2(\bm{27},\bm{1},\bm{1}) - (\bm{1},\bm{3},\bm{5}+\overline{\bm{5}}) - (\bm{1},\bm{1},\bm{5}+\overline{\bm{5}})\,\bigr] \notag\\[3pt]
    \idxbox{$+\tau^{9\hphantom{0}}\bigl[$} & (\bm{351},\bm{2},\bm{10}+\overline{\bm{10}}) - 2(\bm{351'},\bm{2},\bm{1}) - 2(\bm{351},\bm{2},\bm{1}) - (\bm{78},\bm{2},\bm{15}+\overline{\bm{15}}) \notag\\*
    \idxbox{} & \llap{$\mathord{-}\,$}2(\bm{78},\bm{2},\bm{1}) - 3(\bm{27},\bm{2},\bm{5}+\overline{\bm{5}}) - 4(\bm{27},\bm{2},\bm{1}) - 2(\bm{1},\bm{4},\bm{1}) \notag\\*
    \idxbox{} & \llap{$\mathord{-}\,$}(\bm{1},\bm{2},\bm{15}+\overline{\bm{15}}) - 3(\bm{1},\bm{2},\bm{10}+\overline{\bm{10}}) - (\bm{1},\bm{2},\bm{5}+\overline{\bm{5}}) - 4(\bm{1},\bm{2},\bm{1})\,\bigr] \notag\\[3pt]
    \idxbox{$-\tau^{10}\bigl[$} & 4 + 2(\bm{1728},\bm{1},\bm{1}) + (\bm{351'},\bm{3},\bm{1}) + (\bm{351},\bm{3},\bm{1}) + (\bm{351},\bm{1},\bm{15}+\overline{\bm{15}}) \notag\\*
    \idxbox{} & \llap{$\mathord{+}\,$}(\bm{351'},\bm{1},\bm{10}+\overline{\bm{10}}) + (\bm{351},\bm{1},\bm{10}+\overline{\bm{10}}) + 2(\bm{351'},\bm{1},\bm{5}+\overline{\bm{5}}) \notag\\*
    \idxbox{} & \llap{$\mathord{+}\,$}2(\bm{351},\bm{1},\bm{5}+\overline{\bm{5}}) + 2(\bm{351'},\bm{1},\bm{1}) + 4(\bm{351},\bm{1},\bm{1}) + (\bm{78},\bm{3},\bm{5}+\overline{\bm{5}}) \notag\\*
    \idxbox{} & \llap{$\mathord{+}\,$}(\bm{78},\bm{1},\bm{40}+\overline{\bm{40}}) + (\bm{78},\bm{1},\bm{10}+\overline{\bm{10}}) + (\bm{78},\bm{1},\bm{5}+\overline{\bm{5}}) + (\bm{78},\bm{1},\bm{1}) \notag\\*
    \idxbox{} & \llap{$\mathord{+}\,$}(\bm{27},\bm{3},\bm{15}+\overline{\bm{15}}) + 2(\bm{27},\bm{3},\bm{10}+\overline{\bm{10}}) + 2(\bm{27},\bm{3},\bm{5}+\overline{\bm{5}}) + 7(\bm{27},\bm{3},\bm{1}) \notag\\*
    \idxbox{} & \llap{$\mathord{+}\,$}(\bm{27},\bm{1},\bm{40}+\overline{\bm{40}}) + (\bm{27},\bm{1},\bm{15}+\overline{\bm{15}}) + 7(\bm{27},\bm{1},\bm{10}+\overline{\bm{10}}) \notag\\*
    \idxbox{} & \llap{$\mathord{+}\,$}7(\bm{27},\bm{1},\bm{5}+\overline{\bm{5}}) + 10(\bm{27},\bm{1},\bm{1}) + (\bm{1},\bm{3},\bm{24}) + (\bm{1},\bm{3},\bm{10}+\overline{\bm{10}}) \notag\\*
    \idxbox{} & \llap{$\mathord{+}\,$}3(\bm{1},\bm{3},\bm{5}+\overline{\bm{5}}) + 3(\bm{1},\bm{3},\bm{1}) + (\bm{1},\bm{1},\bm{45}+\overline{\bm{45}}) + (\bm{1},\bm{1},\bm{40}+\overline{\bm{40}}) \notag\\*
    \idxbox{} & \llap{$\mathord{+}\,$}(\bm{1},\bm{1},\bm{24}) + 4(\bm{1},\bm{1},\bm{10}+\overline{\bm{10}}) + 3(\bm{1},\bm{1},\bm{5}+\overline{\bm{5}})\,\bigr] \notag\\[3pt]
    \idxbox{\rlap{$+\,O(\tau^{11})\,.$}} &
    \label{eq:PL_O14_w1w3}
\end{alignat}
\endgroup
For $\lambda_\rho^\vee=\omega^\vee_{3'}$ the $\fe_8$ flavor factor breaks to $\fsu(8)$, but the vacuum preserves $\mathfrak{f}_\rho^{\text{vac}}=\fsp(4)$. The corresponding class $\mathcal{S}$ theory is the mixed fixture $\mathcal{S}_{\fe_8}\langle C_{0,3} \rangle\{4A_1,A_4,E_8(a_1)\}$ with manifest flavor symmetry $\fsp(4)\oplus\fsu(5)$, which contains a free hypermultiplet in the $(\bm{8},\bm{1})$. The change in Higgs branch dimension is $\Delta\HB=68$, coming from the decoupled modes $(\bm{1},\bm{56})\oplus(\bm{2},\overline{\bm{28}})\oplus(\bm{3},\bm{8})$. After removing this contribution and reconstructing the representation of the enhanced flavor symmetry, at order $\tau^2$ we recognize the adjoints $\bm{63}$ and $\bm{24}$, plus a singlet coming from the $\fu(1)$.
\begingroup\small\allowdisplaybreaks[4]
\begin{alignat}{1} \label{eq:PL_O14_2w1w2p}
    \idxbox{\rlap{$\operatorname{PL}\big[\mathcal{I}_{\mcO_{1,4}(\omega^\vee_{3'})}\big]\;=$}} & \rule{300pt}{0pt} \notag\\*[3pt]
    \idxbox{$\phantom{+}\tau^{2\hphantom{0}}\bigl[$} & 1 + (\bm{63},\bm{1}) + (\bm{1},\bm{24})\,\bigr] \notag\\[3pt]
    \idxbox{$+\tau^{3\hphantom{0}}\bigl[$} & (\bm{56}+\overline{\bm{56}},\bm{1}) + [(\bm{8},\bm{5})+\text{c.c.}]\,\bigr] \notag\\[3pt]
    \idxbox{$+\tau^{4\hphantom{0}}\bigl[$} & 1 + (\bm{63},\bm{1}) + [(\bm{28},\bm{5})+\text{c.c.}] + (\bm{28}+\overline{\bm{28}},\bm{1}) + (\bm{1},\bm{5}+\overline{\bm{5}})\,\bigr] \notag\\[3pt]
    \idxbox{$+\tau^{5\hphantom{0}}\bigl[$} & [(\bm{56},\bm{5})+\text{c.c.}] + (\bm{56}+\overline{\bm{56}},\bm{1}) + 2[(\bm{8},\bm{10})+\text{c.c.}] + (\bm{8}+\overline{\bm{8}},\bm{1})\,\bigr] \notag\\[3pt]
    \idxbox{$+\tau^{6\hphantom{0}}\bigl[$} & (\bm{70},\bm{10}+\overline{\bm{10}}) + (\bm{63},\bm{5}+\overline{\bm{5}}) + [(\bm{28},\bm{10})+\text{c.c.}] + (\bm{28}+\overline{\bm{28}},\bm{1}) \notag\\*
    \idxbox{} & \llap{$\mathord{+}\,$}(\bm{1},\bm{10}+\overline{\bm{10}}) + (\bm{1},\bm{5}+\overline{\bm{5}})\,\bigr] \notag\\[3pt]
    \idxbox{$+\tau^{7\hphantom{0}}\bigl[$} & [(\bm{216},\bm{10})+\text{c.c.}] + [(\bm{56},\bm{10})+\text{c.c.}] + [(\bm{56},\bm{5})+\text{c.c.}] \notag\\*
    \idxbox{} & \llap{$\mathord{+}\,$}[(\bm{8},\bm{10})+\text{c.c.}] - (\bm{168}+\overline{\bm{168}},\bm{1}) - [(\bm{8},\bm{15})+\text{c.c.}]\,\bigr] \notag\\[3pt]
    \idxbox{$+\tau^{8\hphantom{0}}\bigl[$} & \mathord{-}\,2 + [(\bm{420},\bm{10})+\text{c.c.}] - (\bm{720},\bm{1}) - (\bm{420}+\overline{\bm{420}},\bm{1}) \notag\\*
    \idxbox{} & \hspace*{9.44pt}\llap{$\mathord{-}\,$}(\bm{70},\bm{15}+\overline{\bm{15}}) - (\bm{63},\bm{1}) - 2[(\bm{36},\bm{5})+\text{c.c.}] - [(\bm{28},\bm{5})+\text{c.c.}] \notag\\*
    \idxbox{} & \hspace*{9.44pt}\llap{$\mathord{-}\,$}(\bm{28}+\overline{\bm{28}},\bm{1}) - (\bm{1},\bm{40}+\overline{\bm{40}})\,\bigr] \notag\\[3pt]
    \idxbox{$-\tau^{9\hphantom{0}}\bigl[$} & (\bm{1344}+\overline{\bm{1344}},\bm{1}) + [(\bm{504},\bm{5})+\text{c.c.}] + (\bm{280}+\overline{\bm{280}},\bm{1}) \notag\\*
    \idxbox{} & \llap{$\mathord{+}\,$}[(\bm{216},\bm{15})+\text{c.c.}] + 2[(\bm{216},\bm{10})+\text{c.c.}] + 3[(\bm{216},\bm{5})+\text{c.c.}] \notag\\*
    \idxbox{} & \llap{$\mathord{+}\,$}3(\bm{216}+\overline{\bm{216}},\bm{1}) + [(\bm{56},\bm{40})+\text{c.c.}] + [(\bm{56},\bm{10})+\text{c.c.}] \notag\\*
    \idxbox{} & \llap{$\mathord{+}\,$}[(\bm{56},\bm{5})+\text{c.c.}] + [(\bm{8},\bm{40})+\text{c.c.}] + [(\bm{8},\bm{15})+\text{c.c.}] + 6[(\bm{8},\bm{10})+\text{c.c.}] \notag\\*
    \idxbox{} & \llap{$\mathord{+}\,$}5[(\bm{8},\bm{5})+\text{c.c.}] + 4(\bm{8}+\overline{\bm{8}},\bm{1})\,\bigr] \notag\\[3pt]
    \idxbox{$+\tau^{10}\bigl[$} & \mathord{-}\,1 + (\bm{1512}+\overline{\bm{1512}},\bm{1}) + (\bm{1},\bm{35}+\overline{\bm{35}}) - (\bm{2352},\bm{1}) \notag\\*
    \idxbox{} & \hspace*{9.44pt}\llap{$\mathord{-}\,$}(\bm{1764},\bm{10}+\overline{\bm{10}}) - (\bm{1764},\bm{5}+\overline{\bm{5}}) - 2(\bm{1764},\bm{1}) - 2(\bm{720},\bm{10}+\overline{\bm{10}}) \notag\\*
    \idxbox{} & \hspace*{9.44pt}\llap{$\mathord{-}\,$}2(\bm{720},\bm{5}+\overline{\bm{5}}) - 4(\bm{720},\bm{1}) - [(\bm{420},\bm{40})+\text{c.c.}] - [(\bm{420},\bm{15})+\text{c.c.}] \notag\\*
    \idxbox{} & \hspace*{9.44pt}\llap{$\mathord{-}\,$}6[(\bm{378},\bm{10})+\text{c.c.}] - 6[(\bm{378},\bm{5})+\text{c.c.}] - 4(\bm{378}+\overline{\bm{378}},\bm{1}) \notag\\*
    \idxbox{} & \hspace*{9.44pt}\llap{$\mathord{-}\,$}(\bm{70},\bm{40}+\overline{\bm{40}}) - 5(\bm{70},\bm{10}+\overline{\bm{10}}) - 5(\bm{70},\bm{5}+\overline{\bm{5}}) - 4(\bm{70},\bm{1}) \notag\\*
    \idxbox{} & \hspace*{9.44pt}\llap{$\mathord{-}\,$}(\bm{63},\bm{45}+\overline{\bm{45}}) - (\bm{63},\bm{15}+\overline{\bm{15}}) - 4(\bm{63},\bm{10}+\overline{\bm{10}}) - 6(\bm{63},\bm{5}+\overline{\bm{5}}) \notag\\*
    \idxbox{} & \hspace*{9.44pt}\llap{$\mathord{-}\,$}2(\bm{36}+\overline{\bm{36}},\bm{24}) - 5(\bm{36}+\overline{\bm{36}},\bm{1}) - 2[(\bm{28},\bm{45})+\text{c.c.}] \notag\\*
    \idxbox{} & \hspace*{9.44pt}\llap{$\mathord{-}\,$}2[(\bm{28},\bm{40})+\text{c.c.}] - 2(\bm{28}+\overline{\bm{28}},\bm{24}) - 5[(\bm{28},\bm{10})+\text{c.c.}] \notag\\*
    \idxbox{} & \hspace*{9.44pt}\llap{$\mathord{-}\,$}5(\bm{28}+\overline{\bm{28}},\bm{1}) - (\bm{1},\bm{75}) - (\bm{1},\bm{50}+\overline{\bm{50}}) - 2(\bm{1},\bm{45}+\overline{\bm{45}}) \notag\\*
    \idxbox{} & \hspace*{9.44pt}\llap{$\mathord{-}\,$}(\bm{1},\bm{15}+\overline{\bm{15}}) - 6(\bm{1},\bm{10}+\overline{\bm{10}}) - 7(\bm{1},\bm{5}+\overline{\bm{5}})\,\bigr] \notag\\[3pt]
    \idxbox{\rlap{$+\,O(\tau^{11})\,.$}} &
\end{alignat}
\endgroup
The homomorphism $\lambda_\rho^\vee=2\omega^\vee_2$ has zero label for the
affine node, $\lambda_1=0$, hence we have an enhancement in the commutant of
the embedding. The IR symmetry is $\ff_\rho=\fe_7\oplus\fsu(2)$. Since the
quiver is short, the two fundamental hypermultiplets rotated by this $\fsu(2)$
are attached to the same $\fsu(4)$ gauge node as the four that are rotated by
$\fsu(K) = \fsu(4)$ in a longer quiver, and the six of them together are
rotated by an $\fsu(6)$ flavor symmetry. The exceptional class $\mathcal{S}$
description is now of type $\fe_7$, through the interacting fixture
$\mathcal{S}_{\fe_7}\langle C_{0,3} \rangle\{0,A_2,E_7(a_1)\}$. The theory
already has the correct flavor symmetry $\fe_7\oplus\fsu(6)$.

\begingroup\small\allowdisplaybreaks[4]
\begin{alignat}{1}
    \idxbox{\rlap{$\operatorname{PL}\big[\mathcal{I}_{\mcO_{1,4}(2\omega^\vee_2)}\big]\;=$}} & \rule{300pt}{0pt} \notag\\*[3pt]
    \idxbox{$\phantom{+}\tau^{2\hphantom{0}}\bigl[$} & (\bm{133},\bm{1}) + (\bm{1},\bm{35})\,\bigr] \notag\\[3pt]
    \idxbox{$+\tau^{4\hphantom{0}}\bigl[$} & (\bm{133},\bm{1}) + (\bm{56},\bm{6}+\overline{\bm{6}}) + (\bm{1},\bm{15}+\overline{\bm{15}})\,\bigr] \notag\\[3pt]
    \idxbox{$+\tau^{6\hphantom{0}}\bigl[$} & (\bm{133},\bm{1}) + (\bm{133},\bm{15}+\overline{\bm{15}}) + (\bm{56},\bm{20})\,\bigr] \notag\\[3pt]
    \idxbox{$+\tau^{8\hphantom{0}}\bigl[$} & (\bm{912},\bm{20}) - 2 - (\bm{133},\bm{21}+\overline{\bm{21}}) - (\bm{56},\bm{6}+\overline{\bm{6}}) - 2(\bm{1},\bm{15}+\overline{\bm{15}}) \notag\\*
    \idxbox{} & \llap{$\mathord{-}\,$}(\bm{1},\bm{35}) - (\bm{56},\bm{20}) - (\bm{1463},\bm{1}) - (\bm{1539},\bm{1})\,\bigr] \notag\\[3pt]
    \idxbox{$-\tau^{10}\bigl[$} & \,2 + 2(\bm{1},\bm{15}+\overline{\bm{15}}) + (\bm{1},\bm{35}) + (\bm{1},\bm{105}+\overline{\bm{105}}) + 3(\bm{56},\bm{6}+\overline{\bm{6}}) \notag\\*
    \idxbox{} & \llap{$\mathord{+}\,$}4(\bm{56},\bm{20}) + (\bm{56},\bm{70}+\overline{\bm{70}}) + (\bm{56},\bm{84}+\overline{\bm{84}}) + 2(\bm{133},\bm{1}) \notag\\*
    \idxbox{} & \llap{$\mathord{+}\,$}2(\bm{133},\bm{15}+\overline{\bm{15}}) + 2(\bm{133},\bm{35}) + (\bm{133},\bm{105}+\overline{\bm{105}}) + (\bm{912},\bm{6}+\overline{\bm{6}}) \notag\\*
    \idxbox{} & \llap{$\mathord{+}\,$}(\bm{912},\bm{20}) + (\bm{912},\bm{70}+\overline{\bm{70}}) + (\bm{1463},\bm{1}) + (\bm{1463},\bm{15}+\overline{\bm{15}}) \notag\\*
    \idxbox{} & \llap{$\mathord{+}\,$}(\bm{1539},\bm{1}) + (\bm{1539},\bm{15}+\overline{\bm{15}}) + (\bm{6480},\bm{6}+\overline{\bm{6}}) + (\bm{6480},\bm{20})\,\,\bigr] \notag\\[3pt]
    \idxbox{\rlap{$+\,O(\tau^{11})\,.$}} &
    \label{eq:PL_O14_w2x2}
\end{alignat}
\endgroup
The homomorphism $\lambda_\rho^\vee=\omega^\vee_2+\omega^\vee_{2'}$ also has $\lambda_1=0$, and the enhancement leaves the IR symmetry $\ff_\rho=\fso(12)\oplus\fsu(2)$.
Also here, since the quiver is short the $\fsu(2)$ factor predicted by the homomorphism combines with the usual $\mathfrak{su}(4)$ symmetry to an enhanced $\fsu(6)$ flavor.
In the 4d theory $\mathcal{S}_{\fe_7}\langle C_{0,3} \rangle\{A_1,A_2,E_7(a_1)\}$ it is just a partial closure of the full puncture with orbit $A_1$, and has a manifest $\fso(12)\oplus\fsu(6)$ flavor symmetry. We have checked the two indices agree.
\begingroup\small\allowdisplaybreaks[4]
\begin{alignat}{1}\label{eq:ind-O14-w2w2'}
    \idxbox{\rlap{$\operatorname{PL}\big[\mathcal{I}_{\mcO_{1,4}(\omega^\vee_2+\omega^\vee_{2'})}\big]\;=$}} & \rule{300pt}{0pt} \notag\\*[3pt]
    \idxbox{$\phantom{+}\tau^{2\hphantom{0}}\bigl[$} & 1 + (\bm{1},\bm{35}) + (\bm{66},\bm{1})\,\bigr] \notag\\[3pt]
    \idxbox{$+\tau^{3\hphantom{0}}\bigl[$} & (\bm{12},\bm{6}+\overline{\bm{6}}) + 2(\bm{32},\bm{1})\,\bigr] \notag\\[3pt]
    \idxbox{$+\tau^{4\hphantom{0}}\bigl[$} & 3 + 2(\bm{1},\bm{15}+\overline{\bm{15}}) + (\bm{32}',\bm{6}+\overline{\bm{6}}) + (\bm{66},\bm{1})\,\bigr] \notag\\[3pt]
    \idxbox{$+\tau^{5\hphantom{0}}\bigl[$} & (\bm{12},\bm{6}+\overline{\bm{6}}) + (\bm{12},\bm{20}) + 2(\bm{32},\bm{1}) + (\bm{32},\bm{15}+\overline{\bm{15}})\,\bigr] \notag\\[3pt]
    \idxbox{$+\tau^{6\hphantom{0}}\bigl[$} & 2 + (\bm{1},\bm{15}+\overline{\bm{15}}) + 2(\bm{32}',\bm{20}) + (\bm{66},\bm{15}+\overline{\bm{15}}) - (\bm{1},\bm{21}+\overline{\bm{21}}) \notag\\*
    \idxbox{} & \llap{$\mathord{-}\,$}(\bm{77},\bm{1})\,\bigr] \notag\\[3pt]
    \idxbox{$+\tau^{7\hphantom{0}}\bigl[$} & (\bm{32},\bm{15}+\overline{\bm{15}}) + (\bm{220},\bm{20}) - 2(\bm{12},\bm{6}+\overline{\bm{6}}) - (\bm{32},\bm{21}+\overline{\bm{21}}) \notag\\*
    \idxbox{} & \llap{$\mathord{-}\,$}2(\bm{352}',\bm{1})\,\bigr] \notag\\[3pt]
    \idxbox{$-\tau^{8\hphantom{0}}\bigl[$} & 5 + 4(\bm{1},\bm{15}+\overline{\bm{15}}) + (\bm{1},\bm{21}+\overline{\bm{21}}) + 4(\bm{1},\bm{35}) + (\bm{1},\bm{105}+\overline{\bm{105}}) \notag\\*
    \idxbox{} & \llap{$\mathord{+}\,$}3(\bm{32}',\bm{6}+\overline{\bm{6}}) + 2(\bm{32}',\bm{20}) + (\bm{32}',\bm{70}+\overline{\bm{70}}) + 3(\bm{66},\bm{1}) \notag\\*
    \idxbox{} & \llap{$\mathord{+}\,$}(\bm{66},\bm{15}+\overline{\bm{15}}) + (\bm{66},\bm{21}+\overline{\bm{21}}) + 3(\bm{77},\bm{1}) + (\bm{77},\bm{15}+\overline{\bm{15}}) \notag\\*
    \idxbox{} & \llap{$\mathord{+}\,$}(\bm{352},\bm{6}+\overline{\bm{6}}) + (\bm{462}',\bm{1}) + (\bm{495},\bm{1})\,\bigr] \notag\\[3pt]
    \idxbox{$-\tau^{9\hphantom{0}}\bigl[$} & 8(\bm{12},\bm{6}+\overline{\bm{6}}) + 9(\bm{12},\bm{20}) + 2(\bm{12},\bm{70}+\overline{\bm{70}}) + 2(\bm{12},\bm{84}+\overline{\bm{84}}) \notag\\*
    \idxbox{} & \llap{$\mathord{+}\,$}6(\bm{32},\bm{1}) + 5(\bm{32},\bm{15}+\overline{\bm{15}}) + (\bm{32},\bm{21}+\overline{\bm{21}}) + 4(\bm{32},\bm{35}) \notag\\*
    \idxbox{} & \llap{$\mathord{+}\,$}2(\bm{32},\bm{105}+\overline{\bm{105}}) + 2(\bm{220},\bm{6}+\overline{\bm{6}}) + 2(\bm{220},\bm{20}) + (\bm{220},\bm{70}+\overline{\bm{70}}) \notag\\*
    \idxbox{} & \llap{$\mathord{+}\,$}4(\bm{352}',\bm{1}) + 3(\bm{352}',\bm{15}+\overline{\bm{15}}) + (\bm{560},\bm{6}+\overline{\bm{6}}) + (\bm{560},\bm{20}) \notag\\*
    \idxbox{} & \llap{$\mathord{+}\,$}(\bm{792},\bm{6}+\overline{\bm{6}}) + (\bm{792},\bm{20})\,\bigr] \notag\\[3pt]
    \idxbox{$+\tau^{10}\bigl[$} & (\bm{32}',\bm{56}+\overline{\bm{56}}) - 7 - 10(\bm{1},\bm{15}+\overline{\bm{15}}) - (\bm{1},\bm{21}+\overline{\bm{21}}) - 6(\bm{1},\bm{35}) \notag\\*
    \idxbox{} & \llap{$\mathord{-}\,$}5(\bm{1},\bm{105}+\overline{\bm{105}}) - (\bm{1},\bm{175}) - (\bm{1},\bm{189}) - 10(\bm{32}',\bm{6}+\overline{\bm{6}}) \notag\\*
    \idxbox{} & \llap{$\mathord{-}\,$}12(\bm{32}',\bm{20}) - 2(\bm{32}',\bm{70}+\overline{\bm{70}}) - 5(\bm{32}',\bm{84}+\overline{\bm{84}}) - (\bm{32}',\bm{210}+\overline{\bm{210}}) \notag\\*
    \idxbox{} & \llap{$\mathord{-}\,$}10(\bm{66},\bm{1}) - 10(\bm{66},\bm{15}+\overline{\bm{15}}) - 5(\bm{66},\bm{35}) - (\bm{66},\bm{105}'+\overline{\bm{105}'}) \notag\\*
    \idxbox{} & \llap{$\mathord{-}\,$}3(\bm{66},\bm{105}+\overline{\bm{105}}) - (\bm{66},\bm{189}) - 2(\bm{77},\bm{15}+\overline{\bm{15}}) - (\bm{77},\bm{35}) \notag\\*
    \idxbox{} & \llap{$\mathord{-}\,$}4(\bm{352},\bm{6}+\overline{\bm{6}}) - 6(\bm{352},\bm{20}) - (\bm{352},\bm{70}+\overline{\bm{70}}) - (\bm{352},\bm{84}+\overline{\bm{84}}) \notag\\*
    \idxbox{} & \llap{$\mathord{-}\,$}(\bm{462},\bm{1}) - (\bm{462}',\bm{1}) - (\bm{462},\bm{15}+\overline{\bm{15}}) - 2(\bm{462}',\bm{15}+\overline{\bm{15}}) \notag\\*
    \idxbox{} & \llap{$\mathord{-}\,$}(\bm{462},\bm{35}) - 2(\bm{495},\bm{1}) - 3(\bm{495},\bm{15}+\overline{\bm{15}}) - (\bm{495},\bm{35}) \notag\\*
    \idxbox{} & \llap{$\mathord{-}\,$}(\bm{495},\bm{105}+\overline{\bm{105}}) - (\bm{1728},\bm{6}+\overline{\bm{6}}) - 2(\bm{1728},\bm{20}) \notag\\*
    \idxbox{} & \llap{$\mathord{-}\,$}(\bm{2079},\bm{15}+\overline{\bm{15}})\,\bigr] \notag\\[3pt]
    \idxbox{\rlap{$+\,O(\tau^{11})\,.$}} &
\end{alignat}
\endgroup
For $\lambda^\vee_\rho=\omega^\vee_4$ the homomorphism with zero affine label induces $\fe_8\to\fso(10)\oplus\fsu(4)$, but the $\fsu(4)$ factor recombines with the $\fsu(4)$ flavor symmetry on the right of the quiver to give the flavor symmetry $\fso(10)\oplus\fsu(8)$. In this case the corresponding class $\mathcal{S}$ reduction is of $\fe_7$ type and has only the manifest flavor symmetry $\fsu(2)\oplus\fso(9)\oplus\fsu(6)$, which upon recombination into $\fso(10)\oplus\fsu(8)$ gives the following index:
\begingroup\small\allowdisplaybreaks[4]
\begin{alignat}{1}
    \idxbox{\rlap{$\operatorname{PL}\big[\mathcal{I}_{\mcO_{1,4}(\omega^\vee_4)}\big]\;=$}} & \rule{300pt}{0pt} \notag\\*[3pt]
    \idxbox{$\phantom{+}\tau^{2\hphantom{0}}\bigl[$} & (\bm{45},\bm{1}) + (\bm{1},\bm{63})\,\bigr] \notag\\[3pt]
    \idxbox{$+\tau^{3\hphantom{0}}\bigl[$} & [(\bm{16},\bm{8})+\text{c.c.}]\,\bigr] \notag\\[3pt]
    \idxbox{$+\tau^{4\hphantom{0}}\bigl[$} & (\bm{45},\bm{1}) + (\bm{10},\bm{28}+\overline{\bm{28}}) + (\bm{1},\bm{70})\,\bigr] \notag\\[3pt]
    \idxbox{$+\tau^{5\hphantom{0}}\bigl[$} & [(\bm{16},\bm{56})+\text{c.c.}]\,\bigr] \notag\\[3pt]
    \idxbox{$+\tau^{6\hphantom{0}}\bigl[$} & \mathord{-}\,1 + (\bm{45},\bm{70}) - (\bm{210},\bm{1}) - (\bm{10},\bm{36}+\overline{\bm{36}})\,\bigr] \notag\\[3pt]
    \idxbox{$-\tau^{7\hphantom{0}}\bigl[$} & [(\bm{144},\bm{8})+\text{c.c.}] + [(\bm{16},\bm{168})+\text{c.c.}] + [(\bm{16},\bm{56})+\text{c.c.}] \notag\\*
    \idxbox{} & \llap{$\mathord{+}\,$}[(\bm{16},\bm{8})+\text{c.c.}]\,\bigr] \notag\\[3pt]
    \idxbox{$-\tau^{8\hphantom{0}}\bigl[$} & 3 + (\bm{210},\bm{70}) + (\bm{210},\bm{28}+\overline{\bm{28}}) + (\bm{210},\bm{1}) + (\bm{54},\bm{70}) + (\bm{54},\bm{63}) \notag\\*
    \idxbox{} & \llap{$\mathord{+}\,$}(\bm{54},\bm{1}) + (\bm{45},\bm{378}+\overline{\bm{378}}) + (\bm{45},\bm{70}) + (\bm{45},\bm{63}) + (\bm{45},\bm{28}+\overline{\bm{28}}) \notag\\*
    \idxbox{} & \llap{$\mathord{+}\,$}(\bm{45},\bm{1}) + (\bm{10},\bm{420}+\overline{\bm{420}}) + (\bm{10},\bm{28}+\overline{\bm{28}}) + (\bm{1},\bm{720}) \notag\\*
    \idxbox{} & \llap{$\mathord{+}\,$}(\bm{1},\bm{378}+\overline{\bm{378}}) + (\bm{1},\bm{336}+\overline{\bm{336}}) + 3(\bm{1},\bm{70}) + (\bm{1},\bm{63}) \notag\\*
    \idxbox{} & \llap{$\mathord{+}\,$}(\bm{1},\bm{28}+\overline{\bm{28}})\,\bigr] \notag\\[3pt]
    \idxbox{$+\tau^{9\hphantom{0}}\bigl[$} & [(\bm{16},\bm{120})+\text{c.c.}] - [(\bm{560},\bm{56})+\text{c.c.}] - [(\bm{144},\bm{504})+\text{c.c.}] \notag\\*
    \idxbox{} & \llap{$\mathord{-}\,$}[(\bm{144},\bm{216})+\text{c.c.}] - 2[(\bm{144},\bm{56})+\text{c.c.}] - [(\bm{144},\bm{8})+\text{c.c.}] \notag\\*
    \idxbox{} & \llap{$\mathord{-}\,$}[(\bm{16},\bm{1344})+\text{c.c.}] - [(\bm{16},\bm{1008})+\text{c.c.}] - [(\bm{16},\bm{504})+\text{c.c.}] \notag\\*
    \idxbox{} & \llap{$\mathord{-}\,$}2[(\bm{16},\bm{216})+\text{c.c.}] - 3[(\bm{16},\bm{56})+\text{c.c.}] - 2[(\bm{16},\bm{8})+\text{c.c.}]\,\bigr] \notag\\[3pt]
    \idxbox{$+\tau^{10}\bigl[$} & 1 + 2(\bm{1728},\bm{1}) + 2(\bm{320},\bm{1}) + (\bm{210},\bm{36}+\overline{\bm{36}}) + (\bm{210},\bm{28}+\overline{\bm{28}}) \notag\\*
    \idxbox{} & \llap{$\mathord{+}\,$}(\bm{54},\bm{63}) + (\bm{45},\bm{630}+\overline{\bm{630}}) + (\bm{45},\bm{36}+\overline{\bm{36}}) + (\bm{45},\bm{28}+\overline{\bm{28}}) \notag\\*
    \idxbox{} & \llap{$\mathord{+}\,$}(\bm{1},\bm{630}+\overline{\bm{630}}) + (\bm{1},\bm{378}+\overline{\bm{378}}) + (\bm{1},\bm{336}+\overline{\bm{336}}) + (\bm{1},\bm{36}+\overline{\bm{36}}) \notag\\*
    \idxbox{} & \llap{$\mathord{+}\,$}(\bm{1},\bm{28}+\overline{\bm{28}}) - (\bm{945},\bm{70}) - 2(\bm{945},\bm{1}) - (\bm{320},\bm{420}+\overline{\bm{420}}) \notag\\*
    \idxbox{} & \llap{$\mathord{-}\,$}(\bm{320},\bm{28}+\overline{\bm{28}}) - (\bm{210},\bm{720}) - (\bm{210},\bm{420}+\overline{\bm{420}}) - (\bm{210},\bm{70}) \notag\\*
    \idxbox{} & \llap{$\mathord{-}\,$}(\bm{210},\bm{63}) - (\bm{120},\bm{1512}+\overline{\bm{1512}}) - 3(\bm{120},\bm{28}+\overline{\bm{28}}) - (\bm{54},\bm{70}) \notag\\*
    \idxbox{} & \llap{$\mathord{-}\,$}(\bm{54},\bm{1}) - (\bm{45},\bm{2352}) - 2(\bm{45},\bm{720}) - (\bm{45},\bm{420}+\overline{\bm{420}}) - 2(\bm{45},\bm{70}) \notag\\*
    \idxbox{} & \llap{$\mathord{-}\,$}(\bm{45},\bm{63}) - (\bm{45},\bm{1}) - (\bm{10},\bm{1512}+\overline{\bm{1512}}) - (\bm{10},\bm{1176}+\overline{\bm{1176}}) \notag\\*
    \idxbox{} & \llap{$\mathord{-}\,$}(\bm{10},\bm{420}+\overline{\bm{420}}) - 2(\bm{10},\bm{28}+\overline{\bm{28}}) - (\bm{1},\bm{2352}) - 2(\bm{1},\bm{720}) \notag\\*
    \idxbox{} & \llap{$\mathord{-}\,$}(\bm{1},\bm{420}+\overline{\bm{420}})\,\bigr] \notag\\[3pt]
    \idxbox{\rlap{$+\,O(\tau^{11})\,.$}} &
    \label{eq:PL_O14_w4}
\end{alignat}
\endgroup

\subsubsection{Breakings of \texorpdfstring{$\mathcal{O}_{2,3}$}{O₂,₃}}
The $\lambda^\vee_\rho=\omega^\vee_2$ breaking is the analogue of $\lambda^\vee_\rho=\omega^\vee_2$ of $\mcO_{1,4}$. $\fe_8$ breaks to $\ff_\rho=\mathfrak{f}_\rho^{\text{vac}}=\fe_7$. In the class $\mathcal{S}$ picture it is a partial closure of the full puncture of $\mathcal{S}_{\fe_8}\langle C_{0,3} \rangle \{0,A_4+A_1,E_8(a_1)\}$ by the nilpotent orbit $A_1$. At order $\tau^2$ we recognize the adjoint moment maps $\bm{133}$ and $\bm{8}$ of $\fe_7$ and $\fsu(3)$, plus two singlets of the two $\fu(1)$ factors, one from the $\fe_8$ breaking and one coming from the nilpotent orbit $O=[2,1^3]$ that produces $\mcO_{2,3}$ from $\mcO_{1,4}$.
\begingroup\small\allowdisplaybreaks[4]
\begin{alignat}{1}
    \idxbox{\rlap{$\operatorname{PL}\big[\mathcal{I}_{\mcO_{2,3}(\omega^\vee_2)}\big]\;=$}} & \rule{300pt}{0pt} \notag\\*[3pt]
    \idxbox{$\phantom{+}\tau^{2\hphantom{0}}\bigl[$} & 2 + (\bm{133},\bm{1}) + (\bm{1},\bm{8})\,\bigr] \notag\\[3pt]
    \idxbox{$+\tau^{3\hphantom{0}}\bigl[$} & 4 + (\bm{1},\bm{3}+\overline{\bm{3}}) + 2(\bm{56},\bm{1})\,\bigr] \notag\\[3pt]
    \idxbox{$+\tau^{4\hphantom{0}}\bigl[$} & 4 + (\bm{133},\bm{1}) + 2(\bm{56},\bm{1}) + 2(\bm{1},\bm{3}+\overline{\bm{3}})\,\bigr] \notag\\[3pt]
    \idxbox{$+\tau^{5\hphantom{0}}\bigl[$} & 6 + 2(\bm{133},\bm{1}) + 2(\bm{56},\bm{1}) + (\bm{56},\bm{3}+\overline{\bm{3}}) + 2(\bm{1},\bm{3}+\overline{\bm{3}})\,\bigr] \notag\\[3pt]
    \idxbox{$+\tau^{6\hphantom{0}}\bigl[$} & 7 + (\bm{133},\bm{1}) + (\bm{133},\bm{3}+\overline{\bm{3}}) + 4(\bm{56},\bm{1}) + (\bm{56},\bm{3}+\overline{\bm{3}}) + 3(\bm{1},\bm{3}+\overline{\bm{3}})\,\bigr] \notag\\[3pt]
    \idxbox{$+\tau^{7\hphantom{0}}\bigl[$} & 4 + 2(\bm{133},\bm{1}) + 2(\bm{133},\bm{3}+\overline{\bm{3}}) + 4(\bm{56},\bm{1}) + 2(\bm{56},\bm{3}+\overline{\bm{3}}) \notag\\*
    \idxbox{} & \llap{$\mathord{+}\,$}3(\bm{1},\bm{3}+\overline{\bm{3}})\,\bigr] \notag\\[3pt]
    \idxbox{$+\tau^{8\hphantom{0}}\bigl[$} & 1 + 3(\bm{133},\bm{1}) + 2(\bm{133},\bm{3}+\overline{\bm{3}}) + (\bm{912},\bm{3}+\overline{\bm{3}}) + 2(\bm{56},\bm{1}) \notag\\*
    \idxbox{} & \llap{$\mathord{+}\,$}3(\bm{56},\bm{3}+\overline{\bm{3}}) + 2(\bm{1},\bm{3}+\overline{\bm{3}})\,\bigr] \notag\\[3pt]
    \idxbox{$+\tau^{9\hphantom{0}}\bigl[$} & (\bm{1539},\bm{3}+\overline{\bm{3}}) + (\bm{912},\bm{3}+\overline{\bm{3}}) + 2(\bm{133},\bm{3}+\overline{\bm{3}}) + 2(\bm{56},\bm{3}+\overline{\bm{3}}) - 6 \notag\\*
    \idxbox{} & \llap{$\mathord{-}\,$}2(\bm{1},\bm{3}+\overline{\bm{3}})\,\bigr] \notag\\[3pt]
    \idxbox{$+\tau^{10}\bigl[$} & (\bm{1539},\bm{3}+\overline{\bm{3}}) + (\bm{912},\bm{3}+\overline{\bm{3}}) - (\bm{1539},\bm{1}) - (\bm{1463},\bm{1}) - 6(\bm{133},\bm{1}) \notag\\*
    \idxbox{} & \llap{$\mathord{-}\,$}(\bm{133},\bm{6}+\overline{\bm{6}}) - 8(\bm{56},\bm{1}) - 3(\bm{56},\bm{3}+\overline{\bm{3}}) - 20 - 9(\bm{1},\bm{3}+\overline{\bm{3}})\,\bigr] \notag\\[3pt]
    \idxbox{\rlap{$+\,O(\tau^{11})\,.$}} &
    \label{eq:PL_O23_w1w2}
\end{alignat}
\endgroup
Higgsing $\mcO_{2,3}$ by $\lambda_\rho^\vee=\omega^\vee_{2'}$ breaks $\fe_8$ into $\ff_\rho=\fso(14)$. The vacuum preserves only $\ff_\rho^{\text{vac}}=\fso(13)$.
The corresponding class $\mathcal{S}$ theory is $\mathcal{S}_{\fe_8}\langle C_{0,3} \rangle \{2A_1,A_4+A_1,E_8(a_1)\}$ with manifest symmetry $\fso(13)\oplus\fsu(3)\oplus\fu(1)$ enhancing to the full flavor symmetry $\fso(14)\oplus\fsu(3)\oplus\fu(1)^{\oplus2}$.
\begingroup\small\allowdisplaybreaks[4]
\begin{alignat}{1}
    \idxbox{\rlap{$\operatorname{PL}\big[\mathcal{I}_{\mcO_{2,3}(\omega^\vee_{2'})}\big]\;=$}} & \rule{300pt}{0pt} \notag\\*[3pt]
    \idxbox{$\phantom{+}\tau^{2\hphantom{0}}\bigl[$} & 2 + (\bm{91},\bm{1}) + (\bm{1},\bm{8})\,\bigr] \notag\\[3pt]
    \idxbox{$+\tau^{3\hphantom{0}}\bigl[$} & 2 + (\bm{64}+\overline{\bm{64}},\bm{1}) + 2(\bm{14},\bm{1}) + (\bm{1},\bm{3}+\overline{\bm{3}})\,\bigr] \notag\\[3pt]
    \idxbox{$+\tau^{4\hphantom{0}}\bigl[$} & 2 + (\bm{91},\bm{1}) + (\bm{64}+\overline{\bm{64}},\bm{1}) + (\bm{14},\bm{3}+\overline{\bm{3}}) + 2(\bm{14},\bm{1}) + (\bm{1},\bm{3}+\overline{\bm{3}})\,\bigr] \notag\\[3pt]
    \idxbox{$+\tau^{5\hphantom{0}}\bigl[$} & 4 + 2(\bm{91},\bm{1}) + [(\bm{64},\bm{3})+\text{c.c.}] + (\bm{64}+\overline{\bm{64}},\bm{1}) + (\bm{14},\bm{3}+\overline{\bm{3}}) \notag\\*
    \idxbox{} & \llap{$\mathord{+}\,$}2(\bm{14},\bm{1}) + 2(\bm{1},\bm{3}+\overline{\bm{3}})\,\bigr] \notag\\[3pt]
    \idxbox{$+\tau^{6\hphantom{0}}\bigl[$} & 3 + (\bm{91},\bm{3}+\overline{\bm{3}}) + (\bm{91},\bm{1}) + 2[(\bm{64},\bm{3})+\text{c.c.}] + 2(\bm{64}+\overline{\bm{64}},\bm{1}) \notag\\*
    \idxbox{} & \llap{$\mathord{+}\,$}(\bm{14},\bm{3}+\overline{\bm{3}}) + 4(\bm{14},\bm{1}) + 3(\bm{1},\bm{3}+\overline{\bm{3}})\,\bigr] \notag\\[3pt]
    \idxbox{$+\tau^{7\hphantom{0}}\bigl[$} & 2 + (\bm{364},\bm{3}+\overline{\bm{3}}) + (\bm{91},\bm{3}+\overline{\bm{3}}) + 2(\bm{91},\bm{1}) + 3[(\bm{64},\bm{3})+\text{c.c.}] \notag\\*
    \idxbox{} & \llap{$\mathord{+}\,$}2(\bm{64}+\overline{\bm{64}},\bm{1}) + 2(\bm{14},\bm{3}+\overline{\bm{3}}) + 2(\bm{14},\bm{1}) + 2(\bm{1},\bm{3}+\overline{\bm{3}})\,\bigr] \notag\\[3pt]
    \idxbox{$+\tau^{8\hphantom{0}}\bigl[$} & \mathord{-}\,1 + [(\bm{832},\bm{3})+\text{c.c.}] + (\bm{364},\bm{3}+\overline{\bm{3}}) + (\bm{91},\bm{3}+\overline{\bm{3}}) + 2(\bm{91},\bm{1}) \notag\\*
    \idxbox{} & \hspace*{9.44pt}\llap{$\mathord{+}\,$}3[(\bm{64},\bm{3})+\text{c.c.}] + (\bm{64}+\overline{\bm{64}},\bm{1}) + 2(\bm{14},\bm{3}+\overline{\bm{3}}) - (\bm{104},\bm{1}) \notag\\*
    \idxbox{} & \hspace*{9.44pt}\llap{$\mathord{-}\,$}(\bm{1},\bm{6}+\overline{\bm{6}})\,\bigr] \notag\\[3pt]
    \idxbox{$+\tau^{9\hphantom{0}}\bigl[$} & \mathord{-}\,8 + (\bm{1001},\bm{3}+\overline{\bm{3}}) + [(\bm{832},\bm{3})+\text{c.c.}] + (\bm{91},\bm{3}+\overline{\bm{3}}) \notag\\*
    \idxbox{} & \hspace*{9.44pt}\llap{$\mathord{-}\,$}(\bm{832}+\overline{\bm{832}},\bm{1}) - 2(\bm{104},\bm{1}) - 2(\bm{91},\bm{1}) - [(\bm{64},\bm{6})+\text{c.c.}] \notag\\*
    \idxbox{} & \hspace*{9.44pt}\llap{$\mathord{-}\,$}(\bm{64}+\overline{\bm{64}},\bm{1}) - 3(\bm{14},\bm{3}+\overline{\bm{3}}) - 4(\bm{14},\bm{1}) - (\bm{1},\bm{6}+\overline{\bm{6}}) - 3(\bm{1},\bm{3}+\overline{\bm{3}})\,\bigr] \notag\\[3pt]
    \idxbox{$-\tau^{10}\bigl[$} & 19 + (\bm{3003},\bm{1}) + (\bm{1001},\bm{1}) + 2(\bm{896},\bm{1}) + 2[(\bm{832},\bm{3})+\text{c.c.}] \notag\\*
    \idxbox{} & \llap{$\mathord{+}\,$}3(\bm{832}+\overline{\bm{832}},\bm{1}) + (\bm{364},\bm{6}+\overline{\bm{6}}) + (\bm{364},\bm{3}+\overline{\bm{3}}) + 4(\bm{364},\bm{1}) \notag\\*
    \idxbox{} & \llap{$\mathord{+}\,$}(\bm{104},\bm{3}+\overline{\bm{3}}) + 4(\bm{104},\bm{1}) + 4(\bm{91},\bm{3}+\overline{\bm{3}}) + 6(\bm{91},\bm{1}) \notag\\*
    \idxbox{} & \llap{$\mathord{+}\,$}2[(\bm{64},\bm{6})+\text{c.c.}] + 9[(\bm{64},\bm{3})+\text{c.c.}] + 8(\bm{64}+\overline{\bm{64}},\bm{1}) + (\bm{14},\bm{6}+\overline{\bm{6}}) \notag\\*
    \idxbox{} & \llap{$\mathord{+}\,$}10(\bm{14},\bm{3}+\overline{\bm{3}}) + 16(\bm{14},\bm{1}) + 3(\bm{1},\bm{8}) + (\bm{1},\bm{6}+\overline{\bm{6}}) + 11(\bm{1},\bm{3}+\overline{\bm{3}})\,\bigr] \notag\\[3pt]
    \idxbox{\rlap{$+\,O(\tau^{11})\,.$}} &
    \label{eq:PL_O23_w1w2p}
\end{alignat}
\endgroup
We now look at enhancing homomorphisms of $\mcO_{2,3}$, where the affine node has zero label, $\lambda_1=0$. First we consider $\lambda_\rho^\vee=\omega^\vee_3$. The corresponding class $\mathcal{S}$ theory is the mixed fixture $\mathcal{S}_{\fe_8}\langle C_{0,3} \rangle \{3A_1,A_4+A_1,E_8(a_1)\}$ and contains a free hypermultiplet sector in the $(\bm{1},\bm{2},\bm1)$ of the manifest symmetry $\ff_4\oplus\fsu(2)\oplus\fsu(3)$. We subtract this contribution and recombine representations of $\ff_4\oplus\fsu(2)$ into ones of $\fe_6\oplus\fsu(3)$.
\begingroup\small\allowdisplaybreaks[4]
\begin{alignat}{1}
  \idxbox{\rlap{$\operatorname{PL}\big[\mathcal{I}_{\mcO_{2,3}(\omega^\vee_{3})}\big]\;=$}}  & \rule{300pt}{0pt} \notag\\*[3pt]
  \idxbox{$\phantom{+}\tau^{2\hphantom{0}}\bigl[$} & 1 + (\bm{78},\bm{1},\bm{1}) + (\bm{1},\bm{8},\bm{1}) + (\bm{1},\bm{1},\bm{8})\,\bigr] \notag\\[3pt]
  \idxbox{$+\tau^{3\hphantom{0}}\bigl[$} & 2 + [(\bm{27},\bm{3},\bm{1})+\text{c.c.}] + [(\bm{1},\bm{3},\bm{3})+\text{c.c.}]\,\bigr] \notag\\[3pt]
  \idxbox{$+\tau^{4\hphantom{0}}\bigl[$} & 1 + (\bm{78},\bm{1},\bm{1}) + [(\bm{27},\bm{3},\bm{1})+\text{c.c.}] + [(\bm{27},\bm{1},\bm{3})+\text{c.c.}] + (\bm{1},\bm{8},\bm{1}) \notag\\*
  \idxbox{} & \llap{$\mathord{+}\,$}[(\bm{1},\bm{3},\bm{3})+\text{c.c.}]\,\bigr] \notag\\[3pt]
  \idxbox{$+\tau^{5\hphantom{0}}\bigl[$} & 2(\bm{78},\bm{1},\bm{1}) + [(\bm{27},\bm{3},\bm{3})+\text{c.c.}] + [(\bm{27},\bm{3},\bm{1})+\text{c.c.}] \notag\\*
  \idxbox{} & \llap{$\mathord{+}\,$}[(\bm{27},\bm{1},\bm{3})+\text{c.c.}] + (\bm{1},\bm{6}+\overline{\bm{6}},\bm{1}) + [(\bm{1},\bm{3},\bm{3})+\text{c.c.}] + (\bm{1},\bm{3}+\overline{\bm{3}},\bm{1})\,\bigr] \notag\\[3pt]
  \idxbox{$+\tau^{6\hphantom{0}}\bigl[$} & 2 + [(\bm{78},\bm{3},\bm{3})+\text{c.c.}] + (\bm{78},\bm{1},\bm{1}) + [(\bm{27},\bm{3},\bm{3})+\text{c.c.}] \notag\\*
  \idxbox{} & \llap{$\mathord{+}\,$}2[(\bm{27},\bm{3},\bm{1})+\text{c.c.}] + [(\bm{27},\bm{1},\bm{3})+\text{c.c.}] + [(\bm{1},\bm{6},\bm{3})+\text{c.c.}] \notag\\*
  \idxbox{} & \llap{$\mathord{+}\,$}[(\bm{1},\bm{3},\bm{3})+\text{c.c.}]\,\bigr] \notag\\[3pt]
  \idxbox{$+\tau^{7\hphantom{0}}\bigl[$} & [(\bm{351},\bm{1},\bm{3})+\text{c.c.}] + [(\bm{78},\bm{3},\bm{3})+\text{c.c.}] + 2(\bm{78},\bm{1},\bm{1}) \notag\\*
  \idxbox{} & \llap{$\mathord{+}\,$}[(\bm{27},\bm{6},\bm{3})+\text{c.c.}] + [(\bm{27},\bm{3},\bm{3})+\text{c.c.}] + [(\bm{27},\bm{3},\bm{1})+\text{c.c.}] \notag\\*
  \idxbox{} & \llap{$\mathord{+}\,$}[(\bm{1},\bm{3},\bm{3})+\text{c.c.}]\,\bigr] \notag\\[3pt]
  \idxbox{$+\tau^{8\hphantom{0}}\bigl[$} & [(\bm{351},\bm{3},\bm{3})+\text{c.c.}] + 2(\bm{78},\bm{1},\bm{1}) + [(\bm{27},\bm{6},\bm{3})+\text{c.c.}] + (\bm{1},\bm{8},\bm{1}) \notag\\*
  \idxbox{} & \llap{$\mathord{-}\,$}(\bm{650},\bm{1},\bm{1}) - [(\bm{27},\bm{6},\bm{1})+\text{c.c.}] - [(\bm{27},\bm{3},\bm{1})+\text{c.c.}] \notag\\*
  \idxbox{} & \llap{$\mathord{-}\,$}[(\bm{27},\bm{1},\bm{6})+\text{c.c.}] - [(\bm{1},\bm{6},\bm{3})+\text{c.c.}] - (\bm{1},\bm{6}+\overline{\bm{6}},\bm{1}) \notag\\*
  \idxbox{} & \llap{$\mathord{-}\,$}2[(\bm{1},\bm{3},\bm{3})+\text{c.c.}] - (\bm{1},\bm{3}+\overline{\bm{3}},\bm{1})\,\bigr] \notag\\[3pt]
  \idxbox{$-\tau^{9\hphantom{0}}\bigl[$} & [(\bm{351'},\bm{3},\bm{1})+\text{c.c.}] + [(\bm{351},\bm{3},\bm{1})+\text{c.c.}] + [(\bm{351'},\bm{1},\bm{3})+\text{c.c.}] \notag\\*
  \idxbox{} & \llap{$\mathord{+}\,$}[(\bm{351},\bm{1},\bm{3})+\text{c.c.}] + (\bm{351'}+\overline{\bm{351'}},\bm{1},\bm{1}) + (\bm{351}+\overline{\bm{351}},\bm{1},\bm{1}) \notag\\*
  \idxbox{} & \llap{$\mathord{+}\,$}2(\bm{78},\bm{8},\bm{1}) + [(\bm{78},\bm{3},\bm{6})+\text{c.c.}] + [(\bm{78},\bm{3},\bm{3})+\text{c.c.}] \notag\\*
  \idxbox{} & \llap{$\mathord{+}\,$}2[(\bm{27},\bm{6},\bm{3})+\text{c.c.}] + 2[(\bm{27},\bm{6},\bm{1})+\text{c.c.}] + 5[(\bm{27},\bm{3},\bm{3})+\text{c.c.}] \notag\\*
  \idxbox{} & \llap{$\mathord{+}\,$}4[(\bm{27},\bm{3},\bm{1})+\text{c.c.}] + [(\bm{27},\bm{1},\bm{6})+\text{c.c.}] + 2[(\bm{27},\bm{1},\bm{3})+\text{c.c.}] \notag\\*
  \idxbox{} & \llap{$\mathord{+}\,$}(\bm{27}+\overline{\bm{27}},\bm{1},\bm{1}) + (\bm{1},\bm{15}+\overline{\bm{15}},\bm{1}) + 2[(\bm{1},\bm{6},\bm{3})+\text{c.c.}] + 2(\bm{1},\bm{6}+\overline{\bm{6}},\bm{1}) \notag\\*
  \idxbox{} & \llap{$\mathord{+}\,$}[(\bm{1},\bm{3},\bm{6})+\text{c.c.}] + 5[(\bm{1},\bm{3},\bm{3})+\text{c.c.}] + 3(\bm{1},\bm{3}+\overline{\bm{3}},\bm{1}) + 2(\bm{1},\bm{1},\bm{8})\,\bigr] \notag\\[3pt]
  \idxbox{$+\tau^{10}\bigl[$} & (\bm{1},\bm{8},\bm{8}) + (\bm{1},\bm{8},\bm{1}) - [(\bm{1728},\bm{3},\bm{3})+\text{c.c.}] - [(\bm{1728},\bm{3},\bm{1})+\text{c.c.}] \notag\\*
  \idxbox{} & \llap{$\mathord{-}\,$}(\bm{650},\bm{8},\bm{1}) - (\bm{650},\bm{1},\bm{1}) - [(\bm{351},\bm{6},\bm{3})+\text{c.c.}] - [(\bm{351},\bm{3},\bm{6})+\text{c.c.}] \notag\\*
  \idxbox{} & \llap{$\mathord{-}\,$}3[(\bm{351'},\bm{3},\bm{3})+\text{c.c.}] - 5[(\bm{351},\bm{3},\bm{3})+\text{c.c.}] - 2[(\bm{351'},\bm{3},\bm{1})+\text{c.c.}] \notag\\*
  \idxbox{} & \llap{$\mathord{-}\,$}4[(\bm{351},\bm{3},\bm{1})+\text{c.c.}] - [(\bm{351'},\bm{1},\bm{3})+\text{c.c.}] - 3[(\bm{351},\bm{1},\bm{3})+\text{c.c.}] \notag\\*
  \idxbox{} & \llap{$\mathord{-}\,$}2(\bm{351'}+\overline{\bm{351'}},\bm{1},\bm{1}) - 2(\bm{351}+\overline{\bm{351}},\bm{1},\bm{1}) - 3(\bm{78},\bm{8},\bm{1}) \notag\\*
  \idxbox{} & \llap{$\mathord{-}\,$}2[(\bm{78},\bm{6},\bm{3})+\text{c.c.}] - (\bm{78},\bm{6}+\overline{\bm{6}},\bm{1}) - [(\bm{78},\bm{3},\bm{6})+\text{c.c.}] \notag\\*
  \idxbox{} & \llap{$\mathord{-}\,$}3[(\bm{78},\bm{3},\bm{3})+\text{c.c.}] - (\bm{78},\bm{3}+\overline{\bm{3}},\bm{1}) - 3(\bm{78},\bm{1},\bm{8}) \notag\\*
  \idxbox{} & \llap{$\mathord{-}\,$}[(\bm{27},\bm{10},\bm{3})+\text{c.c.}] - [(\bm{27},\bm{10},\bm{1})+\text{c.c.}] - [(\bm{27},\bm{6},\bm{6})+\text{c.c.}] \notag\\*
  \idxbox{} & \llap{$\mathord{-}\,$}7[(\bm{27},\bm{6},\bm{3})+\text{c.c.}] - 6[(\bm{27},\bm{6},\bm{1})+\text{c.c.}] - 2[(\bm{27},\bm{3},\bm{8})+\text{c.c.}] \notag\\*
  \idxbox{} & \llap{$\mathord{-}\,$}[(\bm{27},\bm{3},\bm{6})+\text{c.c.}] - 17[(\bm{27},\bm{3},\bm{3})+\text{c.c.}] - 11[(\bm{27},\bm{3},\bm{1})+\text{c.c.}] \notag\\*
  \idxbox{} & \llap{$\mathord{-}\,$}[(\bm{27},\bm{1},\bm{6})+\text{c.c.}] - 3[(\bm{27},\bm{1},\bm{3})+\text{c.c.}] - (\bm{27}+\overline{\bm{27}},\bm{1},\bm{1}) \notag\\*
  \idxbox{} & \llap{$\mathord{-}\,$}[(\bm{1},\bm{10},\bm{3})+\text{c.c.}] - (\bm{1},\bm{10}+\overline{\bm{10}},\bm{1}) - (\bm{1},\bm{8},\bm{3}+\overline{\bm{3}}) - (\bm{1},\bm{6}+\overline{\bm{6}},\bm{8}) \notag\\*
  \idxbox{} & \llap{$\mathord{-}\,$}4[(\bm{1},\bm{6},\bm{3})+\text{c.c.}] - 6(\bm{1},\bm{6}+\overline{\bm{6}},\bm{1}) - (\bm{1},\bm{3}+\overline{\bm{3}},\bm{8}) - 2[(\bm{1},\bm{3},\bm{6})+\text{c.c.}] \notag\\*
  \idxbox{} & \llap{$\mathord{-}\,$}8[(\bm{1},\bm{3},\bm{3})+\text{c.c.}] - 6(\bm{1},\bm{3}+\overline{\bm{3}},\bm{1}) - 2(\bm{1},\bm{1},\bm{8})\,\bigr]
  \notag\\[3pt]
    \idxbox{\rlap{$+\,O(\tau^{11})\,.$}} &
\end{alignat}
\endgroup
Similarly to the previous example, for the flow triggered by $\lambda_\rho^\vee=\omega^\vee_{3'}$ there is an enhancement of the IR symmetry to $\ff_\rho=\fsu(9)$, while the vacuum preserves the subalgebra $\mathfrak{f}_\rho^{\text{vac}}=\fsp(4)$. The class $\mathcal{S}$ description is the $\fe_8$ mixed fixture $\mathcal{S}_{\fe_8}\langle C_{0,3} \rangle \{4A_1,A_4+A_1,E_8(a_1)\}$, which contains a free hypermultiplet in the $(\bm{8},\bm{1})$ of the manifest flavor symmetry $\fsp(4)\oplus\fsu(3)$. Once we remove this contribution we can recombine the representations of $\fsp(4)$ into ones of $\ff_\rho=\fsu(9)$ and obtain the index of $\mcO_{2,3}(\omega^\vee_{3'})$.
\begingroup\small\allowdisplaybreaks[4]
\begin{alignat}{1}
    \idxbox{\rlap{$\operatorname{PL}\big[\mathcal{I}_{\mcO_{2,3}(\omega^\vee_{3'})}\big]\;=$}} & \rule{300pt}{0pt} \notag\\*[3pt]
    \idxbox{$\phantom{+}\tau^{2\hphantom{0}}\bigl[$} & 1 + (\bm{80},\bm{1}) + (\bm{1},\bm{8})\,\bigr] \notag\\[3pt]
    \idxbox{$+\tau^{3\hphantom{0}}\bigl[$} & 2 + (\bm{84}+\overline{\bm{84}},\bm{1}) + [(\bm{9},\bm{3})+\text{c.c.}]\,\bigr] \notag\\[3pt]
    \idxbox{$+\tau^{4\hphantom{0}}\bigl[$} & 1 + (\bm{84}+\overline{\bm{84}},\bm{1}) + (\bm{80},\bm{1}) + [(\bm{36},\bm{3})+\text{c.c.}] + [(\bm{9},\bm{3})+\text{c.c.}]\,\bigr] \notag\\[3pt]
    \idxbox{$+\tau^{5\hphantom{0}}\bigl[$} & [(\bm{126},\bm{3})+\text{c.c.}] + (\bm{84}+\overline{\bm{84}},\bm{1}) + (\bm{45}+\overline{\bm{45}},\bm{1}) + [(\bm{36},\bm{3})+\text{c.c.}] \notag\\*
    \idxbox{} & \llap{$\mathord{+}\,$}(\bm{36}+\overline{\bm{36}},\bm{1}) + [(\bm{9},\bm{3})+\text{c.c.}]\,\bigr] \notag\\[3pt]
    \idxbox{$+\tau^{6\hphantom{0}}\bigl[$} & 2 + [(\bm{240},\bm{3})+\text{c.c.}] + [(\bm{126},\bm{3})+\text{c.c.}] + [(\bm{84},\bm{3})+\text{c.c.}] \notag\\*
    \idxbox{} & \llap{$\mathord{+}\,$}2(\bm{84}+\overline{\bm{84}},\bm{1})\,\bigr] \notag\\[3pt]
    \idxbox{$+\tau^{7\hphantom{0}}\bigl[$} & [(\bm{720},\bm{3})+\text{c.c.}] + (\bm{84}+\overline{\bm{84}},\bm{1}) - (\bm{240}+\overline{\bm{240}},\bm{1}) - [(\bm{9},\bm{6})+\text{c.c.}]\,\bigr] \notag\\[3pt]
    \idxbox{$-\tau^{8\hphantom{0}}\bigl[$} & (\bm{1215},\bm{1}) + (\bm{1008}+\overline{\bm{1008}},\bm{1}) + 2[(\bm{240},\bm{3})+\text{c.c.}] \notag\\*
    \idxbox{} & \llap{$\mathord{+}\,$}2(\bm{240}+\overline{\bm{240}},\bm{1}) + [(\bm{126},\bm{6})+\text{c.c.}] + [(\bm{126},\bm{3})+\text{c.c.}] \notag\\*
    \idxbox{} & \llap{$\mathord{+}\,$}(\bm{126}+\overline{\bm{126}},\bm{1}) + 2[(\bm{84},\bm{3})+\text{c.c.}] + [(\bm{45},\bm{3})+\text{c.c.}] + (\bm{45}+\overline{\bm{45}},\bm{1}) \notag\\*
    \idxbox{} & \llap{$\mathord{+}\,$}2[(\bm{36},\bm{3})+\text{c.c.}] + (\bm{36}+\overline{\bm{36}},\bm{1}) + [(\bm{9},\bm{6})+\text{c.c.}] + [(\bm{9},\bm{3})+\text{c.c.}] \notag\\*
    \idxbox{} & \llap{$\mathord{+}\,$}3(\bm{1},\bm{8})\,\bigr] \notag\\[3pt]
    \idxbox{$-\tau^{9\hphantom{0}}\bigl[$} & [(\bm{3402},\bm{3})+\text{c.c.}] + (\bm{3402}+\overline{\bm{3402}},\bm{1}) + (\bm{1540}+\overline{\bm{1540}},\bm{1}) \notag\\*
    \idxbox{} & \llap{$\mathord{+}\,$}3[(\bm{1008},\bm{3})+\text{c.c.}] + 3(\bm{1008}+\overline{\bm{1008}},\bm{1}) + [(\bm{990},\bm{3})+\text{c.c.}] \notag\\*
    \idxbox{} & \llap{$\mathord{+}\,$}[(\bm{630},\bm{6})+\text{c.c.}] + 4[(\bm{630},\bm{3})+\text{c.c.}] + 2(\bm{630}+\overline{\bm{630}},\bm{1}) \notag\\*
    \idxbox{} & \llap{$\mathord{+}\,$}2[(\bm{540},\bm{3})+\text{c.c.}] + 2(\bm{540}+\overline{\bm{540}},\bm{1}) + 3[(\bm{240},\bm{3})+\text{c.c.}] \notag\\*
    \idxbox{} & \llap{$\mathord{+}\,$}3(\bm{240}+\overline{\bm{240}},\bm{1}) + 2[(\bm{126},\bm{6})+\text{c.c.}] + 7[(\bm{126},\bm{3})+\text{c.c.}] \notag\\*
    \idxbox{} & \llap{$\mathord{+}\,$}5(\bm{126}+\overline{\bm{126}},\bm{1}) + 2(\bm{84}+\overline{\bm{84}},\bm{8}) + 3[(\bm{84},\bm{3})+\text{c.c.}] + (\bm{84}+\overline{\bm{84}},\bm{1}) \notag\\*
    \idxbox{} & \llap{$\mathord{+}\,$}(\bm{45}+\overline{\bm{45}},\bm{8}) + 2[(\bm{45},\bm{3})+\text{c.c.}] + 2(\bm{45}+\overline{\bm{45}},\bm{1}) + (\bm{36}+\overline{\bm{36}},\bm{8}) \notag\\*
    \idxbox{} & \llap{$\mathord{+}\,$}4[(\bm{36},\bm{3})+\text{c.c.}] + 2(\bm{36}+\overline{\bm{36}},\bm{1}) + [(\bm{9},\bm{6})+\text{c.c.}] + 3[(\bm{9},\bm{3})+\text{c.c.}] \notag\\*
    \idxbox{} & \llap{$\mathord{+}\,$}2(\bm{1},\bm{8})\,\bigr] \notag\\[3pt]
    \idxbox{$+\tau^{10}\bigl[$} & (\bm{1},\bm{10}+\overline{\bm{10}}) - (\bm{8820},\bm{1}) - [(\bm{6048},\bm{3})+\text{c.c.}] - (\bm{5760},\bm{1}) \notag\\*
    \idxbox{} & \llap{$\mathord{-}\,$}[(\bm{4950},\bm{3})+\text{c.c.}] - 2[(\bm{3465},\bm{3})+\text{c.c.}] - 4[(\bm{3402},\bm{3})+\text{c.c.}] \notag\\*
    \idxbox{} & \llap{$\mathord{-}\,$}2(\bm{3402}+\overline{\bm{3402}},\bm{1}) - [(\bm{2970},\bm{3})+\text{c.c.}] - (\bm{2970}+\overline{\bm{2970}},\bm{1}) \notag\\*
    \idxbox{} & \llap{$\mathord{-}\,$}2(\bm{2772}+\overline{\bm{2772}},\bm{1}) - [(\bm{1890},\bm{6})+\text{c.c.}] - 4[(\bm{1890},\bm{3})+\text{c.c.}] \notag\\*
    \idxbox{} & \llap{$\mathord{-}\,$}3(\bm{1890}+\overline{\bm{1890}},\bm{1}) - (\bm{1215},\bm{8}) - (\bm{1215},\bm{1}) - 2(\bm{1008}+\overline{\bm{1008}},\bm{8}) \notag\\*
    \idxbox{} & \llap{$\mathord{-}\,$}[(\bm{1008},\bm{6})+\text{c.c.}] - 10[(\bm{1008},\bm{3})+\text{c.c.}] - 9(\bm{1008}+\overline{\bm{1008}},\bm{1}) \notag\\*
    \idxbox{} & \llap{$\mathord{-}\,$}[(\bm{990},\bm{3})+\text{c.c.}] - (\bm{990}+\overline{\bm{990}},\bm{1}) - [(\bm{630},\bm{6})+\text{c.c.}] \notag\\*
    \idxbox{} & \llap{$\mathord{-}\,$}8[(\bm{630},\bm{3})+\text{c.c.}] - 4(\bm{630}+\overline{\bm{630}},\bm{1}) - 2[(\bm{540},\bm{3})+\text{c.c.}] \notag\\*
    \idxbox{} & \llap{$\mathord{-}\,$}3(\bm{540}+\overline{\bm{540}},\bm{1}) - (\bm{240}+\overline{\bm{240}},\bm{8}) - [(\bm{240},\bm{6})+\text{c.c.}] \notag\\*
    \idxbox{} & \llap{$\mathord{-}\,$}8[(\bm{240},\bm{3})+\text{c.c.}] - 3(\bm{240}+\overline{\bm{240}},\bm{1}) - [(\bm{165},\bm{6})+\text{c.c.}] \notag\\*
    \idxbox{} & \llap{$\mathord{-}\,$}[(\bm{165},\bm{3})+\text{c.c.}] - 2(\bm{126}+\overline{\bm{126}},\bm{8}) - 3[(\bm{126},\bm{6})+\text{c.c.}] \notag\\*
    \idxbox{} & \llap{$\mathord{-}\,$}17[(\bm{126},\bm{3})+\text{c.c.}] - 10(\bm{126}+\overline{\bm{126}},\bm{1}) - 3(\bm{84}+\overline{\bm{84}},\bm{8}) \notag\\*
    \idxbox{} & \llap{$\mathord{-}\,$}7[(\bm{84},\bm{3})+\text{c.c.}] - 3(\bm{84}+\overline{\bm{84}},\bm{1}) - 2(\bm{45}+\overline{\bm{45}},\bm{8}) - 2[(\bm{45},\bm{3})+\text{c.c.}] \notag\\*
    \idxbox{} & \llap{$\mathord{-}\,$}3(\bm{45}+\overline{\bm{45}},\bm{1}) - 2(\bm{36}+\overline{\bm{36}},\bm{8}) - [(\bm{36},\bm{6})+\text{c.c.}] - 4[(\bm{36},\bm{3})+\text{c.c.}] \notag\\*
    \idxbox{} & \llap{$\mathord{-}\,$}3(\bm{36}+\overline{\bm{36}},\bm{1}) - 2[(\bm{9},\bm{6})+\text{c.c.}] - [(\bm{9},\bm{3})+\text{c.c.}] - (\bm{1},\bm{8})\,\bigr]
    \notag\\[3pt]
    \idxbox{\rlap{$+\,O(\tau^{11})\,.$}} &
    \label{eq:PL_O23_w3p}
\end{alignat}
\endgroup

\bibliography{references}
\bibliographystyle{utphys}

\end{document}